\documentclass[11pt, a4paper]{report}

\newif\ifarxiv

\arxivtrue

\usepackage[T1]{fontenc}
\usepackage[utf8]{inputenc}
\usepackage[top=20mm, bottom=20mm, left=25mm, right=25mm]{geometry}
\usepackage{amsmath, amssymb, amsfonts, amsthm, multirow} 
\usepackage{makeidx, tcolorbox, makeidx, etoc, enumitem, etoolbox} 
\usepackage[table]{xcolor}
\usepackage[bottom]{footmisc}
\usepackage[colorlinks=true, linktoc=all, linkcolor=black,
citecolor=red, urlcolor=blue]{hyperref}
\usepackage{ragged2e}
\makeindex

\numberwithin{equation}{chapter}

\usepackage[maxnames=6, giveninits, backref, sorting=none, style=numeric-comp, defernumbers=true]{biblatex}
\DefineBibliographyStrings{english}{
  backrefpage = {p.},
  backrefpages = {pp.},
}
\renewbibmacro*{doi+eprint+url}{%
  \printfield{eprint}%
  \newunit\newblock
  \iffieldundef{eprint}
    {\printfield{doi}%
     \newunit\newblock
     \iffieldundef{doi}
       {\usebibmacro{url+urldate}}
       {}}
    {}%
}\renewbibmacro*{in:}{%
  \ifboolexpr{
    test {\iffieldundef{journaltitle}}
    and
    test {\iffieldundef{booktitle}}
    and
    test {\iffieldundef{maintitle}}
  }
    {}
    {\printtext{\bibstring{in}\intitlepunct}}}
  \defbibenvironment{publist}
  {\begin{itemize}
      \setlength{\itemsep}{2\baselineskip}
      \setlength{\parskip}{0pt}
      \setlength{\parsep}{0pt}
    }
    {\end{itemize}}
  {\item[\textbullet\ \mkbibbrackets{\printfield{labelnumber}}]}

\newcommand{\todo}[1]{}
\newenvironment{note}{\begingroup\noindent\color{blue} \textbf{Note:} }{\endgroup}
\newcommand{\abstractformat}[2]{
  {\noindent\textsc{#1:}
    \vspace{2mm}

    \noindent
    #2
  }
}
\newcommand{\abstracts}{
  \ifarxiv
    \vspace*{\fill}
    \begin{center}
      \textbf{\textsc{Summary}}
    \end{center}
    \abstracten
    \vspace*{\fill}
  \else
    \vspace*{\fill}
    \abstractformat{Abstract}{\abstracten}
    \vspace*{\fill}
    \pagebreak
    \vspace*{\fill}
    \abstractformat{Résumé}{\abstractfr}
    \vspace*{\fill}
    \pagebreak
  \fi
}

\usepackage{tikz, tikz-cd}
\usetikzlibrary{calc, decorations.markings, external, shapes.misc,
  decorations.pathreplacing, patterns}
\usepackage{pgf, pgfplots}
\pgfplotsset{compat=1.18}
\usepgfplotslibrary{fillbetween}
\ifdefined\cachetikz
\fi
\tikzset{
  loops/.style={line width = 3pt, red, rounded corners=6pt, opacity=0.55}
  ,bullet/.style={fill, circle, inner sep=1pt}
  ,bigbullet/.style={fill, circle, minimum size=4pt}
  ,arrow at/.style n args={2}{
    postaction={decorate, decoration={markings, mark=at position #1 with {\arrow[scale=2]{#2}}}}
  }
  ,midarrow/.style={postaction = decorate, decoration = {markings, mark = at position 0.55 with {\arrow[scale=2]{>}}}}
  ,endarrow/.style={postaction = decorate, decoration = {markings, mark = at position 1 with {\arrow[scale=2]{>}}}}
  ,begarrow/.style={postaction = decorate, decoration = {markings, mark = at position 0.25 with {\arrow[scale=2]{>}}}}
  ,every picture/.style={baseline=(current bounding box.center)}
}
\newcommand\hcVertex{
  \coordinate (p1) at (0,0);
  \coordinate (p2) at (0.7,0);
  \draw[dashed] (p1) -- (p2);
  \draw (p1) -- ++(120:0.5);
  \draw (p1) -- ++(-120:0.5);
  \draw (p2) -- ++(60:0.5);
  \draw (p2) -- ++(-60:0.5);
  \coordinate (weight) at (0.35,-0.5);
}
\newcommand\sqVertex{
  \coordinate (p1) at (0,0);
  \draw (p1) -- ++(45:0.7);
  \draw (p1) -- ++(-45:0.7);
  \draw (p1) -- ++(135:0.7);
  \draw (p1) -- ++(-135:0.7);
  \coordinate (weight) at (0,-0.7);
}
\newcommand{\CClattice}[2]{
  \foreach \i in {0, 2, ..., #1}{
    \foreach \j in {0, 2, ..., #2}{
      \draw[midarrow] (\i, \j) -- (\i+1, \j+1);
      \draw[midarrow] (\i+1, \j+1) -- (\i+2, \j);
      \draw[midarrow] (\i+1, \j+1) -- (\i, \j+2);
      \draw[midarrow] (\i+2, \j+2) -- (\i+1, \j+1) ;
    }
  }
}

\allowdisplaybreaks

\newcommand{\ensaffiliation}{Laboratoire de Physique de l'ENS Paris}
\newcommand{\iphtaffiliation}{Institut de Physique Théorique, CEA Saclay}

\ifarxiv
  \newcommand{\jurylist}{}
  \newcommand{\juryitem}[3]{
    #1, #2 & #3 \\
  }
  \newcommand{\jurymember}[4]{
    \gappto\jurylist{\noindent\juryitem{#2}{#3}{#4}}
  }
  \newcommand{\jury}{
    \par\vspace{0.5cm}
    {\bfseries\sffamily\Large Composition of the jury:\par}
    \par\vspace{1.5cm}
    \setlength{\fboxsep}{8pt}
    \setlength{\extrarowheight}{4mm}
    \colorbox{gray!10}{
      \begin{tabular}{l @{\hskip 2cm} c}
        \renewcommand{\arraystretch}{2}
        \jurylist
      \end{tabular}
    }
  }
  \makeatletter
  \renewcommand{\maketitle}{%
    \vspace*{4cm}
    \begin{flushleft}
      {\parbox{0.7\textwidth}{\bfseries\sffamily\huge \@title\par}\par}

      \vspace{1.5cm}
      \hrule height .6mm
      \vspace{1.5cm}

      {\bfseries\sffamily\Large \@author\par}

      \vspace{0.7cm}
      \noindent Thesis prepared in
      \begin{itemize}
        \setlength{\itemsep}{1em}
        \setlength{\parskip}{0pt}
        \renewcommand{\labelitemi}{}
        \item {\textit{ \ensaffiliation}}
        \item {\textit{\noindent \iphtaffiliation}}
        \end{itemize}
        and defended in ENS Paris on July 3\textsuperscript{rd}, 2026.
      \vfill{}

      \begin{center}
        \tikzsetnextfilename{coverpic}
        \begin{tikzpicture}
          \draw[in=180, out=0] (-6,-1.5) to (-3,-.5) to (0,-1.5);
          \draw[out=0, in=0, looseness=2.5] (0, -1.5) to (0, 1.5);
          \draw[in=180, out=0] (-6,1.5) to (-3,.5) to (0,1.5);
          \draw[out=180, in=180, looseness=2.5] (-6,1.5) to (-6,-1.5);
          \draw[bend right=40] (-.9,0.1) to (.9,.1);
          \draw[bend left=40] (-.75,0) to (.75,0);
          \draw[bend right=40] (-6.9,0.1) to (-5.1,0.1);
          \draw[bend left=40] (-6.75,0) to (-5.25,0);
          \draw[very thick, blue] (-3, -0.5) arc (-90:90:0.2 and 0.5);
          \draw[very thick, blue, dashed] (-3, 0.5) arc (90:270:0.2 and 0.5);
          \draw[very thick, blue] (0.75, 0) arc (180:0:0.71 and 0.3);
          \draw[very thick, blue, dashed] (0.75, 0) arc (180:0:0.71 and -0.3);
          \draw[very thick, blue] (-6.75, 0) arc (0:180:0.71 and 0.3);
          \draw[very thick, blue, dashed] (-6.75, 0) arc (0:180:0.71 and -0.3);
          \node[draw, thick, inner sep=2pt, cross out] at (-6, -0.75) {};
          \draw[very thick, blue] (-5.5, -0.15) to[out=30,in=30] (-4.9,-1.2);
          \draw[very thick, blue, dashed] (-5.5, -0.15) to[out=-150,in=-150] (-4.9,-1.2);
        \end{tikzpicture}
      \end{center}

      \vfill{}
      \justifying
      \underline{\textbf{Abstract:}}
      \vspace{0.3cm}
      \abstractarxiv

    \end{flushleft}
    \pagebreak
    \vspace*{\fill}
    \begin{flushleft}
      \jury
    \end{flushleft}
    \vspace*{\fill}
    \pagebreak
  }
  \makeatother
\else

\fi

\ifarxiv
  \newcommand{\rapporteur}{Referee}
  \newcommand{\membrejury}{Member of the jury}
  \newcommand{\directeur}{Supervisor}
  \newcommand{\invite}{Invited member}
\else
  \newcommand{\rapporteur}{Rapporteur}
  \newcommand{\membrejury}{Membre du jury}
  \newcommand{\directeur}{Directeur de thèse}
  \newcommand{\invite}{Membre invité}
\fi

\jurymember{1}{Ingo Runkel}           {Université de Hamburg}      {\rapporteur}
\jurymember{2}{Jérôme Dubail}         {Université de Strasbourg}   {\rapporteur}
\jurymember{5}{Pasquale Calabrese}    {SISSA, Trieste}             {\membrejury}
\jurymember{4}{Olalla Castro-Alvaredo}{City, Université de Londres}{\membrejury}
\jurymember{3}{Hugo Duminil-Copin}    {Université de Genève}       {\membrejury}
\jurymember{6}{Jesper Jacobsen}       {Sorbonne Université}        {\directeur}
\jurymember{7}{Sylvain Ribault}       {IPhT, CEA Saclay}           {\directeur}
\jurymember{8}{Hubert Saleur}         {IPhT, CEA Saclay}           {\invite}

\title{Correlation functions of critical loop models}
\ifarxiv
  \date{July 3rd, 2026}
\else
  \entitle{Fonctions de corrélation des modèles de boucles critiques}
  \date{3 Juillet 2026}
\fi
\author{Paul Roux}

\newcommand{\abstractarxiv}{

  We construct the correlation functions of critical loop models. We conjecture that in the
  continuum limit, they can be expanded into infinite sums of conformal blocks, whose
  coefficients are products of three-point structure constants and fusion
  diagrams in an infinite modular tensor category. We give a closed-form formula for the
  three-point structure constants, and explicitly evaluate the fusion diagrams in a few
  examples.

  Our approach combines conformal bootstrap techniques, and algebraic techniques inspired by the
  lattice discretisations of the CFT. We test our construction by comparing our results to
  numerical transfer matrix calculations, and to numerical bootstrap results.

  We provide a pedagogical introduction to loop models: mapping between 2D loop models and 1+1D
  quantum spin chains, representation theory of the Temperley--Lieb algebra, Deligne construction
  of the representations of the classical groups $O(n)$, $U(n)$ and $S_Q$, and derivation of the
  critical exponents by the Coulomb gas technique.
  
}

\newcommand{\abstracten}{

  We study three statistical lattice models of interacting spins: the $O(n)$, $PSU(n)$ and
  $Q$-Potts models. We show that the correlation functions of these models can be expressed in
  terms of correlation functions of models of non-intersecting loops. We construct transfer
  matrices for the spin and loop models, and show that they are elements of Temperley--Lieb
  algebras. We present a pedagogical introduction to the representation theory of these
  algebras.

  By taking the continuum limit of these lattice models at their critical point, we construct a
  family of Conformal Field Theories, dubbed loop CFTs. We review the determination of their
  spectrum of conformal dimensions of these CFTs by computing the continuum limit of the torus
  partition functions of the lattice models. Moreover, we extend the techniques used in the
  original derivation to compute the partition functions in the presence of a topological defect
  line carrying an element of the global symmetry group. This allows us to characterise the
  action of the symmetry group on the conformal fields. We rederive this result by algebraic
  means, by computing branching rules from the Deligne category of the global symmetry group to
  the Temperley--Lieb category.

  Our approach emphasises the importance of the structure of the space of states of the
  theory. By decomposing the space of states under the action of the conformal algebra and its
  commutant, we obtain the decomposition of correlation functions on arbitrary surfaces into
  conformal blocks, in a way that manifestly satisfies conformal bootstrap equations. This
  decomposition involves several new results:
  \begin{itemize}
  \item Three-point structure constants: we present a closed-form formula for all three-point
    structure constants of loop models. We provide evidence of its validity by computing
    three-point functions of the lattice models by numerical transfer matrix techniques, and
    comparing our result with a rigorous result from probability theory.
  \item Conformal blocks: we give formulas for logarithmic torus one-point blocks, and extend
    the known relation between torus one-point blocks and sphere four-point blocks to all blocks
    that appear in loop models, including logarithmic and interchiral blocks. This proves that
    the modular covariance of the torus one-point functions can be deduced from the crossing
    symmetry of four-point functions in loop models.
  \item Factorisation of structure constants: we show that general structure constants are
    products of three-point structure constants, multiplied by rational functions. We explain
    the algebraic origin of these rational functions, and give diagrammatic formulas to compute
    them, using the simple idempotents of the Temperley--Lieb category, known as Jones--Wenzl
    projectors. We check the validity of this approach by comparing these algebraic results with
    numerical bootstrap results.
  \end{itemize}

}

\newcommand{\abstractfr}{

  Nous étudions trois modèles statistiques sur réseau de spins en interaction : les modèles
  $O(n)$, $PSU(n)$ et de Potts à $Q$ états. Nous montrons que les fonctions de corrélation de
  ces modèles peuvent être exprimées en termes de fonctions de corrélation de modèles
  statistiques de boucles sans croisements. Nous construisons des matrices de transfert pour les
  modèles de spins et de boucles, et montrons qu’elles sont des éléments d’algèbres de
  Temperley--Lieb. Nous présentons une introduction pédagogique à la théorie des représentations
  de ces algèbres.

  En prenant la limite continue de ces modèles sur réseau à leur point critique, nous
  construisons une famille de théories conformes des champs, appelées CFT de boucles. Nous
  rappelons la détermination du spectre des dimensions conformes de ces CFT en calculant la
  limite continue des fonctions de partition sur le tore des modèles sur réseau. De plus, nous
  étendons les techniques utilisées dans la dérivation originale afin de calculer les fonctions
  de partition en présence d’une ligne de défaut topologique portant un élément du groupe de
  symétrie globale. Cela nous permet de caractériser l’action du groupe de symétrie sur les
  champs conformes. Nous retrouvons également ce résultat par une méthode algébrique, en
  calculant les règles de branchement de la catégorie de Deligne du groupe de symétrie globale
  vers la catégorie de Temperley--Lieb.

  Notre approche met l’accent sur l’importance de la structure de l’espace des états de la
  théorie. En décomposant cet espace sous l’action de l’algèbre conforme et de son commutant,
  nous obtenons la décomposition en blocs conformes des fonctions de corrélation sur des
  surfaces arbitraires, d’une manière qui satisfait manifestement les équations du bootstrap
  conforme. Cette décomposition fait intervenir plusieurs nouveaux résultats :
  \begin{itemize}
  \item Constantes de structure à trois points : nous présentons une formule explicite pour
    toutes les constantes de structure à trois points des modèles de boucles. Nous donnes des
    preuves de sa validité en calculant numériquement des fonctions à trois points des modèles
    sur réseau à l’aide de techniques de matrices de transfert, puis en comparant nos résultats
    avec un résultat rigoureux issu de la théorie des probabilités.
  \item Blocs conformes : nous donnons des formules pour les blocs logarithmiques à un point sur
    le tore, et étendons la relation connue entre les blocs à un point sur le tore et les blocs
    à quatre points sur la sphère à tous les blocs apparaissant dans les modèles de boucles, y
    compris les blocs logarithmiques et interchiraux. Cela démontre que la covariance modulaire
    des fonctions à un point sur le tore peut être déduite de la symétrie de croisement des
    fonctions à quatre points dans les modèles de boucles.
  \item Factorisation des constantes de structure : nous montrons que les constantes de
    structure générales sont des produits de constantes de structure à trois points, multipliées
    par des fonctions rationnelles. Nous expliquons l’origine algébrique de ces fonctions
    rationnelles et donnons des formules diagrammatiques permettant de les calculer à partir des
    idempotents simples de la catégorie de Temperley--Lieb, connus sous le nom de projecteurs de
    Jones--Wenzl. Nous vérifions la validité de cette approche en comparant les résultats
    algébriques avec des résultats obtenus par le bootstrap numérique.
  \end{itemize}

}

\begin{document}

\nocite{rjrs24, jnrr25, rrj25}

\maketitle

\cleardoublepage
\vspace*{\fill}
\begin{flushright}
  \textit{À ceux que j'aime}
\end{flushright}
\vspace*{\fill}
\pagebreak

\abstracts{}

\newpage
\begingroup
\newgeometry{top=-0.5cm,bottom=2.5cm}

\renewcommand{\contentsname}{Contents}
\etocsettocdepth{subsection}
\etocsettocstyle{\chapter*{Contents}\vspace{-1cm}}{}
\tableofcontents

\restoregeometry
\endgroup
\newpage

\chapter*{Publications}

This thesis is based on the following publications:

\vspace{2cm}

\printbibliography[
  keyword=paulroux,
  heading=none,
  env=publist
]

\chapter*{Introduction}
\addcontentsline{toc}{chapter}{Introduction}
\renewcommand{\theequation}{\arabic{equation}}

\todo{
  \underline{New intro}

  Quantum Field Theories (QFTs) are a family of theories which describe a wide range of
  phenomena, in high-energy physics, in statistical mechanics and in condensed matter
  problems. A key concept in QFT is the Renormalisation Group (RG): it allows one to find an
  approximate solution to any QFT that is close to a QFT whose solution is known.

  Conformal Field Theories (CFTs) are Quantum Field Theories which have an additional symmetry
  under conformal transformations of spacetime. CFTs are fixed points of the RG. On the one
  hand, this makes them challenging to study: they cannot be obtained by a small perturbation of
  another theory, rendering RG approximation schemes inapplicable. On the other hand, this makes
  them fundamental: if we can solve a CFT, we can then approximately solve all QFTs close to it.

  In general, CFTs are not analytically tractable. Nonetheless, the conformal symmetry gives
  access to a method called the conformal bootstrap, which makes it possible to constrain the
  space of consistent CFTs, and perform numerical computations to high accuracy, a famous
  example being the critical exponents of the 3D Ising model. In spacetime dimension $D=2$, due
  to the conformal algebra being infinite dimensional, a few non-trivial CFTs
  have been exactly solved, which essentially fall into two classes:

  \begin{itemize}
  \item Rational CFTs: these include in particular minimal models and integer-level WZW
    models
  \item Irrational CFTs with a continuous spectrum and no conformal spins: these include in
    particular Liouville theory and the $H_3^+$ model \cite{rt05}
  \end{itemize}

  General CFTs on the other hand are expected to have conformal spins, be irrational and their
  spectra could have discrete and continuous parts. A step towards understanding these general
  CFTs is thus to find wider classes of exactly solvable theories.

  \subsubsection{Loop CFTs}
  
  A natural way to construct CFTs is as limits of critical lattice models. At the critical
  point, the divergence of the correlation length makes it possible to describe universal
  properties of these models by a CFT. One of the simplest classes of statistical lattice models
  is models of interacting spins. This includes the Ising model, and more generally the $O(n)$,
  $PSU(n)$ and $Q$-Potts models. As we review in section \ref{sec: lattice models}, these models
  can all be mapped to statistical models whose configurations are sets of non-intersecting
  loops, in which each loop has a statistical weight $n$, where $n$ is the number of components
  of the spins in the cases of the $O(n)$ and $PSU(n)$ models, and $n=\sqrt{Q}$ in the case of
  the Potts model, see \. As such, loop models are well-defined for arbitrary values of the loop weight
  $n$, in contrast to spin models.

  The formulation of these models in terms of loops allows one to understand the common algebraic
  properties of these seemingly very different spin models: their transfer matrices can all be
  written as elements of the Temperley--Lieb algebra, which we study in section \ref{sec: spin
    chains}. Because the parameter $n$ can take arbitrary values in the loop model, we can infer
  results at non-generic values of $n$ by taking limits from generic values, which are technically
  simpler to study.

  The spectrum of conformal dimensions of loop models was determined long ago from the computation
  of their torus partition functions \cite{fsz87}. We review this computation in section \ref{sec:
    coulomb gas}. The results show that the space of states consists of a countable infinity of
  modules of the conformal algebra.  The unique feature of loop models is that the modules of the
  conformal algebra have non-integer multiplicities. As we showed in \cite{rjrs24} and discuss in
  sections \ref{sec: bimod} and \ref{sec: alg}, this must be attributed to a categorical symmetry
  of the model. Loop models also display other features which make them technically more
  difficult to study, but are not unique to loop models:
  \begin{itemize}
  \item They are non-unitary: this is also the case of most minimal models.
  \item They involve non-diagonal fields, i.e. fields with a conformal spin: this is also the case
    of minimal models of the $D$-series in particular.
  \item Their spectrum involves logarithmic modules of the conformal algebra: this is for instance
    also the case of the $GL(1|1)$ Wess-Zumino-Witten model \cite{ss05}, which is completely
    solved.
  \end{itemize}
  After the initial computation of the spectrum of conformal dimensions, the computation of
  correlation functions of loop models has seen little progress until the introduction of
  conformal bootstrap techniques \cite{dv10,ei15,prs16,js18} which we present in this thesis.
}

Conformal Field Theories (CFTs) play a distinguished role among Quantum Field Theories: they sit at the
end of flow lines of the Renormalisation Group.

A natural way to construct CFTs is as limits of critical lattice models. At the critical point,
the divergence of the correlation length makes it possible to describe universal properties of
these models by a CFT. One of the simplest classes of statistical lattice models is models of
interacting spins. This includes the Ising model, and more generally the $O(n)$, $PSU(n)$ and
$Q$-Potts models. As we review in section \ref{sec: lattice models}, these models can all be
mapped to statistical models whose configurations are sets of non-intersecting loops, in which
the number $n$ of components of the spins becomes the statistical weight of the loops, with
$n=\sqrt{Q}$ in the case of the Potts model. As such, loop models are well-defined for
arbitrary values of the loop weight $n$, in contrast to spin models.

The formulation of these models in terms of loops allows one to understand the common algebraic
properties of these seemingly very different spin models: their transfer matrices can all be
written as elements of the Temperley--Lieb algebra, which we study in section \ref{sec: spin
  chains}. Because the parameter $n$ can take arbitrary values in the loop model, we can infer
results at non-generic values of $n$ by taking limits from generic values, which are technically
simpler to study.

The spectrum of conformal dimensions of loop models was determined long ago from the computation
of their torus partition functions \cite{fsz87}. We review this computation in section \ref{sec:
  coulomb gas}. The results show that the space of states consists of a countable infinity of
modules of the conformal algebra.  The unique feature of loop models is that the modules of the
conformal algebra have non-integer multiplicities. As we showed in \cite{rjrs24} and discuss in
sections \ref{sec: bimod} and \ref{sec: alg}, this must be attributed to a categorical symmetry
of the model. Loop models also display other features which make them technically more
difficult to study, but are not unique to loop models:
\begin{itemize}
\item They are non-unitary: this is also the case of most minimal models.
\item They involve non-diagonal fields, i.e. fields with a conformal spin: this is also the case
  of minimal models of the $D$-series in particular.
\item Their spectrum involves logarithmic modules of the conformal algebra: this is for instance
  also the case of the $GL(1|1)$ Wess-Zumino-Witten model \cite{ss05}, which is completely
  solved.
\end{itemize}
After the initial computation of the spectrum of conformal dimensions, the computation of
correlation functions of loop models has seen little progress until the introduction of
conformal bootstrap techniques \cite{dv10,ei15,prs16,js18} which we present in this thesis.

\subsubsection{Integrability}

Loop models are known to be integrable \cite{nie82}. Integrability techniques have at least two
advantages over CFT techniques:
\begin{itemize}
\item Integrability techniques describe entire Renormalisation Group flows between CFTs, instead
  of only describing universal properties of the critical point \cite{abf84,zam87c,zam89}.
\item They capture non-universal properties of the models, allowing for the exact determination
  of physical properties of the models such as their free energy \cite{bax85}, or the study of
  the dynamics of out-of-equilibrium systems \cite{cc06,ce13,cdy16}.
\end{itemize}
In integrable models, the fundamental objects are not local fields, but asymptotic multiparticle
states. Correlation functions can then be computed by resumming form-factors, which are matrix
elements of operators between the asymptotic states \cite{jms21}. This makes it difficult to
exploit the notion of locality, and consequently it is difficult to obtain closed-form
expressions for correlation functions by these techniques. For that reason, in this thesis we
will not present nor use integrability techniques.

\subsubsection{Conformal bootstrap in 2D}

The conformal bootstrap method, on the other hand, exploits locality by postulating that all
correlation functions can be computed from the data of the spectrum of conformal dimensions and
the three-point structure constants. Given the three-point structure constants, correlation
functions can be expressed in terms of a set of functions called conformal blocks, which are
completely determined by conformal symmetry, and are thus model-independent. Decomposing a
correlation function into conformal blocks can be done in several different channels, and the
bootstrap equations state that the result should be independent of a choice of channel. This
requirement leads to constraints on the spectrum and the three-point structure constants. In
spacetime dimensions $d \geq 3$, this approach has been systematically used to numerically
constrain the space of possible theories \cite{prv18}.

In dimension $2$, the infinite-dimensional conformal algebra leads to stronger constraints and
allows in favorable cases the complete determination of the correlation functions. There are
essentially two classes of models for which this is possible:
\begin{itemize}
\item Rational CFTs, in which the space of states consists of finitely many modules of the
  conformal algebra. These include in particular minimal models and integer-level WZW
  models. These models can typically be solved by algebraic techniques, see
  e.g. \cite{ms89c,frs10}.
\item Irrational CFTs with a continuous spectrum and no conformal spins. These include in
  particular Liouville theory and the $H_3^+$ model \cite{rt05}. In Liouville theory in
  particular, requiring the consistency of correlation functions involving degenerate fields
  leads to shift equations, which determine the behaviour of three-point structure constants
  under a shift of their parameters \cite{tes01a,gkrv20}. These shift equations have a unique
  solution, so they completely fix all correlation functions.
\end{itemize} 
Loop models stand in between these two cases: they have a discrete, but infinite spectrum, and
contain fields with arbitrary conformal spins. Moreover, as we explain in section \ref{sec:
  bootstrap}, we do not know how to completely fix their three-point structure constants from
shift equations, though there are reasons to believe it is possible. Despite this, an exact
formula for their three-point structure constants was proposed in \cite{nrj23}, which we present
in \eqref{cref}. This formula was numerically checked in our work \cite{jnrr25} to describe the
critical limit of the three-point functions of lattice loop models, see section \ref{sec: 3pt}.

\subsubsection{Global symmetry in conformal loop models}

Contrary to most exactly solved Conformal Field Theories, in loop models structure constants for
higher-order correlation functions are not products of three-point structure constants:
numerical bootstrap results show that structure constants can in general be written as products
of three-point structure constants, multiplied by algebraic factors, which are rational
functions in the loop weights.

This feature is unique among exactly solved CFTs: in WZW models for instance, local fields
transform under the action of a Lie algebra $\mathfrak{g}$. There is an associated family of chiral
conserved Noether currents. 

This is different to what happens in most CFTs with a group symmetry. In WZW models for
instance, local fields transform under the action of a Lie algebra symmetry $\mathfrak{g}$. The
continuum theory has an associated family of chiral conserved Noether currents. The conformal
fields correspondingly have integer multiplicities, which are the dimensions of the
representations of $\mathfrak{g}$ they carry. Seen under this 
Structure constants for  
The representation theory of the affine current algebra
$\hat{\mathfrak{g}}$ constrains the operator product expansions, making it possible to exactly solve the
models.

In loop models, there is a local operator $J$ of conformal dimensions $(1, 0)$, but it is not
conserved: $\bar \partial J \neq 0$. Instead of a module of an affine algebra
$\hat{\mathfrak{g}}$, the space of states is thus factorised as a bimodule: it is acted upon by the
conformal algebra and an algebra of symmetries which commute with conformal
transformations. This algebra was first introduced in \cite{rs07a}, and we gave its categorical
interpretation in \cite{rjrs24}, see also \cite{jrs22}. As we argue in \ref{sec: alg}, the
bimodule structure of the space of states allows to explicitly decompose correlation functions
over conformal blocks, in a way that is manifestly independent of the choice of channels. This
shows that structure constants can be factorised as products of three-point structure constants,
multiplied by rational functions. The rational functions originite from the categorical
symmetry, and they can be computed explicitly by diagrammatic rules, expressed in terms of
simple idempotents in a quotient of the periodic Temperley--Lieb category, which are operators
known as Jones--Wenzl projectors. Our construction is general, and makes it possible in principle
to compute the structure constants of arbitrary correlation functions of loop models. These
results are new, and were obtained in collaboration with Jesper Jacobsen and Hubert Saleur.

In the case of the torus one-point functions, we check that the algebraic predictions agree with
the results of numerical bootstrap calculations done in our work \cite{rrj25}. In this work, we
also derived new results about one-point logarithmic and interchiral conformal blocks, which we
present in section \ref{subsec: log}. In particular, in this work we showed that in conformal
loop models the modular covariance of torus one-point function can be deduced from the crossing
symmetry of sphere four-point functions. This is in contrast with the case of minimal models, in
which the two constraints are independent \cite{ms89b}.

\subsubsection{Notations}

We will use the following notations:
\begin{itemize}
\item The parameter $n$ of the $O(n)$ and $PSU(n)$ models is parametrised as
  \begin{align}
    \label{eq:270}
    n = -2 \cos \pi \beta^2 \ .
  \end{align}
\item The parameter $Q$ of the $Q$-Potts model is parametrised as
  \begin{align}
  \label{eq:340}
    Q = 4 \cos^2 \pi \beta^2 \ .
  \end{align}
\item The central charge $c$ of the Virasoro algebra is parametrised by
  \begin{align}
  \label{eq:396}
  c = 13 - 6\beta^2 - 6\beta^{-2} \ .
  \end{align}
\item Modules of Temperley--Lieb algebras are denoted with the letter $\mathcal{W}$
\item Modules of the Virasoro algebra $\operatorname{Vir}$ are denoted with the letter $\mathcal{V}$
\item Modules of the conformal algebra $\mathfrak{C}_c = \operatorname{Vir} \oplus \overline{\operatorname{Vir}}$ are
  denoted with the letter $\mathcal{C}$
\item Conformal dimensions are denoted $(\Delta, \bar\Delta)$, and parametrised by a momentum $P$
  \begin{align}
  \label{eq:397}
    \Delta(P) = P^2 - \frac{c-1}{24} \ .
  \end{align}
  We will often use the Kac parametrisation of the momentum
  \begin{align}
    \label{eq:277}
    P_{(r, s)} = \frac12 (\beta r - \beta^{-1}s) \ ,
  \end{align}
  and denote $\Delta_{(r, s)} = \Delta(P_{(r, s)})$.
\item The weights of non-contractible loops will often be parametrised as
  \begin{align}
  \label{eq:400}
  w = 2\cos(2\pi \beta P) \ .
  \end{align}
\end{itemize}

\chapter{Lattice models and spin chains}
\label{chap: models}
\renewcommand{\theequation}{\thechapter.\arabic{equation}}

Physical magnets can be modelled by representing a magnetic solid as a lattice formed of small
magnetic dipoles called spins. The simplest approximation, known as the Ising model, is to model
spins as either pointing up or down. We introduce three families of
2-dimensional lattice models that generalise this: the $O(n)$, $PSU(n)$ and $Q$-Potts spin
models, in equations \eqref{eq:30}, \eqref{eq:46} and \eqref{eq:91}.

At high temperatures, these three models can be mapped to three statistical
models of loops, which we dub $O(n)$, $PSU(n)$ and $Q$-Potts loop models. These models are defined by the
probability laws given in \eqref{eq:12}, \eqref{eq:55} and \eqref{eq:96}.

At high temperatures,
observables of these spin models can be computed using statistical models of loops, dubbed the
$O(n)$, $PSU(n)$ and $Q$-Potts loop models. From the point of view of an observer moving along
an axis of the lattice, $d$-dimensional classical statistical models can equivalently be seen as
$d-1$ dimensional spin chains, with dynamics governed by an operator called the transfer matrix
\index{transfer matrix}, akin to the Hamiltonian operator of quantum mechanics.

\section{Spin and loop models}
\label{sec: lattice models}

This section introduces the $O(n)$, $PSU(n)$ and $Q$-Potts models, in their spin and loop
formulations. We define the correlation functions in both the spin and the loop models, and show
that correlation functions of loops can be seen as an analytic extension of the correlation
functions of spins.

\subsection{The \texorpdfstring{$O(n)$}{O(n)} model}
\label{subsec: O(n)}

\subsubsection{The spin \texorpdfstring{$O(n)$}{O(n)} model}

A natural extension of the Ising model is to model the dipoles as unit vectors
$S_i \in \mathbb{R}^n, |S_i|=1$ pointing in an arbitrary direction. For $n = 1$ in particular we recover
the configurations $S_i \in \{\pm1\}$ of the Ising model, and for $n=2$ we get the configurations of
the XY model. The dipoles sit at the vertices $i \in V$ of a lattice, with edges $e \in E$ between
nearest neighbours. They have an interaction energy that aligns neighbours:
\begin{align}
  \label{eq:27}
- \beta E(S) = \sum_{(ij) \in E} n x \ S_i \cdot S_j \ ,
\end{align}
where $\cdot$ denotes the euclidean scalar product of $\mathbb{R}^n$, $S = \{ S_i, i \in V \}$ is the set of
all the spins, $x > 0$ is a coupling constant and $\beta$ is the inverse temperature of the
system. We neglected interactions between spins which are not nearest neighbours, which is why
the sum is over the set of edges $E$ of the lattice. We also assumed that all pairs of spins
interact with the same coupling $n x$, which means that the lattice represents an ideal crystal
whose unit cell contains a single spin. The factor of $n$ in this definition is chosen for later
convenience.

At thermal equilibrium, the probability of a configuration is given in the canonical ensemble by
the Maxwell-Boltzmann (or Gibbs) distribution:
\begin{align}
  \label{eq:26}
\mathbb{P}(S) \propto e^{-\beta E(S)} = \prod_{(ij) \in E}e^{n x S_i \cdot S_j} \ ,
\end{align}
where the proportionality factor is such that the distribution has total weight 1.
This distribution is invariant under the action of the orthogonal group $O(n)$ on
all spins simultaneously:
\begin{align}
  \label{eq:29}
  \forall g \in O(n), \quad \mathbb{P}(\{ g S_i\}) = \mathbb{P}( \{ S_i \}) \ .
\end{align}
We say that the model has a global $O(n)$ symmetry.

Instead of studying the model defined by the distribution \eqref{eq:26}, we will focus on the
model defined by
\begin{align}
  \label{eq:30}
 \mathbb{P}(S) = \frac{1}{Z} \prod_{(ij) \in E} (1 + n x S_i \cdot S_j) \ ,  
\end{align}
where the normalising constant $Z$ is called the partition function. This model is equivalent
to the model described by \eqref{eq:26} when $x \ll 1$, i.e. at high-temperature. We will argue in
chapter \ref{chap: spectrum} that when $x < x_c$ where $x_c$ is given in \eqref{eq:132}, the two
models are in the same universality class. We prefer the model defined by \eqref{eq:30} because
it can be mapped exactly to a loop model, as we now show.

\subsubsection{High temperature expansion}

The partition function $Z$ introduced in \eqref{eq:30} as the normalisation of the probability
distribution is an important quantity in statistical mechanics:
\begin{align}
  \label{eq:33}
  Z = \int \mathrm{d} S \ e^{-\beta E(S)} = \int \mathrm{d}S \prod_{(ij) \in E} (1 + n x S_i \cdot S_j) \ ,
\end{align}
where $\int \mathrm{d}S = \int_{(\mathbb{S}^{n-1})^V}\prod_i \mathrm{d}S_i$ is the integration over all
the spins, each integrated over the unit sphere $\mathbb{S}^{n-1} \subset \mathbb{R}^n$.

Following \cite{Nienhuis81}, let us expand the product in \eqref{eq:33}. The result will be a
sum of terms, where for each edge $(ij) \in E$ we can choose either the term $1$ or the term $n
x S_i \cdot S_j$. We denote $A \subseteq E$ the set of edges for which we choose the latter:
\begin{align}
  \label{eq:34}
Z = \int \mathrm{d}S \sum_{A \subseteq E} \prod_{(ij) \in A} n x S_i \cdot S_j \
.
\end{align}

Let us focus on a particular spin $S_{i_0}$. In the term corresponding to some $A \subseteq E$
in the product of \eqref{eq:34}, $S_{i_0}$ appears as many times as the number of edges $(i_0j)
\in A$. This number is called the valency of $A$ at $i_0$. If the valency is odd, the spin
appears an odd number of times and the integral over $\mathrm{d}S_{i_0}$ vanishes. Therefore
after integration there only remain the subsets $A$ which have an even valency at every vertex.

We have so far not specified the lattice $E$ on which we consider the model. We are eventually
interested in universal properties of the model, which by definition do not depend on the exact
microscopic details of the lattice. Even then, when we choose a particular lattice model we are
forced to deal with some of its non-universal properties. As long as we do not change the
universality class, we should thus choose the specifics of the lattice model to our convenience.

The partition function \eqref{eq:34} is particularly simple on a honeycomb lattice. Indeed, on
the honeycomb lattice, an even valency can only be $0$ or $2$. We denote
\begin{align}
\label{eq:216}
  \mathcal{L}(E) = \{ A \subseteq E, A \text{ has only even valencies } \}
\end{align}
the collection of such subsets of edges. Elements of $\mathcal{L}(E)$ are configurations of loops.
It is impossible for two loops to intersect, since this would require a vertex of valency four.
\newcommand{\upl}{-- ++(120:1cm)}
\newcommand{\upr}{-- ++(60:1cm)}
\newcommand{\downl}{-- ++(-120:1cm)}
\newcommand{\downr}{-- ++(-60:1cm)}
\newcommand{\lef}{-- ++(180:1cm)}
\newcommand{\rig}{-- ++(0:1cm)}
\newcommand{\hexagon}[2]{
  \begin{scope}[shift={(#1, #2)}]
    \draw (0:\a)
    \foreach \angle in {60,120,180,240,300,360} { -- (\angle:\a) };
  \end{scope}
}
\begin{equation}
  \tikzsetnextfilename{hclat}
  \begin{tikzpicture}[scale=0.5]
    \pgfmathsetmacro{\a}{1} 
    \foreach \row in {0,...,4} {
      \foreach \col in {0,...,5} {
        \pgfmathsetmacro{\x}{\col * 1.5}
        \ifodd\col
          \pgfmathsetmacro{\y}{\row * sqrt(3) + sqrt(3) / 2}
        \else
          \pgfmathsetmacro{\y}{\row * sqrt(3)}
        \fi
        \hexagon{\x}{\y}
      }
    }
    \pgfmathsetmacro{\rt}{sqrt(3)}
    \draw[loops, rounded corners=4pt] (2, \rt) \upr \rig \downr \rig
    \downr \downl \lef \upl \lef -- cycle;
    \pgfmathsetmacro{\y}{sqrt(3) * 3.5}
    \draw[loops, rounded corners=4pt] (3.5, \y) \upr \rig \upr \rig \upr
    \rig \downr \downl \downr \downl \lef \upl \lef \downl \lef -- cycle;
    \pgfmathsetmacro{\y}{sqrt(3) * 2}
    \draw[loops, rounded corners=4pt] (-1, \y) \upr \rig \downr \downl \lef -- cycle;
  \end{tikzpicture}
\end{equation}
In the partition function \eqref{eq:34} we can permute the sum and the integral and perform the
integration over the spin variables using
\begin{subequations}
    \label{eq:8}
  \begin{align}
    &\int \mathrm{d}S_i = 1 \quad (\text{choice of normalisation})\\
    &\int \mathrm{d}S_i \ S_i^a S_i^b = \frac{\delta_{a, b}}{n} \ .
  \end{align}
\end{subequations}
For each vertex $i$ sitting on a loop, denoting $i-1$ and $i+1$ the two
neighbours of the vertex on the loop, we get a factor
\begin{align}
  \label{eq:28}
n x \int \mathrm{d}S_i \ (S^a_{i-1} S_i^a)(S_i^b S_{i+1}^b) = x \,
\delta_{a, b} \, S^a_{i-1} S^a_{i+1} \ .
\end{align}
The indices $a, b$ in \eqref{eq:28} are fixed. Integrating over all the spins on a loop
containing $N$ vertices and $N$ edges thus gives a factor $x^N \delta_a^a = x^N n$. We finally arrive
at
\begin{align}
  \label{eq:32}
  Z = \sum_{A \in \mathcal{L}(E)} x^{|A|} n^{\ell(A)} \ ,
\end{align}
where $|A|$ denotes the number of edges in $A$ and $\ell(A)$ the number of loops
formed by $A$. An edge in $A$ is called a monomer, and we say that $x$ is the weight of
monomers, and $n$ the weight of loops.

\subsubsection{The loop \texorpdfstring{$O(n)$}{O(n)} model}

For $n \in \mathbb{R}_{> 0}$, we define the loop $O(n)$ model as the statistical model whose
configurations are configurations of loops $A \in \mathcal{L}(E)$ and with probability law
\begin{align}
  \label{eq:12}
\mathbb{P}(A) = \frac{1}{Z} x^{|A|} n^{\ell(A)}.
\end{align}
By construction, for $n \in \mathbb{N}$ the high-temperature expansion of
\eqref{eq:32} shows that this model has the same partition function as the spin $O(n)$ model:
\begin{align}
  \label{eq:7}
Z^{\text{spin } O(n)} \underset{n \in \mathbb{N}^{*}}= Z^{\text{loop }O(n)}.
\end{align}
However, the probability \eqref{eq:12} is well-defined for any $n > 0$. Notice that the model is
called $O(n)$ model in reference to its relation with the spin $O(n)$ model, but there exists no
action of the group $O(n)$ on the configurations of the loop model. To make explicit the
relation between loop and spin variables, we can construct a statistical model whose
configurations are pairs $(S, A)$, with probability law
\begin{align}
  \label{eq:10}
  \mathbb{P}(S, A) = \prod_{(ij) \in A} n x S_i \cdot S_j \ .
\end{align}
The high temperature expansion detailed before \eqref{eq:32} shows that the
marginals of this law are the spin and loop probabilities:
\begin{align}
  \label{eq:11}
\int \mathrm{d} S \ \mathbb{P}(S, A) = \mathbb{P}(A) \ , \qquad \sum_{A \in
\mathcal{L}(E)} \mathbb{P}(S, A) = \mathbb{P}(S) \ .
\end{align}

We dub this model the joint $O(n)$ model. In the joint model, we see that edges in $A$ represent
contractions between tensors. While the loop $O(n)$ model only makes sense as a probabilistic
model when $x, n > 0$, physical quantities such as its partition function and correlation
functions are well-defined for $x, n \in \mathbb{C}$. In particular the $O(-2)$ model is related
to symplectic fermions.

\subsubsection{Critical point}

The value of the critical coupling $x_c$ of the $O(n)$ model was first determined in \cite{wns92} by mapping the
$O(n)$ model on the honeycomb lattice to a more general integrable model on the square
lattice. The integrable model on the square lattice is also a loop model, in which each vertex
can be in 9 different states:
\begin{equation}
  \label{eq:79}
\renewcommand{\arraystretch}{2}
\begin{array}{c c c c c}
  \tikzsetnextfilename{rho1}
  \begin{tikzpicture}
    \sqVertex
    \node at (weight) {$\rho_1$};
  \end{tikzpicture}
  &
    \tikzsetnextfilename{rho2}
    \begin{tikzpicture}
      \sqVertex
      \node at (weight) {$\rho_2$};
      \draw[loops] ++(135:0.7) -- (p1) -- ++(-135:0.7);
    \end{tikzpicture}
  & \tikzsetnextfilename{rho3}
    \begin{tikzpicture}
      \sqVertex
      \node at (weight) {$\rho_3$};
      \draw[loops] ++(45:0.7) -- (p1) -- ++(-45:0.7);
    \end{tikzpicture}
  & \tikzsetnextfilename{rho4}
    \begin{tikzpicture}
      \sqVertex
      \node at (weight) {$\rho_4$};
      \draw[loops] ++(-45:0.7) -- (p1) -- ++(-135:0.7);
    \end{tikzpicture}
  & \tikzsetnextfilename{rho5}
    \begin{tikzpicture}
      \sqVertex
      \node at (weight) {$\rho_5$};
      \draw[loops] ++(135:0.7) -- (p1) -- ++(45:0.7);
    \end{tikzpicture}
  \\
  \tikzsetnextfilename{rho6}
  \begin{tikzpicture}
    \sqVertex
    \node at (weight) {$\rho_6$};
    \draw[loops] ++(-135:0.7) -- (p1) -- ++(45:0.7);
  \end{tikzpicture}
  & \tikzsetnextfilename{rho7}
    \begin{tikzpicture}
      \sqVertex
      \node at (weight) {$\rho_7$};
      \draw[loops] ++(135:0.7) -- (p1) -- ++(-45:0.7);
    \end{tikzpicture}
  & \tikzsetnextfilename{rho8}
    \begin{tikzpicture}
      \sqVertex
      \node at (weight) {$\rho_8$};
      \draw[loops] ++(135:0.7) -- (p1) -- ++(-135:0.7);
      \draw[loops] ++(-45:0.7) -- (p1) -- ++(45:0.7);
    \end{tikzpicture}
  & \tikzsetnextfilename{rho9}
    \begin{tikzpicture}
      \sqVertex
      \node at (weight) {$\rho_9$};
      \draw[loops] ++(135:0.7) -- (p1) -- ++(45:0.7);
      \draw[loops] ++(-135:0.7) -- (p1) -- ++(-45:0.7);
    \end{tikzpicture}
  &
\end{array}
\end{equation}
The weight of a configuration is the product of the weights $\rho$ at each vertex. The set of
weights for which the model is integrable forms a line in the space of $\rho_i$ called the spectral
curve. At the point of the spectral curve parametrised by the parameter $u = \frac{\pi}{4} ( 2 -
\beta^2)$, where $u$ is the parameter of \cite[eq. (7)]{wns92}, the weights of the integrable model can
be written as
\begin{align}
  \label{eq:88}
  \rho_1 = 1 - \frac{\cos\lambda}{\cos 3\lambda}, \quad \rho_2 = \rho_3 = -\frac{\sin 2\lambda}{\cos3\lambda},
  \quad \rho_4 = \dots = \rho_8 = -\frac{\cos \lambda}{\cos 3\lambda}, \quad \rho_9 = 0, \ \lambda = \frac{\pi \beta^2}{4} \ .
\end{align}
If we define
\begin{align}
  \label{eq:132}
x_c^{-1} = \frac{\rho_1}{\rho_2} = 2 \sin \frac{\pi\beta^2}{4} = \sqrt{2 \pm
  \sqrt{2-n}} \ ,
\end{align}
then $\frac{\rho_4}{\rho_1} = x_c^2$, and so up to an overall $\rho_1^{|V|}$, the weights of
\eqref{eq:88} are those of the $O(n)$ model on the hexagonal lattice, provided we identify
configurations on the square and hexagonal lattices as follows:
\begin{equation} \renewcommand{\arraystretch}{2}
  \begin{array}{c c @{\hskip 1cm}c@{\hskip 1cm} c c }
    \tikzsetnextfilename{sqV1}
    \begin{tikzpicture}
      \sqVertex
      \node at (weight) {$1$};
    \end{tikzpicture}
    &
      \tikzsetnextfilename{sqV2}
      \begin{tikzpicture}
        \draw[loops] ++(135:0.7) -- (0, 0) -- ++(-135:0.7);
        \draw[loops] ++(45:0.7) -- (0, 0) -- ++(-45:0.7);
        \sqVertex
        \node at (weight) {$x^2$};
      \end{tikzpicture}
    &
      \multirow{5}{*}{
      \tikzsetnextfilename{arrow}
      \begin{tikzpicture}[scale=2]
        \draw[latex-latex] (0,0) to (1,0);
      \end{tikzpicture}
      }
    &
      \tikzsetnextfilename{sqV3}
      \begin{tikzpicture}
        \hcVertex
        \node at (weight) {$1$};
      \end{tikzpicture}
    &
      \tikzsetnextfilename{sqV4}
      \begin{tikzpicture}
        \draw[loops] ++(120:0.5) -- (0, 0) -- ++(-120:0.5);
        \draw[loops] ($(0.7, 0)+(60:0.5)$) -- (0.7, 0) -- ++(-60:0.5);
        \hcVertex
        \node at (weight) {$x^2$};
      \end{tikzpicture}
    \\
    \tikzsetnextfilename{sqV5}
    \begin{tikzpicture}
      \draw[loops] ++(135:0.7) -- (0, 0) -- ++(-135:0.7);
      \sqVertex
      \node at (weight) {$x$};
    \end{tikzpicture}
    &
      \tikzsetnextfilename{sqV6}
      \begin{tikzpicture}
        \draw[loops] ++(45:0.7) -- (0, 0) -- ++(-45:0.7);
        \sqVertex
        \node at (weight) {$x$};
      \end{tikzpicture}
    & &
        \tikzsetnextfilename{sqV7}
        \begin{tikzpicture}
          \draw[loops] ++(120:0.5) -- (0, 0) -- ++(-120:0.5);
          \hcVertex
          \node at (weight) {$x$};
        \end{tikzpicture}
    & \tikzsetnextfilename{sqV8}
      \begin{tikzpicture}
        \draw[loops] ($(0.7,
        0)+(60:0.5)$) -- (0.7, 0) -- ++(-60:0.5);
        \hcVertex
        \node at (weight) {$x$};
      \end{tikzpicture}
    \\ \tikzsetnextfilename{sqV9}
    \begin{tikzpicture}
      \draw[loops] ++(135:0.7) -- (0, 0) -- ++(45:0.7);
      \sqVertex
      \node at (weight) {$x^2$};
    \end{tikzpicture}
    & \tikzsetnextfilename{sqV10}
      \begin{tikzpicture}
        \draw[loops] ++(-135:0.7) -- (0, 0) -- ++(-45:0.7);
        \sqVertex
        \node at (weight) {$x^2$};
      \end{tikzpicture}
    & & \tikzsetnextfilename{hcV1}
        \begin{tikzpicture}
          \draw[loops] ++(120:0.5) -- (0, 0) -- (0.7, 0) -- ++(60:0.5);
          \hcVertex
          \node at (weight) {$x^2$};
        \end{tikzpicture}
    & \tikzsetnextfilename{hcV2}
      \begin{tikzpicture}
        \draw[loops] ++(-120:0.5) -- (0, 0) -- (0.7, 0) -- ++(-60:0.5);
        \hcVertex
        \node at (weight) {$x^2$};
      \end{tikzpicture}
    \\
    \tikzsetnextfilename{hcV3}
    \begin{tikzpicture}
      \draw[loops] ++(-135:0.7) -- (0, 0) -- ++(45:0.7);
      \sqVertex
      \node at (weight) {$x^2$};
    \end{tikzpicture}
    & \tikzsetnextfilename{hcV4}
      \begin{tikzpicture}
        \draw[loops] ++(135:0.7) -- (0, 0) -- ++(-45:0.7);
        \sqVertex
        \node at (weight) {$x^2$};
      \end{tikzpicture}
    & &
        \tikzsetnextfilename{hcV5}
        \begin{tikzpicture}
          \draw[loops] ++(-120:0.5) -- (0, 0) -- (0.7, 0) -- ++(60:0.5);
          \hcVertex
          \node at (weight) {$x^2$};
        \end{tikzpicture}
    &
      \tikzsetnextfilename{hcV6}
      \begin{tikzpicture}
        \draw[loops] ++(120:0.5) -- (0, 0) -- (0.7, 0) -- ++(-60:0.5);
        \hcVertex
        \node at (weight) {$x^2$};
      \end{tikzpicture}
  \end{array}
  \quad .
  \label{eq:sqhc}
\end{equation}
The value of $x_c$ \eqref{eq:132} is the value of the coupling $x$ for which the $O(n)$ model is
integrable, which means that it admits an infinite number of conserved quantities. As we will
argue in chapter \ref{chap: spectrum}, at its critical point the $O(n)$ model is conformally
invariant. Since conformal field theories are known to be integrable \cite{blz94}, it is not
unreasonable to expect that the integrable point coincides with the critical point of the
model. The numerical study of the spectrum of the transfer matrix presented in section \ref{chap:
  spectrum} will confirm this. We thus find that the $O(n)$ model on the honeycomb lattice is
critical when the coupling $x$ is as in \eqref{eq:132}. The sign is $-$ in the dense branch
$\beta^2 \in [\frac12, 1]$, and $+$ in the dilute branch $\beta^2 \in [1, \frac{3}{2}]$. The dense branch
for $n = 1$ has $x_c = 1$, so the probability is uniform; the dense $O(1)$ is in the same universality class
as the percolation model. We represent the phase diagram in figure \eqref{fig:phase diagram}.
\begin{align}
\label{fig:phase diagram}
\tikzsetnextfilename{onphasediag}
  \begin{tikzpicture}[baseline =(base)]
    \coordinate (base) at (0, 0);
    \begin{axis}[
      axis lines = left,
      x label style={at={(axis description cs:1,0)}, anchor=south east},
      y label style={at={(axis description cs:0,1)},rotate=-90, anchor=west},
      domain=-2:2,
      xlabel = \( n \),
      ylabel = \( {x^{-1}} \),
      ymin= 0,
      ymax=2.3,
      legend style = {draw=none, legend cell align=left},
      legend pos = outer north east,
      ]
      \addplot+[name path=dilute, smooth, no markers,samples=1000,blue,thick] {sqrt(2+sqrt(2-x))} node (dilute1) [pos=0.3] {} node (dilute2) [pos=0.7] {} node (dilute) [pos=0.6,sloped, anchor=south] {dilute critical line};
      \addplot+[name path=dense, smooth, no markers, samples=1000,red,thick] {sqrt(2-sqrt(2-x))} node (dense1) [pos=0.3] {} node (dense2) [pos=0.7] {} node (dense) [pos=0.5,sloped, anchor=south] {dense critical line};
      \addplot+[name path=fp, smooth, no markers, opacity=0] {0} node (fp1) [pos=0.31] {} node (fp2) [pos=0.72] {} node (fp) [pos=0.5,sloped, anchor=south] {};
      \addplot+[pattern=north west lines, pattern color=red!20] fill between [of=fp and dilute];
      \addplot+[name path=top, no markers, draw = none, thick] {2.2} node (top1) [pos=0.3] {} node (top2) [pos=0.7] {};
      \addplot+[name path=dilutephase, pattern=north east lines, pattern color=blue!20] fill between [of=dilute and top];
      \legend{,,,dense phase,,dilute phase}
    \end{axis}
    \draw[midarrow] (dilute1) -- ++(0,-3.2cm);
    \draw[midarrow] (dilute1) -- ++(0,0.5cm);
    \draw[midarrow] (fp1) -- ++(0,1.13cm);
    \draw[midarrow] (dilute2) -- ++(0,-1.8cm);
    \draw[midarrow] (dilute2) -- ++(0,1cm);
    \draw[midarrow] (fp2) -- ++(0,2.2cm);
    \begin{scope}[xshift=7.2cm,yshift=2.6cm]
      \draw[midarrow] (0,0) -- node[anchor=west,pos=1] {RG flows} ++(0.6cm,0);
      \node[draw, rectangle] (box) at (0,-4) {Phase diagram of the $O(n)$ and $PSU(n)$ loop models};
    \end{scope}
  \end{tikzpicture}
\end{align}

\subsubsection{Correlation functions of spins}

The most natural class of observables in the spin models are the correlation functions of spins,
which are the probability densities for a given number of spins to have a fixed orientation:
\begin{align}
  \label{eq:35}
  \left\langle \prod_i S_i^{a_i} \right\rangle = \frac{1}{Z} \int \mathrm{d} \mathbb{P} \ \prod_i S_i^{a_i}\ .
\end{align}
We are interested in the behaviour of the correlation functions on very large lattices, because we want to
describe macroscopic systems, that have a large number of spins. Denoting $\mathbb{H}(a)$ the
honeycomb lattice with edges of length $a$ and $\mathcal{D}$ some domain in the plane
$\mathbb{C}$, our goal is to compute the correlation functions on the graph
$H(a) \cap \mathcal{D}$ in the limit $a \to 0$. We call this limit the continuum limit. Rigorous results about
the existence of continuum limits of lattice models only exist in very specific cases, namely
the critical Ising model and critical percolation, i.e. the $O(1)$ loop model \cite{smir01}.

We must distinguish between two situations. The first case is when several spins
$S_j, j = 1, \dots, k$ are at a distance comparable to $a$ from each other, in which case they
combine in the limit $a \to 0$ into a tensor observable $\mathcal{O}^{a_1 \dots a_k}(z)$, where
$z \in \mathcal{D}$. The second case is when spins or groups of spins $\mathcal{O}$ remain at a finite distance from
each other when $a \to 0$. In this case they remain distinct operators in the continuum. To
summarise, we can write
\begin{align}
  \label{eq:36}
  \lim_{a \to 0} \left\langle \prod_{i=1}^M S_i^{a_i} \right\rangle
  = \big\langle \mathcal{O}^{a_1 \dots a_j}_1(z_1) \dots \mathcal{O}^{a_k \dots a_M}_N(z_N) \big\rangle \ ,
\end{align}
where $\mathcal{O}_i^{a_{j_1} \dots a_{j_i}}$ is an $O(n)$ tensor that inserts spins in a neighbourhood of
the point $z_i \in \mathcal{D}$.When $n \in \mathbb{N}_{>0}$ the $O(n)$ model is only critical for
$n=1$ and $n=2$.
\todo{
  what about $x \in \mathbb{C}$, $n \geq 2$?
}
The only unsolved critical $O(n)$ model for $n \in \mathbb{N}_{>0}$ is thus the dense
$O(1)$ model, which is critical percolation. We will argue throughout this thesis that solving
this model first requires understanding how the correlation functions can be defined for generic
$n \in \mathbb{C}$. On top of being analytically more tractable, the models for generic $n$ will
reveal common structures between a priori unrelated lattice models, and allow us to compute
their correlation functions in a unified framework. The central result of this thesis is a
(conjectured) general solution to the following problem:
\vspace{0.3cm}
\tikzexternaldisable
\refstepcounter{equation}
\par\noindent
\begin{minipage}{0.93\textwidth}
  \begin{tcolorbox}
    At the critical point, extend to $n \in \mathbb{C}$ and compute all the correlation
    functions of \eqref{eq:36}.
  \end{tcolorbox}
\end{minipage}
\hfill(\theequation)\par
\tikzexternalenable
\vspace{0.3cm}
\noindent
The conjecture is formulated at the end of chapter \ref{chap: correls}.

\todo{
  give a more precise reference once chapter 3 is re-worked.
}

\subsubsection{Correlation functions of loops}

Let us go back to the lattice model for now, and find a similar high temperature expansion for
the correlation functions of spins as we did for the partition function in
\eqref{eq:32}. We expand the product over edges in the definition \eqref{eq:35}, where
$\mathbb{P}$ is given by \eqref{eq:30}:
\begin{align}
  \label{eq:54}
\left\langle \prod_{i=1}^M S_i^{a_i} \right\rangle = \sum_{A \subseteq E} \int
  \mathrm{d}S \prod_{i=1}^M S_i^{a_i} \prod_{(ij) \in A} nx \, (S_i \cdot S_j) \ .
\end{align}
At points outside the insertions the subgraph $A$ has even valency. At a point $i$ where a spin
is inserted, $A$ must have odd valency, since in this case we get a term
\begin{align}
  \label{eq:40}
n x \int \mathrm{d}S_i S_i^a (S_i^b S_j^b) = x \delta^{a, b} S_j^b
\end{align}
or a term
\begin{align}
  \label{eq:41}
(n x)^3 \int \mathrm{d} S_i S_i^a (S_i^b S_j^b) (S_i^c S_k^c) (S_i^d S_l^d) = n
  x^3 \big(\delta^{a, b} \delta^{c, d} + \delta^{a, c} \delta^{b, d} + \delta^{a, d}\delta^{b, c}\big)
  S_j^b S_k^c S_l^d.
\end{align}
In all cases, one of the three edges coming out of the vertex $i$ carries a fixed spin, while
the spins at the ends of the other two edges are either free or contracted
together. Diagrammatically, this means that there is always a leg coming out of the insertion
and carrying the fixed spin, and possibly also a piece of loop:
\begin{align}
  \label{eq:37}
  \tikzsetnextfilename{hcspin1}
  \begin{tikzpicture}
    \coordinate (p1) at (0,0);
    \coordinate (p2) at (0.7,0);
    \coordinate (p3) at ($(p1)+(120:0.7)$);
    \coordinate (p4) at ($(p1)+(-120:0.7)$);
    \draw (p1) -- (p2);
    \draw (p1) -- (p3);
    \draw (p1) -- (p4);
    \draw[loops, rounded corners=15pt] (p3) -- (p1) -- (p4);
    \draw[loops, line cap=round] ($(p1) + (0.1, 0)$) -- (p2);
  \end{tikzpicture}
  \hspace{1cm} \text{ or } \hspace{1cm}
  \tikzsetnextfilename{hcspin2}
  \begin{tikzpicture}
    \coordinate (p1) at (0,0);
    \coordinate (p2) at (0.7,0);
    \coordinate (p3) at ($(p1)+(120:0.7)$);
    \coordinate (p4) at ($(p1)+(-120:0.7)$);
    \draw (p1) -- (p2);
    \draw (p1) -- (p3);
    \draw (p1) -- (p4);
    \draw[loops, line cap=round] ($(p1) + (0.1, 0)$) -- (p2);
  \end{tikzpicture} \quad .
\end{align}
Let us introduce a few notations. For a set $M$ of vertices $z_i$ in the domain $\mathcal{D}$ we call
$\pi(M)$ the set of planar pairings of $M$, i.e. the set of partitions of $M$ into subsets of
exactly two elements, such that each pair of points can be linked together by non-crossing
lines. In particular $\pi(M) = \emptyset$ if $|M| \in 2 \mathbb{N} + 1$. For instance, if
$\mathcal{D} = \mathbb{C}$ is the full plane, for any points $z_1, \dots, z_4$,
$\pi(\{z_1, \dots, z_4\}) = \{(z_1z_2)(z_3z_4), (z_1z_3)(z_2z_4), (z_1z_4)(z_2z_3)\}$. Lastly, for
$p \in \pi(M)$ a pairing we denote $L^p(E)$ the collection of subsets of $E$ which have odd valency
at the vertices $z_i \in M$, and even valency everywhere else, and such that two points of odd
valency are linked by an open piece of loop if and only if they are paired in $p$. The
high-temperature expansion for the correlation function of spins is then:
\begin{subequations}
  \label{eq:39}
  \begin{align}
    \left\langle \prod_i S_i^{a_i} \right\rangle &= \sum_{p \in \pi(M)} C_p \prod_{(ij) \in p} \delta^{a_i, a_j} \ , \\
    C_p &= Z^{-1} \sum_{A \in L^p(E)} x^{|A|} n^{\ell(A)} \ .
  \end{align}
\end{subequations}
In particular if $\mathcal{D} = \mathbb{C}$,
\begin{itemize}
\item if $M = 2$ we find
  \begin{align}
    \label{eq:42}
    \left\langle S_i^a S_j^b \right\rangle = C_{(ij)} \delta^{a, b} \ .
  \end{align}
\item if $M = 4$,
  \begin{align}
    \label{eq:43}
    \left\langle S_i^a S_j^b S_k^c S_l^d \right\rangle
    = C_{(ij)(kl)} \delta^{ab}\delta^{cd} + C_{(ik)(jl)}\delta^{ac}\delta^{bd} + C_{(il)(jk)}\delta^{ad}\delta^{bc} \ .
  \end{align}
  The three correlation functions of the loop model on the right-hand side can be pictured as
  \begin{equation}
    \label{eq:135}
\tikzsetnextfilename{cijkl}
    \begin{tikzpicture} \draw (0, 0) node[bullet] {} -- (0, 1) node[bullet] {} (1, 1)
      node[bullet] {} -- (1, 0) node[bullet] {};
    \end{tikzpicture}
    \qquad \qquad \tikzsetnextfilename{cikjl}
    \begin{tikzpicture} \draw (0, 0) node[bullet] {} -- (1, 0) node[bullet] {} (1, 1)
      node[bullet] {} -- (0, 1) node[bullet] {};
    \end{tikzpicture}
    \qquad \qquad \tikzsetnextfilename{ciljk}
    \begin{tikzpicture} \draw (0, 0) node[bullet] {} -- (1, 1) node[bullet] {} (1, 0)
      node[bullet] {} to[out=55, in=35, looseness=2.5] (0, 1) node[bullet] {};
    \end{tikzpicture}
    \quad .
  \end{equation}
\item On the other hand if $\mathcal{D}$ is a disk, and there are four spins
  $S_i, S_j, S_k, S_l$ inserted on the boundary of $\mathcal{D}$ in this cyclic order, the
  planarity of the partition implies that
  \begin{align}
    \label{eq:45}
\left\langle S_i^a S_j^b S_k^c S_l^d \right\rangle = C_{(ij)(kl)}
    \delta^{ab}\delta^{cd} + C_{(il)(jk)}\delta^{ad}\delta^{bc} \ .
  \end{align}
  The two loop correlations of the right-hand side can be represented as
  \begin{align}
    \label{eq:136}
\tikzsetnextfilename{cdisk1}
    \begin{tikzpicture}
      \pgfmathsetmacro{\r}{sqrt(2) / 2}
      \draw (0.5, 0.5) circle (\r);
      \draw (0, 0) node[bullet] {} to[out=45, in=-45] (0, 1) node[bullet] {};
      \draw (1, 0) node[bullet] {} to[out=135, in=-135] (1, 1) node[bullet] {};
    \end{tikzpicture}
    \qquad \qquad \tikzsetnextfilename{cdisk2}
    \begin{tikzpicture}
      \pgfmathsetmacro{\r}{sqrt(2) / 2}
      \draw (0.5, 0.5) circle (\r);
      \draw (0, 0) node[bullet] {} to[out=45, in=135] (1, 0) node[bullet] {};
      \draw (0, 1) node[bullet] {}
      to[out=-45, in=-135] (1, 1) node[bullet] {};
    \end{tikzpicture}
    \quad .
  \end{align}
\end{itemize}

Equation \eqref{eq:39} motivates the definition of the correlation functions of the loop model
as the quantities $C_P$ for all pairings $P$ of vertices of the lattice.

In the joint model described by $\mathbb{P}(S, A)$ we see that the insertion of a spin $S_i^a$ at a point
$i$ also inserts a leg coming out of the vertex $i$, carrying the index $a$ and that must end at
another insertion point carrying the same index $a$. In the continuum theory for the joint
model, the operators $\mathcal{O}^{a_1, \dots, a_k}(z)$ thus insert $k$ legs at the point $z$, which can
be contracted together or go to another insertion point.

\subsection{The Potts model}
\label{subsec: Potts}

The $O(n)$ model can be seen as a generalisation of the Ising model in which we make the spin
continuous instead of discrete in $\{\pm 1\}$. In the Potts model, spins instead can take $Q$
possible values. Correlations of spins can be expressed and extended in terms of correlation
functions of extended objects called clusters. In any dimension $d$, clusters can equivalently be
described in terms of $(d-1)$-dimensional surfaces surrounding them. In $d=2$ dimensions in
particular, clusters are surrounded by loops, which provides the relation between the Potts model
and the $O(n)$ model of section \ref{subsec: O(n)}.

\subsubsection{The Potts spin model}

In the Potts model, we take spins with values in a discrete set $[Q] = \{1, \dots, Q \}$. Spins
sit at the vertices $V$ of a graph, whose set of edges we denote as $E$. The spins have an
interaction energy that tends to align them:
\begin{align}
  \label{eq:44}
- \beta E(S) = \sum_{(ij) \in E} x \, \delta_{S_i, S_j} \ , \quad x > 0
\end{align}
so that the equilibrium model is described by the probability distribution
\begin{align}
  \label{eq:46}
\mathbb{P}(S) = \sum_S e^{x \delta_{S_i, S_j}} \ ,
\end{align}
where $\sum_S = \sum_{i \in V} \sum_{S_i \in [Q]}$. This model is symmetric under the action of the symmetric
group on $Q$ elements $S_Q$:
\begin{align}
  \label{eq:47}
\mathbb{P}( \{ g \cdot S_i \} ) \propto \mathbb{P}( \{ S_i \} ), \quad \forall g
  \in S_Q \ .
\end{align}
For $Q=2$ in particular, the Potts model is equivalent to the Ising model: if we denote the two
possible values for the Potts spin as $\pm 1$, we have $2\delta_{S_i, S_j} - 1 = S_i S_j$.

\subsubsection{High temperature expansion}

For $\delta \in \{0, 1\}$, we have the identity
\begin{align}
  \label{eq:48}
e^{x \delta} = 1 + v \, \delta \ , v = e^x - 1 \ .
\end{align}
This allows us to expand the partition function
\begin{align}
  \label{eq:49}
Z = \sum_S \prod_{(ij) \in E} e^{x \, \delta_{S_i, S_j}} \ .
\end{align}
We insert \eqref{eq:48} and expand the product over edges to get
\begin{align}
  \label{eq:50}
  Z &= \sum_{A \subseteq E} \sum_S \prod_{(ij) \in A} v \, \delta_{S_i, S_j} \nonumber \\
    &= \sum_{A \subseteq E} \sum_S v^{|A|} \prod_k \prod_{(ij) \in A_k} \delta_{S_i, S_j} \ ,
\end{align}
where in the second line we wrote $\{A_k\}$ the set of connected components of the graph with
vertices $V$ and edges $A$.
Summing over all possible values for the spins, the product of Kronecker $\delta$s imposes that the
spins must be identical in each connected component $A_k$. Denoting the number of connected
components $k(A)$, we arrive at
\begin{align}
  \label{eq:51}
Z = \sum_{A \subseteq E} v^{|A|} Q^{k(A)} \ .
\end{align}
This expansion is called high-temperature expansion because it relies on the identity
\eqref{eq:48} which looks like a high-temperature expansion of $e^{x \, \delta}$, but it is an exact
expansion. Moreover, contrary to the expansion of the $O(n)$ model \eqref{eq:32}, it is valid on
any graph.

\subsubsection{The FK cluster model}

We can view \eqref{eq:51} as the partition function for a model whose variables are subsets of
edges $A \subseteq E$, called cluster configurations, with the probability law
\begin{align}
  \label{eq:55}
\mathbb{P}(A) \propto v^{|A|} Q^{k(A)} \ .
\end{align}
Connected components of $A$ are called clusters. This model is called the
Fortuin-Kasteleyn (FK) cluster model \cite{fk72}, or FK model for short. It is a
well-defined probability model for any $Q \in \mathbb{R}_{>0}$, and can also be extended to an arbitrary
complex value of $Q$. For $Q = 1$ in particular it reduces to bond percolation, in
which each edge is occupied with a probability $p = \frac{v}{1+v}$, and edges are mutually
independent. The relation between spin and cluster configurations is made clear by defining
a joint probability law
\begin{align}
  \label{eq:64}
\mathbb{P}(S, A) = \prod_{(ij) \in A} v \, \delta_{S_i, S_j} \ .
\end{align}
The marginal laws of the joint probability are respectively the FK and Potts laws:
\begin{align}
  \label{eq:65}
\sum_S \mathbb{P}(S, A) = \mathbb{P}(A), \qquad \sum_{A \subseteq E}
  \mathbb{P}(S, A) = \mathbb{P}(S) \ .
\end{align}

\subsubsection{Self-dual critical point on the square lattice}

The value of the critical coupling $x_c$ at which the phase transition of the Potts model occurs
can be computed by a duality argument. On planar graphs, the Potts model admits a duality
transformation, which generalises the Kramers-Wannier duality of the Ising model
\cite{bax85}. Call $V^{*}, E^{*}$ the set of vertices and edges of the dual graph. By definition
$V^{*}$ has a vertex for each face of the graph $(V, E)$, and there is an edge $(ij) \in E^{*}$ if
and only if the corresponding faces of $(V, E)$ share a common edge. Recall the
Euler relation for planar graphs:
\begin{align}
  \label{eq:56}
|V| - |E| + |F| = 2 \ ,
\end{align}
where $|F|$ is the number of faces of the graph (including a face at $\infty$ if the graph is drawn
on a plane). Starting from \eqref{eq:48} we can expand $e^{x \, \delta}$ as
\begin{align}
  \label{eq:57}
e^{x \, \delta} = v(v^{-1} + \delta) \ .
\end{align}
We expand the product over edges in the partition function to get
\begin{align}
  \label{eq:58}
Z = v^{|E|} \sum_{A \subseteq E} \left( \frac{1}{v} \right)^{|E|-|A|} Q^{k(A)} \ .
\end{align}
In order to relate this to an expansion on the dual graph, we recall that for any $A$,
\begin{align}
  \label{eq:59}
k(A) = |V| - |A| + k(A^{*}) - 1 \ .
\end{align}
This can be proved by induction on the number of edges of $A$:
\begin{quote} if $A$ has no edges then $k(A) = |V|$ and $k(A^{*}) = 1$ so \eqref{eq:59} is
  verified. When an edge is added to $A$, it can either close a face in which case $k(A)$ is
  unchanged, but $k(A^{*})$ increases by one, or it can join two components of $A$ in which case
  $k(A)$ decreases by one. In both cases \eqref{eq:59} is preserved.
\end{quote}
Inserting \eqref{eq:59} in \eqref{eq:58} we get
\begin{align}
  \label{eq:60}
Z = Q^{|V| - |E|-1} v^{|E|} \sum_{A \subseteq E^{*}} \left( \frac{Q}{v}
  \right)^{|A|} Q^{k(A)} \ ,
\end{align}
where we used $|A^{*}| = |E| - |A|$. On a self-dual graph such as the square lattice, we thus
find that the FK cluster model with parameters $v$ and $\frac{Q}{v}$ have the same partition
function:
\begin{align}
\label{eq:81}
Z(v) = Z \left( \frac{Q}{v} \right) \ ,
\end{align}
up to an overall constant.
The Potts model is known to have a unique critical point on the real line $v > 0$; its
phase diagram is
\begin{equation}
  \label{eq:61}
  \tikzsetnextfilename{rgflow}
  \begin{tikzpicture} \draw[-stealth, arrow at={0.2}{<},
    arrow at={0.7}{>}] (0, 0) node[bullet] {} node[below]{$0$} -- node[below, pos=0.4] {$v_c$}
    node[pos=0.4, bullet] {} (6, 0) node[right]{$v$} node[below]{$_{\infty}$};
  \end{tikzpicture} \quad .
\end{equation}
The
\tikzsetnextfilename{rarr}
$\tikz[scale=0.6, baseline=-3pt] \draw[arrow at={0.6}{>}] (0, 0) -- (1, 0);$ arrows represent the
Renormalisation Group (RG) flow. Since the duality exchanges the high and low temperature phases
$v \to \frac{Q}{v}$, the repulsive critical point must be fixed by the duality, hence
\begin{align}
  \label{eq:62}
v_c = \sqrt Q \ .
\end{align}
In fact, the FK model has a richer phase diagram if we consider also $v, Q \in \mathbb{C}$. For
$Q >0, v<0$ in particular it maps to an antiferromagnetic Potts model \cite{ikh10}. The physics of the antiferromagnetic critical point is completely different from that
of the ferromagnetic, and we will not study it in this thesis.

\subsubsection{Correlation functions}

The natural observables in the Potts model are the correlation functions of spins
\begin{align}
  \label{eq:63}
  \left\langle \prod_{i=1}^M \delta_{S_i, a_i} \right\rangle =
  \sum_S \prod_{i=1}^M \delta_{S_i, a_i} \prod_{(ij) \in E} e^{x \, \delta_{S_i, S_j}} \ .
\end{align}

Using the joint probability law \eqref{eq:64}, we can express these in terms of connectivities
of the FK configurations, similarly to the loop expansion of correlation functions of spins in
the $O(n)$ model that we derived in \eqref{eq:39}.

Indeed, from the probability law \eqref{eq:64} we see that spins on different clusters are
independent, while spins on the same cluster are equal:
\begin{subequations}
  \begin{align}
    \label{eq:66}
    \mathbb{P}(S_i = S_j | i \leftrightarrow j \text{ in } A)
      &= Z^{-1} \sum_S \delta_{S_i, S_j} \prod_{(kl) \in A} v \, \delta_{S_k, S_l} \nonumber\\
      &= Z^{-1} \sum_S \prod_{(kl) \in A} v \, \delta_{S_k, S_l} = Z^{-1} v^{|A|} Q^{k(A)} \nonumber\\
      &= \mathbb{P}(A) \\
    \mathbb{P}(S_i = S_j | i \nleftrightarrow j \text{ in } A)
      &= Z^{-1} \sum_S \delta_{S_i, S_j} \prod_{(kl) \in A} v \, \delta_{S_k, S_l} \nonumber\\
      &= Z^{-1} v^{|A|}Q^{k(A)-1} \label{eq:66bis} \nonumber\\
      &= \frac{1}{Q} \mathbb{P}(A) \ ,
  \end{align}
\end{subequations}
where $i \leftrightarrow j$ means that $i$ and $j$ are in the same cluster. In the case where the spins are in
distinct clusters, the $\delta_{S_i, S_j}$ factors imposes that the spins on the two clusters are
equal, hence the exponent $k(A)-1$ in \eqref{eq:66bis}.

This allows us to express correlation functions of spins in terms of connectivities in the FK
model. Let us see how this works for a two-point function:
\begin{align}
  \label{eq:68}
\left\langle \delta_{S_i, a} \delta_{S_j, b} \right\rangle &= Z^{-1}\sum_{S, A}
                                                       \delta_{S_i, a} \delta_{S_j, b} \prod_{(kl) \in A} v \, \delta_{S_k, S_l} \nonumber \\ &= Z^{-1}
                                                                                                                           \delta_{a, b} \sum_{\substack{S, A\\ i \leftrightarrow j}} \delta_{S_i, a} \prod_{(kl) \in A} v
  \, \delta_{S_k, S_l} + \sum_{\substack{S, A\\ i \nleftrightarrow j}} \delta_{S_i, a}
  \delta_{S_j, b} \prod_{(kl) \in A} v \, \delta_{S_k, S_l} \nonumber \\ &= Q^{-1} \delta_{a, b}
                                                           \mathbb{P}(i \leftrightarrow j) + Q^{-2} \mathbb{P}(i \nleftrightarrow j)
\end{align}
This expression can be simplified by replacing the $\delta_{S_i, a}$ by centered variables
$t_{S_i, a} = \delta_{S_i, a} - \frac{1}{Q}$. Using $\mathbb{P}(i \leftrightarrow j) + \mathbb{P}(i \nleftrightarrow j) = 1$, we arrive at
\begin{align}
  \label{eq:70}
\left\langle t_{S_i, a} t_{S_j, b} \right\rangle = Q^{-1} t_{a, b} \mathbb{P}(i
  \leftrightarrow j) \ .
\end{align}
More generally, a correlation function of $M$ spins can be expressed in terms of linear
combinations of various connectivities between subsets of the $M$ spins. For instance, with three spins inserted:
\begin{align}
  \label{eq:67}
  \left\langle \delta_{S_i, a} \delta_{S_j, b} \delta_{S_k, c} \right\rangle
  &= \frac{\delta_{a, b} \delta_{b, c}}{Q} \mathbb{P}(i \leftrightarrow j \leftrightarrow k) +
    \frac{1}{Q^2} (\delta_{a, b} \mathbb{P}(i \leftrightarrow j \nleftrightarrow k) + \text{cyclic permutations}) \nonumber \\
  &\quad \quad + \frac{1}{Q^3} \mathbb{P}(i \nleftrightarrow j \nleftrightarrow k) \ .
\end{align}
This can be simplified using $\mathbb{P}(i \nleftrightarrow j \nleftrightarrow k) = 1 - \mathbb{P}(i \leftrightarrow j \leftrightarrow k) - \mathbb{P}(i \nleftrightarrow j \leftrightarrow k) - \mathbb{P}(i \leftrightarrow j \nleftrightarrow k) -\mathbb{P}(j
\nleftrightarrow i \leftrightarrow k) $ and $\mathbb{P}(i \leftrightarrow j \nleftrightarrow k) = \mathbb{P}(i \leftrightarrow j) - \mathbb{P}(i \leftrightarrow j \leftrightarrow k)$. In the three-point function $\left\langle ttt
\right\rangle$, all constant terms and probabilities involving only two of the three spins vanish, and
we obtain
\begin{align}
  \label{eq:71}
\left\langle t_{S_i, a} t_{S_j, b} t_{S_k, c} \right\rangle = \left( Q^{-1}
  \delta_{a, b}\delta_{b, c} - Q^{-2} (\delta_{a, b} + \delta_{b, c} + \delta_{a, c}) + 2Q^{-3}
  \right) \mathbb{P}(i \leftrightarrow j \leftrightarrow k) \ .
\end{align}
We see that this correlation function is factorised as a tensorial part, times a probability in
the FK model. Starting from four external points, there exist more than one connectivity of the
clusters that involve all points: for instance, for four external points, there are four
connectivities involving all four points:
\begin{equation}
  \label{eq:72}
  \begin{array}{c @{\hspace{2cm}} c @{\hspace{2cm}} c @{\hspace{2cm}} c}
    \tikzsetnextfilename{connec1}
    \begin{tikzpicture} \draw (0, 0) node[bullet] {} -- (0, 1) node[bullet] {} -- (1, 1)
      node[bullet] {} -- (1, 0) node[bullet] {};
    \end{tikzpicture}
    & \tikzsetnextfilename{connec2}
      \begin{tikzpicture} \draw (0, 0) node[bullet] {} -- (0, 1) node[bullet] {} (1, 1)
        node[bullet] {} -- (1, 0) node[bullet] {};
      \end{tikzpicture}
    & \tikzsetnextfilename{connec3}
      \begin{tikzpicture} \draw (0, 0) node[bullet] {} -- (1, 0) node[bullet] {} (1, 1)
        node[bullet] {} -- (0, 1) node[bullet] {};
      \end{tikzpicture}
    & \tikzsetnextfilename{connec4}
      \begin{tikzpicture} \draw (0, 0) node[bullet] {} -- (1, 1) node[bullet] {} (1, 0)
        node[bullet] {} .. controls (1.5, 1.5) .. (0, 1) node[bullet] {};
      \end{tikzpicture}
  \end{array}
  \quad .
\end{equation}
The correlation function of spins $\left\langle \prod_{i=1}^4 t_{S_i, a_i} \right\rangle$ is a linear
combination of the four connectivities \eqref{eq:72}. We will see in section \ref{sec: alg} a
systematic way to treat these correlation functions.

This motivates us to define the correlation functions of the FK cluster model as the
probabilities of all possible connectivities between any number of given points. A connectivity
is a planar partition of the points, without singletons. The above statement can then be
formulated as

\tikzexternaldisable
\begin{tcolorbox}
  \noindent
  $M$-point correlation functions $\left\langle \prod_{i=1}^M t_{S_i, a_i} \right\rangle$ are linear
  combinations of $M$-point connectivities of the FK model, whose coefficients are
  tensors in the indices $a_i$.
\end{tcolorbox}
\tikzexternalenable

\subsubsection{The Potts loop model}

In 2 dimensions, any cluster model can be reformulated in terms of loop variables, by defining
loops as circling around the clusters. Formally, loops live on the graph medial to the graph on
which the spins live. By definition, if $G = (V, E)$ is a graph, the medial graph of $G$ has a
vertex at each edge of $G$, and an edge between two vertices whenever the two corresponding
edges of $G$ are consecutive edges of a face. The medial graph of the square lattice is the
square lattice. Below in \eqref{fig: perco loop} we draw a piece of square lattice. In blue we
draw a cluster configuration, and in red the corresponding loop configuration. The edges of
the loop configuration are on the edges of the medial graph, and the loops turn at every vertex
of the medial graph:
\newcommand{\ul}{-- ++(-0.5, 0.5)}
\newcommand{\ur}{-- ++(0.5, 0.5)}
\newcommand{\dl}{-- ++(-0.5, -0.5)}
\newcommand{\dr}{-- ++(0.5, -0.5)}
\begin{align}
  \tikzsetnextfilename{medial}
  \begin{tikzpicture}[cluster/.style={blue, line width=2pt, draw opacity=0.5} ]
    \draw (-0.5, -0.5) grid (3.5, 3.5);
    \draw[cluster] (0, 0) -- (2, 0) -- (2, 2) -- (1, 2) -- (1, 0);
    \draw[cluster] (3, 0) -- (3, 3);
    \draw[cluster] (0, 1) -- (0, 3);
    \draw[cluster] (1, 3) circle (1pt);
    \draw[cluster] (2, 3) circle (1pt);
    \draw[loops, line width=1.5pt] (-0.5, 0) \ur \dr \ur \ul \ur
    \ul \ur \dr \ur \dr \dl \dr \dl \dr \dl \ul \dl \ul \dl -- cycle;
    \draw[loops, line width=1.5pt] (2.5, 0) \ur \ul \ur \ul \ur \ul \ur
    \dr \dl \dr \dl \dr \dl \dr \dl -- cycle;
    \draw[loops, line width=1.5pt] (2, 1.5) \ul \dl \dr \dl \dr \ur \ul -- cycle;
    \draw[loops, line width=1.5pt] (-0.5, 1) \ur \ul \ur \ul \ur \dr \dl \dr \dl
    \dr \dl -- cycle; \draw[loops, line width=1.5pt] (0.5, 3) \ur \dr \dl -- cycle;
    \draw[loops, line width=1.5pt] (1.5, 3) \ur \dr \dl -- cycle;
  \end{tikzpicture}
  \label{fig: perco loop}
\end{align}
In the example \eqref{fig: perco loop}, the cluster has 5 connected components and there are 5
loops.

For $A$ a cluster configuration, we denote $A^{*}$ the corresponding loop configuration on
the medial graph. Notice that in $A^{*}$ all edges are occupied by a piece of loop. We say that
the loop model is completely packed.

The partition function of the cluster model can equivalently be seen as the partition
function for the completely packed loop model. If the graph is planar, we can use the relations
\begin{align}
  \label{eq:73}
\ell(A^{*}) = k(A) + c(A), \quad k(A) = |V| - |A| + c(A) \ ,
\end{align}
where $k(A)$ is the number of connected components of $A$ as in \eqref{eq:51}, $\ell(A^{*})$ is the
number of loops in $A^{*}$ as in \eqref{eq:32}, and $c(A)$ is the number of independent cycles
formed by $A$, also called \href{https://en.wikipedia.org/wiki/Cyclomatic_number}{cyclomatic
  number}. The second relation is the Euler relation. The first relation can be shown by
induction on the number of edges of $A$:
\begin{quote} If $A$ has no edge then $\ell(A^{*}) = k(A) = |V|$. When we add an edge, either we
  join two previously disjoint clusters in which case two loops merge so
  $\ell(A^{*}) \to \ell(A^{*}) -1$, or we form a new cycle in which case $k(A)$ is unchanged but we
  separate the loop that turned around the cluster into two loops, on either sides of the cycle.
\end{quote}
Using \eqref{eq:73}, we can rewrite the partition function \eqref{eq:51} of the FK model as
\begin{align}
  \label{eq:69}
Z = n^{|V|} \sum_{A^{*}} \left( \frac{v}{n} \right)^{|A|} n^{\ell(A^{*})}, \quad
  n = \sqrt Q \ .
\end{align}
The partition function at the critical point $v=n$ is particularly simple:
\begin{align}
  \label{eq:90}
Z = \sum_{A^{*}} n^{\ell(A^{*})} \ ,
\end{align}
where we dropped the overall factor $n^{|V|}$. Note that we had to assume that the graph was
planar in order to find the relations \eqref{eq:73}. If the cluster winds around both directions
of the torus, \eqref{eq:73} becomes invalid, as is seen in the example of figure \eqref{eq:74}.
\begin{align}
  \label{eq:74}
  \tikzsetnextfilename{nccluster}
  \begin{tikzpicture}[cluster/.style={blue, line width=2pt, draw opacity=0.5} ]
    \draw (-0.5, -0.5) grid (2.5, 2.5);
    \draw[cluster] (0, 0) -- (2, 0);
    \draw[cluster] (1, -0.5) -- (1, 2.5);
    \draw[cluster] (-0.5, 1) -- (2.5, 1);
    \draw[cluster] (0, 2) -- (2, 2);
    \draw[loops, line width=1.5pt] (0.9, -0.5) -- (0.9, -0.4) -- ++(-0.4, 0.4)
    \dl \ul \ur \dr \ur \ul \dl -- ++(-0.4, 0.4) -- ++(-0.1, 0);  
    \begin{scope}[xscale=-1, xshift=-2cm]
      \draw[loops, line width=1.5pt] (0.9, -0.5) -- (0.9, -0.4) -- ++(-0.4, 0.4)
      \dl \ul \ur \dr \ur \ul \dl -- ++(-0.4, 0.4) -- ++(-0.1, 0);
    \end{scope}
    \begin{scope}[xshift=2cm, yshift=2cm, scale=-1]
      \draw[loops, line width=1.5pt] (0.9, -0.5) -- (0.9, -0.4) -- ++(-0.4, 0.4)
      \dl \ul \ur \dr \ur \ul \dl -- ++(-0.4, 0.4) -- ++(-0.1, 0);
    \end{scope}
    \begin{scope}[yshift=2cm, yscale=-1]
      \draw[loops, line width=1.5pt] (0.9, -0.5) -- (0.9, -0.4) -- ++(-0.4, 0.4)
      \dl \ul \ur \dr \ur \ul \dl -- ++(-0.4, 0.4) -- ++(-0.1, 0);
    \end{scope}
  \end{tikzpicture}
\end{align}
The first equality of \eqref{eq:73} on a general graph is
\begin{align}
\label{eq:217}
\ell(A^{*}) = k(A) + c(A) - 2g(A) \ ,
\end{align}
where $g(A)$ is the genus of the graph $(V, A)$, i.e. the smallest possible $g$ such that $(V,
A)$ can be embedded in a surface of genus $g$. The cluster of the figure \eqref{eq:74} has the
topology of a torus $g(A)=1$, and $\ell(A^{*}) = 1, k(A) = 1, c(A) = 2$.

On a torus in particular, the partition function of the FK model can be expressed in terms of
loops as
\begin{align}
\label{eq:218}
Z &= \sum_{A^{*} \,|\, g(A)=0} n^{\ell(A^{*})} + \sum_{A^{*} \,|\, \, g(A) = 2} n^{\ell(A^{*}) + 2} \nonumber \\
  &= \sum_{A^{*}} n^{\ell(A^{*})} + (Q-1) \sum_{A^{*} \,|\, g(A) = 2} n^{\ell(A^{*})} \ .
\end{align}
In a configuration $A$ with $g(A) = 2$, the corresponding configuration of loops $A^{*}$ does
not have any non-contractible loop. Conversely, a loop configuration $A^{*}$ in which all loops
are contractible can either correspond to a configuration with $g(A) = 2$, or to a cluster
configuration in which all clusters are contractible. These two types of configurations are dual
to each other, and since the critical model is self-dual on the square lattice:
\begin{align}
\label{eq:219}
  Z_0(n) := \sum_{A^{*} \text{ contractible}}n^{\ell(A^{*})} = 2 \sum_{A^{*}, g(A)=2} n^{\ell(A^{*})} \ .
\end{align}
The partition function $Z_0(n)$ can be interpreted as the partition function of a loop model in
which non-contractible loops have weight 0.
Denoting $Z(Q)$ the partition function of the FK cluster model, and $Z(n)$ the partition
function of the loop model, inserting \eqref{eq:219} in \eqref{eq:218} we arrive at
\begin{align}
\label{eq:220}
Z(Q) = Z(n) + \frac12(Q-1) Z_0(n) \ .
\end{align}

\subsubsection{Weight-changing operators}

We have mapped the partition function of the FK model onto that of a completely packed loop
model in the case of planar graphs. Let us see how we can extend this mapping to the computation
of correlation functions. We start with a two-point function, i.e. the probability that two
points lie in the same cluster. In any configuration, the two marked points are in the same
cluster if all the loops surrounding the first point also surround the second:
\begin{align}
  \tikzsetnextfilename{twoptcluster}
  \begin{tikzpicture}
    \draw[thick, red, fill=blue!30] (1.5, 0) ellipse[x radius=2cm, y radius=0.4cm];
    \node[draw, cross out, inner sep=2pt] at (0, 0) {};
    \node[draw, cross out, inner sep=2pt] at (3, 0) {};
  \end{tikzpicture}
  \qquad \qquad \qquad
  \tikzsetnextfilename{twoptnocluster}
  \begin{tikzpicture}
    \draw[thick, red, fill=blue!30] (0, 0) circle (0.3cm);
    \draw[thick, red, fill=blue!30] (2, 0) circle (0.5cm);
    \node[draw, cross out, inner sep=2pt] at (0, 0) {};
    \node[draw, cross out, inner sep=2pt] at (2, 0) {};
    \draw[red, opacity=0.4, line width = 5pt] (-0.6, -0.6) -- (2.6, 0.6);
    \draw[red, opacity=0.4, line width = 5pt] (-0.6, 0.6) -- (2.6, -0.6);
  \end{tikzpicture}
\end{align}
Thus, we need to enforce that no loops surround exactly one of the two points. This can be
achieved if we impose that any loop surrounding the given point have weight $0$, similarly to
non-contractible loops in $Z_0(n)$ \eqref{eq:219}. More generally, to compute all possible
connectivities, we must enforce that loops encircling any subset of the marked points has weight
$0$. For instance, to compute the first correlation of \eqref{eq:72} in the cluster model, we
must enforce that each loop surrounding one of the points surrounds all of the points, i.e. give
weight $0$ to loops that surround only $1, 2$ or $3$ points.

In fact, in the loop model we can compute correlation functions in which each possible type of
non-contractible loop has an arbitrary weight $w$. Values of the weights other that $0$ will not
help us solve our original problem of computing correlation functions of Potts spins, but having
an additional continuous parameter to play with on top of the loop weight $n$ will allow us to
use analyticity arguments in chapter \ref{chap: correls}.

The counterpart of the modified loop weight in the spin model is not entirely clear. A modified
weight $w$ for the loops winding around a given point can be obtained by attaching topological defect line carrying an element $g \in O(n)$, such that $\operatorname{Tr}g = w$:
\begin{align}
  \label{eq:93}
\tikzsetnextfilename{defop}
  \begin{tikzpicture}
    \node[bullet] at (0, 0) {};
    \draw[dashed] (0, 0) -- node[pos=0.7, below right] {$g$} (4, 0);
    \draw (0, 0) circle (2cm);
    \node at (1.05, 2.15) {$\operatorname{Tr}g = w$};
  \end{tikzpicture} \quad .
\end{align}
On the lattice, this is realised by modifiying the interactions to $S_igS_j$ on all edges along
a line running from the insertion point and to infinity. We will see in chapter \ref{chap:
  correls} that this interpretation is not always possible when the operator is inserted in a
correlation function on a surface with a non-trivial topology.

\subsection{The \texorpdfstring{$PSU(n)$}{PSU(n)} model}
\label{subsec: U(n)}

\subsubsection{The \texorpdfstring{$PSU(n)$}{PSU(n)} spin model}

Besides the subtlety on surfaces with non-trivial topology, the main difference between the
$O(n)$ and Potts loop models is that the loops in the Potts model are completely packed,
i.e. they occupy every edge of the lattice, whereas there can be empty edges in the $O(n)$
model.

We now introduce a spin model based on complex spins $Z_i \in \mathbb{C}^n$, which has a
$PSU(n)$ symmetry, and whose loop expansion is a model of completely packed loops. Since the
Hermitian form of $\mathbb{C}^n$ is not symmetric, we must choose an orientation for each
edge. We still denote oriented edges as $(ij)$, where it is implied that the orientation is
$i \to j$. The loop expansion is simplest when the spins sit at vertices of the square
lattice with the following orientation, called the Chalker-Coddington orientation:

\begin{align}
  \label{fig: lattice U(n)}
  \tikzsetnextfilename{latUn}
  \begin{tikzpicture}[scale=0.5]
    \CClattice{6}{6}
  \end{tikzpicture} \qquad .
\end{align}
The model is defined by the (now complex) measure
\begin{align}
  \label{eq:91}
\mathbb{P}(S) = \prod_{(ij) \in E} nx (\overline{Z}_i \cdot Z_j) \ .
\end{align}
Besides the complex spins, the difference with the $O(n)$ model \eqref{eq:30} is that there is
no constant term in the weight of an edge. This is what makes the corresponding loop model
completely packed. Though the measure \eqref{eq:91} is not real-valued, the loop expansion will
show that the partition function is real. While this model is physically less natural than the
$O(n)$ model, there are a few reasons why it is useful:
\begin{enumerate}
\item The algebraic treatment of the $PSU(n)$ model in section \ref{sec: spin chains} will be
  simpler than for the $O(n)$ model, because the corresponding algebras will be dense instead of
  dilute, see the last paragraph of \ref{subsec: TL}
\item Its loop expansion \eqref{eq:99} shows that the $PSU(n)$ model is very closely related to
  the loop expansion of the Potts model, studied in section \ref{subsec: Potts}. At this stage,
  the main difference we can see is that in the Potts model we need to give weight 0 to certain
  loops.
\end{enumerate}

\subsubsection{The \texorpdfstring{$PSU(n)$}{PSU(n)} loop model}

Let us integrate over spins in the partition function of the $PSU(n)$ model:
\begin{align}
  \label{eq:13}
  Z = \int \mathrm{d}S \prod_{(ij) \in E} n \ \overline S_i \cdot S_j
\end{align}
Focus on a vertex $i_0$. There are two incoming and two outcoming edges, thus in $Z$ the spin
$S_{i_0}$ appears twice and its conjugate as well, and we find that the integral over $S_{i_0}$
gives:
\begin{subequations}
  \begin{align}
    \label{eq:16}
\int \mathrm{d} S_{i_0} \overline S_{i_0}^a S_{i_0}^b \overline S_{i_0}^c
    S_{i_0}^d = \frac{1}{n^2} \left( \delta^{a, b}\delta^{c, d} + \delta^{a, d} \delta^{b, c}
    \right) \ ,
  \end{align}
\end{subequations}
corresponding to the two loop configurations
\begin{equation}
  \label{eq:96}
  \begin{array}{c @{\hspace{1cm}} c}
    \tikzsetnextfilename{961}
    \begin{tikzpicture}[scale=1.2]
      \draw[midarrow] (0, 0) -- (-45:0.7);
      \draw[midarrow] (0, 0) -- (135:0.7);
      \draw[midarrow] (-135:0.7) -- (0, 0);
      \draw[midarrow] (45:0.7) -- (0, 0);
      \draw[loops, rounded corners = 8pt, line width = 2pt] ++(-45:0.7) -- (0, 0) -- ++(45:0.7);
      \draw[loops, rounded corners = 8pt, line width = 2pt] ++(-135:0.7) -- (0, 0) -- ++(135:0.7);
    \end{tikzpicture}
    & \tikzsetnextfilename{962}
      \begin{tikzpicture}[scale=1.2]
        \draw[midarrow] (0, 0) -- (-45:0.7);
        \draw[midarrow] (0, 0) -- (135:0.7);
        \draw[midarrow] (-135:0.7) -- (0, 0) ;
        \draw[midarrow] (45:0.7) -- (0, 0) ;
        \draw[loops, rounded corners = 8pt, line width = 2pt] ++(-45:0.7) -- (0, 0) -- ++(-135:0.7);
        \draw[loops, rounded corners = 8pt, line width = 2pt] ++(45:0.7) -- (0, 0) -- ++(135:0.7);
      \end{tikzpicture}
  \end{array}
  \quad .
\end{equation}
Thus, we find
\begin{align}
  \label{eq:99}
Z = \sum_{A \in \operatorname{CP}} n^{\ell(A)} \ ,
\end{align}
where $\operatorname{CP}$ denotes the set of completely packed loop configurations on the
lattice. This expansion justifies the choice of orientation of figure \eqref{fig: lattice U(n)}:
it forces loops to turn at every vertex, like they do in the Potts loop model. Such
configurations exist if and only if the lattice has an even number of spins in both directions.
On a planar graph, the partition function \eqref{eq:99} is the same as that of the critical
Potts model \eqref{eq:69}. This shows that the $PSU(n)$ model defined by the measure
\eqref{eq:91} is critical, without the need to tune any parameter. The expression
\eqref{eq:99} is the partition function of the $PSU(n)$ on a lattice with any topology.

\subsection{Loop models on the lattice}

The mappings presented so far make loop models appear as a unifying framework to study
correlation functions of three families of lattice spin models: the Potts, $O(n)$ and $PSU(n)$
spin models. For each of these models, we have shown that correlation functions of spins can be
decomposed into a geometric part captured by the loop model, and a tensorial part related to the
global symmetry of the spin model.

Though the loop models corresponding to the three lattice models are each different and
are all in different universality classes, their critical limits have very similar
properties. Focusing on the loop models allows us to retain the common necessary structure
between these models that will allow us to compute their correlation functions in the
critical limit.

For this thesis, we call lattice loop model any lattice model whose configurations are
configurations of non-intersecting loops on a lattice. We call correlation functions of the
model the probabilities for a given number of marked points to be paired by strings of open loop
segments, possibly with arbitrary modified statistical weights for loops surrounding given
subsets of points.

We call an exact solution of the model a closed-form formula for the continuum limit of all
correlation functions of the model.

\section{Spin chains}
\label{sec: spin chains}

To motivate the introduction of the transfer matrix, we make an analogy with the better-known
corresponding field-theoretical concepts.

The physical observables written so far were expressed as sums over configurations of spins,
clusters or loops on the lattice. In field theory language, this is called a Lagrangian
description: in the continuum limit, we describe the sum over configurations as a path integral:
\begin{align}
  \label{eq:1}
  Z = \sum_{\text{configs}} e^{-E[\text{config}]} \sim Z = \int \mathcal{D}\varphi e^{-S[\varphi]} \ ,
\end{align}
where $S = \int \mathrm{d}^2x \mathcal{L}$ is the action, and the Lagrangian $\mathcal{L}$ is the effective Lagrangian
obtained by coarse-graining the local energy density of the lattice model. In the spin $O(n)$
model for instance, we can take the continuum limit by defining a local spin field
$\varphi(z) \in \mathbb{R}^n$ whose value at the point $z$ is the average of the values of the spins in a
mesoscopic region around $z$. The local energy density of \eqref{eq:27} leads to a Lagrangian
\begin{align}
\label{eq:221}
\mathcal{L}(\varphi) = (\nabla \varphi)^2 + \lambda_1 \varphi^2 + \lambda_2 \varphi^4 + \dots \ .
\end{align}
This formulation is however not suitable to study the critical point of the model, since the
Lagrangian flows under the renormalisation group (RG) to an infrared fixed point at which the
theory becomes scale invariant and is no longer described by a local perturbation around the
original Lagrangian in terms of the microscopic field $\varphi$. This problem is solved if we instead
use a Hamiltonian description. This means trading path integrals for evolution of states:
\begin{align}
  \label{eq:75}
  \int_{\varphi(x, t=0)=f_0(x)}^{\varphi(x, t=T)=f_T(x)} \mathcal{D}\varphi \, e^{-S[\varphi]} = \langle f_T | e^{-H T} | f_0 \rangle \ ,
\end{align}
where $H$ is a linear operator acting on the space of states, which is the space of functions on
a constant-time slice of the system. As we approach the critical point, the Hamiltonian becomes
gapless: the energies of its lowest eigenstates scale to zero in the thermodynamic limit, and
the low-energy spectrum is described by a conformal field theory.

The transfer matrix formalism is the lattice counterpart of the Hamiltonian formalism. On a
lattice with $L$ columns and $M$ rows, our goal is to reformulate the lattice partition
functions \eqref{eq:33}, \eqref{eq:51} and \eqref{eq:13} as
\begin{align}
  \label{eq:76}
  Z = \langle \psi_M | T^M | \psi_0 \rangle \ ,
\end{align}
where $| \psi_0 \rangle$, $| \psi_M \rangle$ describe the states of the spins on the first and last
rows. Since the imaginary time direction is discrete, we have traded the exponential $e^{-H
t}$ for a matrix power $T^M$. The matrix $T$ that realises \eqref{eq:76} is called the transfer
matrix. It can be seen as the exponential of the hamiltonian that evolves the system of one time
step. 

\subsection{Transfer matrix}
\label{subsec: trm}

\subsubsection{Transfer matrix for the spin Potts model}

We first construct the transfer matrix \index{transfer matrix} of the Potts spin model. We
restrict for concreteness to the case of the square lattice, but the construction works on
general graphs. The idea is to compute the partition function \eqref{eq:49} by constructing the
sum over spins row by row. We define partial partition functions in which the spins of the
$m-1$ first rows are summed and the $m$-th row has a fixed configuration $S \in [Q]^L$, where
$L$ is the number of spins per row:
\begin{align}
  \label{eq:80}
  Z(\sigma) = \sum_{\substack{S \in [Q]^{V_{\leq m}}\\i \in V_m \Rightarrow S_i = \sigma_i}} \prod_{(ij) \in E} e^{x \delta_{S_i,S_j}} \ ,
\end{align}
where we denoted $V_{\leq m}$ the set of vertices of the $m$ first rows, $V_m$ the vertices of the
$m$-th row, and $\sigma = \{ \sigma_i \}_{i \in V_m}$. We define the transfer matrix $T$ as the matrix which
sends $Z(\sigma) \to Z(\sigma')$ where $\sigma' = \{ \sigma_i \}_{i \in V_{m+1}}$, i.e.
\begin{align}
  \label{eq:82}
Z(\sigma') = \sum_{\sigma} T_{\sigma', \sigma} Z(\sigma) \ .
\end{align}
We see that the transfer matrix is indexed by the possible states of a row of spins, such that
the summation over all possible states of the row corresponds algebraically to taking a matrix
product. We obtain the partition function with boundary conditions given by $\sigma$ and
$\sigma'$ at the first and last rows as
\begin{align}
  \label{eq:83}
Z(\sigma', \sigma) = \langle \sigma' | T^M | \sigma \rangle \ .
\end{align}
The matrix elements of $T$ are obtained by comparing \eqref{eq:80} and \eqref{eq:82}:
\begin{align}
  \label{eq:84}
  T_{\sigma', \sigma} = \prod_{(i,i+1) \in E_m} e^{x \delta_{\sigma_i, \sigma_{i+1}}} \prod_{i \in V_m} e^{x \delta_{\sigma_i, \sigma'_i}}  \ .
\end{align}
The set of configurations $| \sigma \rangle$ of a row spans the vector space
\begin{align}
  \label{eq:86}
  \mathcal{S} = V_Q^{\otimes L} \ , \quad V_Q = \operatorname{Span} \{ | 1 \rangle, \dots, | Q \rangle \} \ , \quad L = |V_m| \ .
\end{align}
We used the notation $E_m$ to denote the set of edges of the $m$-th row. For
instance on a square lattice with open (i.e. non-periodic) boundary conditions we can take $E_m$
to be
\begin{equation}
  \label{eq:85}
\tikzsetnextfilename{851}
  \begin{tikzpicture}
    \draw (0, 0.05) grid (5, 1);
    \node[below] at (0, 0) {$\sigma_1$};
    \node[below] at (1, 0) {$\sigma_2$};
    \node[below] at (3, 0) {$\dots$};
    \node[below] at (5, 0) {$\sigma_6$};
  \end{tikzpicture}
  \quad \quad \text{or} \quad \quad
  \tikzsetnextfilename{852}
  \begin{tikzpicture}
    \draw (0, 0) grid (5, 0.95);
    \node[above] at (0, 1) {$\sigma'_1$};
    \node[above] at (1, 1) {$\sigma'_2$};
    \node[above] at (3, 1) {$\dots$};
    \node[above] at (5, 1) {$\sigma'_6$};
  \end{tikzpicture}
\quad .
\end{equation}
Both choices lead to a valid transfer matrix, although not the same. The
symmetric group $S_Q$ acts globally on $\mathcal{S}$ by permuting the basis $\{ | 1 \rangle,
\dots, | Q \rangle \}$ in each copy of the tensor product. The statement that this is a symmetry
of the model becomes
\begin{align}
  \label{eq:87}
\forall g \in S_Q, \quad [T,g] = 0 \ .
\end{align}
Using the expansion \eqref{eq:48}, the transfer matrix \eqref{eq:84} can be rewritten in terms
of local operators as
\begin{align}
  \label{eq:3}
  T^V = \prod_{e \in E^H_m} (1 + vJ_i) \prod_{i \in V_m} (v \, 1 + D_i) \ .
\end{align}
Here $1$ denotes the identity operator, and the matrices $J_i$, $D_i$ are defined by:
\begin{align}
  \label{eq:102}
(J_i)_{\sigma', \sigma} = \prod_{k=1}^L \delta_{\sigma_i, \sigma'_i} \delta_{\sigma_{i+1}, \sigma'_{i+1}}, \quad (D_i)_{\sigma', \sigma} =
  \prod_{\substack{k=1\\k \neq i}}^L \delta_{\sigma_i, \sigma'_i} \ .
\end{align}
The letters $J$ and $D$ stand for Join and Detach operators, which describes the action of $J$
and $D$ on clusters, as we discuss around \eqref{eq:104}. From their matrix elements
\eqref{eq:102}, it is straightforward to check that the operators $D_i$ and $J_i$ obey the
algebraic relations
\begin{align}
  \label{eq:14}
    [J_i, J_j]  &= [D_i, D_j] = 0, \\
    [J_i, D_j]  &= 0 \quad j \neq i, i+1 \\
    J_i^2       &= J_i \\
    D_i^2       &= Q D_i \\
    J_i D_i J_i &= J_i D_{i+1} J_i = J_i \\
    D_i J_i D_i &= D_i J_{i-1} D_i = D_i \ .
\end{align}
In the following we denote $J_i, D_i$ the generators of the abstract algebra
defined by the relations \eqref{eq:14}, and keep the same notation for their action on
representations of the algebra. We call this algebra the Join-Detach algebra.

\subsubsection{Transfer matrix for the FK cluster model}

We can construct a transfer matrix for the FK cluster model by building a different
representation of the Join-Detach algebra. Suppose we have constructed the sum over
configurations up to row $m$. When we construct the configurations of the row $m+1$, in order to
know when we terminate a cluster, we keep track of which of the $L$ vertices of row $m$ are in
the same clusters. This means that we should define the space of states of a row as the span
\begin{align}
  \label{eq:103}
\mathcal{S} = \operatorname{Span} \{ \pi, \pi \in \mathcal{P}_L \} \ ,
\end{align}
where $\mathcal{P}_L$ is the set of planar partitions of the vertices. A planar partition is a partition
of the ordered set $\{1, \dots, L\}$ such that there do not exist four elements $a < b < c < d$
such that $a, c$ are in one block and $b, d$ in another. For instance, if $L=4$ all partitions
are planar except $\{(13)(24)\}$.

We define the actions of the generators $J_i$ and $D_i$ on $\mathcal{S}$ by
\begin{align}
  \label{eq:104}
J_i \pi = \pi^{i \leftrightarrow i+1} \ , \quad D_i \pi = 
  \begin{cases}
    Q \pi \quad \text{if } i \text{ is a singleton} \\
    \pi^{\{i\}} \quad \text{else}   
  \end{cases} \ ,
\end{align}
where $\pi^{i \leftrightarrow i+1}$ is the partition obtained by grouping the blocks containing the vertices
$i$ and $i+1$, and $\pi^{\{i\}}$ is the partition obtained by isolating the vertex $i$ into its
own singleton. For instance, if $\pi = \{(125)(34)(6)\}$,
$\pi^{2 \leftrightarrow 3} = \{(12345)(6)\}$, $\pi^{1 \leftrightarrow 2} = \pi$,
$\pi^{\{1\}} = \{(1)(2, 5)(3, 4)(6)\}$, and $\pi^{\{6\}} = \pi$. If a vertex $i$ is a singleton in
$\pi$, detaching $i$ terminates the cluster containing $i$, hence the factor $Q$ in \eqref{eq:104}.

The operators $J_i, D_i$ of \eqref{eq:104} are another realisation of the Join-Detach algebra,
and by construction the transfer matrix obtained from the operators defined in \eqref{eq:3}
builds the partition function of the FK model. This gives an algebraic understanding of the
relation between the spin and loop versions of the model: their transfer matrices are the same
element of the Join-Detach algebra, acting in two different modules \index{modules} of the
algebra. This fact motivates the study of this algebra in section \ref{subsec: TL}. Note that
like in the Lagrangian version presented in section \ref{sec: lattice models}, the
representation in terms of spins is well-defined for $Q \in \mathbb{N}$, while the representation on FK
clusters is well-defined for any $Q \in \mathbb{C}$.

\subsubsection{Transfer matrix for the \texorpdfstring{$O(n)$}{O(n)} spin model}

In the case of the $O(n)$ spin model, \eqref{eq:82} cannot be directly taken as the definition
of the transfer matrix, because spins of the $O(n)$ model are continuous variables which must be
integrated instead of summed over.

However, the loop expansion \eqref{eq:8} shows that after integration over the spins, vertices
of the lattice are all in one of the 8 configurations pictured in \eqref{eq:sqhc}. The transfer
matrix can thus be constructed as a matrix acting on the space of possible configurations of the
edges of a given row, and summing over all possible configurations for the vertices of this row.

According to the integral over the spins \eqref{eq:8}, an edge can either be empty, which we
denote as $| 0 \rangle$, or carry one of the $n$ components of a spin. We thus define the space of
states of the edges of a row as
\begin{align}
  \label{eq:89}
\mathcal{S} = (\mathbb{R} \oplus \mathbb{R}^n)^{\otimes L} \ ,
\end{align}
where $L$ is the number of spins per row. While we could in principle still write the transfer
matrix in components as in \eqref{eq:86}, this quickly becomes cumbersome. Instead, we introduce
a graphical notation. We denote $| e_a \rangle$ a basis of
$\mathbb{R}^n \subset \mathbb{R} + \mathbb{R}^n$, and $C_{ij}$ the linear operator on
$\mathcal{S}$ that projects on $\mathbb{R}^n$ and contracts the $i$-th and $j$-th terms of the tensor product:
\begin{align}
  \label{eq:92}
  C_{ij} | e_a \rangle_i \otimes | e_b \rangle_j = \delta_{a, b} | 0 \rangle_i \otimes | 0 \rangle_j \ ,
  \quad C_{ij} | 0 \rangle_i \otimes | v \rangle_j = C_{ij} | v \rangle_i \otimes | 0 \rangle_j = 0 \ ,
\end{align}
for any $v \in \mathbb{R}^{n+1}$. We use the notation $| v \rangle_i$ to denote that $| v \rangle$ is on the $i$-th
site in the tensor product \eqref{eq:89}. We represent $C_{ij}$ as a cap diagram
\begin{equation}
  \label{eq:94}
  \tikzsetnextfilename{94}
  \begin{tikzpicture}
    \node[bullet] at (0, 0) {};
    \node[bullet] at (0, 1) {};
    \node[bullet] at (1, 1) {};
    \node[below] at (0, 0) {$i$};
    \node[bullet] at (1, 0) {};
    \node[below] at (1, 0) {$j$};
    \draw (0, 0) to[out=90, in=90] (1, 0);
  \end{tikzpicture} \ .
\end{equation}
We also introduce the operator $D_{ij}$ that inserts a pair of spins with free
indices at sites $i, j$, represented by a cup diagram:
\begin{equation}
  \label{eq:95}
D_{ij} | v_1 \rangle_i \otimes | v_2 \rangle_j = (v_1^0 v_2^0) \sum_{a=1}^n | e_a \rangle_i \otimes | e_a \rangle_j =
  \tikzsetnextfilename{95}
  \begin{tikzpicture}
    \node[bullet] at (0, 1) {};
    \node[bullet] at (1, 1) {};
    \node[bullet] at (0, 0) {};
    \node[bullet] at (1, 0) {};
    \node[below] at (0, 0) {$i$};
    \node[below] at (1, 0) {$j$};
    \draw (0, 1) to[out=-90, in=-90] (1, 1);
  \end{tikzpicture} \quad .
\end{equation}
Lastly, we need an operator $E_{ij}$ which transports the spin from site $i$ to site $j$, and an
operator $B_i$ which projects the site $i$ on the zero component:
\begin{align}
  \label{eq:97}
  & E_{ij} | v_1 \rangle_i \otimes | v_2 \rangle_j = v_2^0 | 0 \rangle_i \otimes | v_1 \rangle_j
    \quad = \quad
    \tikzsetnextfilename{97}
    \begin{tikzpicture}
      \node[bullet] at (0, 0) {};
      \node[bullet] at (1, 0) {};
      \node[below] at (0, 0) {$i$};
      \node[bullet] at (0, 1) {};
      \node[bullet] at (1, 1) {};
      \node[below] at (1, 0) {$j$};
      \draw (0, 0) to[out=90, in=-90] (1, 1);
    \end{tikzpicture} \ \\[0.3cm]
  & B_i | v \rangle_i = v^0 | 0 \rangle_i \quad = \quad
    \tikzsetnextfilename{972}
    \begin{tikzpicture}
      \node[bullet] at (0, 0) {}; \node[bullet] at (0, 1) {};
    \end{tikzpicture}
\end{align}
Thanks to these graphical notations, we see that the partition function for the
$O(n)$ model, which has the 8 vertex configurations of \eqref{eq:sqhc}, is generated by the
transfer matrix
\begin{align}
  \label{eq:98}
  T &= \prod_i \check R_{2i, 2i+1} \prod_i \check R_{2i+1, 2i+2} \ ,
\end{align}
where the matrices $\check R_{i, i+1}$ sum over possible configurations for the vertex above
points $i$ and $i+1$:
\begin{align}
  \label{eq:52}
  \check{R}_{i, i+1} &= B_iB_{i+1} + x (E_{i, i} + E_{i+1, i+1}) \nonumber \\
  & \qquad \qquad \ \, + x^2 \left( E_{i, i}E_{i+1, i+1} + D_{i, i+1} + C_{i, i+1} + E_{i, i+1} + E_{i+1, i} \right) \ . 
\end{align}
The transfer matrix \eqref{eq:98} builds a row of the tilted square lattice:
\begin{align}
  \label{eq:108}
  \tikzsetnextfilename{108}
  \begin{tikzpicture}[scale=0.7]
    \pgfmathsetmacro{\rtwo}{sqrt(2) / 2}
    \foreach \i in {0, 2, ..., 8}{
      \draw (\i, 0) -- ++(135 :\rtwo);
      \draw (\i, 0) -- ++(45 :\rtwo);
      \draw (\i, 0) -- ++(-135 :\rtwo);
      \draw (\i, 0) -- ++(-45 :\rtwo);
      \draw (\i+1, 1) -- ++(135 :\rtwo);
      \draw (\i+1, 1) -- ++(45 :\rtwo);
      \draw (\i+1, 1) -- ++(-135 :\rtwo);
      \draw (\i+1, 1) -- ++(-45 :\rtwo);
    }
  \end{tikzpicture} \quad .
\end{align}
The group $O(n)$ acts globally on $\mathcal{S}$ by acting simultaneously on the
$\mathbb{R}^n$ component in each tensorand. The statement that the model is $O(n)$ symmetric is the
statement that
\begin{align}
  \label{eq:2}
\forall g \in O(n), \quad [T, g] = 0 \ .
\end{align}
This is verified because the $C_{i,j}, D_{i,j}$ and $E_{i,j}$ themselves commute with $O(n)$:
\begin{subequations}
  \begin{align*}
    C_{ij} g | v_1 \rangle \otimes g | v_2 \rangle
    &= (\sum_{a=1}^n (gv_1)^a (gv_2)^a) | 0 \rangle \otimes | 0 \rangle
      = (\sum_{a=1}^n v_1^a \cdot v_2^a) | 0 \rangle \otimes | 0 \rangle \\
    &= C_{ij} | v_1 \rangle \otimes | v_2 \rangle = g C_{ij} | v_1 \rangle \otimes | v_2 \rangle \ , \\
    g D_{ij} | v_1 \rangle \otimes | v_2 \rangle
    &= v_1^0 v_2^0\sum_{b, c, a} g^{ba}g^{ca} | e_b \rangle \otimes | e_c \rangle = v_1^0
      v_2^0 \sum_a | e_a \rangle \otimes | e_a \rangle \\
    &= D_{ij} g| v_1 \rangle \otimes g | v_2 \rangle  \ , \\
    E_{ij} g| v_1 \rangle \otimes g | v_2 \rangle &= v_2^0 | 0 \rangle \otimes g | v_1 \rangle = g E_{ij} | v_1 \rangle \otimes | v_2 \rangle \ .
  \end{align*}
\end{subequations}

\subsubsection{Transfer matrix for the \texorpdfstring{$PSU(n)$}{PSU(n)} spin model}

With the formalism introduced in the previous paragraph, it is straightforward to define a
transfer matrix for the $PSU(n)$ loop model. The space of states of a row is the data of a
complex vector for each site
\begin{align}
  \label{eq:100}
S = (\mathbb{C}^n)^{\otimes 2L} \ ,
\end{align}
where we now call $2L$ the (even) number of spins on a row. The first vertex of
\eqref{eq:96} simply corresponds to the identity, and the second to the operator
\begin{align}
  \label{eq:101}
  e_i | Z_i \rangle \otimes | Z_{i+1} \rangle
  &=
    \begin{cases}
      \overline{Z_i} \cdot Z_{i+1} \sum_a | f_i^a \rangle \otimes | f_{i+1}^a \rangle =
      \tikzsetnextfilename{1011}
      \begin{tikzpicture}[scale=0.7]
        \node[bullet] at (0, 0) {};
        \node[bullet] at (1, 0) {};
        \node[bullet] at (0, 1.2) {};
        \node[bullet] at (1, 1.2) {};
        \draw[midarrow] (0, 0) to[out=90, in=90] (1, 0);
        \draw[midarrow] (1, 1.2) to[out=-90, in=-90] (0, 1.2);
      \end{tikzpicture}
      \ , \quad i \text{ even } \\[1cm]
      \overline{Z_{i+1}} \cdot Z_i \sum_a | f_i^a \rangle \otimes |
      f_{i+1}^a \rangle
      = \tikzsetnextfilename{1012}
      \begin{tikzpicture}[scale=0.7]
        \node[bullet] at (0, 0) {};
        \node[bullet] at (1, 0) {};
        \node[bullet] at (0, 1.2) {};
        \node[bullet] at (1, 1.2) {};
        \draw[midarrow] (1, 0) to[out=90, in=90] (0, 0);
        \draw[midarrow] (0, 1.2) to[out=-90, in=-90] (1, 1.2);
      \end{tikzpicture} \ , \quad i \text{ odd }
    \end{cases} \\
\end{align}
where $f^a$ is a basis of $\mathbb{C}^n$. The $\check{R}$-matrix is
\begin{align}
  \label{eq:109}
  \check{R}_{i, i+1} = 1 + e_i \ .
\end{align}
In passing, using \eqref{eq:3} and \eqref{eq:19} we see that the $\check{R}$-matrices for the
loop expansion of the Potts model are almost the same as for the $PSU(n)$ model:
\begin{align}
  \label{eq:110}
  \text{Potts:} \quad \check{R}_{2i, 2i+1} = 1 + \frac{v}{n} e_{2i}, \qquad \check R_{2i+1, 2i+2} = \frac{n}{v} + e_i \ .
\end{align}

\subsection{Temperley--Lieb algebras}
\label{subsec: TL}

We have reduced the computation of the partition function of the models of section \ref{sec:
  lattice models} to a problem of computing powers of the transfer matrix. Moreover, we have shown that
the transfer matrix can be written as a product of local matrices. We can simplify the problem
even further if we know the representation theory of the algebra generated by the local
matrices. In the case of the Potts, $O(n)$ and $PSU(n)$ models, this algebra is the
Temperley--Lieb algebra, which we now define.

\subsubsection{Temperley--Lieb algebra \texorpdfstring{$TL_L(n)$}{TL(n)}}

The operators $e_i$ introduced in \eqref{eq:101} can be checked to obey the following algebraic
relations:
\begin{subequations}
  \begin{align}
    \label{eq:15}
1 e_i &= e_i 1 = e_i, \quad \forall i \\ e_i^2 &= n e_i, \quad \forall i\\
e_ie_{i+1}e_i &= e_i , \quad i < L-1\\ e_{i+1} e_i e_{i+1} &= e_{i+1}, \quad i < L-1 \\ e_i e_j
&= e_j e_i, \quad |i - j| > 1 \quad .
  \end{align}
\end{subequations}
The Temperley--Lieb algebra $TL_L(n)$ is the abstract algebra generated by $L$ elements
$1$, $e_1, \dots, e_{L-1}$ satisfying the relations \eqref{eq:15}. The Join-Detach algebra on $L$
sites is isomorphic to $TL_{2L}(n=\sqrt Q)$, by the morphism
\begin{align}
  \label{eq:19}
J_i \mapsto Q^{- \frac12} e_{2i}, \quad D_i \mapsto Q^{\frac12} e_{2i-1}, \quad
i =1, \dots, L \ .
\end{align}
This is another formulation of the equivalence between the FK cluster model and the Potts loop model.

In a transfer matrix built from the local operators $e_i$, the last and first sites do not
interact, said otherwise the boundary conditions are open. Powers of the transfer matrix
therefore build arbitrarily long strips, of fixed width $L$:
\begin{equation}
  \label{eq:112}
  \tikzsetnextfilename{112}
  \begin{tikzpicture}[scale=0.15]
    \draw (0, 0) grid (8, 20);
    \draw[<->] (0, -1) -- node[midway, below]{$L$} (8, -1);
    \draw[<->] (9, 0) -- node[midway, right]{$M$} (9, 20);
  \end{tikzpicture}
\end{equation}

Following the graphical notations introduced in \eqref{eq:101} to represent
the action of the generators $e_i$ on the space of states of the Potts and $PSU(n)$ loop
models, we represent $e_i$ as a diagram
\begin{align}
  \label{eq:53}
  \tikzsetnextfilename{eidiag}
  \begin{tikzpicture}[scale=0.5]
    \foreach \i in {1, 3, 4, 5, 6, 8} {
      \node[bullet] at (\i, 0) {};
      \node[bullet] at (\i, 2) {};
    }
    \node at (2, 1) {$\dots$};
    \node at (7, 1) {$\dots$};
    \draw (1, 0) -- (1, 2);
    \draw (3, 0) -- (3, 2);
    \draw (6, 0) -- (6, 2);
    \draw (8, 0) -- (8, 2);
    \draw (4, 0) node[below] {$_i$} to[out=90, in=90, looseness=2] (5, 0) node[below] {$_{i+1}$};
    \draw (4, 2) to[out=-90, in=-90, looseness=2] (5, 2);
  \end{tikzpicture}
\end{align}
In fact, these graphical notations can be used to make computations in the algebra
itself. A general element of the algebra can be written as a linear combination of words, where
a word is a product of the generators $e_i$. We can graphically represent words as non-crossing
perfect matchings between two rows of $L$ points, representing two rows of vertices of the
lattice. A non-crossing perfect matching is a pairing of the $2L$ points that can be represented
as a set of non-crossing lines between the points. An example diagram with $L=6$ is:
\begin{align}
  \label{eq:113}
\tikzsetnextfilename{113}
  \begin{tikzpicture}[scale=0.5]
    \foreach \i in {0, 1, ..., 5}{
      \node[bullet] at (\i, 0) {};
      \node[bullet] at (\i, 2) {};
    }
    \draw (0, 0) to[out=90, in=90, looseness=1.5] (1, 0);
    \draw (0, 2) to[out=-90, in=90] (2, 0);
    \draw (1, 2) to[out=-90, in=-90] (4, 2);
    \draw (2, 2) to[out=-90, in=-90, looseness=1.5] (3, 2);
    \draw (4, 0) to[out=90, in=90, looseness=1.5] (3, 0);
    \draw (5, 0) to[out=90, in=-90] (5, 2);
  \end{tikzpicture} \quad .
\end{align}
A line running between the top and bottom rows is called a through-line, whereas a
line between sites on the same row is called an arc.

The dimension of the algebra can be determined by recursion. To see this, note that we can
represent any diagram with the $2L$ sites on the same row, by unfolding the diagram as:
\begin{align}
  \label{eq:114}
  \tikzsetnextfilename{1141}
  \begin{tikzpicture}[scale=0.5]
    \foreach \i in {0, 1, ..., 5}{
      \node[bullet] at (\i, 0) {};
      \node[bullet] at (\i, 2) {};
    }
    \draw (0, 0) to[out=90, in=90, looseness=1.5] (1, 0);
    \draw (0, 2) to[out=-90, in=90] (2, 0);
    \draw (1, 2) to[out=-90, in=-90] (4, 2);
    \draw (2, 2) to[out=-90, in=-90, looseness=1.5] (3, 2);
    \draw (4, 0) to[out=90, in=90, looseness=1.5] (3, 0);
    \draw (5, 0) to[out=90, in=-90] (5, 2);
  \end{tikzpicture} \quad \to \quad
  \tikzsetnextfilename{1142}
  \begin{tikzpicture}[scale=0.5]
    \foreach \i in {0, 1, ..., 11}{
      \node[bullet] at (\i, 0) {};
    }
    \draw (0, 0) to[out=90, in=90, looseness=1.5] (1, 0);
    \draw (11, 0) to[out=90, in=90] (2, 0);
    \draw (10, 0) to[out=90, in=90] (7, 0);
    \draw (9, 0) to[out=90, in=90, looseness=1.5] (8, 0);
    \draw (4, 0) to[out=90, in=90, looseness=1.5] (3, 0);
    \draw (5, 0) to[out=90, in=90, looseness=1.5] (6, 0);
  \end{tikzpicture} \quad .
\end{align}
The arch starting from the first site in the unfolded diagram divides the diagram into two
independent smaller diagrams. If we call $d_L = \dim TL_L(n)$, we thus find that
$d_L = \sum_{k=0}^{L-1} d_k d_{L-1-k}$, where $d_0 = 1$. Denoting $f(x) = \sum_L d_L x^L$ the
generating function of the sequence $d_L$, this implies
\begin{align}
  \label{eq:116}
f(x)^2 = \frac{f(x)-1}{x} \ .
\end{align}
This implies that $f(x) = \frac{1 - \sqrt{1-4x}}{2x}$, and we can expand $f$ in power series to
identify the coefficients $d_L$:
\begin{align}
  \label{eq:117}
\dim TL_L(n) = \frac{1}{L+1} \binom{2L}{L+1} \quad .
\end{align}
This is the $n$-th Catalan number.

Graphically, the multiplication of Temperley--Lieb diagrams is obtained by stacking the diagrams
on of each other. This is extended by linearity to a multiplication of arbitrary elements in the
algebra. We choose the convention that the product $ab$ is represented with the diagram for $a$
on top of the diagram for $b$. The relations \eqref{eq:114} are translated graphically. For
instance, in $TL_6(n)$:
\begin{subequations}
  \label{eq:118}
  \begin{align}
    &e_2 e_3 e_2 \quad =
      \tikzsetnextfilename{1181}
      \quad \begin{tikzpicture}[scale=0.5]
        \foreach \i in {0, 1, ..., 5}{
          \node[bullet] at (\i, 0) {};
          \node[bullet] at (\i, 2) {};
          \node[bullet] at (\i, 4) {};
          \node[bullet] at (\i, 6) {};
        }
        \draw (0, 0) -- (0, 6);
        \draw (4, 0) -- (4, 6);
        \draw (5, 0) -- (5, 6);
        \draw (1, 0) to[out=90, in=90] (2, 0);
        \draw (1, 2) to[out=-90,in=-90] (2, 2);
        \draw (3, 0) -- (3, 2);
        \draw (2, 2) to[out=90,in=90] (3, 2);
        \draw (2, 4) to[out=-90,in=-90] (3, 4);
        \draw (1, 2) -- (1, 4);
        \draw (1, 4) to[out=90,in=90] (2, 4);
        \draw (1, 6) to[out=-90,in=-90] (2, 6);
        \draw (3, 4) -- (3, 6);
      \end{tikzpicture} \quad = \quad
      \tikzsetnextfilename{1182}
      \begin{tikzpicture}[scale=0.5]
        \foreach \i in {0, 1, ..., 5}{
          \node[bullet] at (\i, 0) {};
          \node[bullet] at (\i, 2) {};
        }
        \draw (0, 0) -- (0, 2);
        \draw (3, 0) -- (3, 2);
        \draw (4, 0) -- (4, 2);
        \draw (5, 0) -- (5, 2);
        \draw (1, 0) to[out=90,in=90] (2, 0);
        \draw (1, 2) to[out=-90,in=-90] (2, 2);
      \end{tikzpicture} \quad = \quad e_2 \\[1cm]
    &(e_2)^2 \quad = \quad
      \tikzsetnextfilename{1183}
      \begin{tikzpicture}[scale=0.5]
        \foreach \i in {0, 1, ..., 5}{
          \node[bullet] at (\i, 0) {};
          \node[bullet] at (\i, 2) {};
          \node[bullet] at (\i, 4) {};
        }
        \draw (0, 0) -- (0, 2);
        \draw (3, 0) -- (3, 2);
        \draw (4, 0) -- (4, 2);
        \draw (5, 0) -- (5, 2);
        \draw (1, 0) to[out=90,in=90] (2, 0);
        \draw (1, 2) to[out=-90,in=-90, looseness=2] (2, 2);
        \draw (0, 2) -- (0, 4);
        \draw (3, 2) -- (3, 4);
        \draw (4, 2) -- (4, 4);
        \draw (5, 2) -- (5, 4);
        \draw (1, 2) to[out=90,in=90, looseness=2] (2, 2);
        \draw (1, 4) to[out=-90,in=-90] (2, 4);
      \end{tikzpicture} = n e_2 \ .
  \end{align}
\end{subequations}
The graphical rule is that any loop left in the middle of the diagram gives a factor $n$. It is
possible to prove \cite{rsa14} that these graphical rules are equivalent to the relations of
\eqref{eq:15}, i.e. that the algebra generated by the diagrams is isomorphic to the algebra
defined by \eqref{eq:15}.

\subsubsection{Affine Temperley--Lieb algebra}

This thesis focuses on the theory of loop models in the bulk. This means that we are primarily
interested in the case where the lattice has periodic boundary conditions, i.e. when the
transfer matrix builds a square lattice in the shape of a cylinder of arbitrary length:
\begin{align} \hspace{-.5cm}
  \label{fig:cyl-lat}
  \tikzsetnextfilename{figcyllat}
  \begin{tikzpicture}[scale=0.5]
    \foreach \i in {0, ..., 14} {
      \pgfmathsetmacro{\y}{\i / 1.4}
      \draw (2, \y) arc[start angle=0, end angle=180, x radius=2cm, y radius=-0.2cm];
    }
    \pgfmathsetmacro{\L}{10}
    \foreach \i in {0, 1, ..., 10} {
      \pgfmathsetmacro{\t}{(10-\i) * 180 / \L}
      \pgfmathsetmacro{\x}{2 * cos(\t)}
      \pgfmathsetmacro{\y}{-0.2 * sin(\t)}
      \draw (\x, \y) -- ++ (0, 10);
    }
    \draw (0, 10) ellipse[x radius=2cm, y radius=0.2cm];
    \draw (2, 0) arc[start angle=0, end angle=180, x radius=2cm, y radius=-0.2cm];
    \draw[dashed] (2, 0) arc[start angle=0, end angle=180, x radius=2cm, y radius=0.2cm];
    \node[below=3pt] (0, -0.2) {$L$};
    \draw[<->] (-3, 0) -- node[midway, left]{$M$} (-3, 10);
  \end{tikzpicture} \quad .
\end{align}
This means that the algebra generated by the $\check{R}$-matrices has an additional
generator $e_L$ that connects the last and first sites of the chain. It obeys the relations
\eqref{eq:15}, extended to include the cases where one of the indices is $i$, and with the
convention $e_{L+1} = e_1$.

The affine Temperley--Lieb algebra $aTL_L(n)$ is the algebra generated by the $e_i, i = 1, \dots,
L$ and additional generators $u, u^{-1}$ which we call the generators of translations. The
generator $u$ is represented by the diagram
\begin{align}
  \label{eq:105}
  u \quad &= \quad
        \tikzsetnextfilename{1051}
        \begin{tikzpicture}[scale=0.4]
          \foreach \i in {0, 1, 2, 5, 6, 7}{
            \node[bullet] at (\i, 0) {};
            \node[bullet] at (\i, 2) {};
          }
          \node at (3.5, 1) {$\dots$};
          \foreach \i in {0, 1, 5, 6}{
            \pgfmathsetmacro{\x}{\i+1}
            \draw (\i, 0) to[out=90, in=-90] (\x, 2);
          }
          \foreach \i in {2, 7}{
            \pgfmathsetmacro{\x}{\i+0.5}
            \draw (\i, 0) to[out=90, in=-130] (\x, 1);
          }
          \foreach \i in {0, 5}{
            \pgfmathsetmacro{\x}{\i-0.5}
            \draw (\x, 1) to[out=50, in=-90] (\i, 2);
          }
        \end{tikzpicture}
        \quad , \\[0.5cm]
  u^{-1} \quad
      &= \quad
        \tikzsetnextfilename{1052}
        \begin{tikzpicture}[scale=0.4]
          \begin{scope}[yscale=-1]
            \foreach \i in {0, 1, 2, 5, 6, 7}{
              \node[bullet] at (\i, 0) {};
              \node[bullet] at (\i, 2) {};
            }
            \node at (3.5, 1) {$\dots$};
            \foreach \i in {0, 1, 5, 6}{
              \pgfmathsetmacro{\x}{\i+1}
              \draw (\i, 0) to[out=90, in=-90] (\x, 2);
            }
            \foreach \i in {2, 7}{
              \pgfmathsetmacro{\x}{\i+0.5}
              \draw (\i, 0) to[out=90, in=-130] (\x, 1);
            }
            \foreach \i in {0, 5}{
              \pgfmathsetmacro{\x}{\i-0.5}
              \draw (\x, 1) to[out=50, in=-90] (\i, 2);
            }
          \end{scope}
        \end{tikzpicture}
\quad ,
\end{align}
and the $aTL_L(n)$ algebra is defined by the relations \eqref{eq:15} and
\begin{subequations}
  \label{eq: ue}
  \begin{align}
    \label{eq:115}
u e_i &= e_{i+1} u, \quad \forall i \\ u u^{-1} &= 1 \\ e_1 u^2 &= e_1 e_2 \dots e_{L-1} \quad .
  \end{align}
\end{subequations}
The last relation can be understood diagrammatically:
\begin{align}
\label{eq:222}
  e_1 u^2 \quad
  &= \quad
  \tikzsetnextfilename{e1u2}
  \begin{tikzpicture}[scale=0.5]
    \foreach \i in {1, ..., 9}{
      \node[bullet] at (\i, 0) {};
      \node[bullet] at (\i, 2) {};
      \node[bullet] at (\i, 4) {};
    }
    \foreach \i in {1, 2, 6, 7}{
      \draw (\i, 0) to[out=90, in=-90] ++(2, 2);
    }
    \draw (8, 0) to[out=90, in=-165] ++(2, 1.2);
    \draw (9, 0) to[out=90, in=-155] ++(1, 0.8);
    \draw (1, 2) to[out=-90, in=15]  ++(-1, -0.8);
    \draw (2, 2) to[out=-90, in=25]  ++(-2, -1.2);
    \draw (1, 2) to[out=90,   in=90, looseness=1.5] (2, 2);
    \draw (1, 4) to[out=-90, in=-90, looseness=1.5] (2, 4);
    \foreach \i in {3, 4, 8, 9}{
      \draw (\i, 2) -- (\i, 4);
    }
    \node at (5, 1) {$\dots$};
    \node at (7, 3) {$\dots$};
  \end{tikzpicture}
  \\[0.5cm]
  & = \quad
    \tikzsetnextfilename{prodei}
    \begin{tikzpicture}[scale=0.5]
      \foreach \i in {1, ..., 9}{
        \node[bullet] at (\i, 0) {};
        \node[bullet] at (\i, 2) {};
      }
      \foreach \i in {1, 2, 6, 7}{
        \draw (\i, 0) to[out=90, in=-90] ++(2, 2);
      }
      \draw (1, 2) to[out=-90,   in=-90, looseness=1.5] (2, 2);
      \node at (5, 1) {$\dots$};
      \draw (8, 0) to[out=90, in=90, looseness=1.5] (9, 0);
    \end{tikzpicture}
  \quad = \quad  e_1 \dots e_{L-1} \ .
\end{align}
The additional generator $u$ makes the algebra inifinite-dimensional, since
powers of $u$ cannot be unwound: all the $u^k$ are linearly independent. Note that $u^L$ is
central, i.e. commutes with all elements, according to \eqref{eq:115}:
\begin{align}
\label{eq:119}
u^L e_i = e_{i+L} u^L = e_i u^L, \quad \forall i \ .
\end{align}
There are two reasons why we introduce the generator of translations:
\begin{enumerate}
\item We are interested in transfer matrices or hamiltonians which are translation invariant,
  i.e. such that $[T, u] = 0$. This means that $T$ leaves the eigenspaces of $u$ invariant, said
  otherwise that $T$ and $u$ can be codiagonalised.
\item We will study in chapter \ref{chap: spectrum} the partition functions of the loop models
  on tori with arbitrary modular parameter $\tau$:
\begin{equation}
  \label{eq:120}
  \tikzsetnextfilename{120}
  \begin{tikzpicture}
    \draw (0, 0) -- (3, 0) -- (4, 2) -- (1, 2) -- cycle;
    \draw[-stealth , densely dotted] (0, 0) -- node[midway, left]{$T^M$} (0, 2);
    \draw[-stealth , densely dotted] (0, 2) -- node[midway, above]{$u^k$} (1, 2);
    \draw[stealth-stealth, densely dotted] (0, -0.2) -- node[midway, below]{$L$} (3, -0.2);
  \end{tikzpicture}
\end{equation}
Such a partition function can be written as
\begin{align}
  \label{eq:121}
  Z(k, L, M) = \operatorname{Tr} u^k T^M \ , \quad \tau = \frac{k + i M}{L} \ .
\end{align}
This trace can only be decomposed over representations of the $aTL_L(n)$ algebra,
not over representations of the algebra generated by the generators $e_1, \dots, e_L$.
\end{enumerate}

\subsubsection{Jones--Temperley--Lieb algebras}

For most of the following, we will not need to use the full $aTL_L(n)$ algebra,
but rather its finite dimensional quotient in which $u^L = 1$. Indeed, the natural action of the
translation generator $u$ on the spaces defined in \eqref{eq:86}, \eqref{eq:103}, \eqref{eq:89},
\eqref{eq:100} all satisfy this relation. We call this quotient the unoriented
Jones--Temperley--Lieb algebra:
\begin{align}
\label{eq:122}
uJTL_L(n) = aTL_L(n) / \left\langle u^L = 1 \right\rangle \ .
\end{align}
Note that the transfer matrix \eqref{eq:98} that generates the square
lattice in diagonal propagation does not commute with $u$: from \eqref{eq:115} we see that
\begin{align}
\label{eq:208}
u T u^{-1} = \prod_i \check R_{2i+1, 2i+1} \prod_i \check R_{2i, 2i+1} \ne T
\end{align}
but commutes with $u^2$. It is thus useful to introduce the subalgebra of $uJTL_{2L}(n)$
generated by the $e_i$ and the generator $u^2$. We call this algebra the Jones--Temperley--Lieb
algebra $JTL_L(n)$:
\begin{align}
\label{eq:364}
JTL_L(n) = \left\langle u^2, e_i, i=1, \dots, 2L \middle| u^{2L}=1 \text{ and \eqref{eq:15}} \right\rangle \subseteq uJTL_{2L}(n)
\end{align}
This terminology was introduced in \cite{rs07}.

We introduced around \eqref{eq:93} the notion of an operator that changes the weight of loops
winding around it to some arbitrary value $w$. If we think of inserting this operator somewhere
on the boundary circle of a cylinder, its defect line running along the axis of the
cylinder, then the operator changes the weight of loops that wind around the periodic direction
of the cylinder:
\begin{align}
  \label{eq:128}
  \tikzsetnextfilename{128}
  \begin{tikzpicture}[scale=0.5]
    \draw (0, 10) ellipse[x radius=2cm, y radius=0.2cm];
    \draw (2, 0) arc[start angle=0, end angle=180, x radius=2cm, y radius=-0.2cm];
    \draw[dashed] (2, 0) arc[start angle=0, end angle=180, x radius=2cm, y radius=0.2cm];
    \draw[thick, red] (2, 4) arc[start angle=0, end angle=180, x radius=2cm, y radius=-0.3cm];
    \draw[thick, red, dashed] (2, 4) arc[start angle=0, end angle=180, x radius=2cm, y radius=0.3cm];
    \node[right] at (2, 4) {$w$};
    \pgfmathsetmacro{\i}{2}
    \pgfmathsetmacro{\t}{(6-\i) * 180 / 6}
    \pgfmathsetmacro{\x}{2 * cos(\t)}
    \pgfmathsetmacro{\y}{-0.2 * sin(\t)}
    \draw[dashed] (\x, \y) -- ++ (0, 10);
    \draw (-2, 0) -- (-2, 10);
    \draw (2, 0) -- (2, 10);
  \end{tikzpicture} \quad .
\end{align}
This modified weight for non-contractible loops can be obtained in the algebra by
quotienting by the relation $\prod_{i\overset{2}=1}^L e_i \prod_{i \overset{2}=2}^L e_i = w u
\prod_{i \overset{2}= 1}^L e_i$. Diagrammatically:
\begin{align}
  \label{eq:20}
  \tikzsetnextfilename{horizncloop}
  \begin{tikzpicture}[scale=0.6]
    \foreach \i in {0, ..., 7}{
      \node[bullet] at (\i, 0) {};
      \node[bullet] at (\i, 1) {};
      \node[bullet] at (\i, 2) {};
    }
    \foreach \i in {0, 2, ..., 6}{
      \pgfmathsetmacro{\ipo}{\i+1}
      \draw (\i, 0) to[out=90, in=90] (\ipo, 0);
      \draw (\i, 1) to[out=-90, in=-90] (\ipo, 1);
    }
    \foreach \i in {1, 3, ..., 5}{
      \pgfmathsetmacro{\ipo}{\i+1}
      \draw (\i, 1) to[out=90, in=90] (\ipo, 1);
      \draw (\i, 2) to[out=-90, in=-90] (\ipo, 2);
    }
    \draw (7, 1) to[out=90, in=180] (7.5, 1.25);
    \draw (0, 1) to[out=90, in=0] (-0.5, 1.25);
    \draw (7, 2) to[out=-90, in=180] (7.5, 1.75);
    \draw (0, 2) to[out=-90, in=0] (-0.5, 1.75);
  \end{tikzpicture}
  \quad = \quad w \ u \quad
  \tikzsetnextfilename{horizncloop2}
  \begin{tikzpicture}[scale=0.6]
    \foreach \i in {0, ..., 7}{
      \node[bullet] at (\i, 0) {};
      \node[bullet] at (\i, 1) {};
    }
    \foreach \i in {0, 2, ..., 6}{
      \pgfmathsetmacro{\ipo}{\i+1}
      \draw (\i, 0) to[out=90, in=90] (\ipo, 0);
      \draw (\i, 1) to[out=-90, in=-90] (\ipo, 1);
    }
\end{tikzpicture} \quad .
\end{align}

\subsubsection{Temperley--Lieb category}

We can slightly generalise the notion of a Temperley--Lieb diagram by allowing the top and bottom
rows of diagrams to have different numbers of sites. The resulting algebraic structure is not
an algebra anymore, since the product $ab$ is only defined if the bottom row of $a$ has the same
number of sites as the top row of $b$. Instead, such diagrams form a category, called the
(affine) Temperley--Lieb category. The objects of the Temperley--Lieb category are the natural
numbers, where a number $L \in \mathbb{N}$ represents a row of $L$ sites. The space of morphisms
$L \to L'$ is the space spanned by Temperley--Lieb diagrams with $L$ sites on the bottom row and
$L'$ sites on the top row. Lastly, the composition of morphisms is given by the diagram
multiplication as defined around \eqref{eq:118}. In this thesis, we will mostly use the language
of algebras rather than the categorical language, so we do not give more detail about this
formulation.

\subsubsection{Dilute algebras}

The diagrams we introduced in equations \eqref{eq:94}-\eqref{eq:97} are similar to
Temperley--Lieb diagrams, except they can have empty sites, i.e. sites not at the end of a
line. Since empty sites represent a vector proportional to $| 0 \rangle$ and sites at the end
of a line represent a vector in the orthogonal $\mathbb{R}^n$ (see \eqref{eq:89} and above), the
multiplication $ab$ of diagrams $a, b$ should be zero if the occupancies of the bottom row of
$a$ and top row of $b$ are different. Apart from this condition, the multiplication is given by
an obvious extension of the graphical rules for the Temperley--Lieb algebra, for instance:
\begin{align}
  \label{eq:77}
  \tikzsetnextfilename{muldil1}
  \begin{tikzpicture}[scale=0.5]
    \foreach \i in {1, 2, 3, 4, 5, 6} {
      \node[bullet] at (\i, 0) {};
      \node[bullet] at (\i, 2) {};
      \node[bullet] at (\i, 4) {};
    }
    \draw (1, 0) to[out=90, in=-90] (3, 2) to[out=90, in=-90] (2, 4);
    \draw (1, 2) to[out=90, in=90, looseness=1.5] (2, 2)
    to[out=-90, in=-90, looseness=1.5] (1, 2);
    \draw (3, 0) to[out=90, in=-90] (4, 2) to[out=90, in=90, looseness=1.5] (5, 2)
    to[out=-90, in=90] (5, 0);
    \draw (3, 4) to[out=-90, in=-90] (6, 4);
    \draw (4, 4) to[out=-90, in=-90, looseness=1.5] (5, 4);
  \end{tikzpicture}
  \quad = \quad n \quad
  \tikzsetnextfilename{muldil2}
  \begin{tikzpicture}[scale=0.5]
    \foreach \i in {1, 2, 3, 4, 5, 6} {
      \node[bullet] at (\i, 0) {};
      \node[bullet] at (\i, 2) {};
    }
    \draw (3, 0) to[out=90, in=90] (5, 0);
    \draw (3, 2) to[out=-90, in=-90] (6, 2);
    \draw (4, 2) to[out=-90, in=-90, looseness=1.5] (5, 2);
    \draw (1, 0) to[out=90,in=-90] (2, 2);
\end{tikzpicture}
\end{align}

\subsection{Modules of Temperley--Lieb algebras}
\label{subsec: repTL}

The purpose of this section is to give a minimal introduction to the representation theory of
the Temperley--Lieb algebras defined in section \ref{subsec: TL}. We will not try to prove
results nor present the algebraic framework that is needed to derive these results, for which we
recommend \cite{rsa14}. The representation theory of the affine Temperley--Lieb algebra is
studied in \cite{gl98}.

The Temperley--Lieb algebras $TL_L(n)$ and $aTL_L(n)$ are generically semisimple, which means
that any of their modules can be decomposed into a direct sum of irreducible modules. This is
however not the case when
\begin{align}
\label{eq:123}
n = -2 \cos \pi \frac{p}{q}, \quad p, q \in \mathbb{Z}.
\end{align}
For such values of $n$ the action on modules obeys additional relations which change
their representation theory. \todo{give an example.}

As a consequence of non-semisimplicity, the transfer matrices built from Temperley--Lieb algebras
at non-generic parameter $n$ are typically non-diagonalisable. We will see in chapter \ref{chap:
correls} that this implies that the corresponding conformal field theories are
logarithmic. This complication is one of the primary motivations for studying the loop models
instead of the original spin models; since the loop models are well-defined for any $n$, we can
study them at generic $n$ where the transfer matrices are diagonalisable, and analytically
continue the results to the case of non-generic $n$. The conformal field theories are also
logarithmic at $n$ generic, but only with known Jordan blocks of rank 2, see section
\ref{subsec: log}.

\subsubsection{Action of diagrams on link patterns}

We have already seen in section \ref{subsec: trm} that the construction of the transfer matrices
for the Potts spin and FK cluster models could be interpreted as two different modules of the
Temperley--Lieb algebra. We now construct a family of modules \index{modules} of the
Temperley--Lieb algebra. The action of the transfer matrix on these modules constructs the loop
configurations of the Potts and $PSU(n)$ models.

If we cut a configuration of completely packed loops on a square lattice at some row, we can
encode the configuration of this row by a diagram which we call a link pattern \index{link pattern}:
\begin{align}
\label{eq:124}
\tikzsetnextfilename{124}
  \begin{tikzpicture}[scale=0.6]
    \foreach \i in {1, 2, ..., 8}{
      \node[bullet] at (\i, 0) {};
    }
    \draw (1, 0) to[out=-90, in=-90] (4, 0);
    \draw (2, 0) to[out=-90, in=-90] (3, 0);
    \draw (5, 0) -- (5, -1.5);
    \draw (6, 0) -- (6, -1.5);
    \draw (7, 0) to[out=-90, in=-90] (8, 0);
\end{tikzpicture}
\end{align}
The arches represent cut loops, and the open segments can either come from spins inserted below
the row, which emit a piece of loop as described in \eqref{eq:37}, or from loops winding around
the vertical direction in the case where the lattice has periodic boundary conditions in the
vertical direction. For instance the following cut produces the link pattern of \eqref{eq:124}:
\begin{align}
  \label{fig:lp_def}
  \tikzsetnextfilename{eqlpdef}
  \begin{tikzpicture}[scale=0.8]
    \foreach \i in {0, 2, ..., 6}{
      \foreach \j in {0, 2, ..., 4}{
        \draw (\i, \j) -- (\i+1, \j+1);
        \draw (\i+1, \j+1) -- (\i+2, \j);
        \draw (\i+1, \j+1) -- (\i, \j+2);
        \draw (\i+2, \j+2) -- (\i+1, \j+1) ;
      }
    }
    \draw[loops] (0.1, 6) -- (0.1, 5.9) -- (1, 5) -- (0, 4) -- (1, 3) -- (2, 4) -- (3, 3)
    -- (4, 4) -- (3, 5) -- (3.9, 5.9) -- (3.9, 6);
    \draw[loops] (1, 5) -- (2, 4) -- (3, 5) -- (2, 6) -- cycle;
    \draw[loops] (4.1, 6) -- (4.1, 5.9) -- (5, 5) -- (4, 4) -- (5, 3) -- (4, 2) -- (5, 1)
    -- (4.1, 0.1) -- (4.1, 0);
    \draw[loops] (0.1, 0) -- (0.1, 0.1) -- (1, 1) -- (0, 2) -- (1, 3) -- (2, 2) -- (3, 3)
    -- (4, 2) -- (3, 1) -- (3.9, 0.1) -- (3.9, 0);
    \draw[loops] (2, 0) -- (1, 1) -- (2, 2) -- (3, 1) -- cycle;
    \draw[loops] (7.9, 0) -- (7.9, 0.1) -- (7, 1) -- (6, 0) -- (5, 1) -- (6, 2) -- (5, 3)
    -- (6, 4) -- (5, 5) -- (6, 6) -- (7, 5) -- (7.9, 5.9) -- (7.9, 6);
    \draw[loops] (6, 4) -- (7, 3) -- (8, 4) -- (7, 5) -- cycle;
    \draw[loops] (6, 2) -- (7, 1) -- (8, 2) -- (7, 3) -- cycle;
    \draw[dashed] (-1, 4.5) -- (9, 4.5);
  \end{tikzpicture} \quad .
\end{align}
The open loop segments of a link pattern are called defect lines, or defects for
short. The action of the Temperley--Lieb algebra on link patterns is defined by the same
diagrammatic rules as for the multiplication, and the additional rules that we forget about
defect lines that are left behind, for instance
\begin{align}
\label{eq:125}
\tikzsetnextfilename{1251}
  \begin{tikzpicture}[scale=0.6]
    \foreach \i in {1, ..., 8}{
      \node[bullet] at (\i, 0) {};
      \node[bullet] at (\i, 2) {};
    }
    \draw (1, 0) to[out=-90, in=-90] (4, 0);
    \draw (1, 0) to[out=90, in=90] (2, 0);
    \draw (4, 0) to[out=90, in=90] (3, 0);
    \draw (2, 0) to[out=-90, in=-90] (3, 0);
    \draw (5, 0) -- (5, -1.5);
    \draw (6, 0) -- (6, -1.5);
    \draw (7, 0) to[out=-90, in=-90] (8, 0);
    \draw (5, 0) to[out=90, in=90] (6, 0);
    \draw (8, 0) to[out=90, in=-90] (6, 2);
    \draw (7, 0) to[out=90, in=-90] (5, 2);
    \draw (7, 2) to[out=-90, in=-90] (8, 2);
    \draw (1, 2) to[out=-90, in=-90] (4, 2);
    \draw (2, 2) to[out=-90, in=-90] (3, 2);
    \draw[dashed] (0, 0) -- (9, 0);
  \end{tikzpicture} \quad = \quad n \quad
  \tikzsetnextfilename{1252}
  \begin{tikzpicture}[scale=0.6]
    \foreach \i in {1, 2, ..., 8}{
      \node[bullet] at (\i, 0) {};
    }
    \draw (1, 0) to[out=-90, in=-90] (4, 0);
    \draw (2, 0) to[out=-90, in=-90] (3, 0);
    \draw (5, 0) to[out=-90, in=-90] (6, 0);
    \draw (7, 0) to[out=-90, in=-90] (8, 0);
\end{tikzpicture} \quad .
\end{align}

\subsubsection{Standard modules of \texorpdfstring{$TL_L(n)$}{TL(n)}}

We denote $\mathcal{V}_r$ the linear span of the set of link patterns with $2r$ defect lines, for
$r \in \frac12 \mathbb{N}$. This convention is chosen so that $r$ becomes a Kac index in the continuum
limit, as we will see in \ref{subsec: torpar}. If $L \in 2 \mathbb{N}$ then link patterns have an even number
of defect lines; $r \in \mathbb{N}$, and if $L \in 2 \mathbb{N} +1$,
$r \in \mathbb{N} + \frac12$. The action of the Temperley--Lieb algebra on link patterns introduced above
\eqref{eq:125} is an action on the space $\mathcal{V} = \bigoplus_r \mathcal{V}_r$. It is clear from the
diagrammatic definition that the action of a Temperley--Lieb diagram can only preserve the number
of defect lines, or decrease it by an integer; this means that the space $\mathcal{V}$ is not irreducible under the
action of $TL_L(n)$. The action is triangular with respect to the decomposition
$\bigoplus \mathcal{V}_r$: $\mathcal{V}_0, \mathcal{V}_{\frac12}$ are stable subspaces, and
\begin{align}
\label{eq:126}
TL_L(n) \cdot \mathcal{V}_r \subseteq \bigoplus_{k \overset{-1}= r}^0 \mathcal{V}_k \ .
\end{align}
This means that we can recursively form quotients
\begin{align}
\label{eq:127}
\mathcal{W}_0 = \mathcal{V}_0, \quad \mathcal{W}_{\frac12} = \mathcal{V}_{\frac12}, \quad \mathcal{W}_r = \mathcal{V}_r /
\mathcal{W}_{r-1} \ .
\end{align}
Unwinding the definitions of the quotient, we can still give a simple diagrammatic
rule for the action of $TL_L(n)$ on the space $\mathcal{W}_r$; the space is spanned by link
patterns with $2r$ defect lines, and the action is defined by diagrammatic rules similar to
\eqref{eq:125} except that contracting two defect lines together now gives $0$:
\begin{subequations}
    \label{eq:137}
    \begin{align}
      \tikzsetnextfilename{1371}
      &\begin{tikzpicture}[scale=0.6]
        \foreach \i in {1, 2, ..., 8}{
          \node[bullet] at (\i, 0) {};
          \node[bullet] at (\i, 2) {};
        }
        \draw (1, 0) to[out=-90, in=-90] (4, 0);
        \draw (1, 0) to[out=90, in=90] (4, 0);
        \draw (2, 0) to[out=-90, in=-90] (3, 0);
        \draw (5, 0) -- (5, -1.5);
        \draw (6, 0) -- (6, -1.5);
        \draw (7, 0) to[out=-90, in=-90] (8, 0);
        \draw (2, 0) to[out=90, in=90] (3, 0);
        \draw (5, 0) to[out=90, in=90] (6, 0);
        \draw (8, 0) to[out=90, in=-90] (6, 2);
        \draw (7, 0) to[out=90, in=-90] (5, 2);
        \draw (7, 2) to[out=-90, in=-90] (8, 2);
        \draw (1, 2) to[out=-90, in=-90] (4, 2);
        \draw (2, 2) to[out=-90, in=-90] (3, 2);
      \end{tikzpicture} \quad = 0 \quad , \\[0.5cm]
      \tikzsetnextfilename{1372}
      &\begin{tikzpicture}[scale=0.6]
        \foreach \i in {1, 2, ..., 8}{
          \node[bullet] at (\i, 0) {};
          \node[bullet] at (\i, 2) {};
        }
        \draw (1, 0) to[out=-90, in=-90] (4, 0);
        \draw (1, 0) to[out=90, in=90] (4, 0);
        \draw (2, 0) to[out=-90, in=-90] (3, 0);
        \draw (2, 0) to[out=90, in=90] (3, 0);
        \draw (5, 0) -- (5, -1.5);
        \draw (6, 0) -- (6, -1.5);
        \draw (7, 0) to[out=-90, in=-90] (8, 0);
        \draw (1, 2) to[out=-90, in=-90] (4, 2);
        \draw (2, 2) to[out=-90, in=-90] (3, 2);
        \draw (6, 0) to[out=90, in=90] (7, 0);
        \draw (6, 2) to[out=-90, in=-90] (7, 2);
        \draw (5, 0) -- (5, 2); \draw (8, 0) -- (8, 2);
    \end{tikzpicture}
        \quad = \quad n^2 \quad
        \tikzsetnextfilename{1373}
        \begin{tikzpicture}[scale=0.6]
          \foreach \i in {1, 2, ..., 8}{
            \node[bullet] at (\i, 0) {};
          }
          \draw (1, 0) to[out=-90, in=-90] (4, 0);
          \draw (2, 0) to[out=-90, in=-90] (3, 0);
          \draw (6, 0) to[out=-90, in=-90] (7, 0);
          \draw (5, 0) -- (5, -1.5);
          \draw (8, 0) -- (8, -1.5);
      \end{tikzpicture} \quad .
  \end{align}
\end{subequations}
The modules $\mathcal{W}_r$ are called standard modules. It can be shown
\cite{rsa14} that they are the irreducible representations of $TL_L(n)$ when $n$ is generic. In
the categorical language, a link pattern with $2r$ defect lines and $L$ sites is a morphism $2r
\to L$.

\subsubsection{Adjunction of diagrams}

If $d: L_1\to L_2$ is a diagram with $L_1$ bottom sites and $L_2$ top sites, we define its adjoint
$d^{\dagger}$ as the morphism $L_2 \to L_1$ represented by the diagram obtained by reflecting
$d$ along the horizontal axis. For example,
\begin{align}
\label{eq:134}
  \tikzsetnextfilename{134} d \quad = \quad
  \begin{tikzpicture}[scale=0.6]
    \foreach \i in {1, 2, 3, 4, 5, 6}{
      \node[bullet] at (\i, 0) {};
    }
    \foreach \i in {2, 3, 4, 5}{
      \node[bullet] at (\i, 1) {};
    }
    \draw (1, 0) to[out=90,in=90] (2, 0);
    \draw (4, 1) to[out=-90,in=-90] (3, 1);
    \draw (3, 0) to[out=90,in=-90] (2, 1);
    \draw (6, 0) to[out=90,in=-90] (5, 1);
    \draw (4, 0) to[out=90,in=90] (5, 0);
  \end{tikzpicture},
  \qquad d^{\dagger} \quad = \quad
  \tikzsetnextfilename{1342}
  \begin{tikzpicture}[scale=0.6, yscale=-1]
    \foreach \i in {1, 2, 3, 4, 5, 6}{
      \node[bullet] at (\i, 0) {};
    } \foreach \i in {2, 3, 4, 5}{
      \node[bullet] at (\i, 1) {};
    }
    \draw (1, 0) to[out=90,in=90] (2, 0);
    \draw (4, 1) to[out=-90,in=-90] (3, 1);
    \draw (3, 0) to[out=90,in=-90] (2, 1);
    \draw (6, 0) to[out=90,in=-90] (5, 1);
    \draw (4, 0) to[out=90,in=90] (5, 0);
\end{tikzpicture} \quad .
\end{align}

In the Temperley--Lieb category we can generalise the rules defined in \eqref{eq:125} to define
the action of any morphism $L \to L'$ on a link pattern with $L$ defects. In particular, for any
two link patterns $p, q$ with $2r$ defect lines, the composition $p^{\dagger} q$ is a morphism
$2r \to 2r$ proportional to the identity, which we denote as $p^{\dagger}q = \left\langle p | q
\right\rangle 1$. This defines a bilinear form $\left\langle \cdot | \cdot \right\rangle$ on
$\mathcal{W}_r$. For example,
\begin{subequations}
  \begin{align}
    \label{eq:140}
    &\left\langle\hspace{0.3cm}
      \tikzsetnextfilename{1401}
      \begin{tikzpicture}[scale=0.5, baseline=(base)]
        \coordinate (base) at (0, -.5);
        \foreach \i in {0, ..., 5}{
          \node[bullet] at (\i, 0) {};
        }
        \draw (1, 0) to[out=-90, in=-90] (4, 0);
        \draw (2, 0) to[out=-90, in=-90, looseness=1.5] (3, 0);
        \draw (0, 0) -- (0, -1.5);
        \draw (5, 0) -- (5, -1.5);
      \end{tikzpicture}
      \hspace{0.3cm} \middle| \hspace{0.3cm}
      \tikzsetnextfilename{1402}
      \begin{tikzpicture}[scale=0.5, baseline=(base)]
        \coordinate (base) at (0, -.5);
        \foreach \i in {0, ..., 5}{
          \node[bullet] at (\i, 0) {};
        }
        \draw (2, 0) to[out=-90, in=-90, looseness=1.5] (3, 0);
        \draw (4, 0) to[out=-90, in=-90, looseness=1.5] (5, 0);
        \draw (0, 0) -- (0, -1.5);
        \draw (1, 0) -- (1, -1.5);
      \end{tikzpicture}
      \hspace{0.3cm} \right\rangle \quad = \quad
      \tikzsetnextfilename{1403}
      \begin{tikzpicture}[scale=0.5]
        \foreach \i in {0, ..., 5}{
          \node[bullet] at (\i, 0) {};
        }
        \draw (1, 0) to[out=-90, in=-90] (4, 0);
        \draw (2, 0) to[out=-90, in=-90, looseness=1.5] (3, 0);
        \draw (0, 0) -- (0, -1.5);
        \draw (5, 0) -- (5, -1.5);
        \draw (2, 0) to[out=90, in=90, looseness=1.5] (3, 0);
        \draw (4, 0) to[out=90, in=90, looseness=1.5] (5, 0);
        \draw (0, 0) -- (0, 1.5);
        \draw (1, 0) -- (1, 1.5);
      \end{tikzpicture}
      \quad = \quad n \quad , \\[0.3cm]
    &\left\langle \hspace{0.3cm}
      \tikzsetnextfilename{1404}
      \begin{tikzpicture}[scale=0.5, baseline=(base)]
        \coordinate (base) at (0, -.5);
        \foreach \i in {0, ..., 5}{
          \node[bullet] at (\i, 0) {};
        }
        \draw (1, 0) to[out=-90, in=-90, looseness=1.5] (2, 0);
        \draw (4, 0) to[out=-90, in=-90, looseness=1.5] (5, 0);
        \draw (0, 0) -- (0, -1.5);
        \draw (3, 0) -- (3, -1.5);
      \end{tikzpicture}
      \hspace{0.3cm} \middle| \hspace{0.3cm}
      \tikzsetnextfilename{1405}
      \begin{tikzpicture}[scale=0.5, baseline=(base)]
        \coordinate (base) at (0, -.5);
        \foreach \i in {0, 1, 2, 3, 4}{
          \node[bullet] at (\i, 0) {};
        }
        \draw (0, 0) to[out=-90, in=-90] (3, 0);
        \draw (1, 0) to[out=-90, in=-90, looseness=1.5] (2, 0);
        \draw (4, 0) -- (4, -1.5);
        \draw (5, 0) -- (5, -1.5);
      \end{tikzpicture}
      \hspace{0.3cm} \right\rangle \quad = \quad
      \tikzsetnextfilename{1406}
      \begin{tikzpicture}[scale=0.5]
        \foreach \i in {0, 1, 2, 3, 4, 5}{
          \node[bullet] at (\i, 0) {};
        }
        \draw (1, 0) to[out=-90, in=-90, looseness=1.5] (2, 0);
        \draw (4, 0) to[out=-90, in=-90, looseness=1.5] (5, 0);
        \draw (0, 0) -- (0, -1.5);
        \draw (3, 0) -- (3, -1.5);
        \draw (0, 0) to[out=90, in=90] (3, 0);
        \draw (1, 0) to[out=90, in=90, looseness=1.5] (2, 0);
        \draw (4, 0) -- (4, 1.5);
        \draw (5, 0) -- (5, 1.5);
      \end{tikzpicture}
      \quad = \quad 0 \quad .
  \end{align}
\end{subequations}
As a consequence of the irreducibility of $\mathcal{W}_r$, the bilinear form
$\left\langle \cdot | \cdot \right\rangle$ can be shown to be nondegenerate when $n$ is
generic. When $n$ is non-generic, the bilinear form is degenerate, and the space $\mathcal{W}_r$ is
reducible, since the null space of $\left\langle \cdot | \cdot \right\rangle$ is stable under the action of the algebra.

\subsubsection{Modules of periodic Temperley--Lieb algebras}

When we have periodic boundary conditions we focus on the cases of the $uJTL_L(n)$ and the
$JTL_L(n)$ algebras, in which $u^L=1$, respectively $u^{2L} = 1$. Since $JTL_L(n) \subseteq
uJTL_{2L}(n)$, we focus first on $uJTL_L(n)$. We can build modules from link patterns with a
periodic boundary condition, for instance:
\begin{align}
\label{eq:130}
  \tikzsetnextfilename{130}
  \begin{tikzpicture}[scale=0.6]
    \foreach \i in {1, ..., 8}{
      \node[bullet] at (\i, 0) {};
    }
    \draw (1, 0) to[out=-90,in=-90] (4, 0);
    \draw (2, 0) to[out=-90,in=-90] (3, 0);
    \draw (5, 0) to[out=-90, in=0] (0.5, -1.4);
    \draw (8, 0) to[out=-90, in=180] (8.5, -1.4);
    \draw (6, 0) -- (6, -1.5) node[below] {$_1$};
    \draw (7, 0) -- (7, -1.5) node[below] {$_2$};
\end{tikzpicture}
\end{align}
In the transfer matrix picture, the condition $u^L =1$ means that we ignore the
winding of defects around the cylinder. Graphically:
\begin{align}
  \label{eq:133}
  \tikzsetnextfilename{133} u^L \quad
  \begin{tikzpicture}[scale=0.6]
    \foreach \i in {1, ..., 8}{
      \node[bullet] at (\i, 0) {};
    }
    \draw (1, 0) to[out=-90,in=-90] (4, 0);
    \draw (2, 0) to[out=-90,in=-90] (3, 0);
    \draw (5, 0) to[out=-90, in=0] (0.5, -1.4);
    \draw (8, 0) to[out=-90, in=180] (8.5, -1.4);
    \draw (6, 0) -- (6, -1.5) node[below] {$_1$};
    \draw (7, 0) -- (7, -1.5) node[below] {$_2$};
  \end{tikzpicture}
  \quad &= \quad
      \tikzsetnextfilename{1332}
      \begin{tikzpicture}[scale=0.6]
        \foreach \i in {1, ..., 8}{
          \node[bullet] at (\i, 0) {};
        }
        \draw (1, 0) to[out=-90,in=-90] (4, 0);
        \draw (2, 0) to[out=-90,in=-90] (3, 0);
        \draw (5, 0) to[out=-90, in=0] (0.5, -1.4);
        \draw (8, 0) to[out=-90, in=180] (8.5, -1.4);
        \draw (7, -2.5) node[below] {$_2$} to[out=90, in=180] (8.5, -2);
        \draw (0.5, -2) to[out=0, in=-90] (7, 0);
        \draw (6, -2.5) node[below] {$_1$} to[out=90, in=180] (8.5, -1.7);
        \draw (0.5, -1.7) to[out=0, in=-90] (6, 0);
      \end{tikzpicture}
  \\[0.3cm]
    &= \quad
      \tikzsetnextfilename{1333}
      \begin{tikzpicture}[scale=0.6]
      \foreach \i in {1, ..., 8}{
        \node[bullet] at (\i, 0) {};
      }
      \draw (1, 0) to[out=-90,in=-90] (4, 0);
      \draw (2, 0) to[out=-90,in=-90] (3, 0);
      \draw (5, 0) to[out=-90, in=0] (0.5, -1.4);
      \draw (8, 0) to[out=-90, in=180] (8.5, -1.4);
      \draw (6, 0) -- (6, -1.5) node[below] {$_1$};
      \draw (7, 0) -- (7, -1.5) node[below] {$_2$};
    \end{tikzpicture}
      \quad .
\end{align}
There is one difference with the open boundary case; in the case of an open
boundary, because of planarity the defect lines could never be shuffled and we could keep track
of which was which simply by their position on the link pattern. However, in the case of
periodic boundary conditions the defect lines can be cyclically permuted, so in order to
keep track of which is which we need to label them from $1$ to $2r$.

We can define modules $\widetilde{\mathcal{V}}_r$ spanned by the link patterns with $2r$ labeled
defects. The action of $uJTL_L(n)$ on these diagrams can only reduce the number of defects, so
we can define the quotients
\begin{align}
\label{eq:131}
\widetilde{\mathcal{W}}_0 = \widetilde{\mathcal{V}}_0, \quad
\widetilde{\mathcal{W}}_r = \widetilde{\mathcal{V}}_r / \widetilde{\mathcal{W}}_{r-1} \ ,
\end{align}
similar to the construction of \eqref{eq:127}. Contrary to the case of open boundary
conditions, these modules are not irreducible if $r > 0$. Indeed, the group $\mathbb{Z}_{2r}$ acts on
$\widetilde{\mathcal{W}_r}$ by permuting the $2r$ labels of the defect lines. This action commutes with
the action of $uJTL_L(n)$. This means that we can decompose $\widetilde{\mathcal{W}}_r$ into modules
$\mathcal{W}_{(r, s)}$ of $uJTL_L(n)$, indexed by the irreducible representations of
$\mathbb{Z}_{2r}$. Since $\mathbb{Z}_{2r}$ is abelian its irreducible representations are 1-dimensional. We denote
them $Z_s$, $s \in \frac{1}{r}\mathbb{Z} \cap [0, 2)$. By definition, in $Z_s$,
$1 \in \mathbb{Z}_{2r}$ acts as $e^{i \pi s}$. We sometimes denote the modules
$\mathcal{W}_{(r, s)}$ as $\mathcal{W}^L_{(r, s)}$ when we want to make the number of sites explicit.
Diagrammatically, the modules $\mathcal{W}_{(r, s)}$ are spanned by link patterns with $2r$ defects with
no labels. The action of the algebra may induce a cyclic permutation $\sigma$ of the defects, in
which case they pick a phase $e^{i \pi \sigma s}$:
\begin{align}
\label{eq:106}
\mathcal{W}_{(r, s)} = \{ \text{unlabelled link patterns with } 2r \text{ defect lines} \} \otimes_{\mathbb{Z}_{2r}} Z_s \ .
\end{align}
For instance in $\mathcal{W}^6_{(2, \frac12)}$:
\begin{align}
\label{eq:171}
  \tikzsetnextfilename{diagw212}
  \begin{tikzpicture}[scale=0.7]
    \foreach \i in {0, ..., 5}{
      \node[bullet] at (\i, 0) {};
      \node[bullet] at (\i, 2) {};
    }
    \draw (0, 0) to[out=-90,in=-90, looseness=1.5] (1, 0);
    \draw (2, 0) -- (2, -1.5);
    \draw (3, 0) -- (3, -1.5);
    \draw (4, 0) -- (4, -1.5);
    \draw (5, 0) -- (5, -1.5);
    \draw (1, 0) to[out=90,in=90] (2, 0);
    \draw (0, 0) to[out=90, in=-45] (-0.5, 1);
    \draw (5.5, 1) to[out=135, in=-90] (5, 2);
    \draw (5, 0) to[out=90,in=-90] (4, 2);
    \draw (4, 0) to[out=90,in=-90] (3, 2);
    \draw (3, 0) to[out=90,in=-90] (2, 2);
    \draw (0, 2) to[out=-90,in=-90] (1, 2);
\end{tikzpicture}
  \quad = \quad e^{-i \frac{\pi}{2}} \quad
  \tikzsetnextfilename{lpw212}
  \begin{tikzpicture}[scale=0.7]
    \foreach \i in {0, ..., 5}{
      \node[bullet] at (\i, 0) {};
    }
    \draw (0, 0) to[out=-90,in=-90] (1, 0);
    \draw (2, 0) -- (2, -1.5);
    \draw (3, 0) -- (3, -1.5);
    \draw (4, 0) -- (4, -1.5);
    \draw (5, 0) -- (5, -1.5);
\end{tikzpicture}
\end{align}
When $r=0$, the action of the algebra on link patterns may leave non-contractible
loop winding around the cylinder. We can define a module $\mathcal{W}_{(0, s)}$ in which these
loops have an arbitrary weight $w \in \mathbb{C}$ parametrised as
\begin{align}
\label{eq:231}
  w = 2\cos\pi s \ .
\end{align}
For instance, in $\mathcal{W}_{(0, s)}$:
\begin{align}
\label{eq:129}
  \tikzsetnextfilename{129}
  \begin{tikzpicture}[scale=0.6]
    \foreach \i in {0, ..., 7}{
      \node[bullet] at (\i, 1) {};
      \node[bullet] at (\i, 2) {};
    }
    \foreach \i in {0, 2, ..., 6}{
      \pgfmathsetmacro{\ipo}{\i+1}
      \draw (\i, 1) to[out=-90, in=-90] (\ipo, 1);
    } \foreach \i in {1, 3, ..., 5}{
      \pgfmathsetmacro{\ipo}{\i+1}
      \draw (\i, 1) to[out=90, in=90] (\ipo, 1);
      \draw (\i, 2) to[out=-90, in=-90] (\ipo, 2);
    }
    \draw (0, 2) to[out=-90, in=0] (-0.5, 1.75);
    \draw (0, 1) to[out=90, in=0] (-0.5, 1.25);
    \draw (7, 1) to[out=90, in=180] (7.5, 1.25);
    \draw (7, 2) to[out=-90, in=180] (7.5, 1.75);
  \end{tikzpicture}
  \quad = \quad w \quad
  \tikzsetnextfilename{1292}
  \begin{tikzpicture}[scale=0.6]
    \foreach \i in {0, ..., 7}{
      \node[bullet] at (\i, 1) {};
    }
    \foreach \i in {1, 3, ..., 5}{
      \pgfmathsetmacro{\ipo}{\i+1}
      \draw (\i, 1) to[out=-90, in=-90] (\ipo, 1);
    }
    \draw (7, 1) to[out=-90, in=180] (7.5, 0.75);
    \draw (0, 1) to[out=-90, in=0] (-0.5, 0.75);
\end{tikzpicture}
\end{align}

For $n$ generic, the modules $\mathcal{W}_{(r, s)}, r \in \mathbb{N} +
\left\{\frac{L}{2}\right\}, s \in \frac{1}{r} \mathbb{Z} \cap (-1, 1]$ can be shown to be the
irreducible representations of the $uJTL_L(n)$ algebra, where $\left\{ \frac{L}{2} \right\}$ is
the fractional part of $L$, and by convention for $r = 0$ we denote $\frac{1}{r} \mathbb{Z} = (-1, 1] + i
\mathbb{R}$.

Since the Jones--Temperley--Lieb algebra $JTL_L(n) \subseteq uJTL_L(n)$ is the subalgebra generated by
$e_i, u^2$, we deduce that the irreducible modules of the $JTL_L(n)$ algebra are the
$\mathcal{W}_{(r, s)}, r \in \mathbb{N}, s \in \frac{1}{r}\mathbb{Z} \cap [0, 1)$. The range is
restricted to $s \in [0, 1)$ since the module only depends on $s$ through the eigenvalues of
cyclic permutations preserving the orientations of the defect lines, that is of even
permutations of the defect lines, and these by definition have eigenvalue $e^{2i\pi k s}, k \in
\mathbb{Z}$ inside of the module $\mathcal{W}_{(r, s)}$ of $uJTL_{2L}(n)$.

If we want to describe cluster variables instead of loops, there is a small subltety. Cutting a
configuration of clusters as in \eqref{fig:lp_def}, when the system has a periodic boundary
condition we generically obtain $2r$ defect lines if there are $r$ clusters which extend from
the bottom of the configuration all the way to the cut. But if there is a single cluster $r=1$,
then for a long cylinder $M \gg L$, almost surely the cluster will wrap around the periodic
direction, thus leaving no defect lines, but no non-contractible loops. This means that in order
to describe the Potts model, the algebra should have no module $\mathcal{W}_{(1, s)}$, but a module
$\mathcal{W}_{(0, \frac12)}$ instead, since $w(\frac12) = 0$ \eqref{eq:231}. We define the
Potts--Temperley--Lieb algebra $PTL_{2L}(n)$ as the algebra whose irreducible modules are the
modules $\mathcal{W}_{(0,s)}, \mathcal{W}_{(r, s)}$,
$r \in \mathbb{N}^{*} + 2, s \in \frac{1}{r}\mathbb{Z}$. The existence of such an algebra is guaranteed by the
Artin-Wedderburn theorem, however to the extent of our knowledge there exists no presentation of
this algebra in terms of generators and relations, contrary to the diagrammatic presentation for
the Temperley--Lieb algebras introduced in this section.

\section{Summary}

\begin{align}
  \renewcommand{\arraystretch}{1.6}
\label{eq:111}
  \begin{array}{| c | c | c | c |}
    \hline
    & O(n) & \text{Potts} & PSU(n) \\
    \hline
    \text{Spins} & S_i \in \mathbb{R}^n,  |S_i|=1 & S_i \in \{1, \dots, Q\} & S_i \in \mathbb{C}^n, |S_i|=1 \\
    \hline
    \text{Interaction energy} & 1 + x S_i \cdot S_j & e^{x \delta_{S_i, S_j}} & \bar S_i \cdot S_j \\
    \hline
    \text{Global symmetry group} & O(n) & S_Q & PSU(n) \\
    \hline
    \text{Critical coupling} & x_c = \sqrt{2 \pm \sqrt{2-n}} & x = 1 & \text{N.A.} \\
    \hline
    \text{Loop weight} & n & \sqrt Q & n \\
    \hline
    \text{Critical partition function}
    & \displaystyle \sum_{A \in \mathcal{L}(E)} x^{|A|}n^{\ell(A)}
           & \displaystyle \sum_{A \subseteq E} (e^x-1)^{|A|}Q^{k(A)} & \displaystyle \sum_{A \in \operatorname{CP}} n^{\ell(A)} \\
    \text{Vertex configurations} & \text{\eqref{eq:sqhc}} & \text{\eqref{eq:96}} & \text{\eqref{eq:96}} \\
    \hline 
    \text{\begin{tabular}{c c}Algebra for the periodic\\transfer matrix\end{tabular}}
    & uJTL_L(n) & PTL_L(n) & JTL_L(n) \\
    \hline
  \end{array}
\end{align}

\chapter{Spectrum of loop models}
\label{chap: spectrum}

In chapter \ref{chap: models} we have studied mappings between partition functions and
correlation funtions of spin, cluster and loop models on finite size lattices, in Lagrangian and
Hamiltonian formalisms. As we approach the critical point, the
correlation lengths of these models diverge. This implies that at large distances, the two-point
correlation functions depend on the positions of the insertion points as power-laws:
\begin{align}
  \label{eq:38}
  \left\langle \mathcal{O}(z) \mathcal{O}(w) \right\rangle \underset{|z-w| \gg 1}\simeq \frac{A}{(z-w)^{\Delta} (\bar z - \bar w)^{\bar\Delta}}\ .
\end{align}
The exponents $(\Delta, \bar \Delta)$ are called conformal dimensions, for reasons that we explain in
chapter \ref{chap: correls}. Their sum $\Delta + \bar \Delta$ is the critical exponent associated to the
operator $\mathcal{O}$, and their difference $\Delta - \bar\Delta$ is called the conformal spin of the operator; it
controls the behaviour of the insertion under rotations. As an example of an operator
with non-zero spin, consider in the $O(n)$ model the local operator
\begin{align}
  \mathcal{O}_i^{a, b} = S_i^a S_{i+1}^b - S_i^b S_{i+1}^a \ .
\end{align}
This operator has spin $1$: rotating it by $\pi$ swaps the labels $a$ and $b$, changing
$\mathcal{O}^{a, b} \to -\mathcal{O}^{a, b}$. And indeed in the correlation $\left\langle \mathcal{O}_i^{a, b} \mathcal{O}_j^{a, b} \right\rangle$ if
we take the insertions at $i$ and move it half a turn around the other insertion so that
$z-w \mapsto e^{i\pi}(z-w)$, after a global rotation of $\pi$ of the plane we end up with the same
configuration that we started with, but with the labels $a$ and $b$ permuted in $\mathcal{O}_i$, thus a minus sign.

\todo{make a drawing}

In this chapter we denote
\begin{align}
  G \in \{ O(n), S_Q, PSU(n) \}
\end{align}
the global symmetry group of the model.
Morphisms between representations of $G$ can be represented diagrammatically using diagrams
similar to the Temperley--Lieb diagrams introduced in \ref{subsec: TL}, but which allow for
crossings of the lines. Since these morphisms are well-defined for $n, Q$ arbitrary, they can be
seen as morphisms in a category that extends the category of representations of $O(n)$, known as
a Deligne category.

By restricting to non-crossing diagrams, we can decompose the spaces of states of the spin
chains introduced in section \ref{sec: spin chains} under the action of the Temperley--Lieb
algebra. This gives the decomposition of the tensor operators $\mathcal{O}^{a_1 \dots a_k}$ introduced around
\eqref{eq:36} into irreducible pieces, which are not mixed together under the action of the
transfer matrix.

The conformal dimensions corresponding to each of these irreducible tensors can be derived from
the torus partition function of the model. We extend the method used in \cite{fsz87} to the
case where there is a defect line carrying a defect $g$ along one of the cycles of the
torus. This method provides an independent formula for the decomposition of the tensors
$\mathcal{O}^{a_1, \dots, a_k}$, which is found to agree with the algebraic derivation.

\section{Representations of \texorpdfstring{$O(n)$}{O(n)},
  \texorpdfstring{$PSU(n)$}{PSU(n)} and \texorpdfstring{$S_Q$}{SQ}}
\label{sec: repthy}

In this section we review the structure, dimension and tensor product decomposition of
irreducible representations of the groups $PSU(n)$, $O(n)$ and $S_Q$ for use in sections
\ref{sec: bimod} and \ref{sec: coulomb gas}. We do not aim to give proofs or derivations, and
refer the interested reader to \cite{fh04} for a detailed exposition. The formulas for
dimensions and decompositions of tensor products given in this section are implemented in
the computer algebra system SageMath \cite{rrz23}, based on the programming language Python.

\subsection{Representation theory of classical groups}
\label{subsec: repN}

\subsubsection{Representations of \texorpdfstring{$S_Q$}{S(Q)}}

The results stated in this paragraph are a short summary of \cite[\textsection4.1]{fh04}. The symmetric
group $S_Q$ is a finite group, thus it has as many irreducible representations as conjugacy classes. The
number of conjugacy classes of $S_Q$ is equal to the number $p(Q)$ of integer partitions of $Q$,
i.e. to the number of decompositions $Q = \lambda_1 + \dots + \lambda_n$, $\lambda_1 \geq \dots \geq \lambda_n > 0$.

We denote partitions as $\lambda = [\lambda_1 \dots \lambda_n]$, and we often denote repeated $\lambda_i$s with an
exponent. For example, the partition $12 = 4 + 3 + 3 + 1 + 1$ can be denoted $[43311]$ or
$[43^21^2]$. Alternatively, we can represent a partition $(\lambda_1, \dots, \lambda_n)$ as a Young diagram,
with $\lambda_i$ boxes at row $i$. The Young diagram of the partition $[43^21^2]$ is
\begin{align}
\label{eq:139}
  [43^21^2] =
  \tikzsetnextfilename{ydiag}
  \begin{tikzpicture}[scale=0.6]
    \draw (3, 0) grid (4, -1);
    \draw (0, 0) grid (1, -5);
    \draw (1, 0) grid (3, -3);
  \end{tikzpicture}
\quad .
\end{align}
The number of horizontal rows of the diagram is called the length of $\lambda$ and denoted as
$\ell(\lambda)$, and the number of boxes is called its size and denoted $|\lambda|$. We define
the conjugate diagram $\tilde\lambda$ of $\lambda$ as the diagram obtained by exchanging rows
and columns, e.g. for the previous example
\begin{align}
\label{eq:31}
  \widetilde{[43^21^2]} \quad = \quad
  \tikzsetnextfilename{31}
  \begin{tikzpicture}[xscale=-0.6, yscale=0.6, rotate=-90]
    \draw (3, 0) grid (4, -1);
    \draw (0, 0) grid (1, -5);
    \draw (1, 0) grid (3, -3);
\end{tikzpicture}
\quad = \quad [5 3^2 1] \ .
\end{align}
To each Young diagram with $Q$ boxes, we can associate an irreducible representation of
$S_Q$. To see this, choose some numbering of the boxes of the diagram with elements
${1, \dots, Q}$, e.g.
\begin{align}
\label{eq:398}
\tikzsetnextfilename{ytab}
  \begin{tikzpicture}[scale=0.6]
    \draw (3, 0) grid (4, -1);
    \draw (0, 0) grid (1, -5);
    \draw (1, 0) grid (3, -3);
    \node at (0.5, -0.5) {10};
    \node at (1.5, -0.5) {4};
    \node at (2.5, -0.5) {9};
    \node at (3.5, -0.5) {3};
    \node at (0.5, -1.5) {5};
    \node at (1.5, -1.5) {2};
    \node at (2.5, -1.5) {7};
    \node at (0.5, -2.5) {8};
    \node at (1.5, -2.5) {6};
    \node at (2.5, -2.5) {12};
    \node at (0.5, -3.5) {1};
    \node at (0.5, -4.5) {11};
  \end{tikzpicture}
\quad .
\end{align}
In general, such a numbered Young diagram is called a Young tableau of shape $\lambda$. Given a Young
tableau $T$, denote $R_T$ the set of elements of $S_Q$ that preserve the rows of $T$, and $C_T$
the set of those which preserve the columns of $T$. For instance, if $T$ is the Young tableau of
\eqref{eq:398}, $(493)(27) \in R_T$, and $(42)(18) \in C_T$.

Then, in the group algebra $\mathbb{C} S_Q = \operatorname{Span} \{ e_g, g \in S_Q\}$, with
multiplication defined by $e_g e_h = e_{gh}$, we define symmetriser and antisymmetriser
operators $s_T, a_T$ by
\begin{align}
\label{eq:141}
s_T = \sum_{g \in R_T} e_g, \qquad a_T = \sum_{g \in C_T} (-1)^{\epsilon(g)} e_g \ ,
\end{align}
where $\epsilon(g)$ is the signature of the permutation $g$. The operators
$p_T = s_T a_T \in \mathbb{C} S_Q$ are idempotent up to a scalar, i.e.
$p_T^2 \propto p_T$. The operator $p_T$ is called a Young symmetriser. It can be shown that
\begin{itemize}
\item the image $\operatorname{Im}p_T$ only depends on the Young diagram $\lambda$ and
does not depend on the choice of a tableau. We thus abusively denote $p_{\lambda}$ any of the $p_T$.
\item the images $\operatorname{Im}p_\lambda$ for all Young diagrams $\lambda$ with
$|\lambda|=Q$ are the irreducible representations of $S_Q$. They are called Specht modules.
\end{itemize}
Let us give a few examples.
\begin{itemize}
\item if $\lambda = [Q]$ then $C_{\lambda} = \{1\}$ and $R_{\lambda} = S_Q$, so
  $p_{\lambda} = s_{\lambda} = \sum_{g \in S_Q} e_g$. The image of $p_{\lambda}$ in
  $\mathbb{C} S_Q$ is one-dimensional, spanned by $\sum_{g \in S_Q} e_g$, and $S_Q$ acts trivially on
  it. Thus $[Q]$ is the trivial representation.
\item If $\lambda = [1^Q]$, $p_{\lambda} = \sum (-1)^{\epsilon(g)} e_g$. The image is also 1-dimensional, spanned by
  $\sum_{g \in S_Q} (-1)^{\epsilon(g)} e_g$, and $S_Q$ acts on it as $g = \epsilon(g)$. This is the signature
  representation of $S_Q$.
\item if $\lambda = [(Q-1)1]$, we choose the tableau $T$ such that $R_T$ is the set of
permutations that fix $Q$, and $C_T = \{1, (1Q)\}$. Then
\begin{align}
  p_T = \sum_{g \in S_Q, g(Q)=Q} e_g - e_{g(1Q)} \ .
  \end{align}
The image of $p_T$ is $(Q-1)$-dimensional, spanned by the elements
$p_{\lambda} \cdot (kQ)$, $k=1, \dots, Q-1$. This the standard representation of $S_Q$.
\end{itemize}
In the following, we denote $\lambda$ the irreducible representation of the
symmetric group indexed by the Young diagram $\lambda$. The dimensions of the irreducible
representations are:
\begin{align}
\label{eq:142}
\dim \lambda = \frac{Q!}{\prod_{i,j} h_{\lambda}(i,j)} \quad ,
\end{align}
Here, the product in the denominator is over boxes of the tableau, $(i,j)$ are the row and column
indices and $h_{\lambda}(i, j)$ is the hook length of the box $(i, j)$, which is the number of
boxes crossed by a hook at the box $(i,j)$:
\begin{align}
\label{eq:143}
  \tikzsetnextfilename{hookl}
  \begin{tikzpicture}[scale=0.6]
    \draw (3, 0) grid (4, -1);
    \draw (0, 0) grid (1, -5);
    \draw (1, 0) grid (3, -3);
    \draw[latex-latex, red, thick] (2.5, -3.5) -- (2.5, -2.5) -- (3.5, -2.5);
    \draw[latex-latex, green!50!black, thick] (1.5, -3.5) -- (1.5, -1.5) -- (3.5, -1.5);
    \node at (0.5, -0.5) {$_{(1, 1)}$};
    \node at (1.5, -0.5) {$_{(1, 2)}$};
    \node at (2.5, -0.5) {$_{(1, 3)}$};
    \node at (3.5, -0.5) {$_{(1, 4)}$};
    \node at (0.5, -1.5) {$_{(2, 1)}$};
    \node at (0.5, -2.5) {$_{(3, 1)}$};
    \node at (0.5, -3.5) {$_{(4, 1)}$};
    \node at (0.5, -4.5) {$_{(5, 1)}$};
  \end{tikzpicture} \quad .
\end{align}
In the example \eqref{eq:143}, the diagram is $\lambda = [43^21^2]$, and $h_{\lambda}(3, 3) = 1$, $h_{\lambda}(2, 2) = 3$.

Lastly, the decomposition of tensor products of irreducible representations is
\cite{bvo13}:
\begin{align}
\label{eq:144}
\lambda \otimes \mu = \sum_{\nu} m_{\lambda, \mu, \nu} \nu \ ,
\end{align}
where the $m_{\lambda, \mu, \nu}$ are known integers called Kronecker coefficients. For instance for the
group $S_4$, the tensor product of two standard representations is
\begin{align}
\label{eq:145}
[31] \otimes [31] = [4] + [31] + [2^2] + [21^2] \ .
\end{align}

\subsubsection{Representations of \texorpdfstring{$U(n)$}{U(n)}}

The unitary group $U(n)$ can be described as the group of $n \times n$ matrices $g$ such that
$g^{\dagger}g = 1$. It is the compact real form of $GL(n)$, which implies that complex
linear representations of the two groups are in one-to-one correspondence via the inclusion
$U(n) \hookrightarrow GL(n)$. We write the coefficient-by-coefficient complex conjugation of
$U(n)$ as
\begin{equation}\label{eq:UnConjugation} c \colon U(n) \to U(n), \quad g=(g_{ij}) \mapsto \bar g
= (\bar g_{ij}),
\end{equation}
whereas the adjoint map $g\mapsto g^\dagger$ acts as
$(g^\dagger)_{ij} = (\bar g^T)_{ij} = \bar g_{ji}$. Because $c$ is a group morphism, given a
representation $\rho: U(n) \to \operatorname{GL}(R)$ of $U(n)$ on a linear space $R$,
$\rho \circ c$ is also a representation of $U(n)$. Since for $g\in U(n)$,
$c(g) := \bar g = (g^{-1})^T$, $\rho \circ c$ is nothing but the representation dual (or
contragredient) to $\rho$. We henceforth denote this representation as $\bar R$.

The group $U(n)$ has two $n$-dimensional irreducible representations: the fundamental
representation which we denote $V$ in which a matrix $g$ acts by matrix product: $g \cdot v =
gv$, and its dual called the antifundamental $\bar V$ in which $g \cdot v = \bar g v$. We
denote components of vectors in the fundamental as $v = (v^a)$ and we say they transform
covariantly. Components of vectors in the antifundamental are denoted as $v = (v_a)$, and we say
they transform contravariantly.

The representations of the unitary group $U(n)$ are all tensorial, which means that they can all
be described as spaces of tensors whose indices satisfy some symmetries. The simplest examples
of such representations after the fundamental and antifundamental are the adjoint
representation, and the symmetric and antisymmetric tensors with two indices:
\begin{subequations}
  \begin{align}
    \label{eq:138}
&\text{adjoint: } ({v^a}_b) \text{ with } \bar{v}^a{}_b + v^b{}_a = 0, \text{
  dimension } n^2-1 \quad , \\
&\text{(anti)-symmetric: } (v^{ab}), \text{ with } v^{ab} = \pm v^{ba},
\text{ dimension } \frac{n(n\pm1)}{2} \ .
  \end{align}
\end{subequations}
Algebraically, this means that all irreducible representations of $U(n)$ are subrepresentations
of some $V^{p, q} = V^{\otimes p} \otimes \bar V^{\otimes q}$. The possible independent ways of symmetrising the
$p$ covariant indices are encoded by the irreducible representations $\lambda$ of $S_p$, and the same
goes for the $q$ contravariant indices. Thus, the irreducible representations of $U(n)$ are all
subsets of some $V^{\lambda} \otimes \bar V^{\mu}$, where
$V^{\lambda} = p_{\lambda} V^{\otimes p}$ is the image of the Young symmetriser $p_{\lambda}$, acting on
$V^{\otimes p}$ by permuting the $p$ components of the tensor product. The representations
$V^{\lambda} \otimes \bar V^{\mu}$ are not irreducible; for instance, the representation
$V \otimes \bar V$ contains a trivial subrepresentation, generated by the vector
$\sum_{a=1}^n| e_a \rangle \otimes | e^a \rangle$. We call $\lambda \overline{\mu}$ the representation obtained by removing
all contractions between the covariant and contravariant indices of
$V^{\lambda}\otimes \bar V^{\mu}$, i.e. the intersection of $V^{\lambda} \otimes \bar V^{\mu}$ with the kernels of all
contractions in $V^{\otimes |\lambda|} \otimes \bar V^{\otimes |\mu|}$. The representation
$\lambda \overline{\mu}$ is irreducible, and all irreducible representations of $U(n)$ can be obtained
in this way.

The dimensions of the representations $\lambda\bar\mu$ are given by a hook length formula \cite{ek79}:
\begin{align}
\label{eq:157}
\dim \lambda\overline\mu = \prod_{(i,j) \in \lambda}
\frac{n-1+i+j-\tilde\lambda_j-\tilde\mu_i}{h_\lambda(i,j)}\prod_{(i,j) \in \mu}
\frac{n+1-i-j+\lambda_j+\mu_i}{h_\mu(i,j)} \ .
\end{align}
The decomposition rules for the decomposition of the tensor product of irreducible
representations is given, when $|\lambda_1\bar\mu_1|+|\lambda_2\bar\mu_2| \leq n$, by \cite{koi89}:
\begin{align}
  \label{eq:212}
  \begin{array}{r c l}
    \lambda_1\bar\mu_1 \otimes \lambda_2\bar\mu_2
    & = & \sum_{\nu\bar\rho} \Gamma^{\nu\bar\rho}_{\lambda_1\bar\mu_1,\lambda_2\bar\mu_2} \nu\bar\rho \ , \\[0.3cm]
    \Gamma^{\nu\bar\rho}_{\lambda_1\bar\mu_1,\lambda_2\bar\mu_2}
    & = &
          \sum_{\alpha,\beta,\eta,\theta} \left(\sum_\kappa c^{\lambda_1}_{\kappa,\alpha}
          c^{\mu_2}_{\kappa,\beta}\right)\left(\sum_\gamma
          c^{\lambda_2}_{\gamma,\eta}c^{\mu_1}_{\gamma,\theta}\right)c^{\nu}_{\alpha,\theta}c^{\rho}_{\beta,\eta} \ ,
\end{array}
\end{align}
where all indices range over the whole set of Young diagrams. The coefficients
$c_{\lambda,\mu}^\nu \in \mathbb N$ are
\href{https://en.wikipedia.org/wiki/Littlewood%E2%80%93Richardson_rule}{Littlewood-Richardson
coefficients}. They vanish when $\mu$ or $\nu$ get large, which ensures the sums are finite. The
tensor product of representations with only covariant indices is obtained as a particular case:
\begin{align}
\label{eq:147}
\lambda \otimes \mu = \sum_{\delta} c^{\delta}_{\lambda, \mu} \delta \ .
\end{align}
Below are a few examples of applications of this formula:
\begin{subequations}
  \begin{align}
    [1] \otimes [1] &= [2] + [1^2] \ , \label{eq:11Un} \\
    [1] \otimes \overline{[1]} &= [1]\overline{[1]} + [\,] \ ,\\
    [1] \otimes [1]\overline{[1]} &= [2]\overline{[1]} + [1^2]\overline{[1]} + [1] \ , \\
    [1]\overline{[1]} \otimes [1]\overline{[1]} &= [2]\overline{[2]} + [2]\overline{[11]} +
                                            [11]\overline{[2]} + [11]\overline{[11]} +
                                            2[1]\overline{[1]} + [\,] \ ,\\
    [k] \otimes \overline{[k]} &= \sum_{i=0}^k [i]\overline{[i]} \ ,\\
    [4] \otimes \overline{[21^2]} &= [4]\overline{[21^2]} + [3]\overline{[21]} + [3]\overline{[1^3]} +
                              [2]\overline{[1^2]} \ .
\end{align}
\end{subequations}
The empty Young tableau $[\,]$ corresponds to the trivial representation of $U(n)$.

\subsubsection{Representations of \texorpdfstring{$SU(n)$}{SU(n)}}

Since $SU(n) \subset U(n)$, any irreducible representation $\rho: U(n) \to \lambda \bar \mu$ can
be restricted to an irreducible representation of $SU(n)$. However, since the determinant
representation $D = [1^n]$ of $U(n)$ and its dual $\bar D = \overline{[1^n]}$ restrict to the
trivial representations of $SU(n)$, two representations of $U(n)$ that can be obtained from one
another by tensoring with $D$ or $\bar D$ restrict to the same representation of $SU(n)$.

To see the effect of tensoring with $D$ and $\overline{D}$, let us introduce a new labeling for
irreducible representations of $U(n)$:
\begin{align} \lambda\bar\mu = V_{\lambda_1, \dots, \lambda_k, \underbrace{0, \dots, 0,}_{n - k
- k'} -\mu_{k'} , \dots, -\mu_1}
\end{align}
where $\lambda = [\lambda_1 \dots \lambda_k]$ and $\mu = [\mu_1 \dots \mu_{k'}]$. In
this parametrisation, the tensor product with $D$ and $\overline{D} = D^{-1}$ is:
\begin{align} V_{a_1, \dots, a_n} \otimes D^{\otimes r} = V_{a_1+r, \dots, a_n+r} \ .
\end{align}
In terms of Young diagrams, this translates to
\begin{align}\label{eq:lmxDr} \lambda\bar\mu \otimes D^{\otimes r} =
[(\lambda_1+r)\dots(\lambda_k+r) \underbrace{r \dots r}_{n-k-k'} (r - \mu_{k'})\dots (r -\mu_2)
(r-\mu_1)] \ .
\end{align}
Pictorially, tensoring with $D$ amounts to removing the first column of length $\tilde \mu_1$
from $\mu$ and adding a column of length $n-\tilde\mu_1$ to $\lambda$; below is an example,
drawn for $U(6)$:
\begin{equation}
  \begin{array}{c c c c c}
    \tikzsetnextfilename{32131D}
    \begin{tikzpicture}[scale=0.5]
      \draw[black!40] (0, 0) grid (3, -2);
      \draw[black!40] (0, 0) grid (-3, 1);
      \draw (0, 0) -- (3, 0) -- (3, -2) -- (1, -2) -- (1, -3) -- (0, -3);
      \draw (0, 0) --(-3, 0) -- ++(0, 1) -- ++(2, 0) -- ++(0, 1) -- ++(1, 0);
      \draw (0, -3) -- (0, 2);
      \node at (1.5, -1) {$\lambda$};
      \node at (-1.5, 0.5) {$\mu$};
      \node[right] at (3, 0) {$\otimes D$};
      \node[below=7pt] at (0, -3) {$[3^21]\overline{[31]} \otimes D$};
    \end{tikzpicture}
    & = &
          \tikzsetnextfilename{321132Di}
          \begin{tikzpicture}[scale=0.5]
            \draw[black!40] (0, 0) grid (3, -2);
            \draw[black!40] (-1, 0) grid (-3, 1);
            \draw (0, 0) -- (3, 0) -- (3, -2) -- (1, -2) -- (1, -3) -- (0, -3);
            \draw (-1, 0) --(-3, 0) -- ++(0, 1) -- ++(2, 0) -- ++(0, -1);
            \draw (0, -3) -- (0, 0);
            \draw[dashed] (0,0) rectangle (-1,2);
            \draw[dashed] (0, -5) -- (0, 2.8);
            \draw[dashed] (-1, -5) -- (-1, 2.8);
            \draw[decorate,decoration={brace,mirror}] (0.2, 0) --
            node[midway,right=5pt] {$\tilde\mu_1$} ++(0, 2);
            \draw[pattern=north east lines, pattern color=red] (0,0) rectangle (-1,2);
            \draw[pattern=north west lines, pattern color=green] (0,0) rectangle (-1,-4);
            \draw[decorate,decoration={brace,mirror}] (-1.2, -0.1) --
            node[midway,left=5pt] {$n-\tilde\mu_1$} ++(0, -4);
          \end{tikzpicture}
    & = &
          \tikzsetnextfilename{4221nm52}
          \begin{tikzpicture}[scale=0.5]
            \draw[black!40] (0, 0) grid (-1, -3);
            \draw[black!40] (0, 0) grid (3, -2);
            \draw[black!40] (-1, 0) grid (-3, 1);
            \draw (0, 0) -- (3, 0) -- (3, -2) -- (1, -2) -- (1, -3) -- (0, -3);
            \draw (0, 0) --(-3, 0) -- ++(0, 1) -- ++(2, 0) --++(0, -1);
            \draw (0, -3) -- ++(0, -1) -- ++(-1, 0) -- (-1, 0);
            \node[below=7pt] at (-0.5, -4) {$[4^2 2 1^{n-5}]\overline{[2]}\quad$};
          \end{tikzpicture}
  \end{array} \quad .
\end{equation}
Similarly, tensoring with $D^{-1}$ removes the first column $\tilde \lambda_1$ from $\lambda$ and adds a
column of length $n-\tilde\lambda_1$ to $\mu$. Iterating this procedure, we can show that one can
always reach a pair of diagrams of the form $\nu \overline{[\,]}$ with $\ell(\nu) \leq n-1$.
\begin{quote}
  There are two cases to consider. First, if $\mu\neq [\,]$, the RHS of
\eqref{eq:lmxDr} is a Young diagram with at most $n-1$ lines, thus it corresponds to an
irreducible representation of $SU(n)$. If on the other hand $\mu=[\,]$ and $\lambda$ has $n$
lines, tensoring with $D^{-1}$ removes the first column of $\lambda$. Iterating, one can again
reach a Young diagram with at most $n-1$ lines.
\end{quote}
In summary, irreducible representations of $SU(n)$ are indexed by Young tableaux
$\nu$ with $\ell(\nu) \leq n-1$.

In the above example for instance we get
\begin{align} [3^21]\overline{[31]} \otimes D^{\otimes 3} = [6^243^{n-5}2]\overline{[\,]}
\underset{SU(n)}= [6^243^{n-5}2].
\end{align}

\subsubsection{Representations of \texorpdfstring{$PSU(n)$}{PSU(n)}}

Since $PSU(n) = U(n)/U(1) \ (= SU(n) / \mathbb{Z}_n)$, irreducible representations of $SU(n)$ are in
one-to-one correspondence with irreducible representations of $U(n)$ in which $U(1)$ acts
trivially. On a representation
$\lambda\bar\mu \subseteq [1]^{\otimes |\lambda|} \otimes \overline{[1]}^{\otimes |\mu|}$, a scalar matrix
$g$ acts as $g^{|\lambda| - |\mu|}$, so the representations of $SU(n)$ are the $\lambda\bar\mu$ such that
$|\lambda| = |\mu|$. Using the isomorphism of equation \eqref{eq:lmxDr}, we can show that these are the
same as the representations $\nu$ such that $|\nu|$ is a multiple of $n$:
\begin{align}
\label{eq:154}
\{ \lambda\bar\mu, |\lambda| = |\mu| \} = \{ \nu, n \, | \, |\nu| \}
\end{align}
The inclusion from left to right is obtained by tensoring with $r=\mu_1$
determinants in \eqref{eq:lmxDr}; the diagram of the right-hand side then has size $|\lambda| +
(n-1)\mu_1 - (|\mu| - \mu_1) = n\mu_1$ which is indeed a multiple of $n$. Conversely, if $|\nu|
= r n$, equation \eqref{eq:lmxDr} gives
\begin{align} \nu \overline{[\,]} \otimes D^{-r} = [(\nu_1 -r)\dots(\nu_k-r) \underbrace{(-r)
\dots (-r)}_{n-k}].
\end{align}
The sum of the coefficients on the RHS is $|\nu| - nr = 0$, and since the Young diagrams
$\lambda, \mu$ corresponding to these coefficients are respectively given by the positive and
negative coefficients, they verify $|\lambda| = |\mu|$.

In summary, representations of $PSU(n)$ are indexed by Young diagrams $\nu$ with $\ell(\nu) \leq
n-1$ and $n \ | \ |\nu|$.

\subsubsection{Representations of \texorpdfstring{$O(n)$}{O(n)}}

The orthogonal group can be defined as the set of real $n \times n$ matrices such that $g^Tg =
1$. Like those of $U(n)$, the representations of $O(n)$ are tensorial. There are two differences
with the case of $U(n)$:
\begin{itemize}
\item the fundamental $V$ of $O(n)$ coincides with its dual $\bar V$, since $(g^{-1})^T = g$ for
$g \in O(n)$
\item contracted indices are invariant: for instance tensors with two indices can be decomposed
as symmetric traceless , antisymmetric and fully contracted:
  \begin{align}
  \label{eq:146}
V \otimes V = [2] + [1^2] + [ \, ] \ ,
  \end{align}
where the additional $[ \, ]$ compared to \eqref{eq:11Un} reflects the fact that
$\sum_{a=1}^n | e^a \rangle \otimes | e^a \rangle$ is invariant under $O(n)$ but not $U(n)$.
\end{itemize}
Consider the image $p_{\lambda} V^{\otimes |\lambda|}$ of the Young symmetriser associated to a partition
$\lambda$ with $\ell(\lambda) \leq n$, acting on $V^{\otimes |\lambda|}$. The irreducible representation
$\lambda$ of $O(n)$ is defined as the intersection of $p_{\lambda}V^{\otimes |\lambda|}$ with the kernels of all possible
contractions of $V^{\otimes p}$. Said otherwise, the irreducible representations of $O(n)$ are the
traceless subspaces of the irreducible representation of $U(n)$.

  The dimensions of these representations are given by a hook length formula:
\begin{align}
\label{eq:149}
\dim U_\lambda = \prod_{(i,j)\in \lambda,\ i\geq j}
\frac{n+\lambda_i+\lambda_j-i-j}{h_\lambda(i,j)} \prod_{(i,j)\in \lambda,\ i< j}
\frac{n-\tilde{\lambda}_i-\tilde{\lambda}_j+i+j-2}{h_\lambda(i,j)}
\end{align}
In \eqref{eq:150} we give a few examples of applications of this formula. In each box of the tableau, we
indicate the corresponding factor in the product of formula \eqref{eq:149}:
\begin{align}
\label{eq:150}
  &\dim [2] \quad = \quad
    \tikzsetnextfilename{dim2}
    \begin{tikzpicture}[scale=0.7]
      \draw (0, 0) grid (2, 1);
      \node at (0.5, 0.5) {$\frac{n+2}{2}$};
      \node at (1.5, 0.5) {$_{n-1}$};
    \end{tikzpicture}
    \quad = \quad \frac{(n+2)(n-1)}{2} = \frac{n(n+1)}{2} - 1 \ , \\
  &\dim [321] \quad = \quad
    \tikzsetnextfilename{dim321}
    \begin{tikzpicture}[scale=0.7]
      \draw (0, 0) grid (3, -1);
      \draw (0, -1) grid (2, -2);
      \draw (0, -2) grid (1, -3);
      \node at (0.5, -0.5) {$\frac{n+4}{5}$};
      \node at (1.5, -0.5) {$\frac{n-4}{3}$};
      \node at (2.5, -0.5) {$_{n-2}$};
      \node at (0.5, -1.5) {$\frac{n+2}{3}$};
      \node at (1.5, -1.5) {$n$};
      \node at (0.5, -2.5) {$n$};
\end{tikzpicture}
\quad = \quad \frac{1}{45} n^2(n^2-4)(n^2-2) \ .
\end{align}
The decomposition of tensor products of irreducible representations is given in the
stable range $|\mu| + |\nu| \leq \left\lfloor \frac{n}{2} \right\rfloor$ by \cite{koi89}:
\begin{align}
\label{eq:211}
  \lambda \otimes \mu = \sum_\nu N_{\lambda,\mu,\nu} \nu \ ,
\end{align}
where the Newell--Littlewood numbers $N_{\lambda,\mu,\nu}\in\mathbb{N}$ are $n$-independent, and invariant under
permutations of the three indices $\lambda,\mu,\nu$. They are related to the Littlewood-Richardson
coefficients $c^{\lambda}_{\mu, \nu}$ defined above \eqref{eq:147} by
\begin{align}
\label{eq:21}
N_{\lambda, \mu, \nu} = \sum_{\alpha, \beta, \gamma} c^{\lambda}_{\alpha, \beta}c^{\mu}_{\alpha, \gamma} c^{\nu}_{\beta, \gamma} \ .
\end{align}

\subsubsection{Relation between \texorpdfstring{$U(n)$}{U(n)} and
\texorpdfstring{$O(n)$}{O(n)}}

Since $O(n)$ is a subgroup of $U(n)$, we can study how representations of $U(n)$ decompose into
irreducible representations of $O(n)$, i.e. find branching coefficients $m^{\lambda
\overline{\mu}}_{\nu} \in \mathbb{N}$ such that
\begin{align}
\label{eq:148}
\lambda\overline\mu \underset{O(n)}= \sum_\nu m^{\lambda\overline{\mu}}_{\nu}
\nu^{O(n)} \ .
\end{align}
It can be shown that these coefficients are given by \cite{htw03}:
\begin{equation}\label{eq:branchingUnOn} m^{\lambda\overline\mu}_{\nu} =
\sum_{\alpha,\beta,\gamma,\delta} c^{\nu}_{\alpha,\beta}
c^{\lambda}_{\alpha,2\gamma}c^{\mu}_{\beta,2\delta} \ ,
\end{equation}
where $c^{\lambda}_{\mu,\nu}$ are Littlewood-Richardson coefficients, $2\lambda$
is the diagram such that $(2\lambda)_i=2 \lambda_i$, and the sums range over the set of all
Young diagrams. In the case of fully covariant representations of $U(n)$, the branching rules
reduce to
\begin{align} \lambda \underset{O(n)}{=} \sum_{\nu,\gamma} c^\lambda_{\nu,2\gamma} \nu^{O(n)}
\end{align}
Below are a few examples of branchings $U(n) \downarrow O(n)$, valid for $n$ large enough:
\begin{subequations}
  \begin{align} [k]\overline{[\,]} &\underset{O(n)}{=} \sum_{i = 0}^{\lfloor\frac{k}{2}\rfloor}
[k - 2i]\\ [1] \overline{[1]} &\underset{O(n)}= [2] + [1^2]\label{eq:adj_dec},\\
[4]\overline{[21]} &\underset{O(n)}{=}
[61]+[52]+[51^2]+[421]+[5]+2[41]+[32]+[31^2]+[2^21]\nonumber\\ &\quad\quad +[3]+2[21]+[1].
  \end{align}
\end{subequations}
The term $2[21]$ means two copies of the representation $[21]$, not to be
confused with the previous notation for $2\lambda$. Equation \eqref{eq:adj_dec} is the
statement that the adjoint $[1]\overline{[1]}$ of $U(n)$ which is made of anti-hermitian
matrices, decomposes into $[2]$, symmetric traceless matrices, and $[1^2]$, antisymmetric
matrices.

\subsection{Deligne categories}
\label{subsec: deligne}

We have learned how to decompose $U(n)$, $O(n)$ and $S_Q$ tensors with an arbitrary number of
indices into irreducible representations of the groups, by symmetrising the indices in all
possible ways. In this section, we study the algebra formed by the morphisms between spaces of
tensors, and show in what sense it allows us to generalise the notion of representations of
classical groups to arbitrary $n, Q \in \mathbb{C}$.

\subsubsection{The category of representations of \texorpdfstring{$U(n)$}{U(n)}}

In section \ref{subsec: repN}, we have seen that the representations of $U(n)$ are tensorial,
i.e. subrepresentations of some $V^{p, q} = [1]^{\otimes p} \otimes \overline{[1]}^{\otimes q}$. To study
representation morphisms between representations of $U(n)$, it is thus enough to study morphisms
$V^{p, q} \to V^{p', q'}$ for all integers $p, q, p', q'$. By definition, a morphism of
representations is a linear map that commutes with the action of $U(n)$.

There are three types of elementary morphisms that commute with the action $U(n)$. Given a basis
$\{e_a, a = 1, \dots, n\}$ of $\mathbb{C}^n$, and some vectors $S=\sum_{a=1}^n S^a e_a$, their
action on two tensorands in $V^{p, q}$ can be written as:
\begin{itemize}
\item $p_{ij} | S_1 \rangle_i \otimes | S_2 \rangle_j = | S_2 \rangle_i \otimes | S_1 \rangle_j$:
  $p_{ij}$ permutes two covariant or two contravariant indices $i$ and $j$
\item $c_{ij} | S_1 \rangle_i \otimes | S_2 \rangle_j = \bar S_1 \cdot S_2$: $c_{ij}$ contracts a covariant index
  $i$ with a contraviant index $j$
\item $d_{ij} = \sum_a | e^a \rangle_i \otimes | e_a \rangle_j$: $d_{ij}$ creates an invariant tensor.
\end{itemize}
We can naturally extend the graphical notations of sections \ref{subsec: trm} and
\ref{subsec: TL} to represent these operators. We represent a factor $V$ as a site with an
$\uparrow$, and a factor $\bar V$ as a $\downarrow$:
\begin{align}
\label{eq:151}
  p_{ij} =
  \tikzsetnextfilename{pij}
  \begin{tikzpicture}[scale=0.6]
    \draw[>->] (0, 0) to[out=90, in=-90] (1, 2);
    \draw[>->] (1, 0) to[out=90, in=-90] (0, 2);
  \end{tikzpicture}
  \quad \text{or} \quad
  \tikzsetnextfilename{pij2}
  \begin{tikzpicture}[scale=0.6]
    \draw[<-<] (0, 0) to[out=90, in=-90] (1, 2);
    \draw[<-<] (1, 0) to[out=90, in=-90] (0, 2);
  \end{tikzpicture}
  \tikzsetnextfilename{cij} \quad \quad c_{ij} =
  \begin{tikzpicture}[scale=0.6]
    \draw[>->] (0, 0) to[out=90, in=90, looseness=1.5] (1, 0);
  \end{tikzpicture}
  \quad \quad d_{ij} =
  \tikzsetnextfilename{dij}
  \begin{tikzpicture}[scale=0.6]
    \draw[>->] (0, 0) to[out=-90, in=-90, looseness=1.5] (1, 0);
  \end{tikzpicture} \quad .
\end{align}
A general morphism from $V^{p, q} \to V^{p', q'}$ can thus be represented as a
diagram with $(p, q)$ (respectively $(p', q')$) up and down arrows on its bottom (respectively
top) row, with all points linked two by two by lines that respect the orientation of the arrows;
for instance the following diagram represents the morphism which sends a tensor $T$ with
components $T = (T^{a, b, c, d}_{e, f})$ to a tensor $U$ such that $U^{a, b, c}_d = \sum_{e,
f}T^{b, a, e, f}_{f, e} {\delta^c}_d$:
\begin{align}
  \label{eq:153}
  \tikzsetnextfilename{diagrepun}
  \begin{tikzpicture}[scale = .5]
    \draw[>->] (0, 0) to[out=90, in=-90 , looseness=1.5] (2, 2);
    \draw[>->] (1, 0) to[out=90, in=-90 , looseness=1.5] (1, 2);
    \draw[>->] (2, 0) to[out=90, in=90] (5, 0);
    \draw[>->] (3, 0) to[out=90, in=90, looseness=1.5] (4, 0);
    \draw[>->] (4, 2) to[out=-90, in=-90, looseness=1.5] (3, 2);
  \end{tikzpicture}
  \quad .
\end{align}
The diagrams of the type \eqref{eq:153} can be composed by the same kind of
diagrammatic rules as those described in \ref{subsec: TL}: loops are erased with a factor $n$,
and lines can be straightened, corresponding to the algebraic relations
\begin{align}
\label{eq:152}
  c_{ij}d_{ij} =
  \tikzsetnextfilename{cijdij} 
  \begin{tikzpicture}[scale=0.7]
    \draw[>->] (0, 0.07) to[out=-90, in=-90, looseness=1.5] (1, 0);
    \draw (0, 0) to[out=90, in=90, looseness=1.5] (1, 0);
  \end{tikzpicture}
  \quad = \quad n \ , \\
  c_{ij} d_{ik} c_{ik} d_{ij} =
  \tikzsetnextfilename{cijdijcikdij}
  \begin{tikzpicture}[scale=0.7]
    \draw[>->] (0, 0) to[out=-90,in=-90] (1, 0);
    \draw[>-] (-1, 0) to[out=90,in=90] (0, -0.07);
    \draw[<-<] (-1, 1) to[out=-90,in=-90] (0, 1);
    \draw[->] (1, 0) -- (1, 1);
    \draw (0, 0.93) to[out=90,in=90] (1, 1);
  \end{tikzpicture}
\quad = \quad 1 \ .
\end{align}
The tensor product of two morphisms is obtained by putting their diagrams next to
each other.

\subsubsection{The Deligne category \texorpdfstring{$\widetilde{\operatorname{Rep}} \,U(n)$}{Rep
U(n)}}

Like for the Temperley--Lieb category introduced in \ref{subsec: TL}, the pairs of integers
$(p, q)$ can be seen as objects in the category of representations of $U(n)$, and the diagrams
as morphisms between them. The diagrams and their multiplications are well-defined for
$n \in \mathbb{C}$; the objects $(p, q)$ and the morphisms given by the diagrams form a category
denoted $\widehat{\operatorname{Rep}} \, U(n)$ in \cite{br19}. This category has a notion of
tensor product, defined by $(p, q) \otimes (p', q') = (p + p', q+q')$, and such that the tensor
product of two morphisms is obtained by drawing them side-by-side. The category
$\widehat{\operatorname{Rep}}\,U(n)$ however lacks a notion to replace irreducible
representations; it only has objects $(p, q)$ corresponding to the representations $V^{p,
  q}$. According to Schur-Weyl duality, which we introduce in section \ref{sec: bimod}, in the
category formed by the objects $V^{p, q}$ in $\operatorname{Rep}\,U(n)$ irreducible
representations are the images of simple idempotent morphisms. Simple idempotent morphisms also
make sense in $\widetilde{\operatorname{Rep}}\,U(n)$. This allows, via categorical constructions
called the Karoubi envelope and the additive completion \cite{del07}, to construct a category
called the Deligne category $\widetilde{\operatorname{Rep}} \,U(n)$, by adjoining formal objects
thought of as the images of the simple idempotents, and all of their direct sums. In the Deligne
category, by construction, all objects are direct sums of simple objects, on which the
idempotent morphisms are $0$ or $1$. These objects replace the notion of irreducible
representations.

The Deligne category $\widetilde{\operatorname{Rep}} \,U(n)$ is semisimple, except when $n \in
\mathbb{N}$.

Note that the diagram algebra and so the Deligne category do not encode the $n$-dependent
properties of the representations of $U(n)$, namely that irreducible representations
$\lambda\bar\mu$ have $\ell(\lambda) + \ell(\mu) \leq n$, or the bound on the length of the tableaux for the tensor
product decomposition \eqref{eq:212} to be valid. The category captures the $n$-independent
information, which is why it makes sense for generic $n$: its simple objects are pairs of Young
diagrams $\lambda\bar\mu$ of any size, and their tensor product are given by \eqref{eq:212} irrespective
of their length.

In the Deligne category, there is a well-defined notion of dimension of an object; it can be
obtained as the trace of the idempotent which projects on this object. The trace is obtained by
gluing the top and bottom rows together, and counting a factor $n$ for each loop. For instance,
the idempotent which projects on $[2]$ is
\begin{align}
\label{eq:155}
  P_{[2]} = \frac12 \left(
  \tikzsetnextfilename{1551}
  \begin{tikzpicture}[scale=0.4]
    \draw[>->] (0, 0) to[out=90, in=-90] (0, 2);
    \draw[>->] (1, 0) to[out=90, in=-90] (1, 2);
  \end{tikzpicture}
  \ + \
  \tikzsetnextfilename{1552}
  \begin{tikzpicture}[scale=0.4]
    \draw[>->] (0, 0) to[out=90, in=-90] (1, 2);
    \draw[>->] (1, 0) to[out=90, in=-90] (0, 2);
  \end{tikzpicture}
\right) \quad,
\end{align}
and
\begin{align}
  \operatorname{Tr}P_{[2]} = \frac12 \left(
  \tikzsetnextfilename{trid}
  \begin{tikzpicture}[scale=0.4]
    \draw[>->] (0, 0) to[out=90, in=-90] (0, 2);
    \draw[>->] (1, 0) to[out=90, in=-90] (1, 2);
    \draw (0, 2) to[out=90, in=60] (-0.4, 2) to[out=-120, in=120] (-0.4, 0)
    to[out=-60, in=-90] ($(0, 0) + (0, 0.1)$);
    \draw (1, 2) to[out=90, in=60] (-0.8, 2) to[out=-120, in=120] (-0.8, 0)
    to[out=-60, in=-90] ($(1, 0) + (0, 0.1)$);
  \end{tikzpicture}
  \ + \
  \tikzsetnextfilename{trp}
  \begin{tikzpicture}[scale=0.4]
    \draw[>->] (0, 0) to[out=90, in=-90] (1, 2);
    \draw[>->] (1, 0) to[out=90, in=-90] (0, 2);
    \draw (0, 2) to[out=90, in=60] (-0.4, 2) to[out=-120, in=120] (-0.4, 0)
    to[out=-60, in=-90] ($(0, 0) + (0, 0.1)$);
    \draw (1, 2) to[out=90, in=60] (-0.8, 2) to[out=-120, in=120] (-0.8, 0)
    to[out=-60, in=-90] ($(1, 0) + (0, 0.1)$);
  \end{tikzpicture}
  \right) = \frac12 (n^2 + n) = \frac12 n(n+1).
  \label{eq:198}
\end{align}
In general, it can be shown that the dimension of the simple object indexed by
$\lambda\bar\mu$ is a polynomial in $n$, given by \eqref{eq:157}.

\subsubsection{The Deligne category \texorpdfstring{$\widetilde{\operatorname{Rep}} \,PSU(n)$}{Rep
PSU(n)}}

The group $SU(n)$ does not have a Deligne category; indeed, in $SU(n)$ the determinant
representation is trivial: $[1^n] \simeq [ \, ]$. But for any other $SU(k)$, $[1^n] \neq [ \, ]$. There
exists no known way to realise this in the category, and it is reasonable to assume that it is not possible.

For $PSU(n)$ on the other hand, there are even more relations between the irreducible
representations, and it is possible to construct the corresponding Deligne category. It is
simply the sub-category of $\widetilde{\operatorname{Rep}}\,U(n)$ generated by the simple
objects $\lambda\bar\mu$ with $|\lambda| = |\mu|$, c.f. \eqref{eq:154}.

\subsubsection{The Deligne category \texorpdfstring{$\widetilde{\operatorname{Rep}} \,O(n)$}{Rep
O(n)}}

The construction of the Deligne category for $O(n)$ follows the same steps as for the group
$U(n)$. The only difference is that the morphisms are represented by diagrams without
orientations, since $V$ and $\bar V$ are isomorphic under $O(n)$. Thus simple idempotents of
$\widetilde{\operatorname{Rep}}\,U(n)$ can be decomposed, similarly to \eqref{eq:148}.
For instance, the projector of \eqref{eq:155} is not simple anymore. It can be decomposed as:
\begin{align}
\label{eq:156}
  P_{[2]} = \frac{1}{2} \left( \
  \tikzsetnextfilename{1561}
  \begin{tikzpicture}[scale=0.4]
    \draw (0, 0) to[out=90, in=-90] (0, 2);
    \draw (1, 0) to[out=90, in=-90] (1, 2);
\end{tikzpicture}
  \ + \
  \tikzsetnextfilename{1562}
  \begin{tikzpicture}[scale=0.4]
    \draw (0, 0) to[out=90, in=-90] (1, 2);
    \draw (1, 0) to[out=90, in=-90] (0, 2);
\end{tikzpicture}
  \ \right) - \frac{1}{n} \
  \tikzsetnextfilename{1563}
  \begin{tikzpicture}[scale=0.4]
    \draw (0, 0) to[out=90, in=90] (1, 0);
    \draw (0, 2) to[out=-90, in=-90] (1, 2);
\end{tikzpicture}
\ ,
\end{align}
which is the categorical version of the fact that $[2]^{O(n)}$ is the space of
symmetric traceless tensors.

\subsubsection{The category of representations of \texorpdfstring{$S_Q$}{SQ}}

Like for $U(n)$ and $O(n)$, representations of the symmetric group $S_Q$ can all be obtained as
subspaces of $(\mathbb{C}^Q)^{\otimes L}$, on which $S_Q$ acts by permuting a basis $| e_a \rangle$ of each
tensorand. There are two types of elementary operations which commute with the action of $S_Q$,
similar to the ones introduced in \eqref{eq:102}:
\begin{itemize}
\item the Join operator $J_{ij} | e_a \rangle_i \otimes | e_b \rangle_j = \delta_{a, b}$ 
\item the Detach and creation operators $D_i | e_a \rangle_i = 1$, $E_i 1 = | e_a \rangle_i$.
\item the permutation operator $p_{ij} | e_a \rangle_i \otimes | e_b \rangle_j = | e_b \rangle_i \otimes | e_a \rangle_j$.
\end{itemize}
These operators can be represented diagrammatically as
\begin{align}
\label{eq:224}
  J_{ij}
  &= \quad
    \tikzsetnextfilename{jijdiag}
    \begin{tikzpicture}[scale=0.5]
      \foreach \i in {0, 2, 3, 4, 6, 7, 8, 10}{
        \node[bullet] at (\i, 0) {};
      }
      \foreach \i in {1, 3, 4, 6, 7, 9}{
        \node[bullet] at (\i, 2) {};
      }
      \foreach \i in {1.5, 5, 8.5}{
        \node at (\i, 1) {$\dots$};
      }
      \foreach \i in {4, 6}{
        \draw (\i, 0) -- (\i, 2);
      }
      \foreach \i in {0, 2}{
        \draw (\i, 0) to[out=90, in=-90] ++(1, 2);
      }
      \foreach \i in {8, 10}{
        \draw (\i, 0) to[out=90, in=-90] ++(-1, 2);
      }
      \draw (3, 0) node[below] {$_i$}
      to[out=90, in=90, looseness=0.5] (7, 0)
      node[below] {$_j$};
    \end{tikzpicture} \quad ,
  &D_i
    = \quad
    \tikzsetnextfilename{didiag}         
    \begin{tikzpicture}[scale=0.5]
      \foreach \i in {1, 3, 4, 5, 7}{
        \node[bullet] at (\i, 0) {};
      }
      \foreach \i in {1, 3, 4, 6}{
        \node[bullet] at (\i, 2) {};
      } 
      \foreach \i in {1, 3}{
        \draw (\i, 0) -- (\i, 2);
      }
      \foreach \i in {5, 7}{
        \draw (\i, 0) to[out=90, in=-90] ++(-1, 2);
      }
      \node[below] at (4, 0) {$_i$};
      \foreach \i in {2, 5.5}{
        \node at (\i, 1) {$\dots$};
      }
    \end{tikzpicture} \quad , \nonumber \\[0.5cm]
  E_i
  &= \quad
    \tikzsetnextfilename{eidiagpart}
    \begin{tikzpicture}[scale=0.5, yscale=-1]
      \foreach \i in {1, 3, 4, 5, 7}{
        \node[bullet] at (\i, 0) {};
      }
      \foreach \i in {1, 3, 4, 6}{
        \node[bullet] at (\i, 2) {};
      } 
      \foreach \i in {1, 3}{
        \draw (\i, 0) -- (\i, 2);
      }
      \foreach \i in {5, 7}{
        \draw (\i, 0) to[out=90, in=-90] ++(-1, 2);
      }
      \node[above] at (4, 0) {$_i$};
      \foreach \i in {2, 5.5}{
        \node at (\i, 1) {$\dots$};
      }
    \end{tikzpicture} \quad , \quad
    &p_{ij} = \quad
    \tikzsetnextfilename{pijdiagpart}
    \begin{tikzpicture}[scale=0.5]
      \foreach \i in {1, 3, 4, 5, 6, 8}{
        \node[bullet] at (\i, 0) {};
        \node[bullet] at (\i, 2) {};
      }
      \foreach \i in {1, 3, 6, 8}{
        \draw (\i, 0) -- (\i, 2);
      }
      \draw (4, 0) to[out=90, in=-90] (5, 2);
      \draw (5, 0) to[out=90, in=-90] (4, 2);
      \foreach \i in {2, 7}{
        \node at (\i, 1) {$\dots$};
      }
    \end{tikzpicture}
\end{align}
where a line represents a Kronecker $\delta$ between the sites at its two ends, and no line
represents a factor 1. Words in the operators $J_{ij}, D_i, p_{ij}$ with $L$ bottom sites and
$L'$ top sites span the space of morphisms
$(\mathbb{C}^Q)^{\otimes L} \to (\mathbb{C}^Q)^{\otimes L'}$ that commute with the action of
$S_Q$ \cite{ms93}. The space of diagrams with $L$ bottom and $L$ top sites is an algebra, called
the partition algebra $\mathcal{P}_L(Q)$.
 
\subsubsection{The Deligne category \texorpdfstring{$\widetilde{\operatorname{Rep}} \,S_Q$}{Rep
    SQ}}

The construction of the Deligne categories for $U(n)$ and $O(n)$ was made possible by the
stabilisation of the coefficients of tensor product decompositions. In the case of the symmetric
group, the Kronecker coefficients which give the decomposition of irreducible representations
\eqref{eq:144} for $Q \in \mathbb{N}$ are indexed by tableaux of length $Q$, so they cannot be compared
between different values of $Q$.

On the other hand, the structure of modules of the partition algebra is mostly independent of
$Q$. As we review in section \ref{subsec: bimodglob}, modules of the partition algebra in the
\emph{stable range} $Q \geq |\lambda| + \lambda_1$ are indexed by Young diagrams written as
$[Q-|\lambda|, \lambda]$. This motivates the following parametrisation of irreducible representations of
$S_Q$, which reveals their stable structure: to any diagram $\lambda$ we associate the irreducible
representation $\lambda_Q$ of $S_Q$ indexed by
\begin{align}
  \label{eq:230}
  \lambda_Q = [Q - |\lambda|, \lambda] \ .
\end{align}
For instance,
\begin{itemize}
\item for $Q \geq 1$ $[\,]_Q = [Q]$ is the trivial representation of $S_Q$
\item for $Q \geq 2$ $[1]_Q = [Q-1, 1]$ is the standard representation of $S_Q$.
\end{itemize}
In this parametrisation, the tensor product given in example \eqref{eq:145} is written as
\begin{align}
\label{eq:225}
[1]_Q \otimes [1]_Q = [\,]_Q + [1]_Q + [2]_Q + [1^2]_Q \ .
\end{align}
Written in this form, \eqref{eq:225} is valid for any $Q > 2$; more generally, this
parametrisation makes the Kronecker coefficients stable: $m_{\lambda_Q, \mu_Q, \nu_Q}$ is independent of
$Q$ in the stable range . The coefficients $M_{\lambda, \mu, \nu} = m_{\lambda_Q, \mu_Q, \nu_Q}$ are called reduced
Kronecker coefficients.

The construction of Deligne category $\widetilde{\operatorname{Rep}}\,S_Q$ follows from there
the construction for $U(n)$ and $O(n)$: first form a category
$\widehat{\operatorname{Rep}}\,S_Q$ with objects $L \in \mathbb{N}$, and morphisms given by partition
diagrams, and then take the Karoubi envelope and additive completion to obtain the Deligne
category. The Deligne category has simple objects indexed by Young diagrams $\lambda$ of any size, and
the structure constants for the decomposition of their tensor products are the reduced Kronecker
coefficients:
\begin{align}
\label{eq:226}
\lambda \otimes \mu = \bigoplus_{\nu} M_{\lambda, \mu, \nu} \nu \ .
\end{align}
The dimensions of simple objects are polynomials in $Q$, given by the hook-length formula
\eqref{eq:142}. The dimension $\dim\lambda$ can be obtained diagrammatically as the trace of the
simple idempotent which projects on $\lambda$, where the trace of a diagram $A$ is $Q^{k(A)}$, and
$k(A)$ is the number of connected components obtained when gluing the top and bottom rows of the
diagram together. For instance, the projector onto the standard representation is
\begin{align}
\label{eq:227}
  P_{[1]} \quad = \quad
  \tikzsetnextfilename{idpart}
  \begin{tikzpicture}[scale=0.5]
    \node[bullet] at (1, 0) {};
    \node[bullet] at (1, 2) {};
    \draw (1, 0) -- (1, 2);
  \end{tikzpicture}
  \quad - \frac1Q \quad
  \tikzsetnextfilename{eipart}
  \begin{tikzpicture}[scale=0.5]
    \node[bullet] at (1, 0) {};
    \node[bullet] at (1, 2) {};
  \end{tikzpicture} \quad ,
\end{align}
and
\begin{align}
\label{eq:228}
  \operatorname{Tr} P_{[1]} =
  \tikzsetnextfilename{tridpart}
  \begin{tikzpicture}[scale=0.5]
    \node[bullet] at (1, 0) {};
    \node[bullet] at (1, 2) {};
    \draw (1, 0) -- (1, 2);
    \draw (1, 0) to[out=-90, in=-90, looseness=1.5] (0, 0) -- (0, 2)
    to[out=90, in=90, looseness=1.5] (1, 2);
  \end{tikzpicture}
  \quad - \frac1Q \quad
  \tikzsetnextfilename{treipart}
  \begin{tikzpicture}[scale=0.5]
    \node[bullet] at (1, 0) {};
    \node[bullet] at (1, 2) {};
    \draw (1, 0) to[out=-90, in=-90, looseness=1.5] (0, 0) -- (0, 2)
    to[out=90, in=90, looseness=1.5] (1, 2);
  \end{tikzpicture} \quad = Q - \frac{1}{Q} Q = Q-1 \ .
\end{align}

\section{Action of the global symmetry on the spin chain}
\label{sec: bimod}

We have all the required tools to decompose the spaces of states of the $O(n)$, $PSU(n)$ and
Potts models into irreducible representations of the Temperley--Lieb algebra and the symmetry
groups $G$. This decomposition will give us no information on the
critical exponents. Its purpose is to determine how the spaces of states of our models can be
factorised into a geometrical part, the loops, transforming under the action of diagram
algebras, and a tensorial part, which transforms under the action of the group $U(n)$, $O(n)$ or
$S_Q$.

\subsection{Decomposition under the global symmetry}
\label{subsec: bimodglob}

\subsubsection{Schur-Weyl duality}

When two algebras $A$ and $B$ of endomorphisms of a vector space $\mathcal{S}$ are mutual
centralisers, i.e. when the set of morphisms of $\mathcal{S}$ which commute with all morphisms
in $A$ is exactly $B$, and conversely, then Schur-Weyl duality states that the space can be
decomposed as
\begin{align}
\label{eq:158}
\mathcal{S} = \bigoplus_i A_i \otimes B^i
\end{align}
where $A_i, B^i$ are irreducible modules of $A$ and $B$ respectively. In words, $\mathcal{S}$ can be
decomposed into a sum of pieces which are fully factorised under the actions of $A$ and $B$. The
decomposition cannot involve multiplicities; if a given term
$A_i \otimes B^i$ appears twice in the decomposition, then the morphism of
$\mathcal{S}$ that exchanges the two copies of $A_i \otimes B^i$ is not trivial, but it commutes with
$A$ and $B$. This is a contradiction.

The classical example of application of this theorem is for the action of $U(n)$ on
$[1]^{\otimes L}$. In this case, we have seen that the algebra of morphisms that commute with
$U(n)$ is the algebra given by oriented diagrams with all arrows pointing up. Since all arrows
are pointing up, no contractions are possible and the algebra of diagrams is isomorphic to the
symmetric group $S_L$. We find the decomposition
\begin{align}
\label{eq:159}
[1]^{\otimes L} \underset{U(n) \times \mathcal{S}_L}= \bigoplus_{\lambda, |\lambda|=L, \ell(\lambda) \leq n}
\lambda^{U(n)} \otimes \lambda^{S_L} \ ,
\end{align}
where $\lambda^{U(n)} = \lambda \overline{[ \, ]}$ is the fully covariant irreducible representation of
$U(n)$ indexed by the Young diagram $\lambda$, $\lambda^{S_L}$ is the Specht module associated with
$\lambda$, and the sum is over all distinct Young diagrams with $L$ boxes and at most $n$ rows.

\subsubsection{The Walled-Brauer algebra}

The transfer matrix of the $PSU(n)$ model, built from the transfer matrices of \eqref{eq:109},
commutes with the action of $U(n)$ on the space of states \eqref{eq:100} in which $U(n)$ acts
alternatively in the fundamental and its dual:
\begin{align}
\label{eq:160}
\mathcal{S} = \left([1] \otimes \overline{[1]}\right)^{\otimes L} \ .
\end{align}
This makes sense for $n$ generic as an object in $\widetilde{\operatorname{Rep}}\, U(n)$. The
morphisms that commute with the action of $U(n)$ are oriented diagrams as described around
\eqref{eq:153}, with top and bottom rows of $2L$ alternating up and down sites. Since the order
of sites does not matter, it is sometimes convenient to represent them instead as diagrams with
top and bottom rows made of $L$ up sites followed by $L$ down sites, as in \eqref{eq:153}. The
algebra formed by such diagrams is called the Walled-Brauer algebra $\mathcal{B}_{L, L}(n)$; the wall
separates the up and down sites, which through-lines cannot cross but arches must cross:
\begin{align}
\label{eq:161}
  \tikzsetnextfilename{wbdiag}
  \begin{tikzpicture}[scale=0.6]
    \draw[>->] (0, 0) to[out=90, in=-90] (1, 2);
    \draw[>->] (1, 0) to[out=90, in=-90] (0, 2);
    \draw[>->] (2, 0) to[out=90, in=90] (5, 0);
    \draw[<-<] (2, 2) to[out=-90, in=-90, looseness=1.5] (3, 2);
    \draw[dashed] (2.5, -0.2) -- (2.5, 2.2);
    \draw[>->] (4, 2) to[out=-90, in=90] (3, 0);
    \draw[>->] (5, 2) to[out=-90, in=90] (4, 0);
  \end{tikzpicture}
\quad .
\end{align}
The irreducible modules of the Walled-Brauer algebra can be constructed very similarly to
the representations $\mathcal{W}_{(r, s)}$ of the periodic Temperley--Lieb algebra introduced in
section \ref{subsec: repTL}. The idea is to construct modules from oriented link patterns with
labelled defects and with crossings allowed, for instance
\begin{align}
\label{eq:162}
  \tikzsetnextfilename{lpwbdiag}
  \begin{tikzpicture}[scale=0.6]
    \draw[<-<] (0, 0) to[out=-90, in=-90] (4, 0);
    \draw[<-<] (1, 0) to[out=-90, in=-90] (3, 0);
    \draw[<-] (-1, 0) -- (-1, -1.5) node[below]{$_1$};
    \draw[<-] (2, 0) -- (2, -1.5)node[below]{$_2$};
    \draw[>-] (5, 0) -- (5, -1.5)node[below]{$_1$};
    \draw[>-] (6, 0) -- (6, -1.5)node[below]{$_2$};
    \draw[dashed] (2.5, 0.2) -- (2.5, -1.7);
\end{tikzpicture}
\quad .
\end{align}
Let us denote
\begin{align}
  \tilde d_p^L = \{ \text{link patterns with $2L$ sites, } p \text{ labeled up and }
  p \text{ labeled down defects}\} \quad .
\end{align}
The commutant of the action of $\mathcal{B}_{L, L}(n)$ on $B^L_p =
\operatorname{Span}(\tilde d_p^L)$ is exactly the group $S_p \times S_p$ which acts by permuting
the labels of the up defects between themselves, and the down defects between themselves. Thus,
by Schur-Weyl duality we can decompose
\begin{align}
\label{eq:165}
B^L_{p} = \bigoplus_{\lambda, \mu} \mathcal{B}^L_{\lambda\bar\mu} \otimes (\lambda^{S_p}\otimes\mu^{S_p}) \ .
\end{align}
The modules $\mathcal{B}^L_{\lambda\bar\mu}$ are the irreducible representations of
the Walled-Brauer algebra. Diagrammatically, denoting $d_p^L$ the set of diagrams in $\tilde
d^L_p$ without the labels, the modules $\mathcal{B}^L_{\lambda\bar\mu}$ can be described as
\begin{align}
\label{eq:166}
\mathcal{B}^L_{\lambda\bar\mu} = \operatorname{Span}(d^L_{|\lambda|}) \otimes_{S_p \times S_p} (\lambda^{S_{|\lambda|}} \otimes \mu^{S_{|\mu|}}) \ .
\end{align}
The tensor product over $S_p \times S_p \subset \mathcal{B}_{L, L}(n)$ means that diagrams carry additional labels on
the up and down arrows, which transform in irreducible representations of the subalgebra
$S_p \times S_p$ if the defect lines are permuted by the action of the algebra. For instance, in
$\mathcal{B}^4_{[1^2]\overline{[2]}}$,
\begin{align}
\label{eq:167}
  \tikzsetnextfilename{B4122}
  \begin{tikzpicture}[scale=0.6]
    \draw[<-] (-1, 0) -- (-1, -1.5);
    \draw[<-<] (0, 0) to[out=-90, in=-90] (3, 0);
    \draw[<-] (2, 0) -- (2, -1.5);
    \draw[<-<] (1, 0) to[out=-90, in=-90] (4, 0);
    \draw[>-] (5, 0) -- (5, -1.5);
    \draw[>-] (6, 0) -- (6, -1.5);
    \draw[dashed] (2.5, -1.7) -- (2.5, 2.2);
    \draw[->] (0, 0) -- (0, 2);
    \draw[->] (1, 0) -- (1, 2);
    \draw[->] (-1, 0) to[out=90,in=-90] (2, 2);
    \draw (2, 0) to[out=90,in=90] (3, 0);
    \draw[<-<] (-1, 2) to[out=-90,in=-90, looseness=0.7] (4, 2);
    \draw[-<] (4, 0) to[out=90, in=-90] (3, 2);
    \draw[-<] (5, 0) to[out=90, in=-90] (5, 2);
    \draw[-<] (6, 0) to[out=90, in=-90] (6, 2);
\end{tikzpicture}
  \quad = \quad - \quad
  \tikzsetnextfilename{B41222}
  \begin{tikzpicture}[scale=0.6]
    \draw[<-<] (0, 0) to[out=-90, in=-90, looseness=0.7] (5, 0);
    \draw[<-<] (2, 0) to[out=-90, in=-90] (4, 0);
    \draw[<-] (1, 0) -- (1, -1.5);
    \draw[dashed] (3.5, -1.7) -- (3.5, 0.2);
    \draw[<-] (3, 0) -- (3, -1.5);
    \draw[>-] (6, 0) -- (6, -1.5);
    \draw[>-] (7, 0) -- (7, -1.5);
  \end{tikzpicture}
\quad ,
\end{align}
where the minus sign comes from the fact that the two left defects which transform
in $[1^2]$ are permuted by the action of the diagram.

We can now write the bimodule decomposition of the space of \eqref{eq:160}:
\begin{align}
\label{eq:168}
  \mathcal{S} = \left( [1] \otimes \overline{[1]} \right)^{\otimes L}
  \underset{\mathcal{B}_{L, L}(n) \times U(n)}= \bigoplus_{\lambda\bar\mu} \mathcal{B}^L_{\lambda\bar\mu} \otimes \lambda\bar\mu \ .
\end{align}
This decomposition generalises the decomposition \eqref{eq:159} to the case of
mixed tensors with $L$ covariant and $L$ contravariant indices.

\subsubsection{The Brauer algebra}

In the case of $O(n)$, the space of morphisms of $[1]^{\otimes L}$ which commute with $O(n)$ is formed
of diagrams between two rows of unoriented sites. They form an algebra called the Brauer
algebra, which we denote $\mathcal{B}_L(n)$. Irreducible representations of the Brauer algebra are made of
link patterns with crossings, whose defects carry a representation $\lambda^{S_p}$ of the group of
permutations of the defects. We denote them $\mathcal{B}_{\lambda}^L$. The bimodule decomposition of the product
of fundamental representations is
\begin{align}
\label{eq:169}
[1]^{\otimes L} = \bigoplus_{\lambda} \mathcal{B}_{\lambda}^L \otimes
\lambda^{S_{|\lambda|}} \ .
\end{align}

\subsubsection{The partition algebra}

In the case of the symmetric group $S_Q$, the space of morphisms that commute with $S_Q$ on
$(\mathbb{C}^Q)^{\otimes L}$ is the partition algebra $\mathcal{P}_L(Q)$ \cite{mar91}. The partition algebra is generated
by diagrams, which represent the connectivity between the points of their two rows, for
instance,
\begin{align}
\label{eq:170}
  \tikzsetnextfilename{partdiag}
  \begin{tikzpicture}[scale=0.7]
    \foreach \i in {0, 1, 2, 3, 4}{
      \node[bullet] at (\i, 0) {};
      \node[bullet] at (\i, 2) {};
    }
    \draw (0, 0) to[out=90, in=-90] (2, 2);
    \draw (0, 0) to[out=70, in=110, looseness=1.5] (1, 0);
    \draw (1, 0) to[out=70, in=110, looseness=1.5] (2, 0);
    \draw (3, 0) to[out=90, in=-90] (0, 2);
    \draw (2, 2) to[out=-90, in=-90] (3, 2);
\end{tikzpicture}
\end{align}
Representations of the partition algebra are spanned by diagrams with $p$ bottom
sites and $L$ top sites, and the defects carry a label which transforms in the Specht module
$\lambda^{S_{|\lambda|}}$ under the action of the symmetric group that permutes them. We denote
them as $\mathcal{P}_{\lambda}^L$. The bimodule decomposition is
\begin{align}
\label{eq:5}
  (\mathbb{C}^Q)^{\otimes L} \underset{\mathcal{P}_L \times S_Q}= \bigoplus_{0 \leq |\lambda| \leq L} \mathcal{P}_{\lambda}^L \otimes \lambda_Q \
\end{align}
where $\lambda_Q$ is a simple object in the category $\widetilde{\operatorname{Rep}}\,S_Q$,
corresponding for $Q \in \mathbb{N}$ to the Specht module $[Q-|\lambda|, \lambda]^{S_Q}$ as explained above equation \eqref{eq:230}.

\subsection{Decomposition under Temperley--Lieb algebras}
\label{subsec: branching}

The bimodule decompositions of the spaces of states of the $PSU(n)$, $O(n)$ and Potts models
obtained in section \ref{subsec: bimodglob} are expressed in terms of modules of non-planar
diagram algebras, the Walled-Brauer, Brauer and partition algebras. However, the transfer
matrices $T$ for each of these models are elements of Temperley--Lieb subalgebras of these
algebras, the $JTL_L(n), uJTL_L(n)$ and Potts-Temperley--Lieb $PTL_L(Q)$ algebras.

Imagine preparing the system in a given state $| v \rangle \in \mathcal{B}_{\lambda}^L$. After iterating the transfer
matrix a large number of times, we will get a vector close to the eigenvector of highest
eigenvalue of the transfer matrix in the module of the Temperley--Lieb algebra containing
$| v \rangle$, which we call the leading eigenvector. Thus, we see that two states
$v \in \mathcal{B}_{\lambda}^L$ will lead to the same state after iterating the transfer matrix if and only if
they are in the same module of the Temperley--Lieb algebra. The Walled-Brauer, Brauer and
partition algebras are thus not physically relevant; two states in the same module of these
algebras but in different modules of their planar subalgebra are physically unrelated.

The decomposition of the space of states which captures the physical properties of the loop
model is thus not the decomposition under the mutually centralising actions of the global
symmetry and the non-planar algebra. We must decompose the spaces of states under the actions of
the Temperley--Lieb algebra, and its commutant. In this section, we obtain this decomposition
for the $PSU(n)$, $O(n)$ and Potts models. The cases of the $O(n)$ and Potts model were first
treated in \cite{jrs22}, and the case of the $PSU(n)$ model in \cite{rjrs24}.

\subsubsection{Branching \texorpdfstring{$\mathcal{B}_{L, L}(n) \downarrow
JTL_L(n)$}{Walled-Brauer to JTL}}

The planar subalgebra of the Walled-Brauer algebra with alternating fundamental and
anti-fundamental representations on the lattice sites is the Jones--Temperley--Lieb algebra, which
we introduced below \eqref{eq:122}.

Given the bimodule decomposition \eqref{eq:168}, obtaining the decomposition under the action of
the Temperley--Lieb algebra becomes an exercise in representation theory; indeed, if we can find
integers $c^{\lambda\bar\mu}_{(r, s)} \in \mathbb{N}$ such that
\begin{align}
\label{eq:163}
\mathcal{B}_{\lambda\bar\mu}^L \underset{JTL_L(n)}= \bigoplus_{(r, s)}
c^{\lambda\bar\mu}_{(r, s)} \mathcal{W}^L_{(r, s)} \ ,
\end{align}
then \eqref{eq:168} gives
\begin{align}
\label{eq:164}
\left( [1] \otimes \overline{[1]} \right)^{\otimes L}\underset{JTL_L(n) \times U(n)}=
\bigoplus_{(r, s)} \mathcal{W}_{(r, s)} \otimes \Omega_{(r, s)} \ , \quad \Omega_{(r, s)} =
\bigoplus_{\lambda\bar\mu} c^{\lambda\bar\mu}_{(r, s)} \lambda\bar\mu \ ,
\end{align}
which is the decomposition of the spin chain under the action of the $JTL_L(n)$
algebra.

A numerical study done in \cite[Appendix B]{jrs22} shows in the similar situation for the $O(n)$
model, that the branching coefficients $c^{\lambda\bar\mu}_{(r, s)}$ do not depend on the spin
chain length, as long as $L \geq r$ such that the representation $\mathcal{W}_{(r, s)}$ exists
on $L$ sites. This should be possible to prove from first principles, but we will take this
observation as a conjecture. We will provide further evidence of the validity of this conjecture
by comparing the coefficients $c^{\lambda\bar\mu}_{(r, s)}$ with the expression \eqref{eq:209}
in section \ref{sec: coulomb gas}.

Because the coefficients $c^{\lambda\bar\mu}_{(r, s)}$ are independent of $L$, it is enough to
pick the lowest value of $L$ such that $\mathcal{W}^L_{(r,s)}$ exists, namely $L=r$. The space
$\mathcal{W}^r_{(r, s)}$ has a single link pattern $p^r_r$, with $2r$ alternating up and down
defects. Thus,
\begin{enumerate}
\item\label{item:1} $\mathcal{W}^r_{(r, s)}$ is annihilated by all generators $e_i$: $e_i \mathcal{W}_{(r, s)}^r = 0$,
\item\label{item:2} the translation $u^2$ acts on $\mathcal{W}^r_{(r, s)}$ as $u^2 \mathcal{W}_{(r, s)}^r = e^{2 i \pi
    s} \mathcal{W}^r_{(r, s)}$.
\end{enumerate}
This shows that $c^{\lambda\bar\mu}_{(r, s)}$ is equal to the dimension of the space of vectors
in $\mathcal{B}_{\lambda\bar\mu}^r$ satisfying \ref{item:1} and \ref{item:2}:
\begin{align}
\label{eq:223}
  c^{\lambda\bar\mu}_{(r, s)} = \dim \left( \mathcal{W}^r_{(r, s)} \cap \bigcap_{i=1}^r \operatorname{ker} e_i
  \cap \operatorname{ker} (u^2 - e^{2 i \pi s}) \right) \ .
\end{align}
We now propose a combinatorial formula to count this dimension.

First, notice that a link pattern $p$ in which two neighbouring sites $i$ and $i+1$ are
connected by an arch is not annihilated by $e_i$. Thus, the space of link patterns satisfying
\ref{item:1} is the span of link patterns in which no two neighbouring sites are connected by an
arch. We denote
\begin{align}
  \ell^r_{|\lambda|} = \{& \text{ link patterns with no neighbouring sites connected } \nonumber\\
  & \quad \text{and with } |\lambda| \text{ pairs of up and down defects } \} \ .
\end{align}
Recall from \eqref{eq:166} that $\mathcal{B}_{\lambda\bar\mu}^L$ is a space of link patterns
whose defects carry a representation of $S_p \times S_p$. In particular, the subspace of vectors of
$\mathcal{B}_{\lambda\bar\mu}^r$ annihilated by the $e_i$ is
\begin{align}
\label{eq:172}
B^{0, \lambda\bar\mu}_r = \operatorname{Span} (\ell^r_{|\lambda|} ) \otimes_{S_p
\times S_p} (\lambda \otimes \mu) \ .
\end{align}
According to point \ref{item:2}, the branching coefficient $c^{\lambda\bar\mu}_{(r, s)}$ is the
dimension of the eigenspace of $u^2$ for the eigenvalue $e^{2 i \pi s}$ inside of
$B^{0, \lambda\bar\mu}_r$.

The action of $u^2$ splits the diagrams in $\ell^r_{|\lambda|}$ into orbits. For instance in $\ell^4_3$
there are two orbits, each of length 4:
\begin{align}
  \label{eq:183}
  \tikzsetnextfilename{orbitsell43}
  \begin{tikzpicture}[scale=0.7]
    \draw[>->] (1, 0) to[out=90, in=-90] (2, 2);
    \draw[<-<] (2, 0) to[out=90, in=-90] (1, 2);
    \draw[>->] (3, 0) to[out=90, in=-90] (4, 2);
    \draw[<-<] (4, 0) to[out=90, in=-90] (5, 2);
    \draw[>->] (5, 0) to[out=90, in=-90] (6, 2);
    \draw[<-<] (6, 0) to[out=90, in=-90] (7, 2);
    \draw[<-<] (0, 2) to[out=-90, in=-90, looseness=0.7] (3, 2);
  \end{tikzpicture}
  \quad , \quad
  \tikzsetnextfilename{orbitsell432}
  \begin{tikzpicture}[scale=0.7]
    \draw[>->] (1, 0) to[out=90, in=-90] (2, 2);
    \draw[<-<] (2, 0) to[out=90, in=-90] (1, 2);
    \draw[>->] (3, 0) to[out=90, in=-90] (4, 2);
    \draw[<-<] (4, 0) to[out=90, in=-90] (3, 2);
    \draw[>->] (5, 0) to[out=90, in=-90] (6, 2);
    \draw[<-<] (6, 0) to[out=90, in=-90] (7, 2);
    \draw[<-<] (0, 2) to[out=-90, in=-90, looseness=0.4] (5, 2);
  \end{tikzpicture}
  \quad .
\end{align}
Let us focus on a link pattern $d \in \ell^r_{|\lambda|}$ whose orbit under $u^2$ has length
$\omega$. When acting on
$d \otimes_{S_p \times S_p} (\lambda \otimes \mu) \in B_{L,L}^{\lambda\bar\mu}$, since
$(u^2)^\omega$ leaves the link pattern invariant, the action of $(u^2)^{\omega}$ reduces to a pair of
cyclic permutation $(\sigma,\sigma) \in S_p \times S_p$ of the $\uparrow$ defects between themselves, and the
$\downarrow$ defects between themselves. The permutation $\sigma$ has the same order as
$(u^2)^\omega$, i.e. $r/\omega$. The dimension of the eigenspace $e^{2i \pi s}$ of $u^2$ inside the subspace
generated by this orbit is thus equal to the multiplicity of the representation $Z_s = e^{i \pi s}$ (see above
\eqref{eq:106}) of $\mathbb{Z}_{r / \omega}$ inside the Specht module $S_r$. This multiplicity can be deduced
from the branching $S_r \downarrow \mathbb{Z}_r$, which has a known combinatorial expression \cite{ste89}:
\begin{align}
\label{eq:173}
\lambda \underset{\mathbb{Z}_r}= \bigoplus_{T \in T_{\lambda}}
Z_{\frac{\operatorname{ind}(T)}{r}} \ .
\end{align}
In this formula, $T_{\lambda}$ is the set of standard Young tableaux of shape
$\lambda$, i.e. the set of possible numberings of the boxes of $\lambda$ with numbers $1, \dots,
|\lambda|$ such that rows and columns are increasing. The number $\operatorname{ind}(T)$ is
combinatorial quantity called the \href{https://en.wikipedia.org/wiki/Young_tableau}{major index
of the tableau}. It is the sum of the descents of the tableau, where an integer $k$ is a descent
if $k+1$ appears in a row strictly below $k$.

From \eqref{eq:173}, we immediately deduce
\begin{align}
\label{eq:174}
\lambda \underset{\mathbb{Z}_{r/\omega}} = \bigoplus_{T \in T_{\lambda}}
Z_{\frac{\omega}{r} \operatorname{ind}T} \ ,
\end{align}
since irreducible representations of $\mathbb{Z}_r$ restrict to irreducible
representations of $\mathbb{Z}_{r/\omega}$. Lastly, recall that $(u^2)^{\omega}$ acts as a pair
of cyclic permutations $(\sigma, \sigma)$ on an orbit of length $\omega$, thus if $(\sigma,
\sigma')$ acts as $(e^{2 i \pi s}, e^{2 i \pi s'})$, $(u^2)^{\omega}$ acts as $e^{2 i \pi (s +
s')}$. We deduce the following branching rule:
\begin{align}
\label{eq:175}
\lambda \otimes \mu = \bigoplus_{T \in T_{\lambda}, T' \in T_{\mu}}
Z_{\frac{\omega}{r} (\operatorname{ind}T + \operatorname{ind}T')} \ .
\end{align}
We arrive at the following result for the multiplicity $c^{\lambda\bar\mu,
\omega}_{(r, s)}$ of the eigenvalue $s$ inside the space generated by an orbit of length
$\omega$:
\begin{align}
\label{eq:176}
 c^{\lambda\bar\mu, \omega}_{(r, s)} = \# \left\{ (T, T') \in T_{\lambda}
\times T_{\mu}, \ \operatorname{ind}T + \operatorname{ind}T' = rs \ \operatorname{mod} r / \omega \right\} \ .
\end{align}
Finally, to obtain the branching coefficients $c^{\lambda\bar\mu}_{(r, s)}$ there
remains to sum over orbits in $\ell^r_{|\lambda|}$. Calling $\mathcal{O}^r_{|\lambda|}$ the set
of orbits of $u^2$ in $\ell^r_{|\lambda|}$ and $\omega(o)$ the length of an orbit $o \in
\mathcal{O}^r_{|\lambda|}$, we arrive at
\begin{align}
  \label{eq:177}
 c^{\lambda\bar\mu}_{(r, s)} = \sum_{o \in \mathcal{O}^r_{|\lambda|}}
c^{\lambda\bar\mu, \omega(o)}_{(r, s)} \ .
\end{align}
Let us give a few examples.
\begin{itemize}
\item For $r=1$, $\mathcal{O}^0_1 = \emptyset$ since the only link pattern with no defects has
two neighbouring sites connected, so $\ell^0_0 = \emptyset$. And $\mathcal{O}^1_1$ contains a
single orbit, of length 1, because there is a single link pattern with two sites and two
defects, so $c_{(1, 0)}^{[1]\overline{[1]}} = 1$.
\item For $r=2$, $\mathcal{O}^0_2$ and $\mathcal{O}^1_2$ are empty, so we find $c^{[\,]}_{(2,
s)} = c^{[1]\overline{[1]}}_{(2, s)} = 0$. And $\mathcal{O}^2_2$ has a single orbit of length
2. There are four possibilities for $\lambda\bar\mu \in
\{[2]\overline{[2]},[11]\overline{[11]},[2]\overline{[11]},[11]\overline{[2]}\}$. In each case
there is a single standard tableau, and $\operatorname{ind}[2] = 0$, $\operatorname{ind}[1^2] =
1$. Thus we find
  \begin{subequations}
    \begin{align} &c^{[2]\overline{[2]}}_{(2,0)} = c^{[11]\overline{[11]}}_{(2,0)} = 1, \quad
c^{[2]\overline{[2]}}_{(2,1/2)} = c^{[11]\overline{[11]}}_{(2,1/2)} = 0 \ , \\
&c^{[2]\overline{[11]}}_{(2,1/2)} = c^{[11]\overline{[2]}}_{(2,1/2)} = 1, \quad
c^{[2]\overline{[11]}}_{(2,0)} = c^{[11]\overline{[2]}}_{(2,0)} = 0 \ .
    \end{align}
  \end{subequations}
\item For $r=3$, $\mathcal{O}^3_3$ has a single orbit of length 3. Young tableaux for the
diagrams $[3]$ and $[1^3]$ have indices $\operatorname{ind}[3] = 0$, $\operatorname{ind}[1^3] =
2$. The diagram $[21]$ has two standard tableaux:
\begin{align}
\label{eq:179}
  \tikzsetnextfilename{tableau1}
  \begin{tikzpicture}[scale=0.6]
    \draw (0, 0) grid (2, -1);
    \draw (0, -1) rectangle (1, -2);
    \node at (0.5, -0.5) {1};
    \node at (1.5, -0.5) {2};
    \node at (0.5, -1.5) {3};
  \end{tikzpicture}
  \quad , \qquad
  \tikzsetnextfilename{tableau2}
  \begin{tikzpicture}[scale=0.6]
    \draw (0, 0) grid (2, -1);
    \draw (0, -1) rectangle (1, -2);
    \node at (0.5, -0.5) {1};
    \node at (1.5, -0.5) {3};
    \node at (0.5, -1.5) {2};
  \end{tikzpicture}
\end{align}
both of which have their major index equal to 1. We deduce for instance
  \begin{subequations}
    \begin{align}
      \label{eq:178}
&c^{[2]\overline{[2]}}_{(2,0)} = c^{[11]\overline{[11]}}_{(2,0)} = 1 ,
c^{[2]\overline{[11]}}_{(2,1/2)} = c^{[11]\overline{[2]}}_{(2,1/2)} = 1 \ , \\
&c^{[3]\overline{[3]}}_{(3,s)} = \delta_{s,0}, \quad c^{[3]\overline{[21]}}_{(3,s)} =
\delta_{s,1/3} + \delta_{s,2/3} \ , \\ &c^{[21]\overline{[21]}}_{(3,s)} = 2\delta_{s,0} +
\delta_{s,1/3} +\delta_{s,2/3} \ .
    \end{align}
  \end{subequations}
\item As a last example let us compute $c^{[3]\overline{[21]}}_{(4,0)}$. Since $[3]$ has index
0, and both tableaux of shape $[21]$ have index 1 \eqref{eq:179}, only $c^{[3][21], 4}_{(4, 0)}$
is non-zero. The set $\ell^4_3$ has only the two orbits of \eqref{eq:183}.
This gives $c^{[3]\overline{[21]}}_{(4,0)} = 2 c^{[3]\overline{[21]}, 4}_{(4, 0)}
= 4$.
\end{itemize}
The representations $\Omega_{(r, s)}$ satisfy
\begin{subequations}
  \begin{align}
    \label{eq:Omrs+1}
    \Omega_{(r,s+1)} = \Omega_{(r,s)}\ ,
  \end{align}
  because the modules $\mathcal{W}_{(r, s)}$ for the $JTL_L(n)$ algebra only depend on $s$ via
  $e^{2 i \pi s}$. Moreover,
  \begin{align}
    \label{eq:Omr-s}
    \Omega_{(r,-s)} = \Omega_{(r,s)} \ ,
  \end{align}
  because the automorphism $u^2 \to u^{-2}$ of $uJTL_L(n)$ maps $s \to -s$.
\end{subequations}
This allows us to restrict our attention to values $s\in \frac{1}{r}\mathbb{Z}\cap [0, \frac12]$ of the second
Kac index, for which we display the first 6 examples of $\Omega_{(r, s)}$ by increasing values of
$r$ then $s$:
\begin{subequations}\label{eq:Om} \allowdisplaybreaks
\begin{align} \Omega_{(1,0)} & = [1]\overline{[1]},\label{eq:Om10}\\ \Omega_{(2,0)} & =
[2]\overline{[2]}+[1^2]\overline{[1^2]},\label{eq:Om20}\\ \Omega_{(2,\frac{1}{2})} & =
[2]\overline{[1^2]}+[1^2]\overline{[2]},\label{eq:Om21/2}\\ \Omega_{(3,0)} & =
[3]\overline{[3]}+[3]\overline{[1^3]}+[1^3]\overline{[3]}+2[21]\overline{[21]}+[2]\overline{[2]}+[2]\overline{[1^2]}+[1^2]\overline{[2]}+[1^3]\overline{[1^3]}
\nonumber\\ &\quad +[1^2]\overline{[1^2]}+[1]\overline{[1]}+[\,]\overline{[\,]},\label{eq:Om30}\\
\Omega_{(3,\frac{1}{3})} & =
[3]\overline{[21]}+[21]\overline{[3]}+[21]\overline{[21]}+[2]\overline{[2]}+[21]\overline{[1^3]}+[1^3]\overline{[21]}+[2]\overline{[1^2]}+[1^2]\overline{[2]}\nonumber\\
&\quad +[1^2]\overline{[1^2]}+[1]\overline{[1]},\label{eq:Om31/3}\\ \Omega_{(4,0)} & =
[4]\overline{[4]}+[4]\overline{[2^2]}+[2^2]\overline{[4]}+[4]\overline{[21^2]}+[21^2]\overline{[4]}+3[31]\overline{[31]}+2[3]\overline{[3]}
\nonumber\\ &\quad
+[31]\overline{[2^2]}+[2^2]\overline{[31]}+2[31]\overline{[21^2]}+2[21^2]\overline{[31]}
+[31]\overline{[1^4]}+[1^4]\overline{[31]} \nonumber\\
&\quad+2[2^2]\overline{[2^2]}+[2^2]\overline{[21^2]}+[21^2]\overline{[2^2]}+3[21^2]\overline{[21^2]}+[2^2]\overline{[1^4]}+[1^4]\overline{[2^2]}+[1^4]\overline{[1^4]}\nonumber\\
&\quad +2[3]\overline{[1^3]}+2[1^3]\overline{[3]}+8[21]\overline{[21]}
+4[21]\overline{[1^3]}+4[1^3]\overline{[21]}+2[1^3]\overline{[1^3]} \nonumber\\ &\quad
+6[2]\overline{[2]}+4[2]\overline{[1^2]} +4[1^2]\overline{[2]}
+6[1^2]\overline{[1^2]}+4[1]\overline{[1]}+2[\,]\overline{[\,]}.\label{eq:Om40}
\end{align}
\end{subequations}
These expressions were obtained by numerically implementing the combinatorial
formula \eqref{eq:176}, \eqref{eq:177}.

\subsubsection{Branching \texorpdfstring{$\mathcal{B}_L(n) \downarrow uJTL_L(n)$}{Brauer to uJTL}}

The computation of the branching rules $\mathcal{B}_L(n) \downarrow uJTL_L(n)$ was first done in \cite{jrs22} and
follows the same lines as for the branching rules $\mathcal{B}_{L, L}(n) \downarrow JTL_L(n)$. The result is
again coefficients $c^{\lambda}_{(r, s)}$ such that
\begin{align}
  \label{eq:180}
\mathcal{B}^L_{\lambda} = \bigoplus_{\lambda} c^{\lambda}_{(r, s)} \mathcal{W}_{(r, s)} \ .
\end{align}
The coefficients are given by
\begin{align}
  \label{eq:181}
c^{\lambda}_{(r, s)} = \sum_{o \in \mathcal{O}^r_{|\lambda|}} c^{\lambda, \omega(o)}_{(r, s)}, \quad c^{\lambda, \omega}_{(r, s)} =
\# \{ T \in T_{\lambda}, \operatorname{ind}(T) = rs \mod 2 r / \omega \} \ .
\end{align}
These coefficients allow us to write the decomposition \eqref{eq:169} as
\begin{align}
\label{eq:182}
[1]^{\otimes L} \underset{uJTL_L(n) \times O(n)}= \bigoplus_{(r, s)} \mathcal{W}_{(r, s)} \otimes \Lambda_{(r,
s)}, \quad \Lambda_{(r, s)} = \bigoplus_{\lambda} c^{\lambda}_{(r, s)} \lambda \ .
\end{align}
The first few examples of the representations $\Lambda_{(r, s)}$ are
\begin{subequations} \allowdisplaybreaks
\label{lxxx-all}
\begin{align} \Lambda_{(\frac12,0)} &= [1]\ , \label{lhz} \\ \Lambda_{(1,0)} &= [2]\ , \\ \Lambda_{(1,1)} &=
[1^2]\ , \label{loo} \\ \Lambda_{(\frac32,0)}&= [3]+[1^3]\ ,
\label{l320} \\ \Lambda_{(\frac32,\frac23)} &= [21]\ ,
\label{l3223} \\ \Lambda_{(2,0)}&= [4]+[2^2]+[21^2]+[2]+[\,]\ ,
\label{l20} \\ \Lambda_{(2,\frac12)}& = [31]+[21^2]+[1^2]\ , \\ \Lambda_{(2,1)} &= [31]+[2^2]+[1^4]+[2]\ ,
\label{l21} \\ \Lambda_{(\frac52,0)} &= [5]+[32]+2[31^2]+[2^21]+[1^5]+[3]+2[21]+[1^3]+[1]\ ,
\label{l520} \\ \Lambda_{(\frac52,\frac25)} &= [41]+[32]+[31^2]+[2^21]+[21^3]+[3]+2[21]+[1^3]+[1]\ ,
\\ \Lambda_{(3, 0)} &= [6]+2[42]+2[41^2]+[3^2]+2[321]+2[31^3]+2[2^3]+[2^21^2]+[21^4] \nonumber \\ & \quad
+2[4]+4[31]+4[2^2]+4[21^2]+2[1^4]+4[2]+2[1^2]+2[\,]\ ,
\label{l30} \\ \Lambda_{(3,\frac13)} &= [51]+[42]+2[41^2]+[3^2]+3[321]+[31^3]+2[2^21^2]+[21^4]
\nonumber \\ & \quad +[4]+5[31]+2[2^2]+5[21^2]+[1^4]+2[2]+4[1^2]\ , \\ \Lambda_{(3,\frac23)} &=
[51]+2[42]+[41^2]+3[321]+2[31^3]+[2^3]+[2^21^2]+[21^4] \nonumber \\ & \quad
+2[4]+4[31]+4[2^2]+4[21^2]+2[1^4]+4[2]+2[1^2]+[\,]\ , \\ \Lambda_{(3, 1)} &=
[51]+[42]+2[41^2]+2[3^2]+2[321]+2[31^3]+[2^3]+2[2^21^2]+[1^6] \nonumber \\ & \quad
+[4]+5[31]+2[2^2]+5[21^2]+[1^4]+2[2]+4[1^2]\ ,
\label{l310} \\ \Lambda_{(\frac72, 0)} &= [7]+2[52]+3[51^2]+2[43]+5[421]+2[41^3]+3[3^21]+3[32^2]
\nonumber \\ & \quad +5[321^2]+3[31^4]+2[2^31]+2[2^21^3]+[1^7]+2[5]+8[41]+10[32] \ , \nonumber \\ &
\quad +12[31^2]+10[2^21]+8[21^3]+2[1^5]+7[3]+14[21]+7[1^3]+5[1] \ , \\ \Lambda_{(\frac72, \frac27)} &=
[61]+2[52]+2[51^2]+2[43]+5[421]+3[41^3]+3[3^21]+3[32^2]+5[321^2] \nonumber \\ & \quad
+2[31^4]+2[2^31]+2[2^21^3]+[21^5]+2[5]+8[41]+10[32] \nonumber \\ & \quad
+12[31^2]+10[2^21]+8[21^3]+2[1^5]+7[3]+14[21]+7[1^3]+5[1]\ .
\end{align}
\end{subequations}

\subsubsection{Branching \texorpdfstring{$\mathcal{P}_L(Q) \downarrow PTL_{2L}(\sqrt Q)$}{partition algebra to Potts--Temperley--Lieb}}

The branching $\mathcal{P}_L(Q) \downarrow PTL_{2L}(\sqrt Q)$ was determined in \cite{jrs22}, by combinatorial
techniques close to the ones used for the case of the Walled-Brauer and Brauer algebras. The
result is coefficients $d^{\lambda}_{(r, s)}$ such that
\begin{align}
\label{eq:232}
\mathcal{P}_{\lambda}^L = \bigoplus d^{\lambda}_{(r, s)} \mathcal{W}_{(r, s)} \ ,
\end{align}
for any irreducible module $\mathcal{P}_{\lambda}^L$ of the partition algebra $\mathcal{P}_L(n)$. The coefficients
$d^{\lambda}_{(r, s)}$ are given by the combinatorial formula \cite[(5.24)]{jrs22}. These coefficients
allow us to write the decomposition \eqref{eq:5} as
\begin{align}
\label{eq:234}
(\mathbb{C}^Q)^{\otimes L} \underset{PTL_{2L}(n) \times S_Q}= \bigoplus_{(r, s)} \mathcal{W}_{(r, s)} \otimes \Xi_{(r, s)}, \quad
  \Xi_{(r, s)} = \bigoplus_{\lambda} d^{\lambda}_{(r, s)} \lambda_Q \ .
\end{align}
The representations $\Xi_{(r, s)}$ only depend on the greatest common divisor of $r$ and $rs$, and satisfy
\begin{align}
\label{eq:235}
\Xi_{(r, s+1)} = \Xi_{(r, s)} \ ,
\Xi_{(r, -s)} = \Xi_{(r, s)} \ .
\end{align}
The first few examples of $\Xi_{(r, s)}$ are:
\begin{align}
  \label{eq:236}
  \Xi_{(2, 0)} &= [2] \ , \\
  \Xi_{(2,\frac12)} &= [1^2] \ , \\
  \Xi_{(3, 0)} &= [3]+[1^3]  \ , \\
  \Xi_{(3,\frac13)} &= [21]  \ , \\
  \Xi_{(4, 0)} &= [4]+[2^2]+[21^2]+[3]+[21]+2[2]+[1]+[] \  , \\
  \Xi_{(4,\frac14)} &= [31]+[21^2]+[21]+[1^3]+[1^2] \ , \\
  \Xi_{(4,\frac12)} &= [31]+[2^2]+[1^4]+[3]+[21]+[2]+[1^2]+[1]\ , \\
  \Xi_{(5, 0)} &= [5]+[32]+2[31^2]+[2^21]+[1^5]+[4]+3[31]+2[2^2]+3[21^2]+[1^4] \nonumber \\ 
             & \quad +2[3]+4[21]+2[1^3]+2[2]+2[1^2]+[1] \ , \\
  \Xi_{(5,\frac15)} &= [41]+[32]+[31^2]+[2^21]+[21^3]+[4]+3[31]+2[2^2]+3[21^2]+[1^4] \nonumber \\ 
             & \quad +2[3]+4[21]+2[1^3]+2[2]+2[1^2]+[1] \ .
\end{align}

\subsubsection{Bimodule structure}

The decompositions \eqref{eq:164} and \eqref{eq:182} show that all states of the spin chain
which transform in a certain module $\mathcal{W}_{(r, s)}$ carry a representation
$G_{(r, s)} \in \{ \Omega_{(r, s)}, \Lambda_{(r, s)}, \Xi_{(r, s)} \}$ respectively for the $PSU(n)$, $O(n)$
and Potts models:
\begin{align}
\label{eq:107}
\mathcal{S} = \bigoplus_{(r, s)} \mathcal{W}_{(r, s)} \otimes G_{(r, s)} \ .
\end{align}
The representation $G_{(r, s)}$ describes how the states of this module transform under the
global symmetry group $G$. As representations of the global symmetry group, these
representations are not irreducible; we have obtained their decomposition into irreducible
representations by computing branching coefficients.

According to Schur-Weyl duality however, the representations $\Omega_{(r, s)}$,
$\Lambda_{(r, s)}$ are irreducible modules of the commutant algebra of the Temperley--Lieb algebras
$JTL_L(n)$, $uJTL_L(n)$ on the spin chain. This commutant algebra is known, it was determined in
\cite{rs07}. Let us note that neither the representations $\Omega_{(r, s)}$ nor the
$\Lambda_{(r, s)}$ close under the tensor product as representations of $PSU(n)$ and $O(n)$; for
instance
\begin{align}
\label{eq:22}
\Omega_{(1, 0)} \otimes \Omega_{(1, 0)} = [2][2]+[2][11]+[11][2]+[11][11]+2[1][1]+[][] \ ,
\end{align}
which cannot be obtained as a sum $\bigoplus_{(r, s)} m_{(r, s)} \Omega_{(r, s)}$ for any
set of nonnegative integers $m_{(r, s)}$.

It is conceivable that a different notion of the tensor product of irreducible representations
of the commutant algebras $\mathcal{U}_L(n), \mathcal{O}_L(n), \mathcal{S}_L(Q)$ of $JTL_L(n)$,
$uJTL_L(n)$ and $PTL_L(Q)$ could make their tensor products close. In the following we denote
these algebras as
\begin{align}
\label{eq:229}
\mathcal{G}_L(n) \in \{\mathcal{U}_L(n), \mathcal{O}_L(n), \mathcal{S}_L(Q=n^2)\}
\end{align}
when we want to make the discussion generic for all of these algebras.

In general, constructing a well-defined notion of tensor product for modules of an algebra is
possible if the algebra admits a coproduct; in Lie algebras for instance the coproduct is
$g \mapsto 1 \otimes g + g \otimes 1$, which describes how elements of the Lie algebra act on a tensor product
representation. The algebras which admit a coproduct as well as a few basic axioms are called
Hopf algebras, and their representation theory is quite well understood. However, no coproduct
is known in the case of the commutant algebras $\mathcal{G}_L(n)$. This makes it difficult to interpret
these as dynamical symmetry algebras. Nonetheless, we will see in chapter \ref{chap: correls}
that these algebras seem to be the right object to understand the operator product expansions of
the conformal field theory describing critical loop models.

\section{Critical exponents}\label{sec: coulomb gas}

In section \ref{sec: bimod}, we have learned that states of the spin chains for the $PSU(n)$,
$O(n)$ and Potts models can be described as link patterns transforming in a module $\mathcal{W}_{(r, s)}$
of a Temperley--Lieb algebra, and carrying an additional representation of the global symmetry
group $PSU(n)$, $O(n)$ or $S_Q$, which can alternatively be seen as an irreducible
representation of the algebra which centralises the action of the Temperley--Lieb algebra on the
spin chain.

This decomposition carries no information on the value of the critical exponents of the loop
models. We propose two methods for determining the critical exponents; first we show how they
can be obtained by numerical diagonalisation of the transfer matrix in subsection
\ref{subsec: numexp}. This allows us to explicitly associate a critical exponent to each
eigenstate of the transfer matrix. This approach is limited to the approximate determination
of the first few critical exponents. In subsection \ref{subsec: torpar}, we review the
computation of the torus partition functions of loop models first done in \cite{fsz87}, and
extend it to compute the torus partition function in presence of a defect line carrying an
element of the global symmetry group. This gives us an independent formula for the
decompositions \eqref{eq:164} and \eqref{eq:182} which, as we numerically check, agrees with the
decompositions found in \ref{sec: bimod}.

\subsection{Relation to the transfer matrix spectrum}
\label{subsec: numexp}

The transfer matrices with periodic boundary condition construct the space of configurations of
the loop models on the cylinder, see \eqref{eq:115}.
Since we have defined in \eqref{eq:38} the critical exponents for a system in the plane
geometry, in order to relate critical exponents to the eigenvalues of the transfer matrix we
must map the cylinder to the plane; if $w = x + i t$, with $x + L \sim x$ is the coordinate on the
cylinder, then $z = e^{\frac{2 i \pi w}{L}}$ is the coordinate on the plane.
\begin{align}
  \tikzsetnextfilename{cyl_plane}
  \begin{tikzpicture}[scale=1.0,>=stealth]
      \draw (-1,1.5) arc (180:360:1 and 0.35);
      \draw (1,1.5) arc (0:180:1 and 0.35);
      \draw (-1,-1.5) arc (180:360:1 and 0.35);
      \draw[dashed] (1,-1.5) arc (0:180:1 and 0.35);
      \draw (-1,1.5) -- (-1,-1.5);
      \draw (1,1.5) -- (1,-1.5);
      \draw[red] (-1,0.7) arc (180:360:1 and 0.35);
      \draw[red,dashed] (1,0.7) arc (0:180:1 and 0.35);
      \draw[red] (-1,-0.7) arc (180:360:1 and 0.35);
      \draw[red,dashed] (1,-0.7) arc (0:180:1 and 0.35);
      \draw[->] (-0.9, -1.9) arc (200:340:1 and 0.35);
      \node[below] at (0, -2.1) {$x \sim x + L$};
      \draw[->] (-1.3, -1.5) -- node[midway, left] {$t$} (-1.3, 1.5);
    \draw[|->,thick] (2,0) -- (4,0) node[midway,above] {$z=e^{\frac{2 i \pi w}{L}}$};
    \begin{scope}[shift={(8,0)}]
      \draw[->] (-2.2,0) -- (2.5,0) node[right] {$\Re z$};
      \draw[->] (0,-2.0) -- (0,2.2) node[above] {$\Im z$};
      \draw[thick,red] (0, 0) circle (0.4cm);
      \draw[thick,red] (0, 0) circle (1.3cm);
    \end{scope}
  \end{tikzpicture} \quad .
  \label{eq:243}
\end{align}

Inserting the change of variable in \eqref{eq:38} gives, assuming that the operator $\mathcal{O}$
transforms covariantly under the mapping (see chapter \ref{chap: correls}):
\begin{align}
\label{eq:184}
\left\langle \mathcal{O}(z) \mathcal{O}(0) \right\rangle = A e^{-\frac{2\pi}{L} (\Delta + \bar\Delta) t  - i \frac{2\pi}{L} (\Delta - \bar\Delta)x } \ .
\end{align}
On the other hand, this two-point function can be written in the transfer matrix formalism as
\begin{align}
\label{eq:185}
\left\langle \mathcal{O}(z) \mathcal{O}(0) \right\rangle = \frac{\langle \mathcal{O} | u^k T^M | \mathcal{O} \rangle}{\langle 0 | T^M | 0 \rangle} \ ,
\end{align}
where $| 0 \rangle$ is the ground state of the system, i.e. the eigenstate of $T$ of highest
eigenvalue in modulus, and $| \mathcal{O} \rangle = \mathcal{O} | 0 \rangle$ is the state created by the operator
$\mathcal{O}$. In general, the state $\mathcal{O}| 0 \rangle$ can have nonzero components in several irreducible modules
of the Temperley--Lieb algebra. At large distances, \eqref{eq:185} is dominated by the component
of $| \mathcal{O} \rangle$ on the eigenvector with the largest magnitude. We denote
$| V_i \rangle, \Lambda_i$ this eigenvector and its eigenvalue. When the transfer matrix commutes with the
translation $u$ the eigenvector $| V_i \rangle$ can be taken to also be an eigenvector of $u$, and we
denote its eigenvalue $e^{\frac{2 i \pi m_i}{L}}$. We obtain
\begin{align}
\label{eq:186}
\left\langle \mathcal{O}(z) \mathcal{O}(0) \right\rangle \underset{M \to \infty}\simeq \left( \frac{\Lambda_i}{\Lambda_0} \right)^M e^{\frac{2 i k m_i \pi}{L}} \ .
\end{align}
The relation \eqref{eq:186} is exact if $| \mathcal{O} \rangle$ is a common eigenvector of the transfer matrix
$T$ and the translation $u$. Comparing \eqref{eq:184} and \eqref{eq:186}, we see that the
conformal dimensions are related to the common spectrum of $T$ and $u$ as \cite{car84}
\begin{subequations}
  \label{eq:187}
  \begin{align}
    - \log \left( \frac{\Lambda_i}{\Lambda_0} \right) &= \frac{2\pi}{L} (\Delta + \bar \Delta) + o(L^{-2}) \\
    m_i &= \Delta - \bar \Delta \ .
    \label{eq:394}
  \end{align}
\end{subequations}
There are corrections in $\frac{1}{L}$ in \eqref{eq:187} because in reality, the
operators $\mathcal{O}$ which create eigenstates of the transfer matrix only become covariant with respect
to the mapping $w \mapsto z$ in the limit $L \to \infty$. Moreover, the second equation \eqref{eq:394} is
only true modulo $\frac12$, because of an anomaly in finite size \cite{cs23,afl91}.

It should be noted that the relations \eqref{eq:187} provide an efficient way to infer the set of critical exponents of a theory from the spectrum of its transfer matrix.

\subsection{Twisted torus partition functions}
\label{subsec: torpar}

Extracting critical exponents from the eigenvalues of the transfer matrix using \eqref{eq:187}
is a very generally applicable method, but which only allows to numerically compute the
lowest-lying conformal dimensions to a moderate precision. In the specific case of loop models, we
can derive exact expressions for the entire set of conformal dimensions by computing their torus
partition functions.

\subsubsection{Conformal dimensions from the torus partition function}

Before computing the torus partition function of loop models, we recall how the torus partition
function is related to the set of critical exponents. In the transfer matrix formalism, the
partition function is computed as in \eqref{eq:121}, which we reproduce here for convenience:
\begin{align}
\label{eq:199}
Z(k, L, M) = \operatorname{Tr}_{\mathcal{S}} u^k T^M \ .
\end{align}
We can decompose the trace over a basis of eigenstates of the transfer matrix. The transfer
matrix is an element of the Temperley--Lieb algebra which is self-adjoint with respect to the
bilinear form $\langle \cdot | \cdot \rangle$ defined above \eqref{eq:140}. Thus, we can find a basis of vectors
$\{ | v_{(r, s)}^i \rangle \}$ in which the transfer matrix is triangular, and where for fixed $(r, s)$, the
$\{ | v_{(r, s)}^i \rangle, i = 1, \dots, \dim \mathcal{W}_{(r, s)} \}$ form a basis of
$\mathcal{W}_{(r, s)}$, such that
$\left\langle v^i_{(r, s)} \middle| v^i_{(r, s)} \right\rangle \in \{0, \pm1\}$.
Using the scaling law \eqref{eq:187} for the eigenspectrum of $T$ and $u$, \eqref{eq:199} gives,
when $k, L, M \to \infty$ with $\frac{k + iM}{L} \to \tau$
\begin{align}
  Z (k, L, M)
  &\underset{\frac{k+iM}{L} \to \tau}\sim \Lambda_0^M \sum_{(r, s), i} \epsilon^{(r, s), i} \dim (G_{(r, s)}) e^{\frac{2 i \pi k}{L}(\Delta_{(r,s)}^i - \bar \Delta_{(r, s)}^i)}
    e^{- 2\pi \frac{M}{L} (\Delta_{(r, s)}^i + \bar\Delta_{(r, s)}^i)}  \nonumber \\
  &= \Lambda_0^M \sum_{(r, s), i} \epsilon^{(r, s), i} \dim (G_{(r, s)}) e^{2 i \pi \tau \Delta^i_{(r, s)}} e^{-2 i \pi \bar\tau \bar\Delta^i_{(r,
    s)}} \ ,
\label{eq:200}
\end{align}
where $\epsilon^{(r, s), i} = \left\langle v^i_{(r, s)} \middle| v^i_{(r, s)} \right\rangle \in \{ 0, \pm1 \}$.
The factor $\dim G_{(r,s)}$ in each term comes from the bimodule decomposition of section
\ref{sec: bimod}. We introduced the notation
\begin{align}
  G_{(r, s)} \in \{ \Omega_{(r, s)}, \Lambda_{(r, s)}, \Xi_{(r, s)} \}
\end{align}
for the representations of the global symmetry groups derived in section \ref{sec: bimod}, to
keep the discussion generic for the three models.

If we can explicitly compute the partition function as a function of $\tau$, we thus gain access to
the entire spectrum of conformal dimensions $\{ (\Delta_{(r, s)}^i, \bar \Delta_{(r, s)}^i) \}$, as well as
the dimensions $\dim G_{(r, s)}$, but not to the representations $G_{(r, s)}$ themselves. For
these, we need to introduce symmetry defects.

The computation is based on the so-called Coulomb gas construction. This
construction makes it possible to express some of the simplest correlation functions of loop
models, namely the torus partition function and sphere two-point functions, in terms of
correlation functions of a height field. In the continuum, this height field can be described by
a free bosonic theory, making it possible to analytically compute its correlations. We stress
that the mapping between the loops and the height field depends a lot on the geometry, and in
general higher-order correlation functions cannot be expressed in terms of the correlation
functions of the height field; that is, the field theory describing the height field is not the
same as the one describing the correlation functions of the loop models. Only the simplest
correlations coincide, namely the torus partition function and the sphere two-point functions.

In this section, we demonstrate how the mapping works in the case of the torus partition
function, and, following a method used in \cite{jrs22}, we extend the mapping to account for the
introduction of a global symmetry twist in the time-direction.

\subsubsection{Symmetry defect lines}

In \eqref{eq:93} we have introduced the notion of an operator inserting topological defect
line. On the torus, because of the non-trivial topology, such a line can exist on its own; in
the Potts, $O(n)$ and $PSU(n)$ models, this can be realised by changing the interactions along
one non-contractible cycle of the torus to be, respectively, $e^{x \, \delta_{gS_i, S_j}}$,
$1 + x \, S_i \cdot g S_j$, $1 + x \, \overline{S}_i \cdot g S_j$ \cite{afm20}. The partition functions
of the models on the torus in the presence of such a twist are called twisted partition
functions and denoted $Z(g)$. The modified interactions are not symmetric in $S_i, S_j$; they
are defined with the convention that the factor $g$ is always on the spin above the defect line.

The modified interactions along the defect line modify the weights of loops or clusters that
cross the defect line. The weight of contractible loops is unaffected; this is because 
contractible loops cross the defect line as many times going up as going down. Thus, the
integral over the spins is unchanged: for intance, for a small loop crossing the defect line
\begin{align}
  \tikzsetnextfilename{cldef}
  \begin{tikzpicture}[scale=0.7]
    \draw (0, 0) node[below left] {$_1$}
    -- ++(0:1)   node[below right] {$_2$}
    -- ++(60:1)  node[right] {$_3$}
    -- ++(120:1) node[above right] {$_4$}
    -- ++(180:1) node[above left] {$_5$}
    -- ++(240:1) node[left] {$_6$} -- cycle;
    \draw[dashed] (-1, 1.4) -- (2.2, 1.4);
    \draw[loops](0, 0) -- ++(0:1) -- ++ (60:1) -- ++ (120:1) -- ++(180:1) -- ++(240:1) -- cycle;
  \end{tikzpicture} \quad ,
\end{align}
the integral over the spins is
\begin{align}
\label{eq:193}
\int \prod_{i=1}^6 \mathrm{d}S_i (S_1 \cdot S_2) (S_2 \cdot S_3) (S_3 \cdot gS_4) (S_4 \cdot S_5)(gS_5 \cdot S_6) \ .
\end{align}
For $g\in O(n)$, the change of variables $S_4 \mapsto g^{-1} S_4, S_5 \mapsto g^{-1} S_5$ leaves the integral
invariant since $g^{-1} = g^T$, and shows that it is equal to
\begin{align}
  \label{eq:192}
  \tikzsetnextfilename{clnodef}
  \begin{tikzpicture}[scale=0.7]
    \draw (0, 0) node[below left] {$_1$}
    -- ++(0:1)   node[below right] {$_2$}
    -- ++(60:1)  node[right] {$_3$}
    -- ++(120:1) node[above right] {$_4$}
    -- ++(180:1) node[above left] {$_5$}
    -- ++(240:1) node[left] {$_6$} -- cycle;
    \draw[loops](0, 0) -- ++(0:1) -- ++ (60:1) -- ++ (120:1) -- ++(180:1) -- ++(240:1) -- cycle;
  \end{tikzpicture} \quad .
\end{align}
The weight of non-contractible loops that cross the defect line, on the other hand, is
modified. Take a non-contractible loop that winds $(m, m')$ times around the vertical and
horizontal directions. It can be deformed to cross the defect line exactly $m$ times, without
changing its weight, by the same argument as in \eqref{eq:193} above. Thus, after integrating
over the spins which are not at the end of an edge of the defect line, we end up with an
integral of the form
\begin{itemize}
\item In the $O(n)$ case:
  \begin{align}
    \int \prod_{i=1}^m \mathrm{d}S_i (S_1 \cdot g S_2) (S_2 \cdot S_3) (S_3 \cdot g S_4) \dots (S_m \cdot S_1) = \operatorname{Tr}g^m \ .
  \end{align}
  \item In the $PSU(n)$ case, if $m \neq 0$ there are two possibilities; either the
  non-contractible loop is on a cycle of the torus going up, or on a cycle going down:

\renewcommand{\ul}{ -- ++(-1,1)}
\renewcommand{\ur}{ -- ++(1,1)}
\renewcommand{\dl}{ -- ++(-1,-1)}
\renewcommand{\dr}{ -- ++(1,-1)}
\renewcommand{\CClattice}[2]{
\foreach \i in {0,2,...,#1}{
	\foreach \j in {1,3,...,#2}{
		\draw[midarrow] (\i,\j) -- (\i+1,\j+1);
		\draw[midarrow] (\i+1,\j+1) -- (\i+2,\j);
		\draw[midarrow] (\i+1,\j+1) -- (\i,\j+2);
		\draw[midarrow] (\i+2,\j+2) -- (\i+1,\j+1);
              }
            }
	\foreach \j in {1,3,...,#2} {
		\draw[midarrow] (-1,\j+1) -- (0,\j);
		\draw[midarrow] (0,\j+2) -- (-1,\j+1);
		\draw[midarrow] (#1+2,\j) -- (#1+3,\j+1);
		\draw[midarrow] (#1+3,\j+1) -- (#1+2,\j+2);
	}
}
\begin{align}
  \label{fig:CPloops}
  \tikzsetnextfilename{cploops}
  \begin{tikzpicture}[scale=0.65]
    \draw[loops] (0,1) \ur \ul \dl -- cycle;
    \draw[loops, blue] ($(2,1)+(-0.2,-0.2)$) -- (2,1) \ul \ur \ul \dl \ul \ur \ul \ur \dr \ur --++(-0.2,0.2) ;
    \node[anchor=south east] at (-0.5,6.5) {$_{\overline{[1]}}$};
    \draw[loops] (1,4) \ul \ur \dr -- cycle;
    \draw[loops] (3,2) \ur \ul \ur \ul \dl \dr \dl -- cycle;
    \draw[loops] ($(2,1)+(0.2,-0.2)$) -- (2,1) \ur \dr -- ++(-0.2,-0.2);
    \draw[loops] ($(4,1)+(0.2,-0.2)$) -- (4,1) \ur \dr -- ++(-0.2,-0.2);
    \draw[loops, blue] ($(6,1)+(0.2,-0.2)$) -- (6,1) \ur \ul \dl \ul \ur \dr \ur \ul \ur \ul -- ++(0.2,0.2);
    \node[anchor=south west] at (6.5,6.5) {$_{[1]}$};
    \draw[loops] ($(2,7)+(0.2,0.2)$) -- (2,7) \dr \ur -- ++(-0.2,0.2);
    \draw[loops] ($(4,7)+(0.2,0.2)$) -- (4,7) \dr \ur -- ++(-0.2,0.2);
    \draw[loops] (5,4) \ur \ul \dl --cycle;
    \node[align=center] at (2.5, -1) {A configuration of completely packed loops\\with $m=1,m'=0$.};
    \draw[dashed] (-3, 5.5) -- (9, 5.5) node[pos=0, above]{$g$};
    \CClattice{4}{5}
  \end{tikzpicture} \quad .
\end{align}
Non-contractible loops thus correspond to integrals of the form
\begin{align}
\label{eq:194}
\text{up defect:} \qquad &\int \prod_{i=1}^m \mathrm{d}S_i (\bar S_1 \cdot g S_2) (\bar S_2 \cdot S_3) (\bar S_3 \cdot
  gS_4) \dots (\bar S_m \cdot S_1) = \operatorname{Tr} g^m \\
\text{down defect:} \qquad &\int \prod_{i=1}^m \mathrm{d}S_i (\bar g \bar S_1 \cdot S_2) (\bar S_2 \cdot S_3) (\bar g
  \bar S_3 \cdot S_4) \dots (\bar S_m \cdot S_1) = \operatorname{Tr} \bar g^m \ .
\end{align}
Moreover, because loops are completely packed and the lattice has even size in both directions,
non-contractible loops necessarily come in pairs of up and down defects; each individual loop
thus effectively gets a weight
$\sqrt{\operatorname{Tr}g^m \operatorname{Tr}\bar g^m} = \sqrt{\operatorname{Tr}_{[1]\otimes \overline{[1]}}g^m}$.
\end{itemize}
In the Potts model, the presence of the defect line modifies the weight of non-contractible
clusters. Following the discussion above \eqref{eq:220}, we distinguish between contractible
clusters, clusters $A$ winding around both directions of the torus: $g(A) = 2$, and clusters
winding around only one direction: $g(A) = 0$. Any non-contractible cluster with $g(A)=0$ and
winding numbers $(m, m')$ gets its weight modified as
\begin{align}
\label{eq:197}
\sum_i \sum_{S_i=1}^Q \delta_{S_1, gS_2} \delta_{S_2, S_3} \delta_{S_3, gS_4} \dots \delta_{S_m, S_1} =
  \operatorname{Tr}_{\mathbb{C}^Q} g^m = \operatorname{Tr}_{[1] + [\,]}g^m \ ,
\end{align}
where we used the decomposition $\mathbb{C}^Q = [1] + [\,]$ into the standard and the trivial
representation. If the cluster has $g(A) = 0$, then it is surrounded by two loops which
effectively each get the weight $\sqrt{\operatorname{Tr}_{[1] + [\,]}g^m}$. Using the same
reasoning as in \eqref{eq:220}, we can split configurations according to the type of their
non-contractible clusters. Clusters with $g(A)=2$ get the weight
$\operatorname{Tr}_{[1]+[\,]}g$, which can be accounted for in the loop model following the same
reasoning as in \eqref{eq:220}. We arrive at
\begin{align}
\label{eq:237}
Z(Q, g) = Z(n, g) + \frac12 (\operatorname{Tr}_{[1]+[\,]} g^m - 1) Z_0(n) = Z(n, g) + \frac12
  \operatorname{Tr}_{[1]} g^m Z_0(n) \ ,
\end{align}
where $Z(Q, g)$ is the twisted partition function of the cluster model, $Z(n, g)$ the twisted
partition function of the loop mode and $Z_0(n)$ the partition function of the loop model in
which non-contractible loops have weight 0.

In summary, the defect line changes the weights of non-contractible loops to be
\begin{subequations}
  \begin{align}
    \label{eq:ncloopw}
    O(n): \qquad w          &= \operatorname{Tr}_{[1]} g^m \\
    PSU(n): \qquad w        &= \sqrt{\operatorname{Tr}_{[1]\otimes \overline{[1]}} g^m} \\
    \text{Potts: } \qquad w &= \sqrt{\operatorname{Tr}_{[1] + [\,]} g^m} \text{  or  } w = 0 \ .
  \end{align}
\end{subequations}

Contrary to partition functions, twisted partition functions are not modular invariant,
since modular transformations change the topology of the defect line.

In the presence of the defect line, the dimension $d_{(r, s)}$ is replaced by the character
$\chi_{G_{(r, s)}}(g) = \operatorname{Tr}_{G_{(r, s)}}(g)$. Since the character uniquely
characterises the representation, a closed-form formula for the twisted torus partition function
gives access to the representations $G_{(r, s)}$.

\subsubsection{Mapping to a height model}

A configuration of oriented loops on a planar lattice can be seen as the level lines of a height
field $\varphi$, with the convention that the height difference between the left and right sides of an
arrow is equal to a fixed quantity, conventionnally set to $\pi$:
\begin{align}
  \label{eq:189}
  \tikzsetnextfilename{hclatheight}
  \begin{tikzpicture}[scale=0.5,
    arr/.style={postaction={decorate}, decoration={
        markings, mark=at position 0.7 with {\arrow[black, thick, rounded corners=0pt]{>}}}},
    arrrev/.style={postaction={decorate}, decoration={
        markings, mark=at position 0.7 with {\arrow[black, thick, rounded corners=0pt]{<}}}}]
    \pgfmathsetmacro{\a}{1} 
    \foreach \row in {0,...,4} {
      \foreach \col in {0,...,5} {
        \pgfmathsetmacro{\x}{\col * 1.5}
        \ifodd\col
          \pgfmathsetmacro{\y}{\row * sqrt(3) + sqrt(3) / 2}
        \else
          \pgfmathsetmacro{\y}{\row * sqrt(3)} \fi \hexagon{\x}{\y} }
    }
    \pgfmathsetmacro{\y}{sqrt(3) / 2}
    \draw[arr, loops, rounded corners=4pt] (3.5, \y) \upr \rig \downr \rig
    \downr \downl \lef \upl \lef -- cycle;
    \draw[arr, loops, rounded corners=4pt] (2.5, -\y) \upl \upr \upl\upr \upl\upr \upl\upr \upl\upr \upl;
    \pgfmathsetmacro{\y}{sqrt(3) * 3.5}
    \draw[arrrev, loops, rounded corners=4pt, -latex] (3.5, \y) \upr \rig \upr \rig \upr
    \rig \downr \downl \downr \downl \downr \downl \lef \downl \lef \upl \lef \upl \upr -- cycle;
    \pgfmathsetmacro{\y}{sqrt(3) * 3}
    \draw[arr, loops, rounded corners=4pt] (5, \y) \upr \rig \downr \downl \lef -- cycle;
    \pgfmathsetmacro{\y}{sqrt(3) * 2}
    \draw[arrrev, loops, rounded corners=4pt] (-1, \y) \upr \rig \downr \downl \lef -- cycle;
    \pgfmathsetmacro{\y}{sqrt(3) * 3.5}
    \foreach \i in {0.5, 1.5, 2.5, 3.5, 4.5}{
      \pgfmathsetmacro{\y}{sqrt(3) * \i}
      \node at (1.5, \y) {$0$};
    }
    \foreach \i in {0, 1, 3, 4}{
      \pgfmathsetmacro{\y}{sqrt(3) * \i}
      \node at (0, \y) {$0$};
    }
    \pgfmathsetmacro{\y}{sqrt(3) * 2}
    \node at (0, \y) {$\pi$};
    \foreach \i in {0, 1, 2, 3, 4}{
      \pgfmathsetmacro{\y}{sqrt(3) * \i}
      \node at (3, \y) {$-\pi$};
    }
    \foreach \i in {1.5, 4.5}{
      \pgfmathsetmacro{\y}{sqrt(3) * \i}
      \node at (4.5, \y) {$-\pi$};
    }
    \foreach \i in {2.5, 3.5}{
      \pgfmathsetmacro{\y}{sqrt(3) * \i}
      \node at (4.5, \y) {$0$};
    }
    \pgfmathsetmacro{\y}{sqrt(3) * 0.5}
    \node at (4.5, \y) {$-2\pi$};
    \foreach \i in {1, 3}{
      \pgfmathsetmacro{\y}{sqrt(3) * \i}
      \node at (6, \y) {$-\pi$};
    }
    \node at (6, 0) {$-2\pi$};
    \foreach \i in {2, 4}{
      \pgfmathsetmacro{\y}{sqrt(3) * \i}
      \node at (6, \y) {$0$};
    }
    \foreach \i in {0.5, 1.5}{
      \pgfmathsetmacro{\y}{sqrt(3) * \i}
      \node at (7.5, \y) {$-\pi$};
    }
    \foreach \i in {2.5, 3.5, 4.5}{
      \pgfmathsetmacro{\y}{sqrt(3) * \i}
      \node at (7.5, \y) {$0$};
    }
    \draw[-latex] (-1.3, -1) -- (-1.3, 8) node[midway, left] {$M$};
    \draw[-latex] (-0.5, -1.3) --  (8.5, -1.3)node[midway, below] {$L$};
  \end{tikzpicture}
\end{align}
To map the partition function of the loop model to that of the height model, we write
$n = q + q^{-1}$, where $q = -e^{i \pi \beta^2}$. Then, the partition function of \eqref{eq:32} can be
expressed as
\begin{align}
\label{eq:188}
Z = \sum_{A \in \overrightarrow{\mathcal{L}}(E)} x^{|A|} q^{\ell_+(A) - \ell_-(A)} \ ,
\end{align}
where $\overrightarrow{\mathcal{L}}(E)$ is the set of oriented loop configurations on $E$, and
$\ell_+(A), \ell_-(A)$ are the numbers of clockwise and anticlockwise loops in $A$. Indeed, summing
$q^{\ell_+(A) - \ell_-(A)}$ over the $2^{\ell(A)}$ possible orientations for a given loop configuration
$A \in \mathcal{L}(E)$ gives a total weight
\begin{align}
  \sum_{\ell_+ + \ell_- = \ell(A)} \binom{\ell(A)}{\ell_+}q^{\ell_+(A) - \ell_-(A)} = (q + q^{-1})^{\ell(A)} = n^{\ell(A)} \ .
\end{align}
Given that every contractible loop turns a total angle $\pm 2\pi$, the weight
$q^{\ell_+(A) - \ell_-(A)}$ can be obtained for contractible loops by imposing that the weight of a
configuration picks a factor $q^{\frac{\alpha}{2\pi}}$ every time the loops turn of an angle
$\alpha$. Moreover, two height configurations which differ from each other by a shift $\varphi_1 = \varphi_2 +
k\pi$, $k \in \mathbb{Z}$ correspond to the same loop configuration, so the field $\varphi$ must be compactified on
the circle.

\subsubsection{Weight of non-contractible loops}

On a torus, the local weights $q^{\frac{\alpha}{2\pi}}$ give weight 1 to oriented loops, and 2 to
unoriented loops after summing over orientations, because non-contractible loops turn of a total
angle 0. On the other hand, in the twisted partition function $Z(g)$ the non-contractible loops
must have a weight given by \eqref{eq:ncloopw}. In order to account for this weight, we will
multiply configurations with a weight depending on the type and number of non-contractible
loops.

In a given configuration of oriented loops on the torus, because loops are non-crossing, all
non-contractible loops must have the same topology. For a given configuration, we call $W, W'$
the total winding numbers around the vertical and horizontal cycles of the torus, i.e. the
number of times the cycles are crossed by non-contractible loops. In the example \eqref{eq:189}
above, $(W, W') = (1, 0)$. This implies that the height field $\varphi$ is not single-valued on the
torus; denoting $x$ the complex coordinate on the torus of modulus $\tau$:
\begin{align}
\label{eq:190}
\varphi( x + L ) = \varphi(x) + \pi W , \quad \varphi(x + L\tau) = \varphi(x) + \pi W' \ ,
\end{align}
where $W, W'$ were called frustrations in \cite{fsz87}. We denote $Z_{W, W'}$ the partition
function of the height field with frustrations $(W, W')$. We call $N_+, N_-$ the numbers of
non-contractible loops of each orientation, and $(m, m')$ the winding numbers of
non-contractible loops in the oriented loop configuration $A$. The non-crossing condition
implies that $m \wedge m' = 1$, where $\wedge$ denotes the greatest common divisor. The total winding
numbers can be written as
\begin{align}
\label{eq:191}
W = m(N_+ - N_-), \quad W' = m'(N_+ - N_-) \ ,
\end{align}
and because $m \wedge m' = 1$, $W \wedge W' = N_+ - N_-$. We can give an arbitrary weight parametrised as
$w = 2\cos(2 \pi \beta P)$ to non-contractible loops by multiplying the weight of all configurations
with total winding numbers $(W, W')$ by
\begin{align}
\label{eq:233}
2 \cos \big(2 \pi \beta P (W \wedge W')\big) = \sum_{\pm} e^{\pm 2 i \pi \beta P W \wedge W'} \ .
\end{align}
Then, each oriented non-contractible loop gets a total weight $e^{2 i \pi \beta P}$. After summing over
the orientations, unoriented loops get the weight $w(P) = 2\cos(2 \pi \beta P)$. The factor
\eqref{eq:233} can alternatively be written explicitly as a function of $w$ using Chebyshev polynomials defined by
\begin{align}
\label{eq:195}
\tilde T_d(X + X^{-1}) = X^d + X^{-d} \ .
\end{align}
In terms of these, we can rewrite
\begin{align}
\label{eq:196}
2 \cos \big(\pi \beta P (W \wedge W')\big) = \tilde T_{W \wedge W'}(w) \ .
\end{align}
For any configuration of oriented loops, we rewrite $m = W / (N_+-N_-) = \frac{W}{W \wedge W'}$. We
multiply the configurations of loops with windings $(W, W')$ by a factor
$\tilde T_{W \wedge W'}(w)$, where $w$ is the weight of non-contractible loops given in
\eqref{eq:ncloopw}:
\begin{subequations}
  \label{eq:339}
  \begin{align}
    \label{eq:6}
    Z^{O(n)}(g)
    &= \sum_{W, W' \in \mathbb{Z}} Z_{W, W'} \tilde T_{W \wedge W'}\left(
      \operatorname{Tr}\left(g^{\frac{W}{W \wedge W'}}\right) \right) \\
    Z^{PSU(n)}(g)
    &= \sum_{W, W' \in 2 \mathbb{Z}} Z_{W, W'} \tilde T_{W \wedge W'} \left(\sqrt{
      \operatorname{Tr}_{[1] \otimes \overline{[1]}}\left( g^{\frac{W}{W \wedge W'}} \right) } \right) \\
    Z^{\text{Potts}}(g)
    &= \sum_{W, W' \in 2 \mathbb{Z}} Z_{W, W'} \left\{ \tilde T_{W \wedge W'} \left(\sqrt{
      \operatorname{Tr}_{[1]} \left( g^{\frac{W}{W \wedge W'}} \right)} \right)
      + \frac12 \operatorname{Tr}_{[1]}(g) \, \tilde T_{W \wedge W'} (0) \right\} \ .
      \label{eq:240}
  \end{align}
\end{subequations}
The main difference between the case of $O(n)$ and the cases of $PSU(n)$ and Potts is that
because of the parity of the dimensions of the lattice and the fact that loops are completely
packed, the total winding numbers $W$ and $W'$ are forced to be even in the latter cases.

\subsubsection{Critical limit}

We have reduced the problem of computing the critical limit of the torus partition function of
the $O(n)$ and $PSU(n)$ models to a problem of computing the critical limit of the partition
functions $Z_{W, W'}$ of the height field. The field $\varphi$ with the local weights
$q^{\frac{\alpha}{2\pi}}$ for loop turns is known to renormalise to a compactified free boson of radius
$\frac{\beta^2}{4}$. The torus partition function $Z_{W, W'}$ of the height field with frustrations
as in \eqref{eq:190} can be computed by a Gaussian path integral, which gives the result
\begin{align}
  \lim_{\text{critical}} Z_{W, W'}
  &= \int_{\substack{\varphi(x+1) = \varphi(x) + \pi W\\\varphi(x+\tau) = \varphi(x) + \pi W'}} \mathcal{D}\varphi e^{-\frac{\beta^2}{4\pi}\int |\nabla \varphi|^2
  \mathrm{d}^2 x} \nonumber \\
  &= \frac{\beta}{2 \sqrt{\Im \tau} |\eta(\tau)|^2} e^{-\frac{\pi\beta^2}{4 \Im \tau} (W^2|\tau|^2 - 2 W W' \Re \tau + W'^2)} \ .
    \label{eq:202}
\end{align}
\todo{
  reference
  }

\subsubsection{Poisson summation}

In order to compare the expressions \eqref{eq:6} and \eqref{eq:197} with the form given in
\eqref{eq:200}, there remains one last step; we must perform a Poisson resummation of the sums
over $W, W'$, to get rid of the factor $\Im \tau$ in the denominator in \eqref{eq:202}. More
precisely, we split the partition function into two terms:

\begin{itemize}
\item the $W=0$ term in the critical limit of the twisted partition function,
  \begin{align}
    \left . Z^{O(n)}(g) \right |_{W = 0}
    &= \sum_{W' \in \mathbb Z} \frac{\beta}{2\sqrt{\Im \tau}
      |\eta(\tau)|^2}e^{-\frac{\pi\beta^2}{4\Im \tau}W'^2} \tilde T_{W'}(n) \\ 
    \left . Z^{PSU(n)}(g) \right |_{W = 0}
    &= \sum_{W' \in 2\mathbb Z} \frac{\beta}{2\sqrt{\Im \tau}
      |\eta(\tau)|^2}e^{-\frac{\pi\beta^2}{4\Im \tau}W'^2} \tilde T_{W'}(n) \\
    \left . Z^{\text{Potts}}(g) \right |^{\text{term 1}}_{W = 0}
    &= \sum_{W' \in 2\mathbb Z} \frac{\beta}{2\sqrt{\Im \tau} |\eta(\tau)|^2}
      e^{-\frac{\pi\beta^2}{4\Im \tau}W'^2} \tilde T_{W'}(n) \\
    \left . Z^{\text{Potts}}(g) \right |_{W = 0}^{\text{term 2}}
    &= \frac12 \operatorname{Tr}_{[1]}(g) \sum_{W' \in 2\mathbb Z} \frac{\beta}{2\sqrt{\Im \tau} |\eta(\tau)|^2}
      e^{-\frac{\pi\beta^2}{4\Im \tau}W'^2} \tilde T_{W'}(0)
  \end{align}
  We use
  \begin{subequations}
    \begin{align}
      \tilde T_{W'}(n) &= \tilde T_{W'}(2\cos(2 \pi \beta P_{(1, 1)})) = e^{2 i \pi W' \beta P_{(1, 1)}} +
      e^{-2 i \pi W' \beta P_{(1, 1)}} \\
      \tilde T_{W'}(0) &= \tilde T_{W'}(2\cos(2 \pi \beta P_{(0, \frac12)})) \ ,
    \end{align}
  \end{subequations}
  where the momenta $P_{(r, s)}$ are defined in \eqref{eq:277}. We split the two terms in
  \eqref{eq:240} and perform a Poisson resummation using:
  \begin{align}
    \label{eq:207}
    \sum_{W' \in \alpha \mathbb{Z}} e^{-\frac{\pi \beta^2}{4 \Im \tau} W'^2 \pm 2 i \pi W' \beta P_{(r, s_0)}}
    &= \frac{\sqrt{\Im \tau}}{\beta} \sum_{s \in \alpha \mathbb{Z} + s_0} e^{-4 \pi \Im \tau P_{(r, s)}^2}
  \end{align}
  The result of the Poisson summation can be put in a form comparable to \eqref{eq:200} thanks
  to the easily verified identity
  \begin{align}
    \label{eq:4}
    \frac{1}{|\eta(q)|^2} \left| e^{2 i \pi \tau P^2_{(1, s)}} - e^{2 i \pi \tau P_{(1, -s)}^2} \right|^2
    = \frac{2}{|\eta(q)|^2} e^{2 i \pi \tau (\beta - \beta^{-1}s)^2}e^{-2i \pi \bar\tau (\beta + \beta^{-1}s)^2} \ ,
  \end{align}
  We arrive at
  \begin{subequations}
    \begin{align}
      \label{eq:205}
      \left . Z^{O(n)}(g) \right |_{W=0}
      &= \frac{1}{|\eta(q)|^2} \left\{ \sum_{s \in 2\mathbb{N}+1} |\chi_{\left\langle 1, s \right\rangle}^d(\tau)|^2 + \sum_{s \in 2 \mathbb{Z} +
        1} \chi_{(1, s)}(\tau)\chi_{(1, -s)}(\bar\tau) \right\} \, \\ 
      \left . Z^{PSU(n)}(g) \right |_{W=0}
      &= \frac{1}{|\eta(q)|^2} \left\{ \sum_{s \in \mathbb{N}^{*}} |\chi_{\left\langle 1, s \right\rangle}^d(\tau)|^2 + \sum_{s \in
        \mathbb Z} \chi_{(1, s)}(\tau)\chi_{(1, -s)}(\bar\tau) \right\} \, \\
      \left . Z^{\text{Potts}}(g) \right |^{\text{term 1}}_{W=0}
      &= \left. Z^{PSU(n)}(g) \right|_{M=0} \\
      \left . Z^{\text{Potts}}(g) \right |^{\text{term 2}}_{W=0}
      &= \sum_{s \in \mathbb{Z} + \frac12} \chi_{(0, s)}(\tau) \chi_{(0, s)}(\bar \tau) \operatorname{Tr}_{[1]}g \ ,
      \label{eq:294}
    \end{align}
  \end{subequations}
  where the functions $\chi$ are defined as
  \begin{subequations}
    \label{eq:241}
    \begin{align}
      \chi_P(\tau) &= \frac{q^{P^2}}{\eta(\tau)} \ , \quad \eta = \frac{1}{\prod_{n \in \mathbb{N}^{*}}(1-q^n)} \ , \\
      \chi_{(r, s)} &= \chi_{P_{(r, s)}} \ , \\
      \chi^d_{\left\langle r, s \right\rangle} &\underset{\beta^2 \notin \mathbb{Q}}= \chi_{(r, s)} - \chi_{(r, -s)} \ .
    \end{align}
  \end{subequations}
  The function $\eta$ is the Dedekind $\eta$ function, and we will see in chapter \ref{chap: correls}
  that the functions $\chi$ are characters of representations of the conformal algebra. Note that
  our reasoning shows that the partition function of a model in which we give an arbitrary
  loop weight $w = 2\cos (\pi s_0)$ to horizontal non-contractible loops would have a term
  \begin{align}
  \label{eq:295}
  \left.Z(n, w)\right|_{W = 0} = \sum_{s \in s_0 + 2\mathbb{Z}} \chi_{(0, s)}(\tau) \chi_{(0, s)}(\bar\tau) \ .
  \end{align}
  
\item For the $W \neq 0$ terms, the term $\tilde T_{W \wedge W'}(g^{\frac{W}{W \wedge W'}})$ cannot be
  directly resummed. We first write the Euclidean division of $W'$ with $W$:
  \begin{itemize}
  \item in the case of the $O(n)$ model, $W = 2r$, $W' = kW + r'$, where $r' = 0, \dots, 2r-1$.
  \item in the case of the $PSU(n)$ and Potts models $W=2r$, $W'=kW+2r'$ where $r'=0,\dots,r-1$, such that
    $W \wedge W'=2 (r \wedge r')$.
  \end{itemize}
  After Poisson transforming the sum over $k$, using $\tilde T_{2d} = \tilde T_d(X^2-2)$ and some relabelling, we find
  \begin{subequations}
    \label{eq:206}
    \begin{align}
      \left .Z^{O(n)}(g) \right |_{W \neq 0}
      &= \sum_{r \in \frac12 \mathbb{N}^{*}} \sum_{s \in \frac{1}{r} \mathbb{Z}} \chi_{(r,s)}(\tau) \frac{1}{2r} \sum_{r'=0}^{2r-1}e^{i\pi s r'}
        \tilde T_{(2r) \wedge r'} \left(\operatorname{Tr}_{[1]}g^{\frac{2r}{(2r) \wedge r'}} \right) \ , \\
      \left .Z^{PSU(n)}(g) \right |_{W \neq 0}
      &= \sum_{r \in \mathbb{N}^{*}} \sum_{s \in \frac{1}{r} \mathbb{Z}} \chi_{(r,s)}(\tau) \frac{1}{r} \sum_{r'=0}^{r-1}e^{2i\pi s r'}
        \tilde T_{r\wedge r'} \left(\operatorname{Tr}_{[1]\otimes \overline{[1]}}g^{\frac{r}{r \wedge r'}}-2 \right) \ , \\
      \left .Z^{\text{Potts}}(g) \right |^{\text{term 1}}_{W \neq 0}
      &= \sum_{r \in \mathbb{N}^{*}} \sum_{s \in \frac{1}{r} \mathbb{Z}} \chi_{(r,s)}(\tau) \frac{1}{r} \sum_{r'=0}^{r-1}e^{2i\pi s r'}
        \tilde T_{r\wedge r'} \left(\operatorname{Tr}_{[1]+[\,]}g^{\frac{r}{r \wedge r'}}-2 \right) \\
      \left .Z^{\text{Potts}}(g) \right |^{\text{term 2}}_{W \neq 0}
      &= \operatorname{Tr}_{[1]}(g) \left(
        \sum_{r\in 2\mathbb{N}^*} \sum_{s\in\mathbb{Z}+\frac12}\chi_{(r, s)}(\tau)\chi_{(r, s)}(\bar \tau) - \sum_{r\in 2\mathbb{N}+1}
        \sum_{s\in\mathbb{Z}}\chi_{(r,s)}(\tau)\chi_{(r, s)}(\bar\tau) \right)
    \end{align}
  \end{subequations}
  For a loop model in which we give weight $w$ to all non-contractible loops, independently of
  their topological type, the reasoning above shows that the partition function would be
  \begin{align}
  \label{eq:363}
  \left. Z(n, w) \right|_{W \neq 0} = \sum_{r \in \frac12 \mathbb{N}^{*}} \sum_{s \in \frac{1}{r}\mathbb{Z}} \chi_{(r, s)}(\tau)
    \chi_{(r, -s)}(\bar\tau) \tilde T_{W \wedge W'}(w) \ .
  \end{align}
\end{itemize}
The complete partition functions are the sum of the $W = 0$ and $W \neq 0$ terms. They can be
written as
\begin{subequations}
  \label{eq:201}
  \begin{align}
    Z^{O(n)}(g)
    &= \sum_{s \in 2\mathbb{N}+1} |\chi^d_{(1, s)}(\tau)|^2 + \sum_{r \in \frac12 \mathbb{N}^{*}} \sum_{s \in \frac{1}{r} \mathbb{Z}} \chi_{(r, s)}(\tau)
      \chi_{(r, -s)}(\bar \tau) \operatorname{Tr}_{\Lambda_{(r, s)}}(g) \ ,\\
    Z^{PSU(n)}(g)
    &= \sum_{s \in \mathbb{N}^{*}} |\chi^d_{(1, s)}(\tau)|^2 + \sum_{r \in \mathbb{N}^{*}} \sum_{s \in \frac{1}{r} \mathbb{Z}} \chi_{(r, s)}(\tau)
      \chi_{(r, -s)}(\bar \tau) \operatorname{Tr}_{\Omega_{(r, s)}}(g) \ , \\
    Z^{\text{Potts}}(g)
    &= \sum_{s \in \mathbb{N}^{*}} |\chi^d_{(1, s)}(\tau)|^2 + \sum_{r \in \mathbb{N}^{*}} \sum_{s \in \frac{1}{r} \mathbb{Z}} \chi_{(r, s)}(\tau) 
      \chi_{(r, -s)}(\bar \tau) \operatorname{Tr}_{\Xi_{(r, s)}}(g) \ , \\
    Z(n, w = 2\cos(\pi s_0))
    &= \sum_{s \in s_0 + 2\mathbb{Z}} \chi_{(0, s)}(\tau) \chi_{(0, s)}(\bar \tau) + \sum_{r \in \frac12
    \mathbb{N}^{*}} \sum_{s \in \frac{1}{r} \mathbb{Z}} \tilde T_{W \wedge W'}(w) \ ,
    \label{eq:366}
  \end{align}
\end{subequations}
where we identify the characters $\operatorname{Tr}_{G_{(r, s)}}$ of the representations $G_{(r, s)}$ of
\eqref{eq:164}, \eqref{eq:182} and \eqref{eq:234} to be
\begin{subequations}
  \label{eq:203}
  \begin{align}
    \operatorname{Tr}_{\Lambda_{(r, s)}}(g) 
    &= \delta_{r, 1} \delta_{s \in 2 \mathbb{Z}+1} + \frac{1}{2r} \sum_{\substack{a, b \, | \, 2r\\ab=2r}} \varphi_{rs}(a) \tilde T_b
      \left( \operatorname{Tr}_{[1]}(g^a)\right) \ ,
    \\
    \operatorname{Tr}_{\Omega_{(r, s)}}(g) 
    &= \delta_{r, 1} + \frac{1}{r} \sum_{\substack{a, b \, | \, r\\ab=r}} \varphi_{rs}(a) \tilde T_a
      \left( \operatorname{Tr}_{[1] \otimes \overline{[1]}}(g^b) - 2 \right) \ ,
    \\
    \operatorname{Tr}_{\Xi_{(r, s)}}(g) &= (-1)^r\delta_{s\in \mathbb{Z}+\frac{r+1}{2}}\operatorname{Tr}_{[1]}(g)
      + \frac{1}{r} \sum_{\substack{a, b \, | \, r\\ab=r}} \varphi_{rs}(a) \tilde T_b
      \left(\operatorname{Tr}_{[1]+[\,]}(g^a)-2\right) \ .
  \end{align}
\end{subequations}
We have used Ramanujan sums $\varphi_k(r) = \sum_{j=1}^r \delta_{r \wedge j, 1} e^{2 i \pi \frac{kj}{r}} \in \mathbb{Z}$
to rewrite the sums of \eqref{eq:206}. In particular, $\operatorname{Tr}_{\Xi_{(1, s)}}(g) = 0$:
the modules $\mathcal{W}_{(1, s)}$ do not contribute in the case of the Potts models, as discussed below
\eqref{eq:129} at the end of section \ref{subsec: TL}.

The partition function $Z(n, w)$, contrary to the twisted partition functions $Z(g)$, is modular
invariant. We can see it from its definition: in $Z(n, w)$ all non-contractible loops are given
a weight $w$, irrespective of their topology. We cannot interpret $Z(n, w)$ as the partition
function in the presence of a topological defect line in the spin models: there exists no
$g \in G$ such that $Z(n, w) = Z(n, g)$.

The characters $\chi_{G_{(r,s)}}$ can be decomposed in the basis of characters of irreducible
representations. For this, we need to decompose the power-$m$ polynomial
$p_m(x_1, \dots, x_n) = x_1^r + \dots x_n^r$ over characters \cite[Theorem 21.4]{jam78}, \cite[Theorem 21]{oz16}:
\begin{subequations}
  \begin{align}
    \label{eq:204}
    p_m(g) &= \operatorname{Tr}g^m \underset{U(n), O(n)}= \sum_{k=0}^{m-1} (-1)^k \operatorname{Tr}_{[m-k, 1^k]}(g) \\
    p_m(g) &= \operatorname{Tr}_{[1]+[\,]}g^m \underset{S_Q}= \sum_{d \, | \, m} \sum_{k=0}^{d-1} (-1)^k \operatorname{Tr}_{[d-k, 1^k]}(g) \ .
  \end{align}
\end{subequations}
Inserting in \eqref{eq:203}, we obtain an explicit formula for the characters
$\operatorname{Tr}_{G_{(r, s)}}$, expressed as a polynomial in characters of hook
representations $[m-k, 1^k]$, with coefficients in $\frac{1}{r}\mathbb{Z}$.
Since the characters of simple objects in the Deligne categories
$\widetilde{\operatorname{Rep}}\,G$ form a basis of the character ring, these polynomials can be
decomposed over characters of simple objects, using the tensor products \eqref{eq:212}, 
\eqref{eq:150} and \eqref{eq:226}. This is in fact the most efficient way to
numerically compute the branching coefficients $c^{\lambda}_{(r, s)}, c^{\lambda\bar\mu}_{(r, s)}, d^{\lambda}_{(r,
  s)}$, by symbolically computing the decomposition of $\operatorname{Tr}_{G_{(r,s)}}$ over the
basis of 
irreducible characters, using the tensor products of \eqref{eq:212} and \eqref{eq:150}. The
results displayed in \eqref{eq:Om} and \eqref{lxxx-all} were all cross-checked using this method.

\subsubsection{Spectrum of conformal dimensions}

The expressions \eqref{eq:201} explains the numerical observation of section \ref{subsec:
  numexp}, where we saw that conformal dimensions in the modules $\mathcal{W}_{(r>0, s)}$ were of the form
$(\Delta_{(r, s+2n)} + m, \Delta_{(r, -(s+2n))} + p)$. In order to compare \eqref{eq:201} and
\eqref{eq:200}, we expand the prefactor $\frac{1}{\eta(q)}$ in the conformal characters
$\chi_{(r, s)}$ of \eqref{eq:241} using
\begin{align}
\label{eq:214}
\frac{1}{\eta(\tau)} = q^{-\frac{1}{24}} \sum_n p(n) e^{2 i \pi n \tau} \ ,
\end{align}
where $p(n)$ is the number of integer partitions of $n$, with the convention $p(0)=1$. Inserting
this in \eqref{eq:200}, we see that for \eqref{eq:200} and \eqref{eq:201} to agree, exponents in
$\mathcal{W}_{(r,s)}$ must be of the form $(\Delta_{(r, s+2n)} + m, \Delta_{(r, -s-2n)} + q)$, with
$n, m, q \in \mathbb{N}$ and multiplicity $p(m)p(q)$.

In the vacuum module $\mathcal{W}_0$, where there are no through-lines and non-contractible loops have
weight $n$, \eqref{eq:201} predicts that the conformal dimensions are of the form
$(\Delta_{(1, s)} + m, \Delta_{(1, s)} + q)$, where $s \in \mathbb{N}^{*}$ for the $PSU(n)$ and Potts models and $s \in 2 \mathbb{N}+1$ for
the $O(n)$ model, $m, q \in \mathbb{N}$ and that the degeneracies are different from those of $\mathcal{W}_{(r>0,
  s)}$, in particular $(\Delta_{(1, s)} + s, \Delta_{(1, s)})$ has degeneracy $p(s) - 1$ because of the
substraction in the degenerate character $\chi^d_{\left\langle 1, s \right\rangle}$.

These predictions are confirmed by the numerical study of the spectrum of the transfer matrix
presented in \cite[Appendix A]{js18}. In this reference, the computation of roughly the 10 to 20
highest eigenvalues in the modules $\mathcal{W}_{(r \leq 1, s)}$ allowed the authors to extract all critical
exponents up to $\Delta \lesssim 6$, with a precision of roughly 5 digits for
$\Delta \lesssim 3$. In each case, the leading eigenvector $| V_{(r, s)} \rangle$ of the action of the transfer
matrix on the module $\mathcal{W}_{(r, s)}$ was found to have the conformal dimensions
$(\Delta_{(r, s)}, \Delta_{(r, -s)})$, and the subleading eigenvectors were found to have dimensions
shifted by integers, or by $s \to s \pm 1$.

The form \eqref{eq:201} is a strong sign of the conformal invariance of loop models.

For reasons that we will explain in chapter \ref{chap: correls}, we call the set of all
conformal dimensions obtained from an irreducible module of the Temperley--Lieb algebra an
interchiral family.

\tikzexternaldisable
\begin{tcolorbox}
  In summary, we have found that the spectrum of the transfer matrix is related via
  \eqref{eq:187} to the set of conformal dimensions
  \begin{subequations}
    \label{eq:215}
    \begin{align}
      \mathcal{S}^{PSU(n)} &= \{ (\Delta_{(r, s)} + \mathbb{N}, \Delta_{(r, -s)} + \mathbb{N}) \ , r \in \mathbb{N}^{*}, s \in \frac{1}{r} \mathbb{Z} \}
                   \nonumber \\
                 & \qquad \qquad \qquad \bigcup \{(\Delta_{(1, s)} + \mathbb{N}, \Delta_{(1, s)} + \mathbb{N}) \ , s \in \mathbb{N}^{*} \} \\
      \mathcal{S}^{O(n)} &= \{ (\Delta_{(r, s)} + \mathbb{N}, \Delta_{(r, -s)} + \mathbb{N}) \ , r \in \frac12 \mathbb{N}^{*}, s \in \frac{1}{r} \mathbb{Z} \}
                 \nonumber \\
                 & \qquad \qquad \qquad \bigcup \{(\Delta_{(1, s)} + \mathbb{N}, \Delta_{(1, s)} + \mathbb{N}) \ , s \in 2 \mathbb{N} + 1 \} \\
      \mathcal{S}^{\text{Potts}} &= \{ (\Delta_{(r, s)} + \mathbb{N}, \Delta_{(r, -s)} + \mathbb{N}) \ , r \in \mathbb{N} + 2, s \in \frac{1}{r} \mathbb{Z} \}
                   \nonumber \\
                 & \qquad \qquad \qquad \bigcup \{(\Delta_{(1, s)} + \mathbb{N}, \Delta_{(1, s)} + \mathbb{N}) \ , s \in \mathbb{N}^{*} \} \nonumber \\
                 & \qquad \qquad \qquad \bigcup \{(\Delta_{(0, s)} + \mathbb{N}, \Delta_{(0, s)} + \mathbb{N} \ , s \in \mathbb{Z} + \frac12 \} \ .
    \end{align}
  \end{subequations}
  We know the multiplicities of all conformal dimensions, and we know that they are grouped in
  interchiral families, inside which all dimensions can be obtained from the lowest weight by a
  combination of shift by integers and by $s \to s \pm 1$.
\end{tcolorbox}
\tikzexternalenable

\chapter{Correlation functions} 
\label{chap: correls}

The divergence of correlation lengths close to the critical point in statistical models with a
second order phase transition implies that their correlation functions are scale invariant in
the continuum limit. For local statistical models, this often implies that correlation functions
are not only invariant under global rescalings, but also covariant under local ones, i.e. transformations $f$ whose differential is a scalar everywhere:
$\forall z, \mathrm{d}_zf = \lambda(z) \mathrm{id}$. Often, correlation functions are also covariant under
local rotations, which implies that they are covariant under any transformation $f$ whose
differential at every point is the product of a dilation and a rotation:
$\mathrm{d}_zf = \lambda e^{i \theta}$, $\lambda, \theta \in \mathbb{R}$. These are the transformations that locally preserve
angles, called local conformal transformations.

In two dimensions, the group of local conformal transformations is infinite-dimensional; it is
the group of all holomorphic and anti-holomorphic maps. The covariance under conformal
transformations is thus very constraining. In favorable cases, such as Liouville theory and
minimal models, the knowledge of the set of conformal dimensions is in fact enough to fully
determine all correlation functions of the model. The approach of determining correlation
functions of conformal field theories from a minimal set of self-consistent hypotheses
is known as the conformal bootstrap approach (from the idiom ``pull oneself up by one's
  bootstraps'': To begin an enterprise without any outside help (Wiktionary)).

Thanks to conformal covariance, correlation functions on two surfaces with the same
complex structure are related in a known way. The problem of determining correlation functions
with any number of insertions on any surface thus reduces to computing correlation functions for
each conformal class of punctured surfaces. The space $\mathcal{M}_{g, N}$ of conformal classes of
$N$-punctured Riemann surfaces of genus $g$ is called the moduli space. A fundamental theorem
shows that the surfaces $(g, N)$ have
\begin{align}
\label{eq:239}
  \dim_{\mathbb{C}} \mathcal{T}_{g, N} =
  \begin{cases}
    0, & g=0, N \leq 3      \\
    1, & g=1, N = 0        \\
    3g-3+N & \text{else}
  \end{cases}
\end{align}
complex moduli. Formally, the number of moduli is the dimension of the universal covering of $\mathcal{M}_{g, N}$, called the Teichmüller space $\mathcal{T}_{g, N}$.

\section{Correlation functions of tensors}
\label{sec: correltens}

The goal that we have stated in chapter \ref{chap: models} of this thesis is to compute the
continuum limit of the correlations \eqref{eq:36}
\begin{align}
\label{eq:238}
\left\langle \prod_{i=1}^N \mathcal{O}^{a_1, \dots, a_{k_i}}(z_i) \right\rangle
\end{align}
of tensors $\mathcal{O}$ inserted at points $z_i$ on a surface $\Sigma$. The points $z_i$ are called
punctures on the surface. We represent an example of a 5-point correlation function on a surface
of genus 3 in the figure \eqref{eq:78}. Field insertions are represented as bullets if the fields insert
legs, and crosses for fields which do not insert legs. The legs, represented as red lines, carry
indices $a_i$ of the tensor operators, as described around \eqref{eq:39}.
\begin{align}
  \label{eq:78}
  \tikzsetnextfilename{correlg3}
  \begin{tikzpicture}[xscale=0.8]
    \draw[in=180, out=0] (-6,-1.5) to (-3,-.5) to (0,-1.5)
    to (3,-.5) to (6, -1.5);
    \draw[out=0, in=0, looseness=2.5] (6, -1.5) to (6, 1.5);
    \draw[in=180, out=0] (-6,1.5) to (-3,.5) to (0,1.5) to (3,.5)
    to (6, 1.5);
    \draw[out=180, in=180, looseness=2.5] (-6,1.5) to (-6,-1.5);
    \draw[bend right=40] (-.9,0.1) to (.9,.1);
    \draw[bend left=40] (-.75,0) to (.75,0);
    \draw[bend right=40] (-6.9,0.1) to (-5.1,.1);
    \draw[bend left=40] (-6.75,0) to (-5.25,0);
    \draw[bend right=40] (5.1,0.1) to (6.9,.1);
    \draw[bend left=40] (5.25,0) to (6.75,0);
    \draw[red, thick] (-3, 0) to[out=160, in=90] (-7.25, 0) to[out=-90, in=-160] (-3, 0);
    \draw[red, thick] (-3, 0) to[out=-30, in=-70] (0, -0.23);
    \draw[red, thick, dashed] (0, -0.23) to[out=-110, in= 100, bend right] (0, -1.5);
    \draw[red, thick] (0, -1.5) to[out=70,in=-90] (1.5, 0) to[out=90,in=0] (0, 0.7)
    to[out=180,in=30] (-3, 0);
    \draw[red, thick] (1.5, 0) to[out=70,in=-150] (2.5, 0.3);
    \draw[red, thick] (1.5, 0) to[out=0, in=160] (6, -0.5) to[out=-20,in=0, looseness=2] (6, -1)
    to[out=180, in=-5] (1.5, 0);
    \node[bullet, inner sep=1.5pt] at (-3, 0) {};
    \node[bullet, inner sep=1.5pt] at (-7.25, 0) {};
    \node[bullet, inner sep=1.5pt] at (1.5, 0) {};
    \node[bullet, inner sep=1.5pt] at (2.5, 0.3) {};
    \node[draw, thick, inner sep=2pt, cross out] at (6, -0.75) {};
  \end{tikzpicture}
\end{align}
Written in this form, we cannot directly use the Hamiltonian formalism developed in chapter
\ref{chap: spectrum} to compute these correlation functions. Indeed, we have defined states as
slices of the system on cylindrical pieces of lattice, and the insertions of \eqref{eq:78} are
insertions on a local patch of the surface which looks like a plane.

\subsection{Correlation functions of eigenstates}
\label{subsec: correleigen}

Thanks to conformal covariance, we can choose a different representent of $\Sigma_{g, N}$, such that
each puncture is at the end of an infinitely long cylinder. If the insertions are covariant
under conformal transformations, then the correlations on the two surfaces are related in a
known way. For instance, a four-punctured sphere can equivalently be represented as:
\begin{align}
\label{eq:210}
  \tikzsetnextfilename{4ptsphere}
  \begin{tikzpicture}
    \draw (0, 0) circle (1.7);
    \draw (-1.7, 0) arc (-180:0:1.7 and 0.3);
    \draw[dashed] (1.7, 0) arc (0:180:1.7 and 0.3);
    \node[draw, cross out, inner sep=2pt] at (-0.9, -1) {}; 
    \node[draw, cross out, inner sep=2pt] at (0.9, -1) {};
    \node[draw, cross out, inner sep=2pt] at (-0.9, 1) {}; 
    \node[draw, cross out, inner sep=2pt] at (0.9, 1) {};
  \end{tikzpicture}
  \qquad \qquad \text{or} \qquad \qquad
  \tikzsetnextfilename{4ptpants}
  \begin{tikzpicture}
    \draw (-2,1.2) circle (.2 and .5);
    \draw (-2,-1.2) circle (.2 and .5);
    \begin{scope}[shift={(2,1.2)}, xscale=.4]
      \draw (0,-.5) arc (-90:90:.5);
      \draw[dashed] (0,.5) arc (90:270:.5);
    \end{scope}
    \begin{scope}[shift={(2,-1.2)}, xscale=.4]
      \draw (0,-.5) arc (-90:90:.5);
      \draw[dashed] (0,.5) arc (90:270:.5);
    \end{scope}
    \begin{scope}[xscale=.4]
      \draw (0,-.9) arc (-90:90:.9);
      \draw[dashed] (0,.9) arc (90:270:.9);
    \end{scope}
    \draw[out=0, in=180] (-2,1.7) to (0,.9) to (2,1.7);
    \draw[out=0, in=180] (-2,-1.7) to (0,-.9) to (2,-1.7);
    \draw[out=0, in=0, looseness=2.5] (-2,-.7) to (-2,.7);
    \draw[out=180, in=180, looseness=2.5] (2,-.7) to (2,.7);
    \node[draw, cross out, inner sep=2pt] at (-2,1.2) {};
    \node[draw, cross out, inner sep=2pt] at (2,1.2) {};            
    \node[draw, cross out, inner sep=2pt] at (2,-1.2) {};
    \node[draw, cross out, inner sep=2pt] at (-2,-1.2) {}; 
    \node at (-2.4,1.2) {2};
    \node at (2.4,1.2) {3};            
    \node at (2.4,-1.2) {4};
    \node at (-2.4,-1.2) {1}; 
  \end{tikzpicture} \quad .
\end{align}
The tensors $\mathcal{O}^{a_1, \dots, a_k}(z)$ of \eqref{eq:238} fix the values of $k$ spins in a small
neighbourhood of the point $z$ on the lattice. In the loop model, these operators insert $k$
legs, which can be contracted together or with the legs coming from other insertions. When
inserted at the end of a cylinder, these tensors are represented on the space of states as
operators $\mathcal{O}^{a_1, \dots, a_k}$ acting on the spin chain by projecting the $i$-th site onto its
$a_i$-th component $| e_{a_i} \rangle$. The resulting state can be decomposed over the modules
$\mathcal{W}_{(r, s)}$. The diagrammatic description of these modules involves link patterns with
$2r$ defect lines, such that:
\begin{itemize}
\item contracting any two defect lines gives zero,
\item cyclically permuting the defect lines gives a phase $e^{i \pi s}$,
\end{itemize}
and the defect lines carry a representation $G_{(r, s)}$ of the centraliser algebra $\mathcal{G}_L(n)$.
This can be made more down to earth by looking at a simple example. In the $O(n)$ model, consider the
two-point function
\begin{align}
\label{eq:213}
  \left\langle \mathcal{O}^{a, b, c} \mathcal{O}^{d, e, f} \right\rangle &=
  \tikzsetnextfilename{2ptsphere}
  \begin{tikzpicture}
    \draw (0, 0) circle (1.7);
    \draw (-1.7, 0) arc (-180:0:1.7 and 0.3);
    \draw[dashed] (1.7, 0) arc (0:180:1.7 and 0.3);
    \node[draw, cross out, inner sep=2pt] at (-1, -1.2) {};
    \node[below left] at (-1, -1.2) {$\mathcal{O}^{a, b, c}$}; 
    \node[draw, cross out, inner sep=2pt] at (1, 1.2) {};
    \node[above right] at (1, 1.2) {$\mathcal{O}^{d, e, f}$}; 
    \draw[red, very thick, bend left=40] (-1, -1.2) to (1, 1.2);
    \draw[red, very thick, bend right=40] (-1, -1.2) to (1, 1.2);
    \draw[red, very thick, bend left=10] (-1, -1.2) to (1, 1.2);
  \end{tikzpicture}
  \quad = \quad
    \tikzsetnextfilename{2ptcyl}
    \begin{tikzpicture}
      \draw (0, 0) circle (0.3 and 1);
      \begin{scope}[xscale=0.3]
        \node[draw, cross out, inner sep=2pt] at (0, 0) {};
        \node[draw, cross out, inner sep=2pt] at (10, 0) {};
        \node[left=0.3cm] at (0, 0) {$ \mathcal{O}^{a, b, c} $};
        \draw (10, 1) arc (90:-90:1 and 1);
        \draw[dashed] (10, 1) arc (90:-90:-1 and 1);
        \node[right=0.3cm] at (10, 0) {$ \mathcal{O}^{d, e, f} $};
        \draw (0, -1) -- (10, -1);
        \draw (0, 1) -- (10, 1);
        \pgfmathsetmacro{\xu}{cos(180 * 0.3)}
        \pgfmathsetmacro{\yu}{sin(180 * 0.3)}
        \pgfmathsetmacro{\xup}{cos(180 * 0.1)}
        \pgfmathsetmacro{\yup}{sin(180 * 0.1)}
        \pgfmathsetmacro{\xd}{cos(180 * -0.3)}
        \pgfmathsetmacro{\yd}{sin(180 * -0.3)}
        \pgfmathsetmacro{\xt}{10+cos(180 * 0.8)}
        \pgfmathsetmacro{\yt}{sin(180 * 0.8)}
        \pgfmathsetmacro{\xq}{10+cos(180 * -0.2)}
        \pgfmathsetmacro{\yq}{sin(180 * -0.2)}
        \pgfmathsetmacro{\xqp}{10+cos(180 * 0.2)}
        \pgfmathsetmacro{\yqp}{sin(180 * 0.2)}
        \draw[very thick, red] (\xu, \yu) to[out=0, in=180] (4, 1);
        \draw[very thick, red, dashed] (4, 1) to[out=0, in=180] (\xt, \yt);
        \draw[very thick, red, bend right=4] (\xd, \yd) to (\xq, \yq);
        \draw[very thick, red, bend right=4] (\xup, \yup) to (\xqp, \yqp);
      \end{scope}
    \end{tikzpicture}
\end{align}
On a long cylinder, by decomposing the tensors into symmetric traceless, antisymmetric and
invariant parts, this correlation can be decomposed as
\begin{multline}
\label{eq:244}
  \left\langle \mathcal{O}^{a, b, c} \mathcal{O}^{d, e, f} \right\rangle =
  \big(\delta^{ad}\delta^{be}\delta^{cf} + \delta^{ae}\delta^{bf}\delta^{cd} + \delta^{af}\delta^{bd}\delta^{ce}\big) \left\langle V_{(\frac32, 0)}
    V_{(\frac32, 0)} \right\rangle \\
  + \big(\delta^{ad}\delta^{be}\delta^{cf} + e^{\frac{-2 i \pi}{3}} \delta^{ae}\delta^{bf}\delta^{cd} + e^{\frac{-4 i
  \pi}{3}}\delta^{af}\delta^{bd}\delta^{ce}\big) \left\langle V_{(\frac32, \frac23)} V_{(\frac32, \frac23)} \right\rangle\\
  +
  \big(\delta^{ad}\delta^{be}\delta^{cf} + e^{\frac{-4 i \pi}{3}} \delta^{ae}\delta^{bf}\delta^{cd} + e^{\frac{-2 i
      \pi}{3}}\delta^{af}\delta^{bd}\delta^{ce}\big) \left\langle V_{(\frac32, \frac43)} V_{(\frac32, \frac43)} \right\rangle \\
  + \big(\delta^{ad}\delta^{bc}\delta^{ef} + \delta^{ae}\delta^{bc}\delta^{df} + \delta^{af}\delta^{bc}\delta^{de} +
  \delta^{bd}\delta^{ac}\delta^{ef} + \delta^{be}\delta^{ac}\delta^{df} + \delta^{bf} \delta^{ac} \delta^{de} \\
  + \delta^{cd}\delta^{ab}\delta^{ef} + \delta^{ce}\delta^{ab}\delta^{df} + \delta^{cf} \delta^{ab} \delta^{de}
  \big)
  \left\langle V_{(\frac12, 0)} V_{(\frac12, 0)} \right\rangle \ .
\end{multline}
The expression is lengthy but the reasoning is straightforward: the correlation is a sum over
all possible pairings between the indices $a, \dots, f$. Only identical labels can be paired,
hence the Kronecker $\delta$s. In the first three lines, we have written the three pairings in which
all labels of $\mathcal{O}^{a, b, c}$ are paired with labels of $\mathcal{O}^{d, e, f}$. We projected on the three
possible momentum sectors $s=0, \frac23, \frac43$. The last term groups together all the
remaining pairings, in each of which there is exactly one label of $\mathcal{O}^{a, b, c}$ which connects
to $\mathcal{O}^{d, e, f}$. Each of the terms is dominated by the leading eigenstate of the transfer
matrix $V_{(r, s)}$ in the module $\mathcal{W}_{(r, s)}$. We omitted the dependence in the positions,
since it is implied that the fields are inserted at the two extremities of an infinite cylinder.

This formula can be generalised to an arbitrary number of tensors with an arbitrary number of
legs, see \eqref{eq:261}.

We can compare this expression with the similar-looking expansion \eqref{eq:135} for the
correlation function of four spin operators on the sphere. We see that when spin insertions
come close together in the continuum limit, they become a tensor operator which, when inserted
at the end of a long cylinder, inserts a linear combination of eigenstates of the transfer matrix,
whose coefficients inside correlation functions are tensors in the global symmetry indices. 

The probabilistic interpretation of the correlations in the right-hand side of \eqref{eq:244} is
clear: going back to the plane geometry for the drawings, 
\begin{subequations}
  \label{eq:245}
  \begin{multline}
    \left\langle V_{(\frac32, s)}V_{(\frac32, s)} \right\rangle
    = \mathbb{P} \Bigg( \
      \tikzsetnextfilename{p32s1}
      \begin{tikzpicture}[scale=0.5, baseline=(current bounding box.base)]
        \node[draw, cross out, inner sep=2pt] at (0, 0) {};
        \node[draw, cross out, inner sep=2pt] at (0, 0.5) {};
        \node[draw, cross out, inner sep=2pt] at (0, 1) {};
        \node[draw, cross out, inner sep=2pt] at (4, 0) {};
        \node[draw, cross out, inner sep=2pt] at (4, 0.5) {};
        \node[draw, cross out, inner sep=2pt] at (4, 1) {};
        \draw (0, 0) to (4, 0);
        \draw (0, 0.5) to (4, 0.5);
        \draw (0, 1) to (4, 1);
      \end{tikzpicture}
      \ \Bigg) + e^{- i \pi s} \mathbb{P} \Bigg( \ 
      \tikzsetnextfilename{p32s2}
      \begin{tikzpicture}[scale=0.5, baseline=(current bounding box.base)]
        \node[draw, cross out, inner sep=2pt] at (0, 0)   {};
        \node[draw, cross out, inner sep=2pt] at (0, 0.5) {};
        \node[draw, cross out, inner sep=2pt] at (0, 1)   {};
        \node[draw, cross out, inner sep=2pt] at (4, 0)   {};
        \node[draw, cross out, inner sep=2pt] at (4, 0.5) {};
        \node[draw, cross out, inner sep=2pt] at (4, 1)   {};
        \draw (0, 0) to (4, 0.5);
        \draw (0, 0.5) to (4, 1);
        \draw (0, 1) to[out=0, in=45, looseness=2] (4, 0);
      \end{tikzpicture} \hspace{-0.5cm} \Bigg)  \\
      + e^{-2 i \pi s} \mathbb{P} \Bigg( \ 
      \tikzsetnextfilename{p32s3}
      \begin{tikzpicture}[scale=0.5, baseline=(current bounding box.base)]
        \node[draw, cross out, inner sep=2pt] at (0, 0)   {};
        \node[draw, cross out, inner sep=2pt] at (0, 0.5) {};
        \node[draw, cross out, inner sep=2pt] at (0, 1)   {};
        \node[draw, cross out, inner sep=2pt] at (4, 0)   {};
        \node[draw, cross out, inner sep=2pt] at (4, 0.5) {};
        \node[draw, cross out, inner sep=2pt] at (4, 1)   {};
        \draw (0, 0)   to (4, 1);
        \draw (0, 0.5) to[out=0, in=180] (4, 1.35) to[out=0,in=45] (4, 0);
        \draw (0, 1) to[out=0, in=180] (4.5, 1.5) to[out=0, in=90] (4.8, 0) to[out=-90, in=180, looseness=4] (4, 0.5);
      \end{tikzpicture}
      \hspace{-0.5cm}\hspace{0.5cm} \Bigg) \quad .
  \end{multline}
\end{subequations}

\subsection{Combinatorial maps}
\label{subsec: cmaps}

The discussion above allows us to understand the geometric meaning of a correlation
\begin{align}
  \label{eq:209}
  \left\langle \prod_{i=1}^N V_{(r_i, s_i)} \right\rangle
\end{align}
for eigenstates $V_{(r_i, s_i)}$ of the transfer matrix in modules $\mathcal{W}_{(r_i, s_i)}$ of the
affine Temperley--Lieb algebra. 
Each operator $V_{(r_i, s_i)}$ inserts $2r_i$ legs, which cannot be contracted together so as to
form contractible loops. In general, there are many ways to connect the legs coming from each
insertion. We encode every way of connecting the legs, up to cyclic permutations, by an object
called a combinatorial map. Before giving the formal definition, we give a few examples.
\begin{itemize}
\item The first example was given in \eqref{eq:213}: more generally, on the sphere, there is a
  unique way to connect together $2r$ legs coming from two insertions; correspondingly, there is
  a single combinatorial map, often named a watermelon map in the literature:
  \begin{align}
    \label{eq:246}
    \tikzsetnextfilename{watermelon}
    \begin{tikzpicture}
      \node[bullet, inner sep = 1.5pt] at (0, 0) {};
      \node[bullet, inner sep = 1.5pt] at (3, 0) {};
      \draw (0, 0) to[bend right=40] (3, 0);
      \draw (0, 0) to[bend right=20] (3, 0);
      \draw (0, 0) to[bend left=20] (3, 0);
      \draw (0, 0) to[bend left=40] (3, 0);
      \node at (1.5, 0) {$\dots$};
    \end{tikzpicture}
  \end{align}
  Here and in the following, we draw the sphere as a plane with a point at infinity, and often
  use black instead of red lines for loop strands, to make diagrams more readable.
\item On the sphere with three punctures, there is also a single combinatorial map for any
  triplet of integers $(2r_1, 2r_2, 2r_3)$. Below we draw a few examples for different choices
  of $r_i$:
  \begin{align}
    \label{fig:cmaps}
    \tikzsetnextfilename{cmap31}
    \begin{tikzpicture}[baseline=(base), scale = .5]
      \coordinate (base) at (0, .8);
      \node[bigbullet, inner sep = 0] at (0, 0) (a) {};
      \node[bigbullet, inner sep = 0] at (3, 0) (c) {};
      \node[bigbullet, inner sep = 0] at (1.5, 2.6) (b) {};
      \draw (a) -- (c);
      \draw (b) -- (c);
      \draw (a) to [out = 75, in = -135] (b);
      \draw (a) to [out = 45, in = -105] (b);
      \node at (-4.5, -1.5) {$(2r_1, 2r_2, 2r_3)$:};
      \node at (1.5, -1.5) {$(3, 3, 2)$};
    \end{tikzpicture}
    \qquad \quad
    \tikzsetnextfilename{cmap32}
    \begin{tikzpicture}[baseline=(base), scale = .5]
      \coordinate (base) at (0, .8);
      \node[bigbullet, inner sep = 0] at (0, 0) (a) {};
      \node[bigbullet, inner sep = 0] at (3, 0) (c) {};
      \node[bigbullet, inner sep = 0] at (1.5, 2.6) (b) {};
      \draw (a) -- (c);
      \draw (a) -- (b);
      \draw (a) to [out = -15, in = -90] (3.5, 0) to [out = 90, in = 15] (a);
      \node at (1.5, -1.5) {$(4, 1, 1)$};
    \end{tikzpicture}
    \qquad \quad
    \tikzsetnextfilename{cmap33}
    \begin{tikzpicture}[baseline=(base), scale = .5]
      \coordinate (base) at (0, .8);
      \node[bigbullet, inner sep = 0] at (0, 0) (a) {};
      \node[bigbullet, inner sep = 0] at (3, 0) (c) {};
      \node[bigbullet, inner sep = 0] at (1.5, 2.6) (b) {};
      \draw (a) to [out = 75, in = -135] (b);
      \draw (a) to [out = 45, in = -105] (b);
      \draw (a) to [out = -15, in = -90] (3.5, 0) to [out = 90, in = 15] (a);
      \draw (a) to [out = -30, in = -90] (3.8, 0) to [out = 90, in = 30] (a);
      \node at (1.5, -1.5) {$(6, 2, 0)$};
    \end{tikzpicture}
  \end{align}
  Note that legs coming from an insertion are allowed to be contracted together if they wind
  around another insertion; what is forbidden is monogons, i.e. contractible faces.
\item Starting from four punctures, there is more than one map for a given set of $r_i$. For
  instance, for $(2r_1, 2r_2, 2r_3, 2r_4) = (2, 2, 1, 1)$, there are three maps:
  \begin{align}
    \tikzsetnextfilename{cmaps2211-1}
    \begin{tikzpicture}[baseline=(base), scale = .4]
      \coordinate (base) at (0, 1);
      \draw (0, 0) node[bigbullet, inner sep = 0pt]{};
      \draw (3, 0) node[bigbullet, inner sep = 0pt]{};
      \draw (0, 3) node[bigbullet, inner sep = 0pt]{};
      \draw (3, 3) node[bigbullet, inner sep = 0pt]{};
      \node[left] at (0, 0) {$_1$};
      \node[left] at (0, 3) {$_2$};
      \node[right] at (3, 3) {$_3$};
      \node[right] at (3, 0) {$_4$};
      \draw (0, 0) -- (0, 3);
      \draw (0, 0) to [out = 60, in = - 60] (0, 3);
      \draw (3, 0) -- (3, 3);
    \end{tikzpicture}
    \qquad \qquad
    \tikzsetnextfilename{cmaps2211-2}
    \begin{tikzpicture}[baseline=(base), scale = .4]
      \coordinate (base) at (0, 1);
      \draw (0, 0) node[bigbullet, inner sep = 0pt]{};
      \draw (3, 0) node[bigbullet, inner sep = 0pt]{};
      \draw (0, 3) node[bigbullet, inner sep = 0pt]{};
      \draw (3, 3) node[bigbullet, inner sep = 0pt]{};
      \node[left] at (0, 0) {$_1$};
      \node[left] at (0, 3) {$_2$};
      \node[right] at (3, 3) {$_3$};
      \node[right] at (3, 0) {$_4$};
      \draw (0, 0) -- (0, 3);
      \draw (0, 0) -- (3, 0);
      \draw (0, 3) -- (3, 3);
    \end{tikzpicture}
    \qquad \qquad
    \tikzsetnextfilename{cmaps2211-3}
    \begin{tikzpicture}[baseline=(base), scale = .4]
      \coordinate (base) at (0, 1);
      \draw (0, 0) node[bigbullet, inner sep = 0pt]{};
      \draw (3, 0) node[bigbullet, inner sep = 0pt]{};
      \draw (0, 3) node[bigbullet, inner sep = 0pt]{};
      \draw (3, 3) node[bigbullet, inner sep = 0pt]{};
      \node[left] at (0, 0) {$_1$};
      \node[left] at (0, 3) {$_2$};
      \node[right] at (3, 3) {$_3$};
      \node[right] at (3, 0) {$_4$};
      \draw (0, 0) -- (0, 3);
      \draw (3, 0) -- (0, 3);
      \draw (0, 0) to [out = -30, in = -135] (3.5, -.5) to [out = 45, in = -60] (3, 3);
    \end{tikzpicture}
    \label{eq:247}
  \end{align}
  For $(2r_1, 2r_2, 2r_3, 2r_4) = (3, 1, 1, 1)$, the two maps of \eqref{eq:248} only differ by
  the cyclic ordering of the three legs emitted by the first insertion: respectively $(234)$ and
  $(243)$ if we label legs coming from the first insertion by their endpoint. Since the transfer
  matrix preserves the cyclic ordering of legs, these two maps are independent from one another:
  the transfer matrix does not mix together the corresponding tensors inserted at the point $1$.
  \begin{align}
  \label{eq:248}
    \tikzsetnextfilename{cmap3111-1}
    \begin{tikzpicture}[baseline=(base), scale = .4]
      \coordinate (base) at (0, 1);
      \draw (0, 0) node[bigbullet, inner sep = 0pt]{};
      \draw (3, 0) node[bigbullet, inner sep = 0pt]{};
      \draw (0, 3) node[bigbullet, inner sep = 0pt]{};
      \draw (3, 3) node[bigbullet, inner sep = 0pt]{};
      \node[left] at (0, 0) {$_1$};
      \node[left] at (0, 3) {$_2$};
      \node[right] at (3, 3) {$_3$};
      \node[right] at (3, 0) {$_4$};
      \draw (0, 0) -- (3, 0);
      \draw (0, 0) -- (0, 3);
      \draw (0, 0) -- (3, 3);
    \end{tikzpicture}
    \qquad \qquad
    \tikzsetnextfilename{cmap3111-2}
    \begin{tikzpicture}[baseline=(base), scale = .4]
      \coordinate (base) at (0, 1);
      \draw (0, 0) node[bigbullet, inner sep = 0pt]{};
      \draw (3, 0) node[bigbullet, inner sep = 0pt]{};
      \draw (0, 3) node[bigbullet, inner sep = 0pt]{};
      \draw (3, 3) node[bigbullet, inner sep = 0pt]{};
      \node[left] at (0, 0) {$_1$};
      \node[left] at (0, 3) {$_2$};
      \node[above] at (3, 3) {$_3$};
      \node[right] at (3, 0) {$_4$};
      \draw (0, 0) -- (3, 0);
      \draw (0, 0) -- (0, 3);
      \draw (0, 0) to[out=-45, in=-35, looseness=2.5] (3, 3);
    \end{tikzpicture}
  \end{align}
\item On the torus with one puncture with $2$ legs, there is a single combinatorial map:
  \begin{align}
  \label{eq:249}
    \tikzsetnextfilename{torus1pt2legmap}
    \begin{tikzpicture}[scale=0.5]
      \draw (0, 0) ellipse (5 and 2.5);
      \draw[bend right=30] (-1.9,0.2) to (1.9, 0.2);
      \draw[bend left=30] (-1.6,0.05) to (1.6,0.05);
      \node[bullet, inner sep = 1.5pt] at (0, -1.4) {};
      \draw[red] (0, 0) ellipse (3.5 and 1.4);
    \end{tikzpicture}
  \end{align}
  The edge must form a non-contractible loop because of the constraint that defect lines cannot
  be contracted in $\mathcal{W}_{(1, 0)}$. The homotopy class of the loop is not part of the data of the
  map; the correlation is a sum over all possible configurations in which this loop is
  non-contractible.
\end{itemize}
These examples motivate the following definition. A combinatorial map is the data of a graph
with $n$ vertices of valencies $2r_i$, along with a cyclic ordering of the edges at each
vertex. We sometimes call the graph the underlying graph of the map. For instance, in the case
$(2r_1, 2r_2, 2r_3, 2r_4) = (3, 1, 1, 1)$ of example \eqref{eq:248}, there is a unique graph:
denoting the four vertices as $V=\{1, 2, 3, 4\}$, its edges are
$\{E_2 = (12), E_3 = (13) , E_4 = (14)\}$. But there are two combinatorial maps $m_1, m_2$, in
which the three edges coming out of $1$ are cyclically ordered as $(E_2E_3E_4)$ or as
$(E_2E_4E_3)$. For $(2r_1, 2r_2, 2r_3, 2r_4) = (1, 1, 1, 1)$, we saw in \eqref{eq:135} that
there are three corresponding graphs, with sets of edges respectively $\{(12), (34)\}$,
$\{(13), (24)\}$, $\{(14), (23)\}$.

An embedding of a graph with $N$ vertices into a surface $\Sigma_{g, N}$ is a drawing of the graph on
the surface, with the vertices of the graph at the $N$ marked points, and such that the edges of
the graph do not cross. We call embedding of a combinatorial map with $N$ vertices into an
oriented surface $\Sigma_{g, N}$ an embedding of the graph underlying the map, such that the
half-edges coming out of each vertex come in the cyclic order specified by the combinatorial
map, and such that there are no monogons, i.e. contractible faces. The figures \eqref{eq:248}
above show embeddings of the two combinatorial maps $m_1$ and $m_2$. The figure \eqref{eq:250}
below shows another embedding of $m_1$:
\begin{align}
  \label{eq:250}
  \tikzsetnextfilename{embedm1}
  \begin{tikzpicture}[baseline=(base), scale = .4]
    \coordinate (base) at (0, 1);
    \draw (0, 0) node[bullet, inner sep = 1.5pt]{};
    \draw (3, 0) node[bullet, inner sep = 1.5pt]{};
    \draw (0, 3) node[bullet, inner sep = 1.5pt]{};
    \draw (3, 3) node[bullet, inner sep = 1.5pt]{};
    \draw (0, 0) -- (0, 3);
    \draw (0, 0) to [out = 60, in = 0] (0, 3.5) to [out = 180, in = 180] (0, -.5)
    to [out = 0, in = -90] (3, 3);
    \draw (0, 0) to [out = 30, in = 0] (0, 4) to [out = 180, in = 180] (0, -1)
    to [out = 0, in = -135] (3, 0);
  \end{tikzpicture}
\end{align}
In the example \eqref{eq:248}, the two embeddings differ by the cyclic ordering of the legs at
the vertex $1$. The genus of a combinatorial map is defined as the smallest integer $g$ such
that the map can be embedded in a surface of genus $g$. We denote
\begin{align}
\label{eq:254}
  \mathcal{M}_{g, N}(2r_1, \dots, 2r_N) =
  \{ &\text{combinatorial maps with } N \text{ insertions of valencies }
  2r_1, \dots, 2r_N \nonumber \\
  & \qquad \text{ and genus } g \} \ .
\end{align}
The set $\mathcal{M}_{g, N}(2r_1, \dots, 2r_N)$ can only be non-empty if
\begin{align}
\label{eq:253}
\sum_{i=1}^N 2r_i \in \mathbb{N} \ .
\end{align}

In general, it is difficult to count the maps with a given $(g, N)$ \cite{dn10}. In the two
cases $(g, N) = (0, 4)$ and $(g, N) = (1, 1)$, there exist closed-form formulas for these
numbers \cite[(2.15)]{nrj23}, \cite[(2.11)]{rrj25}. These are the two cases for which
there is a single complex modulus \eqref{eq:239}.

We say that two ways of connecting the legs emitted by the insertions $V_{(r_i, s_i)}$ in a
correlation function $\left\langle \prod_{i=1}^N V_{(r_i, s_i)} \right\rangle$ on a surface $\Sigma_{g, N}$ are
combinatorially equivalent if the graphs they form on the surface are two embeddings of the same
combinatorial map. In this thesis, we will never make a distinction between combinatorially
equivalent configurations; our goal is to compute correlation functions of tensors, and there is
nothing in these correlations that constrains the topology of the strands of loops emitted by
the tensors.
\tikzexternaldisable
\begin{tcolorbox}
  In particular, this means that all correlation functions that we will compute will have to be
  single-valued objects, since two configurations of loops which can be obtained from one
  another by a monodromy of one of the insertion points are combinatorially equivalent.
\end{tcolorbox}
\tikzexternalenable
In principle, there is no reason to always identify configurations which are combinatorially
equivalent. We have already introduced in section \ref{sec: coulomb gas} partition functions
with a global symmetry defect line inserted, in which loops with different winding numbers have
different weights, even though they are combinatorially equivalent. In general, differentiating
between combinatorially equivalent configurations requires the introduction of topological
defects, which is beyond the scope of this manuscript.

\subsection{Correlation functions of tensors}

We now have all of the technology required to generalise the simple example of \eqref{eq:244}
and express the correlation functions of general tensors $\mathcal{O}^{a_1, \dots, a_k}$ in terms of
correlation functions of loop states $W_{(r_i, s_i)} \in \mathcal{W}_{(r_i, s_i)}$. The result will be
a generalisation of the relation given in \eqref{eq:39} between correlation functions of spins
and correlation functions of loops.

We consider a correlation function
\begin{align}
\label{eq:252}
\left\langle \prod_{i=1}^N \mathcal{O}^{a^i_1, \dots, a^i_{2r_i}}(z_i) \right\rangle^{\sum_g}
\end{align}
of $N$ tensors inserted at positions $z_i$, with $2r_i$ legs, on a surface $\Sigma_g$ of genus
$g$. In order to generalise the example of \eqref{eq:244}, we need a way to index all of the
possible ways of connecting the indices $a^i_j$ together. As in the right figure of
\eqref{eq:210}, we represent the punctures as pieces of cylinder attached to the surface. Each
index $a^i_j$, $j=1, \dots, 2r_i$ can be represented as a vertex on the circle at the end of the
insertion $i$:
\begin{align}
\label{eq:258}
  \tikzsetnextfilename{correltensors}
  \begin{tikzpicture}
    \draw (-2,1.2) circle (.2 and .5);
    \draw (-2,-1.2) circle (.2 and .5);
    \begin{scope}[shift={(2,1.2)}, xscale=.4]
      \draw (0,-.5) arc (-90:90:.5);
      \draw[dashed] (0,.5) arc (90:270:.5);
    \end{scope}
    \begin{scope}[shift={(2,-1.2)}, xscale=.4]
      \draw (0,-.5) arc (-90:90:.5);
      \draw[dashed] (0,.5) arc (90:270:.5);
    \end{scope}
    \begin{scope}[xscale=.4]
      \draw (0,-.9) arc (-90:90:.9);
      \draw[dashed] (0,.9) arc (90:270:.9);
    \end{scope}
    \draw[out=0, in=180] (-2,1.7) to (0,.9) to (2,1.7);
    \draw[out=0, in=180] (-2,-1.7) to (0,-.9) to (2,-1.7);
    \draw[out=0, in=0, looseness=2.5] (-2,-.7) to (-2,.7);
    \draw[out=180, in=180, looseness=2.5] (2,-.7) to (2,.7);
    \node[left] at (-2.4,1.2) {$\mathcal{O}^{a^2_1, a^2_2, a^2_3, a^2_4}$};
    \node[right] at (2.4,1.2) {$\mathcal{O}^{a^3_1}$};            
    \node[right] at (2.4,-1.2) {$\mathcal{O}^{a^4_1, a^4_3, a^4_2}$};
    \node[left] at (-2.4,-1.2) {$\mathcal{O}^{a^1_1, a^1_2}$};
    \foreach \i in {-0.6, -0.25, 0.25, 0.6}{
      \pgfmathsetmacro{\x}{-2 + 0.2*cos(90*\i)}
      \pgfmathsetmacro{\y}{1.2 + 0.5*sin(90*\i)}
      \node[bullet] at (\x, \y) {};
    }
    \foreach \i in {0}{
      \pgfmathsetmacro{\x}{2 + 0.2*cos(90*\i)}
      \pgfmathsetmacro{\y}{1.2 + 0.5*sin(90*\i)}
      \node[bullet] at (\x, \y) {};
    }
    \foreach \i in {-0.5, 0, 0.5}{
      \pgfmathsetmacro{\x}{2 + 0.2*cos(90*\i)}
      \pgfmathsetmacro{\y}{-1.2 + 0.5*sin(90*\i)}
      \node[bullet] at (\x, \y) {};
    }
    \foreach \i in {-0.5, 0.5}{
      \pgfmathsetmacro{\x}{-2 + 0.2*cos(90*\i)}
      \pgfmathsetmacro{\y}{-1.2 + 0.5*sin(90*\i)}
      \node[bullet] at (\x, \y) {};
    }
    \pgfmathsetmacro{\x}{-2 + 0.2*cos(90*0.25)}
    \pgfmathsetmacro{\y}{1.2 + 0.5*sin(90*0.25)}
    \pgfmathsetmacro{\z}{-2 + 0.2*cos(-90*0.25)}
    \pgfmathsetmacro{\t}{1.2 + 0.5*sin(-90*0.25)}
    \draw[thick, red, looseness=2] (\x, \y) to[out=0,in=0] (\z, \t);
    \pgfmathsetmacro{\x}{-2 + 0.2*cos(90*0.6)}
    \pgfmathsetmacro{\y}{1.2 + 0.5*sin(90*0.6)}
    \pgfmathsetmacro{\z}{2 + 0.2*cos(-90*0)}
    \pgfmathsetmacro{\t}{1.2 + 0.5*sin(-90*0)}
    \draw[thick, red, out=0, in=180] (\x, \y) to[out=-15] (0.3, 0.6) to (\z, \t);
    \pgfmathsetmacro{\x}{-2 + 0.2*cos(90*0.6)}
    \pgfmathsetmacro{\y}{1.2 + 0.5*sin(-90*0.6)}
    \pgfmathsetmacro{\z}{-2 + 0.2*cos(90*0.5)}
    \pgfmathsetmacro{\t}{-1.2 + 0.5*sin(90*0.5)}
    \draw[thick, red, out=0, in=0, looseness=2.5] (\x, \y) to (\z, \t);
    \pgfmathsetmacro{\x}{-2 + 0.2*cos(90*0.5)}
    \pgfmathsetmacro{\y}{-1.2 + 0.5*sin(-90*0.5)}
    \pgfmathsetmacro{\z}{2 + 0.2*cos(90*0.5)}
    \pgfmathsetmacro{\t}{-1.2 + 0.5*sin(90*0.5)}
    \draw[thick, red, out=0, in=180] (\x, \y) to (0.3, -0.6) to (\z, \t);
    \pgfmathsetmacro{\x}{2 + 0.2*cos(90*0)}
    \pgfmathsetmacro{\y}{-1.2 + 0.5*sin(-90*0)}
    \pgfmathsetmacro{\z}{2 + 0.2*cos(90*0.5)}
    \pgfmathsetmacro{\t}{-1.2 + 0.5*sin(-90*0.5)}
    \draw[thick, red, out=180, in=180, looseness=2] (\x, \y) to (\z, \t);
  \end{tikzpicture} \quad .
\end{align}
We call
\begin{align}
\label{eq:257}
  \pi_{g, N} (2r_1, \dots, 2r_N) = \{& \text{ pairings with } 2r_i \text{ vertices at each
                                       insertion } i \nonumber \\
  & \quad \text{ that can be embedded in } \Sigma_{g, N} \} \ .
\end{align}
The example \eqref{eq:258} is a pairing in $\pi_{(0, 4)}(2, 4, 1, 3)$.

To a given pairing $p \in \pi_{g, N}(2r_1, \dots, 2r_N)$, we can associate a unique combinatorial
map $M(p) \in \mathcal{M}_{g, N}(2r'_1, \dots, 2r'_N)$, by removing edges between
points at the same insertion, and joining the $2r_i$ vertices of each insertion into a unique
vertex. For instance, the pairing in \eqref{eq:258} corresponds to the combinatorial map
\begin{align}
\label{eq:259}
    \tikzsetnextfilename{cmap-4321-pairing}
    \begin{tikzpicture}[baseline=(base), scale = .4]
      \coordinate (base) at (0, 1);
      \draw (0, 0) node[bigbullet, inner sep = 0pt]{};
      \draw (3, 0) node[bigbullet, inner sep = 0pt]{};
      \draw (0, 3) node[bigbullet, inner sep = 0pt]{};
      \draw (3, 3) node[bigbullet, inner sep = 0pt]{};
      \node[left] at (0, 0) {$_1$};
      \node[left] at (0, 3) {$_2$};
      \node[right] at (3, 3) {$_3$};
      \node[right] at (3, 0) {$_4$};
      \draw (0, 0) -- (3, 0);
      \draw (0, 0) -- (0, 3);
      \draw (0, 3) -- (3, 3);
    \end{tikzpicture}
\end{align}
Conversely, for a given combinatorial map $M \in \mathcal{M}_{g, N}(2r'_1, \dots, 2r'_N)$, we denote
\begin{align}
\label{eq:262}
\pi(M) = \{ p \in \pi_{g, N}(2r_1, \dots, 2r_N), M(p) = M \}
\end{align}
the set of all pairings that give the combinatorial map $M$. If we choose a pairing $p_0 \in
\pi(M)$, all other pairings $p \in \pi(M)$ can be obtained by cyclically permuting at each insertion
the $2r'_i$ vertices that are connected to a different insertion. For all $p \in \pi(M)$, we denote
$\sigma(p) = (\sigma_1(p), \dots, \sigma_N(p)) \in \mathbb{Z}_{2r'_1} \times \dots \times \mathbb{Z}_{2r'_N}$ the cyclic permutations that send $p_0$
to $p$.
Moreover, for any pairing $p \in \pi_{g, N}(2r_1, \dots, 2r_N)$, we denote
\begin{align}
\label{eq:260}
\delta^{a_p} = \prod_{(kl) \in p} \delta^{a^{i_k}_k, a^{i_l}_l} \ ,
\end{align}
the product of Kronecker $\delta$ over all the edges of $\pi$, where in each term $i_k, i_l \in \{1,
\dots, N\}$ index the insertion points at which the two ends of the edge $(kl)$ sit.
\tikzexternaldisable
\begin{tcolorbox}
  In these notations, the correlation function \eqref{eq:252} of tensor operators can be written
  as
  \begin{multline}
    \label{eq:261}
    \left\langle \prod_{i=1}^N \mathcal{O}^{a^i_1, \dots, a^i_{2r_i}}(z_i) \right\rangle^{\sum_g} =
    \prod_{i=1}^N \left( \sum_{r'_i \overset{-1}= r_i}^0 \sum_{s_i \in \frac{1}{r'_i} \mathbb{Z} \cap (-1, 1]} \right) \\
    \sum_{M \in \mathcal{M}_{g, N}(2r')} 
    \sum_{p \in \pi(M)} \left(\prod_{j=1}^N e^{-i \pi \sigma_j(p) s_j} \delta^{a_p}\right)
      \left\langle \prod_{j=1}^N W_{(r'_j, s_j)} \right\rangle^M
  \end{multline}
  where we abbreviated $2r' = 2r'_1, \dots, 2r'_N$, the sums over $r'_i$ run in increments of
  $-1$. The vectors $W_{(r_i, s_i)}$ are the components of $\mathcal{O}^{a^i}$ in
  $\mathcal{W}_{(r_i, s_i)}$ in the bimodule decomposition \eqref{eq:107}. When $r'_i = 0$ the sum is
  instead over $s \in \beta^2 - 2 \mathbb{N} - 1$, such that the corresponding $W_{(0, s_j)}$ are in the module
  $\mathcal{W}_0$ of the identity, with associated conformal dimensions
  $\Delta \in \Delta_{(0, \beta^2 - 2 \mathbb{N} - 1)} + \mathbb{N} = \Delta_{(1, 2 \mathbb{N} + 1)} + \mathbb{N}$, which are the conformal dimensions
  found in the module of the identity \eqref{eq:215}.
\end{tcolorbox}
\tikzexternalenable
Let us explain the different terms of this formula. The correlation function of the tensors
$\mathcal{O}^{a^i}$ is the statistical sum over all loop configurations in which the $\sum2r_i$ legs of the
inserted tensors are paired together. This sum can be organised into different combinatorial
maps, as discussed around \eqref{eq:258}. The combinatorial maps that enter the correlation do
not all have exactly $2r_i$ legs at each insertion $i$. This is because there are pairings in
which $n < r_i$ pairs of labels of a same tensor are contracted together. These pairings
correspond to combinatorial maps with $r'_i = r_i - n$. Lastly, for a given combinatorial map
$M$, the legs out of each insertion must be cyclically symmetrised in order to obtain a
conformal primary; this is achieved by the factor
$\sum_{p \in \pi(M)} \left( \prod_{j=1}^N e^{- i \pi \sigma_j(p) s_j} \delta^{a_p} \right)$.

It is instructive to see how we can recover the two-point function \eqref{eq:244} from this
rather complicated formula. In this case, $N=3$, $r_1=r_2=\frac32$, so the sums over $r'_1, r'_2$
run over $\{\frac12, \frac32\}$.
\begin{itemize}
\item For $r'_1 = r'_2 = \frac32$, there is a single combinatorial map, the watermelon map
  represented in \eqref{eq:213}. There are three corresponding pairings, which are drawn in
  \eqref{eq:209}. The sum over $(s_1, s_2)$ has nine terms $\{0, \frac23, \frac43\}^2$. The
  terms with $s_1 \neq s_2$ vanish because the corresponding two-point functions
  $\left\langle W_{(\frac32, s_1)}W_{(\frac32, s_2)} \right\rangle$ vanish. The term $(s, s)$ has a
  coefficient
  $\delta^{a, d}\delta^{b, e}\delta^{c, f} + e^{-i \pi s} \delta^{a, e}\delta^{b, f} \delta^{c, d} + e^{-i \pi s} \delta^{a, f}\delta^{b, d}
  \delta^{c, e}$.
\item The terms with $r'_1 \neq r'_2$ vanish because the corresponding two-point functions
  $\left\langle W_{(r'_1, s_1)} W_{(r'_2, s_2)} \right\rangle$ vanish.
\item In the term $r'_1 = \frac12, r'_2 = \frac12$, there is only one term $s_i=0$, and 9
  pairings, giving the product of $\delta$ functions at the end of \eqref{eq:244}.
\end{itemize}
Thus, we recover \eqref{eq:244}.

\section{Conformal bootstrap}
\label{sec: bootstrap}

The formula \eqref{eq:261} reduces the problem of computing correlation functions of tensor
operators to a problem of computing correlation functions
$\left\langle \prod_i V_{(r_i, s_i)} \right\rangle$ of eigenstates of the transfer matrix. The remaining
sections of this chapter are dedicated to computing the simplest of these correlations. This can
be done exactly in the continuum limit, thanks in particular to the fact that the
representations of the conformal algebra have a simple, highest-weight structure.

\subsection{Conformal algebra}

The fact that the torus partition functions \eqref{eq:366} are expressed in terms of characters
of the conformal algebra is a strong indication that loop models are conformally invariant in
the continuum limit. Proving such a result from first principles is difficult in general
\cite{smir01}, but we will assume it in the following. In the continuum limit, eigenstates of
the discrete transfer matrix are replaced by eigenstates of the Hamiltonian, and they transform
under the action of conformal transformations.

\subsubsection{Witt algebra}

On a punctured surface $\Sigma_{g, N}$, the conformal transformations of a small disk-shaped
coordinate patch around a puncture $z_i$ form a group under composition. This group is
isomorphic to the group of conformal transformations of the punctured unit disk $\mathbb{D} \setminus
\{0\}$, which is the group of holomorphic or antiholomorphic Laurent series $\sum_{n \in \mathbb{Z}} a_n z^n$,
$\sum_{n \in \mathbb{Z}} a_n \bar z^n$. The Lie algebra of this group is the direct sum of two Witt algebras,
generated respectively by the holomorphic vector fields $\ell_n = -z^{n+1} \partial$ and their conjugates
$\bar\ell_n$. The two copies of the Witt algebra are respectively called left-moving and
right-moving, and denoted $\text{Witt}$ and $\overline{\text{Witt}}$.

The Lie bracket of the Witt algebra is given by
\begin{align}
\label{eq:255}
[\ell_n, \ell_m] = (n-m) \ell_{n+m} \ .
\end{align}
In particular, the generators $\ell_{-1}, \ell_0, \ell_1$ generate an $\mathfrak{sl}_2$ subalgebra of the
Witt algebra. On the Riemann sphere, they be exponentiated to the group
$PSL_2(\mathbb{C}) = SL_2(\mathbb{C}) / \mathbb{Z}_2$ of global conformal transformations, which are the
Möbius transformations
\begin{align}
\label{eq:265}
z \mapsto \frac{az+b}{cz+d}, \quad ad-bc = 1.
\end{align}
A Möbius transformation is completely fixed by the image of three points, and
conversely for any three points $z_1, z_2, z_3$ there exists a unique Möbius transformation that sends
them to the points $0, 1, \infty$:
\begin{align}
\label{eq:301}
z \mapsto \frac{(z - z_1)(z_2-z_3)}{(z_2-z_1)(z-z_3)} \ .
\end{align}
This image of any other point $z_4$ under this transformation is called the cross-ratio of the four-points.

On the torus, the group of global conformal transformations is the modular group $PSL_2(\mathbb{Z}) \subseteq PSL_2(\mathbb{C})$.

\subsubsection{Conformal algebra and representations}

The group of conformal transformations does not act linearly on the space of states.
From the point of view of lattice models, the reason is that the density of free energy on a
cylinder of circumference $L$ scales with $L$ as \cite{bcn86, aff86}:
\begin{align}
\label{eq:266}
f_0 = -\frac{1}{L} \log \Lambda_0 = C_0 - \frac{\pi c}{6 L^2},
\end{align}
where $C_0$ is a non-universal constant, and $c$ is a universal constant. In CFT language, this
means that the one-point function of the identity field is not invariant under a change of
metric: it has a Weyl anomaly. This implies that the algebra of conformal transformations acts
projectively on the space of states. Equivalently, the space of states transforms linearly under
the action of a central extension of the algebra of conformal transformation. The Witt algebra
has a unique central extension, called the Virasoro algebra and denoted $\mathrm{Vir}_c$ or
$\mathrm{Vir}$. We denote $L_n$ the generators of the Virasoro algebra, and $1$ its central
term. The Lie bracket of the Virasoro algebra is
\begin{align}
\label{eq:267}
[L_n, L_m] = (n-m) L_{n+m} + \frac{c}{12}n(n^2-1) \delta_{n+m, 0}1 \ .
\end{align}
Since the theories we study are invariant under parity, the parameter $c$ must be the same for
the left and right-moving Virasoro algebras. It is called the central charge. The space of
states is thus a module of the conformal algebra
\begin{align}
\label{eq:242}
\mathfrak{C}_c = \mathrm{Vir}_c \oplus \overline{\mathrm{Vir}}_c \ .
\end{align}

\subsubsection{Central charge of loop models}

For a critical lattice model the central charge can be extracted from the finite-size scaling of
the ground state from \eqref{eq:266}. In our case, we can deduce the value of the central charge
of loop models from the limit $\Im\tau \to \infty$ of the torus partition functions \eqref{eq:206}. We have
to be careful: some terms in the partition functions \eqref{eq:206} are dominant compared to the
terms coming from the module $\mathcal{W}_0$, because some states have a larger eigenvalue than the
leading eigenstate of the module $\mathcal{W}_0$. The central charge is given by the scaling of the terms
which correspond to the module $\mathcal{W}_0$, since this is the only term that appears when we compute
the cylinder partition function. These are the terms
$\sum_s \chi^d_{\left\langle 1, s \right\rangle}$. These terms are dominated by the first term
\begin{align}
\label{eq:268}
  (q \bar q)^{P^2_{(1, 1)} - \frac{1}{24}} = e^{-\frac{\pi \Im \tau}{6} (1 - 6(\beta - \beta^{-1})^2)}
  \underset{\Im \tau \to \infty}\sim (\Lambda_0)^{\Im \tau}
\end{align}
Comparing with \eqref{eq:266}, we deduce the value of the central charge as a function of the
parameter $\beta$, related to the parameters $n, Q$ according to \eqref{eq:270}:
\begin{align}
\label{eq:269}
  c = 13 - 6 \beta^2 - 6 \beta^{-2}, \qquad n = -2\cos \pi \beta^2 = \sqrt{Q}.
\end{align}

\subsubsection{Verma modules}

The Virasoro algebra is a Lie algebra of rank 1. It admits a triangular decomposition
\begin{align}
\label{eq:271}
\mathrm{Vir} = \mathrm{Vir}_+ \oplus \mathbb{C}L_0 \oplus \mathrm{Vir}_- \oplus \mathbb{C} \ , \quad \mathrm{Vir}_+ =
  \operatorname{Span} L_{n>0}, \ \mathrm{Vir}_- = \operatorname{Span} L_{n<0} \ ,
\end{align}
where $\mathbb{C}L_0$ is the Cartan subalgebra. This means that for any $P \in \mathbb{C}$ we can
construct a highest-weight module $\mathcal{V}_P$, called a Verma module, as
\begin{align}
\label{eq:272}
L_0 | V_P \rangle = \Delta(P) | V_P \rangle, \quad L_{n>0} | V_P \rangle = 0, \qquad \mathcal{V}_P = \mathcal{U}(\mathrm{Vir}) | V_P \rangle \ ,
\end{align}
where $\mathcal{U}(\mathrm{Vir})$ is the universal enveloping algebra of the Virasoro algebra, and the
relation between $\Delta$ and $P$ is given in \eqref{eq:277}. This means that $\mathcal{V}_P$ is defined as the
linear span
\begin{align}
\label{eq:308}
  \mathcal{V}_P = \operatorname{Span} \{ L | V_P \rangle, L \in \mathcal{L} \}, \qquad \mathcal{L} = \{ L_{-n_1} \dots L_{-n_k}, \ n_1 \geq
  \dots \geq n_k > 0, \ k \geq 0 \} \ ,
\end{align}
and the action of the
generators $L_n$ on the state $L_{-n_1} \dots L_{-n_k} | V_P \rangle$ is defined by using the
commutation relations \eqref{eq:267} to express it as a sum of elements of the basis. The action
of $L_0$ is given by
\begin{align}
\label{eq:274}
L_0 L | V_P \rangle = \left(\Delta(P) + |L| \right) L | V_P \rangle \ ,
\end{align}
where for $L = L_{-n_1} \dots L_{-n_k} \in \mathcal{L}$, we denote $|L| = \sum_{i=1}^k n_i$.
The states in the Verma module can be organised into weight spaces of $L_0$. In each weight
space, $L_0$ acts as $\Delta(P)+n$, $n \in \mathbb{N}$. A vector in the weight space of weight
$\Delta+n$ is called a descendant of level $n$, and the space of level-$n$ descendants has dimension
$p(n)$, the number of integer partitions of $n$. A vector $| v \rangle$ which satisfies $L_{n>0} | v
\rangle$, for all $n \in \mathbb{N}^{*}$ is called a primary state.

For any pair of momenta $(P, \bar P)$, we can form modules of the conformal algebra
$\mathfrak{C}_c$ \eqref{eq:242} by taking a tensor product
\begin{align}
  \mathcal{C}_{P, \bar P} = \mathcal{V}_P \otimes \mathcal{V}_{\bar P} \ ,
\end{align}
where the left- (respectively right-) moving Virasoro algebra acts on the left (respectively
right) tensorand. We also call the modules $\mathcal{C}_{P, \bar P}$ Verma modules.
 
\subsubsection{Degenerate representations}

When $P = P_{(r, s)}$, $r, s \in \mathbb{N}^{*}$, it can be shown that there exists a vector in the space
of descendants of level $rs \in \mathbb{N}^{*}$ that is a primary state. By definition, this state has
dimension
\begin{align}
\label{eq:273}
\Delta_{(r, s)} + rs = \Delta_{(r, -s)} \ .
\end{align}
This primary descendant is called a null vector, and we denote it as $| v_{(r, -s)} \rangle$. We
denote $L_{(r, s)} \in \mathcal{U}(\mathrm{Vir})$ the element such that
$| v_{(r, -s)} \rangle = L_{(r, s)} | V_{P_{(r, s)}} \rangle$. The condition
$L_{n>0} | v_{(r, -s)} \rangle = 0$ implies that the space
$\mathcal{U}(\mathrm{Vir})| v_{(r, -s)} \rangle$ is stable under the action of the Virasoro algebra, and is a
strict submodule of the Verma module $\mathcal{V}_{P_{(r,s)}}$, isomorphic to
$\mathcal{V}_{P_{(r, -s)}}$. The Verma module is thus not irreducible, and we can take the quotient
\begin{align}
\label{eq:275}
\mathcal{V}^d_{\left\langle r, s \right\rangle} = \mathcal{V}_{P_{(r, s)}} / \mathcal{V}_{P_{(r, -s)}} \ .
\end{align}
The module $\mathcal{V}^d_{\left\langle r, s \right\rangle}$ is called a degenerate module. In
$\mathcal{V}^d_{\left\langle r, s \right\rangle}$, $L_{(r, s)} | V_{(r, s)} \rangle = 0$. When
$\beta$ is generic, i.e. $\beta^2 \notin \mathbb{Q}$, $| V_{(r, -s)} \rangle$ is the unique null vector in the module
$\mathcal{V}_{P_{(r, s)}}$, so the module $\mathcal{V}^d_{\left\langle r, s \right\rangle}$ is irreducible \cite{ff84}. In
particular, for $r=s=1$, the Verma module $\mathcal{V}_{P_{(1, 1)}}$ has a null vector at level 1:
$L_{-1} | V_{P_{(1, 1)}} \rangle$. The quotient
$\mathcal{V}^d_{\left\langle 1, 1 \right\rangle}$ is called the identity module.

When $\beta^2 \in \mathbb{Q}$, there are more null vectors, which make the structure of the modules more
complicated. We will not discuss these properties here, since we focus on the generic case
$\beta^2 \notin \mathbb{Q}$.

\subsubsection{Shapovalov form}

Because of the triangular structure \eqref{eq:271}, modules of the Virasoro algebra admit a
natural bilinear form. We can define an adjunction morphism (anti-involution) of the Virasoro
algebra by
\begin{align}
\label{eq:278}
L_n^{\dagger} = L_{-n} \ .
\end{align}
This anti-involution leaves the Cartan subalgebra and the central term invariant, and exchanges
$\mathrm{Vir}_+$ and $\mathrm{Vir}_-$. There exists a unique symmetric bilinear form $\left\langle \cdot \middle|
  \cdot \right\rangle$ on any highest-weight module $\mathcal{V}$ of the Virasoro algebra of primary state $| V_p
\rangle$ which satisfies
\begin{align}
\label{eq:285}
\forall v, w, \quad \big\langle L v \big| w \big\rangle = \big\langle v \big| L^{\dagger} w \big\rangle, \qquad \left\langle V_P | V_P \right\rangle = 1 \ .
\end{align}
This form is called the Shapovalov form. Two vectors at different levels in a module are
orthogonal for the Shapovalov form. Moreover, the kernel $K$ of the Shapovalov form, i.e. the
set of vectors $v$ such that $\forall w, \left\langle v | w \right\rangle = 0$ is a maximal submodule of
$\mathcal{V}$, in the sense that $\mathcal{V}/K$ is always irreducible. In particular, if a descendant state
$| w \rangle \in \mathcal{V}$ is a primary, it is in the kernel $K$, which is why primary states that are
descendants of another primary are called null vectors. The matrix of the Shapovalov form in a
highest-weight module with primary state $V$ is $S_{L, L'} = \left\langle L V | L' V \right\rangle$. Note
that levels are orthogonal to each other: $S_{L, L'} = 0$ if $|L| \neq |L'|$.

\subsubsection{Characters}

As for any Lie algebra, we can define the character of a module $\mathcal{V}$ of the Virasoro algebra as a
formal power series in as many variables as the dimension of the Cartan subalgebra, here 1. We
choose the generator of the Cartan subalgebra to be $L_0 - \frac{c}{24}$, so the character of
$\mathcal{V}$ is:
\begin{align}
\label{eq:276}
\chi_{\mathcal{V}}(q) = \operatorname{Tr}_{\mathcal{V}} q^{L_0 - \frac{c}{24}} \ .
\end{align}
In a Verma module, the number of descendants at level $n$ being $p(n)$, the character can we
written as
\begin{align}
\label{eq:251}
\chi_{\mathcal{V}}(q) = \sum_{n \geq 0} p(n)q^{\Delta + n - \frac{c}{24}} = \frac{q^{P^2}}{\eta(q)} \ ,
\end{align}
using the expansion \eqref{eq:214} for the Dedekind $\eta$ function, and the relation
\eqref{eq:277} between $\Delta$ and $P^2$.
The character of the degenerate module $\mathcal{V}^d_{\left\langle r, s \right\rangle}$ can be obtained from the
quotient structure \eqref{eq:275}:
\begin{align}
\label{eq:256}
\chi_{\mathcal{V}^d_{\left\langle r, s \right\rangle}} = \chi_{(r, s)} - \chi_{(r, -s)} \ .
\end{align}

\subsubsection{Ward identities, state-operator correspondence}

Thanks to the highest-weight structure of modules of the Virasoro algebra, we can deduce
correlation functions of descendant states from correlation functions of primary states, via
identities called conformal Ward identities. The generator of local holomorphic transformations is
the stress-energy tensor
\begin{align}
\label{eq:290}
T(w) = \sum_{n \in \mathbb{Z}} \frac{L_n^{(z)}}{(w-z)^{n+2}} \ ,
\end{align}
where the generators $L_n^{(z)}$ are the generators of the local holomorphic transformations
around the point $w$.

To any state $| V \rangle$, we associate a field $V(z)$ which inserts the state $| V \rangle$ around the
point $z$, as discussed around \eqref{eq:210}. This is the state-operator correspondence. For
$| V \rangle$ a primary state,
\begin{align}
\label{eq:292}
T(w) V(z) = \sum_{n \geq 0} (w-z)^{n-2} L_{-n}^{(z)} V(z) \ ,
\end{align}
because the terms with $L_{n>0}$ are zero, by definition of a primary state. Thus,
\begin{align}
\label{eq:293}
T(w) V(z) = \frac{\Delta V(z)}{(w-z)^2}  + \frac{L_{-1} V(z)}{w-z} + O(1) ,
\end{align}
where $\Delta$ is the conformal dimension of $| V \rangle$. Because $\ell_{-1}$ is the generator of
translations in the Witt algebra, we assume in the following that it acts on fields as
\begin{align}
\label{eq:412}
L_{-1} V((z) = \partial V(z) \ .
\end{align}
On the sphere in particular, this allows to completely fix the correlation functions of
descendant fields in terms of correlation functions of primaries:
\begin{align}
\label{eq:321}
  \left\langle L_{-n}V_1(z_1) \prod_{i=2}^N V_i (z_i) \right\rangle
  &= \frac{1}{2\pi i} \oint_{z_1} (y-z_1)^{-n+1} \left\langle T(y) \prod_{i=1} V_{\Delta_i}(z_i) \right\rangle \mathrm{d}y
\end{align}
The integrand has poles at all $z_i$, determined by \eqref{eq:293}. If we assume that the
stress-energy tensor is a holomorphic 2-form on the sphere, which amounts to \cite{rib24}
\begin{align}
\label{eq:413}
T(z) \underset{z \to \infty}= O \left( \frac{1}{z^4} \right) \ ,
\end{align}
we obtain:
\begin{align}
  \left<L_{-n}V_{\Delta_1}(z_1)\prod_{i=2}^N V_i(z_i)\right>
  = \sum_{i=2}^N \left(-\frac{1}{z_{i1}^{n-1}}\frac{\partial}{\partial z_i} +
  \frac{n-1}{z_{i1}^n} \Delta_i\right) \left<\prod_{i=1}^N V_i(z_i) \right>\ .
  \label{eq:322}
\end{align}
These are the conformal Ward identities.

\subsubsection{BPZ equations}

The primary state $| V^d_{\left\langle 1, 2 \right\rangle} \rangle$ of a degenerate module $\mathcal{V}^d_{\left\langle r, s \right\rangle}$ \eqref{eq:275}
obeys the null vector equation $L_{(r, s)} | V \rangle = 0$.

Let us determine the explicit expression of $L_{(r, s)}$ in the particular case
$(r, s) = (1, 2)$. By definition, $L_{(1, 2)} | V^d_{\left\langle 1, 2 \right\rangle} \rangle$ is the null vector
of the Shapovalov form at level 2. In the basis $(L_{-1}^2, L_{-2})$ of the level 2, the
Shapovalov form has matrix
\begin{align}
\label{eq:302}
S^{(2)} =
  \begin{pmatrix}
    4\Delta(2\Delta+1) & 6\Delta \\
    6\Delta       & 4\Delta + \frac{c}{2}
  \end{pmatrix} \ .
\end{align}
This matrix has a null space for $\Delta \in \{ \Delta_{(1, 2)}, \Delta_{(2, 1)} \}$, with null vectors
\begin{align}
\label{eq:303}
L_{(1, 2)} = L_{-1}^2 - \beta^{-2} L_{-2} \ , \quad L_{(2, 1)} = L_{-1}^2 - \beta^2L_{-2} \ .
\end{align}
The vanishing of the null vector implies that
\begin{align}
\label{eq:307}
\left\langle L_{(1, 2)} V^d_{\left\langle 1, 2 \right\rangle}(z) \prod_{i = 1}^N V_i(z_i) \right\rangle = 0
\end{align}
on the sphere, for any fields $V_i$. By the conformal Ward identities, the correlation function
\eqref{eq:307} can be expressed as a differential operator. We obtain the BPZ equation:
\begin{align}
\label{eq:323}
D_{(1, 2)} \left\langle V^d_{\left\langle 1, 2 \right\rangle}(z) \prod_{i = 1}^N V_i(z_i) \right\rangle = 0 \ ,
\end{align}
where $D_{(1, 2)}$ is a differential operator, polynomial in $\partial_i$, $i \geq 1$ of degree $2$. More
generally, a correlation functions involving a degenerate field $V^d_{\left\langle r, s \right\rangle}$
obeys a differential equation of order $rs$.

In the particular case of sphere three-point functions
$G(z, z_1, z_2) = \left\langle V^d_{(1, 2)}(z) V_1(z_1)V_2(z_2) \right\rangle$, the dependence in the
positions is fixed as we show in \eqref{eq:298}. We can simplify the BPZ equations by writing
them in terms of a single variable, using $(\partial + \partial_1 + \partial_2)G = 0$ (translation invariance), and
$(z\partial + z_1 \partial_1 + z_2 \partial_2)G = 0$ (scale invariance). After eliminating
$\partial_1, \partial_2$ from \eqref{eq:322} and setting $z_1 = 0$, $z_2 = \infty$, we arrive at the constraint
\begin{align}
\label{eq:324}
\left( \partial^2 + \frac{\beta^{-2}}{z} \partial - \frac{\beta^{-2}\Delta_1}{z^2} \right) G(z, 0, \infty) = 0 \ .
\end{align}
Replacing $G(z, 0, \infty) = (-z)^{\alpha}, \alpha = \Delta_2 - \Delta_1 - \Delta_{(1, 2)}$, this amounts to
$\beta^{-2}(\alpha - \Delta_1) = \alpha(\alpha-1)$. This constrains $\alpha$, and after some rewriting in terms of the
momenta $P$ we arrive at the constraint
\begin{align}
\label{eq:317}
P_2 - P_1 \in \left\{ \pm \frac12 \beta^{-1} \right\} \ .
\end{align}
We encode this constraint in a fusion product, which specifies which triples of states can have
non-zero three-point functions:
\begin{align}
\label{eq:327}
\mathcal{V}^d_{\left\langle 1, 2 \right\rangle} \times \mathcal{V}_P = \sum_{\pm} \mathcal{V}_{P \pm \frac12 \beta^{-1}} \ .
\end{align}
The fusion product can be given a representation-theoretic meaning \cite{fswy23,im25}, but we
will not need it in this thesis. Equation \eqref{eq:327} can be rewritten in terms of Kac
indices as
\begin{align}
\label{eq:328}
\mathcal{V}^d_{\left\langle 1, 2 \right\rangle} \times \mathcal{V}_{P_{(r, s)}} = \bigoplus_{\pm} \mathcal{V}_{P_{(r, s \pm 1)}} \ .
\end{align}
In particular:
\begin{align}
\label{eq:330}
\mathcal{V}^d_{\left\langle 1, 2 \right\rangle} \times \mathcal{V}^d_{\left\langle 1, 2 \right\rangle} = \mathcal{V}^d_{\left\langle 1, 1 \right\rangle} \oplus \mathcal{V}^d_{\left\langle
  1, 3 \right\rangle} \ ,
\end{align}
and so the fusion of $\mathcal{V}^d_{\left\langle 1, 3 \right\rangle}$ with a Verma module $\mathcal{V}_P$ can be deduced from
those of $\mathcal{V}^d_{\left\langle 1, 2 \right\rangle}$ by associativity:
\begin{align}
\label{eq:331}
\mathcal{V}^d_{\left\langle 1, 3 \right\rangle} \times \mathcal{V}_P = \mathcal{V}_{P - \beta^{-1}} \oplus \mathcal{V}_P \oplus \mathcal{V}_{P + \beta^{-1}} \ .
\end{align}

\subsection{Conformal spectrum of loop models}

The scaling laws \eqref{eq:187} and \eqref{eq:266} imply that the critical limit of the transfer
matrix $T$ and the lattice translation operator $u$ are
\begin{align}
\label{eq:279}
  T &= e^{\frac{2\pi}{L}\left(L_0 + \bar L_0 - \frac{c}{12} \right)} \\
  u &= e^{\frac{2 i \pi}{L} (L_0 - \bar L_0)} \ .
\end{align}
The torus partition function \eqref{eq:121} thus becomes, in the continuum limit
\begin{align}
\label{eq:280}
Z(\tau) = \operatorname{Tr}_{\mathcal{S}} q^{L_0 - \frac{c}{24}} \bar q^{\bar L_0 - \frac{c}{24}} \ ,
\end{align}
where $\mathcal{S}$ is the space of states of the theory. Assuming that $\mathcal{S}$ can be decomposed as a direct
sum of indecomposable modules of the conformal algebra $\mathfrak{C}_c$:
\begin{align}
\label{eq:281}
\mathcal{S} = \bigoplus_i \mathcal{C}_i
\end{align}
where $i$ indexes irreducible modules of the conformal algebra, the partition function can be
written as
\begin{align}
\label{eq:282}
Z(\tau) = \sum_i \chi_i(q), \quad q = e^{2 i \pi \tau} \ .
\end{align}
It is not possible to completely identify the structure of the space of states from the torus
partition function: characters, being traces, cannot differentiate modules in which the Cartan
element $L_0 + \bar L_0 \in \mathfrak{C}_c$ acts diagonally from modules in which it has the same eigenvalues
but has Jordan blocks. This situation in fact happens in loop models when
$r, s \in \mathbb{N}^{*}$, as we explain in section \ref{subsec: log}. This can probably be attributed to
the fact that the modules $\mathcal{W}_{(r, s)}$, $r, s \in \mathbb{N}^{*}$ having a degenerate highest-weight
vector, as we argue at the end of \ref{sec: 3pt}.

Up to this detail, from the partition functions computed in \eqref{eq:201}, we can read off the
decompositions of the spaces of states of the $O(n)$, $PSU(n)$ and Potts CFTs
\begin{subequations}
  \label{eq:283}
  \begin{align}
    \mathcal{S}^{O(n)} &\underset{\mathfrak{C}_c \times O(n)}= \bigoplus_{s \in 2 \mathbb{N} + 1} \mathcal{C}^d_{\left\langle 1, s \right\rangle} \otimes [\,] \ \oplus
    \bigoplus_{r \in \frac12 \mathbb{N}^{*}} \bigoplus_{s \in \frac{1}{r} \mathbb{Z}} \mathcal{C}_{(r, s)} \otimes \Lambda_{(r, s)} \\
    \mathcal{S}^{PSU(n)} &\underset{\mathfrak{C}_c \times PSU(n)}= \bigoplus_{s \in \mathbb{N}^{*}} \mathcal{C}^d_{\left\langle 1, s \right\rangle} \otimes [\,] \ \oplus
    \bigoplus_{r \in \mathbb{N}^{*}} \bigoplus_{s \in \frac{1}{r} \mathbb{Z}} \mathcal{C}_{(r, s)} \otimes \Omega_{(r, s)} \\
    \mathcal{S}^{\text{Potts}} &\underset{\mathfrak{C}_c \times S_Q}= \bigoplus_{s \in \mathbb{N}^{*}} \mathcal{C}^d_{\left\langle 1, s \right\rangle} \otimes
    [\,] \ \oplus \bigoplus_{r \in \mathbb{N}+2} \bigoplus_{s \in \frac{1}{r} \mathbb{Z}} \mathcal{C}_{(r, s)} \otimes \Xi_{(r, s)} \ ,
  \end{align}
\end{subequations}
where we have introduced the following notations for modules of the conformal algebra $\mathfrak{C}_c$ (the
$\mathcal{C}$ stands for Conformal):
\begin{subequations}
    \label{eq:284}
  \begin{align}
    \mathcal{C}_{(r, s)} = \mathcal{V}_{P_{(r, s)}} \otimes \mathcal{V}_{P_{(r, -s)}}, \quad (r, s) \notin \mathbb{N}^{*} \times \mathbb{N}^{*} \ , \\
    \mathcal{C}^d_{\left\langle r, s \right\rangle} = \mathcal{V}^d_{\left\langle r, s \right\rangle} \otimes \mathcal{V}^d_{\left\langle r, s \right\rangle} \ .
  \end{align}
\end{subequations}
The modules $\mathcal{C}_{(r \neq 0, s)}$ are called non-diagonal modules, because their primary states have
different left and right conformal dimensions for $s \neq 0$. For $s=0$ we still call them
non-diagonal, because the fusion with a degenerate module
$\mathcal{C}^d_{\left\langle 1, s \right\rangle}$ generates non-diagonal modules
$\mathcal{C}_{(r, s \neq 0)}$ \eqref{eq:332}. The primary state of the non-diagonal module
$\mathcal{C}_{(r, s)}$ is denoted $| V_{(r, s)} \rangle$. It has conformal spin $rs$:
\begin{align}
\label{eq:286}
(L_0 - \bar L_0) | V_{(r, s)} \rangle = (L_0 - \bar L_0) | V_{P_{(r, s)}} \rangle \otimes | V_{P_{(r, -s)}} \rangle = rs
  | V_{(r, s)} \rangle \ .
\end{align}
The modules $\mathcal{C}_{(0, s)}$ are diagonal, and remain diagonal after fusion with $V^d_{\left\langle 1, 2 \right\rangle}$:
\begin{align}
  \label{eq:18}
  \mathcal{C}_{(0, s)} = \mathcal{V}_{P = \frac12 \beta^{-1} s} \otimes \mathcal{V}_{\bar P = \frac12 \beta^{-1} s} \ .
\end{align}
In the following we will often prefer the notation $\mathcal{C}_{(0, s)}$ over the notation $\mathcal{C}_{P, \bar
  P}$, which will allow us to write formulas in a unified way for non-diagonal fields $V_{(r,
  s)}$ and diagonal fields $V_{(0, s)}$.

In reality, it is not possible to completely identify the structure of the space of states from
the torus partition functions \eqref{eq:201}. Characters, being traces, cannot differentiate
modules in which the Cartan element $L_0 + \bar L_0 \in \mathfrak{C}_c$ acts diagonally from modules in which
it has the same eigenvalues but has Jordan blocks. This situation in fact happens in loop models
even at generic $\beta$, as we explain in section \ref{subsec: log}.

The chiral fusion rules \eqref{eq:327} a priori lead to four possible terms for the non-chiral
modules:
\begin{align}
\label{eq:329}
  \mathcal{C}^d_{\left\langle 1, 2 \right\rangle} \times \mathcal{C}_{(r, s)}
  = \bigoplus_{\pm, \pm} \mathcal{V}_{P_{(r, s \pm 1)}} \otimes \mathcal{V}_{P_{(r, -s \pm 1)}} \ .
\end{align}
However, the modules $\mathcal{V}_{P_{(r, s+1)}} \otimes \mathcal{V}_{P_{(r, -s+1)}}$ and $\mathcal{V}_{P_{(r, s-1)}} \otimes \mathcal{V}_{P_{(r,
    -s-1)}}$ have non-integer spin, so they are ruled out and we get the fusion rules
\begin{align}
\label{eq:332}
\mathcal{C}^d_{\left\langle 1, 2 \right\rangle} \times \mathcal{C}_{(r, s)} = \bigoplus_{\pm} \mathcal{C}_{(r, s\pm1)} \ .
\end{align}

A basic axiom of CFT is that the set of conformal dimensions $\Re(\Delta+\bar\Delta)$ must be bounded from
below, which is required for the convergence of OPEs \cite{fms97}. In our case, the spectra
\eqref{eq:283} are bounded from below if and only if $\Re \beta^2 > 0$, since:
\begin{align}
\label{eq:287}
\Re (\Delta_{(r, s)} + \Delta_{(r, -s)}) = \frac12 (r^2 \Re \beta^2 + s^2 \Re \beta^{-2}) - \frac{c-1}{12} \ .
\end{align}
This corresponds to the range
\begin{align}
\label{eq:288}
\Re c < 13 \ .
\end{align}
These spectra thus fundamentally cannot be extended further in the complex $c$-plane. This rules
out loop models from the list of potential CFTs dual to gravity in AdS$_3$ space, since in the
weakly-coupled limit a theory dual to gravity must have $c \gg 1$ \cite{bh86}.

\subsection{Conformal blocks}
\label{subsec: blocks}

An arbitrary punctured Riemann surface $\Sigma_{g, N}$ can always be cut into $2g-2+N$ pairs of
pants, using $\dim_{\mathbb{C}}\mathcal{T}_{g, N}$ cutting curves; this is how the result \eqref{eq:239}
is derived. We show an example of decomposition of a $(g, N) = (2, 1)$ surface in \eqref{eq:296}
\begin{align}
\label{eq:296}
  \tikzsetnextfilename{2tor-pants}
  \begin{tikzpicture}[xscale=0.8]
    \draw[in=180, out=0] (-6,-1.5) to (-3,-.5) to (0,-1.5);
    \draw[out=0, in=0, looseness=2.5] (0, -1.5) to (0, 1.5);
    \draw[in=180, out=0] (-6,1.5) to (-3,.5) to (0,1.5);
    \draw[out=180, in=180, looseness=2.5] (-6,1.5) to (-6,-1.5);
    \draw[bend right=40] (-.9,0.1) to (.9,.1);
    \draw[bend left=40] (-.75,0) to (.75,0);
    \draw[bend right=40] (-6.9,0.1) to (-5.1,0.1);
    \draw[bend left=40] (-6.75,0) to (-5.25,0);
    \draw[very thick, blue] (-3, -0.5) arc (-90:90:0.2 and 0.5);
    \draw[very thick, blue, dashed] (-3, 0.5) arc (90:270:0.2 and 0.5);
    \draw[very thick, blue] (0.75, 0) arc (180:0:0.71 and 0.3);
    \draw[very thick, blue, dashed] (0.75, 0) arc (180:0:0.71 and -0.3);
    \draw[very thick, blue] (-6.75, 0) arc (0:180:0.71 and 0.3);
    \draw[very thick, blue, dashed] (-6.75, 0) arc (0:180:0.71 and -0.3);
    \node[draw, thick, inner sep=2pt, cross out] at (-6, -0.75) {};
    \draw[very thick, blue] (-5.5, -0.15) to[out=30,in=30] (-4.9,-1.2);
    \draw[very thick, blue, dashed] (-5.5, -0.15) to[out=-150,in=-150] (-4.9,-1.2);
  \end{tikzpicture} \ .
\end{align}
This gives a special role to the pair of pants surface $\Sigma_{0, 3}$, which is the building
block of all correlation functions:
\begin{align}
\label{eq:297}
  \tikzsetnextfilename{basicpants}
  \begin{tikzpicture}[scale=1.2]
    \draw (-2,0.9) circle (0.2 and 0.5);
    \draw (-2,-0.9) circle (0.2 and 0.5);
    \draw (0.2,-0.5) arc (-90:90:0.2 and 0.5);
    \draw[dashed] (0.2,0.5) arc (90:270:0.2 and 0.5);
    \draw[out=0, in=180] (-2,1.4)  to (0,0.5)  to (0.2, 0.5);
    \draw[out=0, in=180] (-2,-1.4) to (0,-0.5) to (0.2,-0.5);
    \draw[out=0, in=0, looseness=3] (-2,-.4) to (-2,.4);
    \node[draw, cross out, inner sep=2pt] at (-2,0.9) {};
    \node[draw, cross out, inner sep=2pt] at (-2,-0.9) {};
    \node[draw, cross out, inner sep=2pt] at (0.2,0) {};            
    \node[left] at (-2.2,0.9) {2};
    \node[right] at (0.4,0) {3};            
    \node[left] at (-2.2,-0.9) {1}; 
  \end{tikzpicture} \quad .
\end{align}
Since $\dim \mathcal{T}_{0, 3} = 0$, this surface has no conformal moduli, and the correlation functions
of any states $1, 2$ and $3$ are entirely determined by global conformal symmetry. The pair of pants
is in the same conformal class as the three-punctured sphere. In stereographic coordinates on
the sphere, denoting $z_1, z_2, z_3$ the coordinates of the field insertions, the three-point
functions of three primary states are given by
\begin{align}
\label{eq:298}
\left\langle V_1(z_1) V_2(z_2) V_3(z_3) \right\rangle = C_{123}|z_{12}^{\Delta_3 - \Delta_1 - \Delta_2}|^2
  |z_{13}^{\Delta_2 - \Delta_1 - \Delta_3}|^2 |z_{23}^{\Delta_1 - \Delta_2 - \Delta_3}|^2 \ .
\end{align}
We used the notations $z_{ij} = z_i - z_j$, and
\begin{align}
\label{eq:291}
|f(c, \Delta, z)|^2 = f(c, \Delta, z) \bar f(c, \bar\Delta, \bar z)
\end{align}
for any function $f$ of the central charge $c$, conformal dimensions $\Delta$ and complex coordinate
$z$. Note that $\bar z$ is the complex conjugate of $z$, while $\bar\Delta$ is the right-moving
conformal dimension, which is in general not the complex conjugate of the left-moving conformal
dimension. The constants $C_{123}$ are called three-point structure constants. The form
\eqref{eq:298} can be derived from the global Ward identities on the sphere, which are obtained
by inserting \eqref{eq:293} into a correlation function $\left\langle T(y) \prod V_i(z_i) \right\rangle$:
\begin{align}
  \label{eq:299}
  \left< \prod_{i=1}^N V_{\Delta_i}(z_i) \right>
  = \prod_{i=1}^N (cz_i +d)^{-2\Delta_i}\left< \prod_{i=1}^N  V_{\Delta_i}\left(\frac{az_i+b}{cz_i+d}\right)
  \right> \ .
\end{align}
In this formalism, the two-point functions are tubes, which are a neutral element for the
operation of gluing surfaces. And indeed, they are fixed by global conformal symmetry to
\begin{align}
\label{eq:9}
\left\langle V_1(z_1) V_2(z_2) \right\rangle = \frac{B_1 \delta_{\Delta_1, \Delta_2}}{|z_{12}^{\Delta_1}|^2} \ .
\end{align}

In order to compute an arbitrary correlation function using a pair of pants decomposition as in
\eqref{eq:296}, we need to glue together the boundary circles of each pair of pants. In the
Hamiltonian formalism, gluing means tracing over the space of states. Every cut is called a channel.

The simplest examples of decompositions are for the four-pointed sphere $\Sigma_{0, 4}$ and the one-pointed
torus $\Sigma_{0, 1}$, which can be obtained by gluing along a single circle as follows:
\label{eq:289}
\begin{align}
  \tikzsetnextfilename{4ptpant-conf}
  \begin{tikzpicture}[scale=0.7]
    \draw (-2,1.2) circle (.2 and .5);
    \draw (-2,-1.2) circle (.2 and .5);
    \begin{scope}[shift={(2,1.2)}, xscale=.4]
      \draw (0,-.5) arc (-90:90:.5);
      \draw[dashed] (0,.5) arc (90:270:.5);
    \end{scope}
    \begin{scope}[shift={(2,-1.2)}, xscale=.4]
      \draw (0,-.5) arc (-90:90:.5);
      \draw[dashed] (0,.5) arc (90:270:.5);
    \end{scope}
    \begin{scope}[xscale=.4]
      \draw[thick, blue] (0,-.9) arc (-90:90:.9);
      \draw[dashed, thick, blue] (0,.9) arc (90:270:.9);
    \end{scope}
    \draw[out=0, in=180] (-2,1.7) to (0,.9) to (2,1.7);
    \draw[out=0, in=180] (-2,-1.7) to (0,-.9) to (2,-1.7);
    \draw[out=0, in=0, looseness=2.5] (-2,-.7) to (-2,.7);
    \draw[out=180, in=180, looseness=2.5] (2,-.7) to (2,.7);
    \node[draw, cross out, inner sep=2pt] at (-2,1.2) {};
    \node[draw, cross out, inner sep=2pt] at (2,1.2) {};
    \node[draw, cross out, inner sep=2pt] at (2,-1.2) {};
    \node[draw, cross out, inner sep=2pt] at (-2,-1.2) {};
    \node[above] at (-2.4,1.7) {$V_{(r_2, s_2)}$};
    \node[above] at (2.4,1.7) {$V_{(r_3, s_3)}$};
    \node[below] at (2.4,-1.7) {$V_{(r_4, s_4)}$};
    \node[below] at (-2.4,-1.7) {$V_{(r_1, s_1)}$};
  \end{tikzpicture} \hspace{-1cm} \qquad ,
  \qquad \qquad
  \tikzsetnextfilename{torus1pt-conf}
  \begin{tikzpicture}[scale=0.7]
    \draw (0, 0) circle (0.2 and 0.5);
    \draw (0, 0.5) to[out=0, in=180] (3, 1.5) to[out=0, in=0, looseness=2.5] (3, -1.5)
    to[out=180, in=0] (0, -0.5);
    \draw[bend right=40] (2.1,0.1) to (3.9,.1);
    \draw[bend left=40] (2.25,0) to (3.75,0);
    \draw[very thick, blue] (3.75, 0) arc (180:0:0.71 and 0.3);
    \draw[very thick, blue, dashed] (3.75, 0) arc (180:0:0.71 and -0.3);
    \node[draw, cross out, inner sep=2pt] at (0,0) {};
    \node[left] at (-0.2, 0) {$V_{(r_1, s_1)}$};
  \end{tikzpicture} \ .
  \label{eq:305}
\end{align}
The states on the blue circles are, by definition, traced over, and are called channel states or
fields. The trace over the space of states can be factorized using the bimodule decompositions
\eqref{eq:107}, into a trace over the conformal modules $\mathcal{C}$, and a trace over the centralising
modules $G_{(r, s)}$. We will come back to this point in section \ref{sec: alg} when we study four-point functions and one-point functions of loop models.

For now, let us ignore the part coming from the modules $G_{(r, s)}$ and focus on the trace over
the conformal modules. The traces represented in \eqref{eq:305} over a module $\mathcal{C}$ of the
conformal algebra are called non-chiral conformal blocks, and denoted
$\mathcal{G}_{\mathcal{C}}$. If the module $\mathcal{C}$ is factorised into chiral modules as
$\mathcal{C} = \mathcal{V}_L \otimes \mathcal{V}_R$, the non-chiral block $\mathcal{G}_{\mathcal{C}}$ can be factorized into left-moving and right-moving parts,
called chiral conformal blocks:
\begin{align}
\label{eq:25}
\mathcal{G}_{\mathcal{C}} = D_V \mathcal{F}_{\mathcal{V}_L} \bar{\mathcal{F}}_{\mathcal{V}_R} \ .
\end{align}
In \eqref{eq:25}, we left out the three-point structure constants $D_V$ corresponding to the
pairs of pants in \eqref{eq:305} with the primary state $V \in \mathcal{C}$ in the channel, since these are
non-chiral objects. Explicitly:
\begin{subequations}
  \label{eq:373}
  \begin{align}
    \text{    On the sphere:  }        D_V &= \frac{C_{V_1V_2V}C_{VV_3V_4}}{B_V} \label{eq:336} \\
    \text{    On the torus:           }D_V &= \frac{C_{V_1VV}}{B_V} \label{eq:349}
  \end{align}
\end{subequations}
Many authors define the non-chiral blocks $\mathcal{G}_{\mathcal{C}}$ as products of left and right conformal
blocks, leaving out the structure constant $D_V$. Our definition of the conformal blocks with
the structure constants $D_V$ included is natural in the Hamiltonian approach \cite{eber23}:
conformal blocks are traces over conformal modules. With this definition, conformal blocks are
model-dependent.

The chiral blocks $\mathcal{F}_{\mathcal{V}}$ depend only on the holomorphic coordinates $z_i$. They are not
single-valued functions; this is already clear in the case of the three point function
\eqref{eq:298}, which has non-integer powers of $z_{ij}$. In a chiral module, we can compute the
conformal blocks from \eqref{eq:305} by inserting a resolution of the identity in the channel:
\begin{align}
\label{eq:326}
\operatorname{Id}_{\mathcal{V}} = \sum_{L, L' \in \mathcal{L}} S^{-1}_{L, L'} | L \rangle \langle L' | \ ,
\end{align}
where $\mathcal{L}$ is a basis of the module, $B_V$ is the two-point structure constant
$B = \left\langle V V \right\rangle$, and $S^{-1}_{L, L'}$ is the matrix inverse of the Shapovalov form,
normalised such that $\left\langle V | V \right\rangle = 1$.

It is customary to represent blocks with a line for each tube in the figures \eqref{eq:305}
\begin{align}
\label{eq:393}
  \tikzsetnextfilename{blocklines4}
  \begin{tikzpicture}[scale=0.5]
    \draw (0, 0) -- node[midway, below] {$V$} (2, 0);
    \draw (0, 0) -- (-1, 1) node[above left] {$V_{(r_2, s_2)}$} ;
    \draw (0, 0) -- (-1, -1) node[below left] {$V_{(r_1, s_1)}$} ;
    \draw (2, 0) -- (3, 1) node[above right] {$V_{(r_3, s_3)}$} ;
    \draw (2, 0) -- (3, -1) node[below right] {$V_{(r_4, s_4)}$} ;
  \end{tikzpicture} \qquad \qquad
  \tikzsetnextfilename{blocklines1}
  \begin{tikzpicture}[scale=0.5]
    \draw (0, 0) -- (2, 0);
    \draw (2, 0) to[out=35, in=90] (4, 0) to[out=-90, in=-35] (2, 0);
    \node[left] at (0, 0) {$V_{(r_1, s_1)}$} ;
    \node[right] at (4, 0) {$V$};
  \end{tikzpicture} \quad .
\end{align}

\subsubsection{Torus one-point conformal blocks}

We first focus on the case $(g, N) = (1, 1)$, which is represented in the right figure of
\eqref{eq:305}. We focus on the holomorphic part. After inserting the identity as \eqref{eq:326}
in the trace, we have to compute
\begin{align}
  \label{eq:309}
  \tikzsetnextfilename{1ptpant-right}
  \mathcal{F}_{\mathcal{V}} =  \sum_{L, L'} S^{-1}_{L, L'}
  \begin{tikzpicture}[xscale=-1]
    \draw[thick, blue] (-2,0.5) arc (-90:90:-0.2 and 0.7);
    \draw[dashed, thick, blue] (-2,0.5) arc (-90:90:0.2 and 0.7);
    \draw[thick, blue] (-2,-1.9) arc (-90:90:-.2 and .7);
    \draw[dashed, thick, blue] (-2,-1.9) arc (-90:90:0.2 and 0.7);
    \begin{scope}[xscale=.4]
      \draw (0,-0.5) arc (-90:90:0.5);
      \draw (0,0.5) arc (90:270:0.5);
    \end{scope}
    \draw[out=0, in=180] (-2,1.9) to (0,0.5);
    \draw[out=0, in=180] (-2,-1.9) to (0,-0.5);
    \draw[out=0, in=0, looseness=2.5] (-2,-0.5) to (-2,0.5);
    \node[draw, cross out, inner sep=2pt] at (0,0) {};
    \node[right] at (-2.2,1.2) {$LV$};
    \node[right] at (-2.2,-1.2) {$L'V$};
    \node[left] at (0.2, 0) {$1$};
  \end{tikzpicture} \ ,
\end{align}
where $V$ denotes the primary state in $\mathcal{V}$. Denoting $\tau$ the modulus of the torus, and
$q = e^{2 i \pi \tau}$, the torus coordinates can be mapped to the stereographic coordinates of the
sphere using the exponential map of \eqref{eq:243}. The Weyl anomaly produces a term
$q^{-\frac{c}{24}}$, and we obtain the series expansion
\begin{align}
\label{eq:300}
  \mathcal{F}_{\mathcal{V}} &= \operatorname{Tr}_{\mathcal{V}} \left\langle LV | V_1 q^{L_0 - \frac{c}{24}} \right\rangle \nonumber \\ 
  &= \sum_{L, L'} S^{-1}_{L, L'} q^{\Delta + |L| - \frac{c}{24}} \langle LV(0) V_1(1) L'V(\infty) \rangle \ .
\end{align}
By using local conformal Ward identities, we can reduce the chiral part of the three-point
function $\left\langle LV V_1 L'V \right\rangle$ to the three-point function of the primary states:
\begin{align}
\label{eq:304}
\left\langle LV V_1 L'V \right\rangle = g^{L, L'}(\Delta, \Delta_1) \left\langle V V_1 V \right\rangle \ ,
\end{align}
for known constants $g^{L, L'}(\Delta, \Delta_1)$. We will show in equation \eqref{eq:320} how to obtain
the coefficients $g^{L, 1}$, and the general coefficients can be obtained by similar
techniques. Since we present a more efficient way to compute the conformal blocks in
\eqref{eq:319}, we do not display an explicit expression for $g^{L, L'}$. Plugging
\eqref{eq:304} into \eqref{eq:300} gives an expression for the block:
\begin{align}
\label{eq:306}
  \mathcal{F}_{\mathcal{V}}(q) = q^{\Delta - \frac{c}{24}} \sum_{L, L'} S^{-1}_{L, L'} g^{L, L'} \ .
\end{align}

\subsubsection{Zamolodchikov's recursion}

The formula \eqref{eq:306} is explicit, but impractical because it requires computing the
inverse of the Shapovalov form, which is computationnally expensive. An efficient formula for
computing the conformal blocks $\mathcal{F}_{\mathcal{V}}(q)$ can be obtained by analysing their analytic properties
as a function of the weight $\Delta$ of the Verma module $\mathcal{V}$. When $\Delta$ is not one of the degenerate
values $\Delta_{(r, s)}$, the Shapovalov form is non-degenerate. At $\Delta = \Delta_{(r, s)}$, the Shapovalov
form at levels $\geq rs$ has a kernel; its matrix is thus not invertible. Let us denote
$| \chi \rangle = L_{(r, s)} | V_{\Delta} \rangle$ the state which becomes null at
$\Delta = \Delta_{(r, s)}$. We choose a basis for the space of descendants in the Verma module
$\mathcal{V}_{\Delta}$ such that the basis contains all the descendants $L | \chi \rangle$. The singular matrix elements
are all the $S^{-1}_{L\chi, L'\chi}(\Delta)$, and they have the pole
\begin{align}
\label{eq:314}
S^{-1}_{L\chi, L'\chi}(\Delta) = \frac{1}{\Delta - \Delta_{(r, s)}} S^{-1}_{L, L'}(\Delta_{(r, -s)}) \frac{1}{\left\langle \chi |
  \partial_{\Delta} \chi \right\rangle} .
\end{align}
We arrive at
\begin{align}
\label{eq:315}
\mathop{\mathrm{Res}}_{\Delta_{(r, s)}} \mathcal{F}_{\Delta}(q) = R_{rs} \mathcal{F}_{\Delta_{(r, -s)}}(q) \ ,
\end{align}
where
\begin{align}
\label{eq:316}
R_{r, s} = \frac{\langle \chi | V_1 | \chi \rangle}{\langle \chi | \partial_{\Delta}\chi \rangle}
\end{align}
is called a Virasoro block residue. This residue can be computed explicitly \cite{zam03,hjs09}, with
the result
\begin{align}
\label{eq:318}
R_{r, s} = D_{m, n}^{-1} \prod_{r\overset{2}{=}1-2m}^{2m-1} \prod_{s\overset{2}{=}1-2n}^{2n-1} (P_1 - P_{(r,
  s)}) \ , \quad
  D_{m, n} = 2\prod_{r=1-m}^m \prod_{\substack{s=1-n\\(r, s) \notin \{(0, 0), (m,
  n)\}}}^n 2P_{(r,s)} \ .
\end{align}
Assuming that the block $\mathcal{F}_{\Delta}$ is meromorphic in $\Delta$, \eqref{eq:315} completely fixes the block
once we know its value at any point. In \cite{hjs09}, the authors identified the
$\Delta\to\infty$ limit of the block, leading to the result
\begin{align}
\label{eq:319}
\mathcal{F}_P(q) = \frac{q^{P^2}}{\eta(q)} H_P(q), \quad H_P(q) = 1 + \sum_{r, s \geq 1} \frac{q^{rs}}{P^2 - P^2_{(r,
  s)}} R_{r, s} H_{P_{(r, -s)}}(q) \ .
\end{align}
When the external field $V_1$ is the identity, all the residues $R_{rs}$ vanish and we recover
the expression \eqref{eq:241} of the character of the Verma module.

A numerical implementation of the Zamolodchikov recursion for torus 1-point blocks, as well as
the recursion for the sphere four-point blocks \eqref{eq:313} is publicly available as a Julia
package \cite{roux252}. The package is capable of computing the blocks to an arbitrary
precision. On benchmarks, we found the Julia implementation to outperform a previous Python
implementation \cite{rng22b} by a factor $\sim 200$. The Python implementation does not implement
the recursion for torus blocks. The Python implementation was used to produce the numerical
results of \cite{nrj23}, and the Julia implementation was used for the
results of \cite{rrj25}, part of which are presented in section \ref{sec: alg}.

\subsubsection{Sphere four-point conformal blocks}

In the four-point conformal block represented on the left of \eqref{eq:305}, we can set the
positions of the four insertion points to $0, 1, \infty, z$, where $z$ is the cross ratio of the four
coordinates of the insertions. We again focus on the holomorphic chiral block, and insert the
resolution of the identity \eqref{eq:326}.
The trace thus reduces to
\begin{align}
\label{eq:325}
  \mathcal{F}_{\mathcal{V}} &= \sum_{L, L'} \left\langle V_1(z)V_2(0) LV(\infty) \right\rangle \left\langle L'V(0) V_3(\infty)V_4(1) \right\rangle
  S^{-1}_{L, L'} \\
  &= z^{\Delta - \Delta_1 - \Delta_2} \sum_{L, L'} z^{|L|} g^L_{\Delta, \Delta_1, \Delta_2} g^{L'}_{\Delta, \Delta_1, \Delta_2} S_{L, L'}^{-1}\ .
\end{align}
The coefficients $g^L$ are fixed by conformal Ward identities \cite[(1.53), (1.81)]{rib24}:
\begin{align}
\label{eq:320}
  g^L_{\Delta, \Delta_1, \Delta_2} = \prod_{i = 1}^k \left( n_i \Delta_1 - \Delta_2 + \Delta + \sum_{j=i+1}^k n_j \right) \ , \quad
  L = \prod_{i=1}^k L_{-n_i} \ .
\end{align}
Plugging this in \eqref{eq:325} gives an explicit series expansions for the conformal block.

Like torus one-point blocks, four-point blocks have poles at degenerate values of the channel
dimension, from which they can be computed more efficiently than with the series expansion
\eqref{eq:325}:
\begin{align}
\label{eq:382}
\mathop{\mathrm{Res}}_{\Delta_{(r, s)}} \mathcal{F}_{\Delta}(q) = R_{rs} \mathcal{F}_{\Delta_{(r, -s)}}(q) \ ,
\end{align}
where \cite{zam03, rib24}
\begin{align}
\label{eq:383}
  R_{m, n} = D_{m, n}^{-1} \prod_{r\overset{2}=1-m}^{m-1} \prod_{s = 1-n}^{n-1} \prod_{\pm} (P_2 \pm P_1 +
  P_{(r, s)}) (P_3 \pm P_4 + P_{(r, s)}) \ .
\end{align}
This leads to a recursive formula in the elliptic nome
\begin{align}
\label{eq:311}
q = e^{i \pi \tau} \ , \quad \tau = i \frac{K(1-z)}{K(z)} \ ,
\end{align}
where $K$ is the complete elliptic integral of the first kind, and $z$ is the cross-ratio, which
can be recovered from $q$ by
\begin{align}
\label{eq:312}
z = \frac{\theta_2(q)^4}{\theta_3(q)^4} \ .
\end{align}
The functions $\theta_2, \theta_3$ are Jacobi's theta functions. In terms of these variables, the block
can be written as
\begin{align}
  \label{eq:310}
  \mathcal{F}_{\mathcal{V}} = A(q) (16q)^{P^2} H_{\mathcal{V}}(q) \ , \quad
  A(q) = \prod_{k=2,3,4} \theta_k^{-4}(q)^{P_k^2+(-)^k\Delta_1}\ ,
\end{align}
where $H_{\Delta}(q)$ is determined by the recursion relation 
\begin{align}
  \label{eq:313}
  H_{\mathcal{V}}(q) = 1 + \sum_{r, s} \frac{(16q)^{rs}}{\Delta - \Delta_{(r, s)}} R_{r, s} H_{\Delta_{(r, -s)}}(q) \ .
\end{align}

\subsubsection{Relation between sphere and torus blocks}

The proof of the Zamolodchikov recursion relation for sphere four-point blocks uses a geometric
relation between the four-punctured sphere and the punctured torus. A torus of modulus $\tau$ has a
discrete symmetry under the rotation by $\pi$, $z \to -z$. This action has exactly four fixed points:
$0$, $\frac12, \frac{\tau}{2}, \frac{1+\tau}{2}$. The torus is thus a two-sheeted covering of the
sphere almost everywhere, except at 4 branch points:
\begin{align}
\label{eq:370}
\Sigma_{1, 1} / (z \mapsto -z) \simeq \Sigma_{0, 4} \ .
\end{align}
The map $\tau \to z$ of \eqref{eq:311} realises the induced mapping $\mathcal{M}_{0, 4} \to \mathcal{M}_{1, 1}$; while $\tau,
\tau+1$ are the same tori, they correspond to different spheres, with nomes $q$, $-q$.
The 2-covering \eqref{eq:370} is called the pillow geometry \cite{flno09}:
\begin{align}
\label{eq:371}
  \tikzsetnextfilename{pillowgeom}
  \begin{tikzpicture}
    \draw (0, 0) -- (4, 0) -- (5, 3) -- (1, 3) -- cycle;
    \draw (0.5, 1.5) arc (-180:0:2 and 0.4);
    \draw[dashed] (0.5, 1.5) arc (-180:0:2 and -0.4);
    \node[below left] at (0, 0) {$0 \mapsto 0$};
    \node[below right] at (4, 0) {$1 \mapsto \frac{1}{2}$};
    \node[above left] at (1, 3) {$z \mapsto \frac{\tau}{2}$};
    \node[above right] at (5, 3) {$\infty \mapsto \frac{1+\tau}{2}$};
  \end{tikzpicture}
\end{align}
It was shown in \cite{hjs09}, using the recursive expressions of the conformal blocks, that the
blocks on the sphere and the torus are also related. This fact was used in \cite{hjs10} to
deduce modular covariance of the torus 1-point function from the crossing symmetry of the sphere
four-point functions. We also used this relation in \cite{rrj25} to compute torus one-point
functions in loop models.

Let us spell out the relation. We need some notations for the change of variables. We denote
with primes the parameters on the sphere, while unprimed variables denote parameters on the
torus. For instance, the central charge of the torus is $c = 13 - 6 \beta^2 - 6 \beta^{-2}$, that on the
sphere $c' = 13 - 6 (\beta')^2 - 6(\beta')^{-2}$. The relation can then be written:
\begin{align}
\label{eq:372}
  \mathcal{F}_P(\beta | P_1 | q^2) = 16^{-2P^2} a(\beta,P_1|q) \mathcal{F}_{P'} \left(\beta' \middle| P'_0 P'_1 P'_0 P'_0
  \middle| q \right) \ , \\
  \beta' = \frac{\beta}{\sqrt2} \ , \ P' = \sqrt2 P \ , \ P'_1 = \frac{P_1}{\sqrt2} \ , \ 
  P'_0 = P_{(0, \frac12)} (\beta')  \ , \nonumber
\end{align}
where
\begin{align}
\label{eq:403}
 a(\beta,P_1|q) = \frac{1}{\eta(q^2) A'(q)} = z^{-\frac{1}{4\beta^2}} (1-z)^{\frac12-\frac{\beta^2}{8}-\frac{1}{4\beta^2}} \frac{\theta_2(q)^{2\Delta_1+1}}{\eta(q^2)}\ ,
\end{align}
where $A$ was defined in \eqref{eq:310}, and the prime indicates that it is evaluated for the
parameters given in \eqref{eq:372}. This relation can be derived from the recursion relations
\eqref{eq:313}. We argued in \cite{rrj25} that it has a natural interpretation in loop
models. We summarize the change of variables in a table, and detail how various parameters are
changed:
\begin{align}
\label{rel}
\renewcommand{\arraystretch}{1.3}
  \begin{array}{| r | r | c | c |}
    \hline
    \multicolumn{2}{|c|}{} & \text{Torus} & \text{Sphere}
    \\ \hline \multicolumn{2}{|c|}{\text{Correlation function}} & \left<V_1\right> & \left<V'_0V_1'V'_0V'_0\right>
     \\ \hline \multicolumn{2}{|c|}{\text{Conformal block}} &
  \tikzsetnextfilename{1ptblocktable}
     \begin{tikzpicture}[baseline = (base), scale = .3]
   \coordinate (base) at (0, 0);
   \node[below] at (-2.3, 0) {$V_1$};
   \node[right] at (3, 0) {$V$};
   \draw[ultra thick] (-2.5, 0) to (0, 0);
  \draw[ultra thick] plot [smooth, tension = .8] coordinates {(0, 0) (2, 1) (3, 0) (2, -1) (0, 0)};
 \end{tikzpicture}
&
  \tikzsetnextfilename{4ptblockprime}
  \begin{tikzpicture}[baseline = (base), scale = .25]
   \coordinate (base) at (0, 0);
  \draw[ultra thick] (-1 ,2) -- (0, 0) -- (4, 0) -- (5, 2);
  \draw[ultra thick] (-1, -2) -- (0, 0);
  \draw[ultra thick] (5, -2) -- (4, 0);
  \node[left] at (-1, -2) {$V'_0$};
  \node[right] at (5,2) {$V'_0$};
  \node[right] at (5,-2) {$V'_0$};
  \node[left] at (-.8,2) {$V_1'$};
  \node[below] at (2, 0) {$V'$};
 \end{tikzpicture}
 \\ \hline \multicolumn{2}{|c|}{\text{Modulus}} & \tau & \tau
     \\  \multicolumn{2}{|c|}{\text{Nome}} & q & \sqrt{q}
    \\ \hline \multicolumn{2}{|c|}{\text{Central charge parameter}} & \beta & \frac{\beta}{\sqrt2}
     \\  \multicolumn{2}{|c|}{\text{Loop weight}} & n & -\sqrt{2-n}
    \\ \hline
    \multirow{4}{*}{\text{External field}} & \text{Momentum} & P_1 & \frac{P_1}{\sqrt2} \\
    & \text{Kac indices}& (r_1, s_1) & (r_1, \frac{s_1}{2})
    \\  & \text{Weight} & w_1 & \sqrt{w_1+2}
    \\ \hline
    \multirow{4}{*}{\text{Channel field}} & \text{Momentum} & P & \sqrt2 P \\
    & \text{Kac indices} & (r, s) & (2r, s)
     \\  & \text{Weight} & w & w
    \\ \hline
  \end{array}
\end{align}

\subsection{Bootstrap equations}
\label{subsec: booteq}

A punctured surface $\Sigma_{g, N}$ can in general be decomposed into elementary pairs of pants in
infinitely many ways. At the level of correlation functions, this implies that a correlation can
be decomposed into conformal blocks in infinitely many a priori independent ways. The cuts are a
construction we introduce to decompose correlation functions into smaller, manageable pieces:
the conformal blocks. They are not physical, and the correlation functions should therefore not
depend on the choice of cuts we make. A choice of a set of cuts is called a channel
decomposition. The bootstrap equations state that
\tikzexternaldisable
\begin{tcolorbox}
  The correlation functions do not depend on the choice of channel decomposition.
\end{tcolorbox}
\tikzexternalenable
This is in general not manifest, and gives linear sets of equations that constrain the
structure constants, as we now show in the case of $\Sigma_{1, 0}$, $\Sigma_{0, 4}$ and $\Sigma_{1, 1}$.

\subsubsection{Modular invariance on \texorpdfstring{$\Sigma_{1, 0}$}{the torus}}

The correlation function on $\Sigma_{1, 0}$ is the torus partition function of the model. It can be
seen as the torus one-point function of the identity field $V^d_{\left\langle 1, 1 \right\rangle}$. For this
value of the external dimension, $D_V = 1$, because a three-point function involving an
identity field is the same as a two-point function, and the $q$-dependent part of the conformal
block reduces to the conformal character:
\begin{align}
\label{eq:337}
\mathcal{F}_{\mathcal{V}}(q) = \chi_{\mathcal{V}}(q) \ .
\end{align}
The expansion of the correlation function on $\Sigma_{1, 0}$ is thus written
\begin{align}
\label{eq:338}
Z(q) = \sum_{\mathcal{C} \in \mathcal{S}} \dim(G_{\mathcal{C}}) \chi_{\mathcal{C}}(q) \ ,
\end{align}
where the sum is over the terms of the bimodule decomposition \eqref{eq:107}, and we denote
$G_{\mathcal{C}}$ the module which appears as a factor of the conformal module $\mathcal{C}$, namely
$G_{\mathcal{C}_{(r, s)}} = G_{(r, s)}$, and
$G_{\mathcal{C}^d_{\left\langle 1, s \right\rangle}} = [\,]$, the trivial module. The partition function
\eqref{eq:338} was computed in \eqref{eq:201} from the critical limit of the lattice model, and
its form \eqref{eq:339} is manifestly modular invariant. Because a cut along any cycle of the
torus can always be brought back after a global conformal transformation to a cut along the
horizontal cycle which was used to express \eqref{eq:338}, the modular invariance is equivalent
to the fact that the partition function is independent of the choice of channel.

It is worth stressing that the coefficients $\dim G_{\mathcal{C}}$ are not merely an artifact of the
symmetry of the lattice model; the partition function \eqref{eq:338} is the unique modular
invariant object which can be constructed from the set of conformal weights which appear in the
spectra \eqref{eq:215}.

\subsubsection{Crossing symmetry on \texorpdfstring{$\Sigma_{0, 4}$}{the 4-punctured sphere}}

In the case of the four-punctured sphere, all inequivalent decompositions can be obtained from
the following three by a monodromy of one of the external fields:
\begin{align}
  \label{eq:335}
  \tikzsetnextfilename{4ptpants-s}
  \begin{tikzpicture}[scale=0.7]
    \draw (-2,1.2) circle (.2 and .5);
    \draw (-2,-1.2) circle (.2 and .5);
    \begin{scope}[shift={(2,1.2)}, xscale=.4]
      \draw (0,-.5) arc (-90:90:.5);
      \draw[dashed] (0,.5) arc (90:270:.5);
    \end{scope}
    \begin{scope}[shift={(2,-1.2)}, xscale=.4]
      \draw (0,-.5) arc (-90:90:.5);
      \draw[dashed] (0,.5) arc (90:270:.5);
    \end{scope}
    \begin{scope}[xscale=.4]
      \draw[thick, blue] (0,-.9) arc (-90:90:.9);
      \draw[dashed, thick, blue] (0,.9) arc (90:270:.9);
    \end{scope}
    \draw[out=0, in=180] (-2,1.7) to (0,.9) to (2,1.7);
    \draw[out=0, in=180] (-2,-1.7) to (0,-.9) to (2,-1.7);
    \draw[out=0, in=0, looseness=2.5] (-2,-.7) to (-2,.7);
    \draw[out=180, in=180, looseness=2.5] (2,-.7) to (2,.7);
    \node[draw, cross out, inner sep=2pt] at (-2,1.2) {};
    \node[draw, cross out, inner sep=2pt] at (2,1.2) {};            
    \node[draw, cross out, inner sep=2pt] at (2,-1.2) {};
    \node[draw, cross out, inner sep=2pt] at (-2,-1.2) {}; 
    \node at (-2.4,1.2) {2};
    \node at (2.4,1.2) {3};            
    \node at (2.4,-1.2) {4};
    \node at (-2.4,-1.2) {1}; 
  \end{tikzpicture} \quad \qquad
  \tikzsetnextfilename{4ptpants-t}
  \begin{tikzpicture}[scale=0.7]
    \draw (-2,1.2) circle (.2 and .5);
    \draw (-2,-1.2) circle (.2 and .5);
    \begin{scope}[shift={(2,1.2)}, xscale=.4]
      \draw (0,-.5) arc (-90:90:.5);
      \draw[dashed] (0,.5) arc (90:270:.5);
    \end{scope}
    \begin{scope}[shift={(2,-1.2)}, xscale=.4]
      \draw (0,-.5) arc (-90:90:.5);
      \draw[dashed] (0,.5) arc (90:270:.5);
    \end{scope}
    \begin{scope}[xscale=.4]
      \draw[thick, blue] (-2.45,0) arc (-180:0:2.45 and 0.3);
      \draw[dashed, thick, blue] (2.45,0) arc (0:180:2.45 and 0.3);
    \end{scope}
    \draw[out=0, in=180] (-2,1.7) to (0,.9) to (2,1.7);
    \draw[out=0, in=180] (-2,-1.7) to (0,-.9) to (2,-1.7);
    \draw[out=0, in=0, looseness=2.5] (-2,-.7) to (-2,.7);
    \draw[out=180, in=180, looseness=2.5] (2,-.7) to (2,.7);
    \node[draw, cross out, inner sep=2pt] at (-2,1.2) {};
    \node[draw, cross out, inner sep=2pt] at (2,1.2) {};            
    \node[draw, cross out, inner sep=2pt] at (2,-1.2) {};
    \node[draw, cross out, inner sep=2pt] at (-2,-1.2) {}; 
    \node at (-2.4,1.2) {2};
    \node at (2.4,1.2) {3};            
    \node at (2.4,-1.2) {4};
    \node at (-2.4,-1.2) {1}; 
  \end{tikzpicture} \quad \qquad
  \tikzsetnextfilename{4ptpants-u}
  \begin{tikzpicture}[scale=0.7]
    \draw (-2,1.2) circle (.2 and .5);
    \draw (-2,-1.2) circle (.2 and .5);
    \begin{scope}[shift={(2,1.2)}, xscale=.4]
      \draw (0,-.5) arc (-90:90:.5);
      \draw[dashed] (0,.5) arc (90:270:.5);
    \end{scope}
    \begin{scope}[shift={(2,-1.2)}, xscale=.4]
      \draw (0,-.5) arc (-90:90:.5);
      \draw[dashed] (0,.5) arc (90:270:.5);
    \end{scope}
    \begin{scope}[xscale=.4]
      \draw[thick, blue, dashed] (-2.45,0) to[out=-90,in=175] (0, -0.9);
      \draw[thick, blue] (0, -0.9) to[out=5, in=-95] (2.45, 0);
      \draw[thick, blue, dashed] (2.45, 0) to[out=95, in=-5] (0, 0.9);
      \draw[thick, blue] (0, 0.9) to[out=-175, in=85] (-2.45, 0);
    \end{scope}
    \draw[out=0, in=180] (-2,1.7) to (0,.9) to (2,1.7);
    \draw[out=0, in=180] (-2,-1.7) to (0,-.9) to (2,-1.7);
    \draw[out=0, in=0, looseness=2.5] (-2,-.7) to (-2,.7);
    \draw[out=180, in=180, looseness=2.5] (2,-.7) to (2,.7);
    \node[draw, cross out, inner sep=2pt] at (-2,1.2) {};
    \node[draw, cross out, inner sep=2pt] at (2,1.2) {};            
    \node[draw, cross out, inner sep=2pt] at (2,-1.2) {};
    \node[draw, cross out, inner sep=2pt] at (-2,-1.2) {}; 
    \node at (-2.4,1.2) {2};
    \node at (2.4,1.2) {3};            
    \node at (2.4,-1.2) {4};
    \node at (-2.4,-1.2) {1}; 
  \end{tikzpicture} \quad .
\end{align}
These three channels are respectively called $s, t$ and $u$ channels. Below in \eqref{eq:334}
we draw the decomposition obtained from the $u$-channel decomposition by a monodromy of the
insertion $2$ around the field $1$ (figure taken from \cite{eber23}
\begin{align}
  \label{eq:334}
  \tikzsetnextfilename{compl-pants}
  \begin{tikzpicture}[scale=0.7]
    \begin{scope}
      \draw[thick, blue, in=50, out=-130] (.5,1) to (-.5,-1);
      \draw[thick, blue, bend left=20] (-1.1,.35) to (-.7,1.1);
      \draw[thick, blue, bend left=20] (1.1,-.35) to (.7,-1.1);
      \draw[dashed, thick, blue, bend right=30] (-.5,-1) to (-1.1,.35);
      \draw[dashed, thick, blue, bend right=30] (.5,1) to (1.1,-.35);
      \draw[dashed, thick, blue, out=-40, in=140] (-.7,1.1) to (.7,-1.1);
      \draw (-2,1.2) circle (.2 and .5);
      \draw (-2,-1.2) circle (.2 and .5);
      \begin{scope}[shift={(2,1.2)}, xscale=.4]
        \draw (0,-.5) arc (-90:90:.5);
        \draw[dashed] (0,.5) arc (90:270:.5);
      \end{scope}
      \begin{scope}[shift={(2,-1.2)}, xscale=.4]
        \draw (0,-.5) arc (-90:90:.5);
        \draw[dashed] (0,.5) arc (90:270:.5);
      \end{scope}
      \draw[out=0, in=180] (-2,1.7) to (0,.9) to (2,1.7);
      \draw[out=0, in=180] (-2,-1.7) to (0,-.9) to (2,-1.7);
      \draw[out=0, in=0, looseness=2.5] (-2,-.7) to (-2,.7);
      \draw[out=180, in=180, looseness=2.5] (2,-.7) to (2,.7);
      \node[draw, cross out, inner sep=2pt] at (-2,1.2) {};
      \node[draw, cross out, inner sep=2pt] at (2,1.2) {};            
      \node[draw, cross out, inner sep=2pt] at (2,-1.2) {};
      \node[draw, cross out, inner sep=2pt] at (-2,-1.2) {}; 
      \node at (-2.4,1.2) {2};
      \node at (2.4,1.2) {3};            
      \node at (2.4,-1.2) {4};
      \node at (-2.4,-1.2) {1}; 
    \end{scope}
  \end{tikzpicture} \qquad .
\end{align}
The independence of the correlation functions on the choice of cut can be reduced to the
requirement that the three channel expansions $s, t$ and $u$ agree, because we require that
correlation functions are single valued:
\begin{align}
\label{eq:341}
\left\langle V_1V_2V_3V_4 \right\rangle = \sum_{\mathcal{C} \in \mathcal{S}} g^{(s)}_{\mathcal{C}} \mathcal{G}^{(s)}_{\mathcal{C}} = \sum_{\mathcal{C} \in \mathcal{S}} g^{(t)}_{\mathcal{C}}
  \mathcal{G}^{(t)}_{\mathcal{C}} = \sum_{\mathcal{C} \in \mathcal{S}} g^{(u)}_{\mathcal{C}} \mathcal{G}^{(u)}_{\mathcal{C}} \ .
\end{align}
We introduced the notation $\mathcal{G}^{(x)}$ to denote a conformal block in the channel $x \in \{s, t,
u\}$. The conformal blocks in the $t$- and $u$- channels are obtained from the $s$-channel
conformal block which we introduced in \eqref{eq:305} by a permutation of the external fields:
\begin{align}
\label{eq:342}
 \mathcal{G}^{(t)}_{\mathcal{C}}(z) = \mathcal{G}^{(s)}_{\mathcal{C}}(\Delta_1,\Delta_4,\Delta_3,\Delta_2|1-z) \quad , \quad 
 \mathcal{G}^{(u)}_{\mathcal{C}}(z) = |z^{-2\Delta_1}|^2\mathcal{G}^{(s)}_{\mathcal{C}}(\Delta_1,\Delta_3,\Delta_2,\Delta_4|\tfrac{1}{z})\ .
\end{align}
The blocks $\mathcal{G}$ are defined in \eqref{eq:25} as a product of left- and right-moving blocks with a
structure constant $D_V$. We give an ansatz for the structure constants in paragraph
\ref{subsec: shift eq}, which we numerically check from a lattice computation in section
\ref{sec: 3pt}.
The coefficients $g_{(r, s)}$ are algebraic coefficients which come from the modules
$G_{(r, s)}$. At this stage, we consider them as unknowns, which we can determine from
\eqref{eq:341}. We give their algebraic definition and sketch how they can be computed in
section \ref{sec: alg}.

\subsubsection{Modular covariance on \texorpdfstring{$\Sigma_{1, 1}$}{the punctured torus}}

In the case of the punctured torus $\Sigma_{1, 1}$, the cut of the surface can be along any
non-contractible cycle. By a modular transformation
$g: z \mapsto \frac{az+b}{cz+d} \in PSL_2(\mathbb{Z})$, in a correlation function
$\left\langle V_1 \right\rangle$ the cut can always be brought back to the horizontal cycle
$(1, 0)$, at the price of a factor $(c\tau+d)^{\Delta_1}$. We thus define a $(g)$-channel conformal
block as
\begin{align}
 \mathcal{F}^{(g)}_P(q) = (c\tau +d)^{-\Delta_1} \mathcal{F}_P\left(e^{2\pi i \frac{a\tau+b}{c\tau+d}}\right)\ .
\end{align}
Like in the case of the sphere four-point functions, all cuts can be obtained from three basic
cuts; in this case because $PSL_2(\mathbb{Z})$ is generated as a group by three elements. The cycles of
the torus that are mapped to the three cycles $s, t, u$ of the sphere via the mapping
\eqref{eq:370} can be mapped to the cycle $(1, 0)$ by
$g= \left(\begin{smallmatrix} 1 & 0 \\ 0 & 1\end{smallmatrix}\right)$,
$\left(\begin{smallmatrix} 0 & 1 \\ -1 & 0\end{smallmatrix}\right)$, and
$ \left(\begin{smallmatrix} 1 & -2 \\ 1 & -1\end{smallmatrix}\right)$ respectively. Renaming
these three elements $s, t, u$ for convenience, we define:
\begin{align}
  \mathcal{F}^{(s)}_P(q) &= \mathcal{F}_P(q)\quad , \quad \mathcal{F}^{(t)}_P(q) = \tau^{-\Delta_1}\mathcal{F}_P\left(e^{2\pi i (-\frac{1}{\tau})}\right) \ ,
                 \nonumber \\
  \mathcal{F}^{(u)}_P(q) &= (\tau-1)^{-\Delta_1} \mathcal{F}_P\left(e^{2\pi i(\frac{\tau-2}{\tau-1})}\right)\ .
\end{align}
The bootstrap equations on the torus state that the decomposition of the correlation functions
in all channels $g$ agree:
\begin{align}
  \label{eq:374}
  \forall \tau \in \mathbb{C},\ \forall g_1\neq g_2 \in PSL_2(\mathbb{Z})  , \quad \left\langle V_1 \right\rangle = \sum_{\mathcal{C} \in \mathcal{S}} g_{\mathcal{C}} \mathcal{G}^{(g_1)}_{\mathcal{C}}(\tau)  =  \sum_{\mathcal{C} \in \mathcal{S}} g_{\mathcal{C}} \mathcal{G}^{(g_2)}_{\mathcal{C}}(\tau)\ .
\end{align}
The unknowns $g_{\mathcal{C}}$ do not depend on the channel; they did in the case of four-point functions
because of the permutation of the fields required to relate different channels.

\subsection{Shift equations}\label{subsec: shift eq}

In equation \eqref{eq:317}, we have seen that three-point functions
$\left\langle V^d_{\left\langle 1, 2 \right\rangle} V_1 V_2 \right\rangle$ can only be non-vanishing if the momenta
$P_1, P_2$ of the other two external fields are related by a shift
\begin{align}
\label{eq:333}
P_1 = P_2 \pm \frac12 \beta^{-1} \ .
\end{align}
We can constrain the three-point structure constants $C_{123}$ by studying the crossing symmetry
equations for the sphere four-point functions
\begin{align}
\label{eq:343}
\left\langle V^d_{\left\langle 1, 2 \right\rangle} V_1 V_2 V_3 \right\rangle \ .
\end{align}

\subsubsection{Hypergeometric conformal blocks}

This paragraph follows \cite[par. 3.1.2]{rib24}. The correlation function \eqref{eq:343} obeys a
BPZ equation of order 2. This equation has a space of solutions of dimension 2, and a basis of
this space is given by the following functions, called hypergeometric conformal blocks:
\begin{subequations}
\begin{align}
 \mathcal{F}_+^{(s)}(z) &= z^{\beta^{-1} P_1 +\frac{1-\beta^{-2}}{2}}(1-z)^{\beta^{-1} P_3 + \frac{1-\beta^{-2}}{2}} {}_2F_1\left(\tfrac12+ \beta^{-1} P_{123},\tfrac12+\beta^{-1} P_{13}^2,1+2\beta^{-1} P_1,z\right) \ , 
 \\
 \mathcal{F}_+^{(t)}(z) &= z^{\beta^{-1} P_1 +\frac{1-\beta^{-2}}{2}}(1-z)^{\beta^{-1} P_3 + \frac{1-\beta^{-2}}{2}} {}_2F_1\left(\tfrac12+ \beta^{-1} P_{123},\tfrac12+\beta^{-1} P_{13}^2,1+2\beta^{-1} P_3,1-z\right) \ ,
\end{align}
\end{subequations}
where we used the notations $P_{123}=P_1+P_2+P_3$ and $P_{12}^3 = P_1+P_2-P_3$, and ${}_2F_1$ is
the hypergeometric function. The blocks $\mathcal{F}^{(x)}_-$ are obtained from
$\mathcal{F}^{(x)}_+$ by $P_i\to -P_i$ where $i=1,3$ for $x=s,t$.

The change of basis that relates the $s$- and $t$-channel conformal blocks is of the type
\begin{align}
 \mathcal{F}^{(s)}_{\epsilon_1} = \sum_{\epsilon_3=\pm} F_{\epsilon_1,\epsilon_3} \mathcal{F}^{(t)}_{\epsilon_3}\ ,
 \label{fsfft}
\end{align}
where the size 2 matrix $\left(F_{\epsilon_1,\epsilon_3}\right)_{\epsilon_1,\epsilon_3=\pm}$ is a degenerate fusing
matrix. This matrix has the coefficients
\begin{align}
 F_{\epsilon_1,\epsilon_3} = \frac{\Gamma(1+2\beta^{-1}\epsilon_1P_1)\Gamma(-2\beta^{-1} \epsilon_3P_3)}{\prod_\pm \Gamma(\frac12 +\beta^{-1} \epsilon_1P_1 \pm \beta^{-1} P_2 -\beta^{-1} \epsilon_3P_3)}\ ,
 \label{fee}
\end{align}
where $\Gamma$ is the Euler Gamma function.

\subsubsection{Shift equations}

Using the fusing matrix, it is possible to explicitly solve the crossing symmetry equation for
the correlation \eqref{eq:343}:
\begin{align}
\label{eq:345}
  \left\langle V^d_{\left\langle 1, 2 \right\rangle} V_1 V_2 V_3 \right\rangle
  = \sum_{\pm} D^{(s)}_{\pm} |\mathcal{F}^{(s)}_{\pm}|^2 = \sum_{\pm} D^{(t)}_{\pm} |\mathcal{F}^{(t)}_{\pm}|^2 \ .
\end{align}
This linear system fixes all the structure constants $D^{(x)}_{\pm}$ in terms of a single one of
them. Up to a normalization, these structure constants are of the schematic form
$C_{\left\langle 1, 2 \right\rangle11^{\pm}}C_{1^{\pm}23}$, where $1^{\pm}$ are the shifts of the field 1. The
ratios of structure constants $C_{\left\langle 1, 2 \right\rangle11^{\pm}}$ can in turn be determined from the
crossing symmetry of the correlation function
$\left\langle V^d_{\left\langle 1, 2 \right\rangle}V_1V^d_{\left\langle 1, 2 \right\rangle}V_1 \right\rangle$. The details of this
argument can be found in \cite[3.2.1]{rib24}. It leads to the following shift equations for the
three-point structure constants:
\begin{align} \frac{C_{1^-23}}{C_{1^+23}} = (-)^{2r_2}\beta^{-4\beta^{-2}s_1}
\frac{\prod_{\pm,\pm}\Gamma\left(\tfrac12 -\beta^{-1}\overline P_1\pm\beta^{-1} \overline P_2\pm\beta^{-1} \overline
P_3\right)}{\prod_{\pm,\pm} \Gamma\left(\tfrac12 -\beta^{-1} P_1\pm \beta^{-1} P_2\pm\beta^{-1} P_3\right)} \ ,
  \label{eq:shift2}
\end{align}
We denoted $P, \bar P$ the left- and right-moving momenta of the fields $V_1, V_2, V_3$.
These equations can equivalently be written as \cite[(4.13)]{rib24}:
 \begin{multline}
 \frac{C_{(r_1,s_1-1)(r_2,s_2)(r_3,s_3)}}{C_{(r_1,s_1+1)(r_2,s_2)(r_3,s_3)}} = (-)^{2r_3}(-)^{\max(2r_1,2r_2,2r_3,r_1+r_2+r_3)} \beta^{-4\beta^{-2}s_1} 
 \\ \times 
 \prod_{\epsilon_2,\epsilon_3=\pm} 
 \frac{\Gamma\left(\frac12 + \frac12 |\epsilon_2r_2+\epsilon_3 r_3-r_1| + \frac{\beta^{-2}}{2}(\epsilon_2s_2+\epsilon_3s_3-s_1)\right)}{\Gamma\left(\frac12 + \frac12 |\epsilon_2r_2+\epsilon_3 r_3+r_1| + \frac{\beta^{-2}}{2}(\epsilon_2s_2+\epsilon_3s_3+s_1)\right)}\ ,
 \label{cshift}
\end{multline}
where we parametrised the momenta as $(P_i, \bar P_i) = (P_{(r_i, s_i)}, P_{(r_i, -s_i)})$.

The shift equations for the degenerate field $V^d_{\left\langle 2, 1 \right\rangle}$ can be deduced from
\eqref{eq:shift2} by the substitution $\beta \to \beta^{-1}$ and $r \leftrightarrow s$, which imply $(P, \bar P) \to (-P,
\bar P)$.

\subsubsection{Solutions of shift equations}

Since shift equations produce Gamma functions, their solutions should be written in terms of
Barnes' \index{double Gamma function}\index{function!double Gamma---} $\Gamma_\beta$, which satisfies the
following shift relations:
\begin{align}
\frac{\Gamma_\beta(x+\beta)}{\Gamma_\beta(x)} = \sqrt{2\pi}\frac{\beta^{\beta x-\frac12}}{\Gamma(\beta x)}
\quad , \quad 
\frac{\Gamma_\beta(x+\beta^{-1})}{\Gamma_\beta(x)} = \sqrt{2\pi}\frac{\beta^{\frac12-\beta^{-1}x}}{\Gamma(\beta^{-1}x)} \ .
\label{gshift}
\end{align}
Under the assumption that $\Gamma_{\beta}$ is analytic in $x$ and continuous in $\beta$, these equations
uniquely determine the function $\Gamma_{\beta}$, up to its normalisation
\begin{align}
\label{eq:344}
 \Gamma_{\beta}\left(\frac{\beta + \beta^{-1}}{2} \right) = 1 \ .
\end{align}
Indeed, for $\beta \in \mathbb{R} \setminus \mathbb{Q}$, the set
$\frac{\beta + \beta^{-1}}{2} + \mathbb{Z}\beta + \mathbb{Z}\beta^{-1}$ is dense in
$\mathbb{R}$, and $\Gamma_{\beta}$ is completely determined on this set by the shift equations. By analyticity it
is thus entirely determined on the complex plane. The continuity in $\beta$ then fixes
$\Gamma_{\beta}$ for $\beta \in \mathbb{Q}$. By the same argument, in a theory where the two fields $V^d_{\left\langle 1, 2
  \right\rangle}$ and $V^d_{\left\langle 2, 1 \right\rangle}$ can consistently be inserted in correlation
functions, the three-point structure constants are completely fixed by the shift equations. In
Liouville theory with $c \leq 1$ for instance this is the case, and the three-point structure
constants are given by
\begin{align}
\label{eq:347}
C_{123} = \prod_{\pm, \pm, \pm} \Gamma_{\beta}^{-1} (\tfrac{\beta+\beta^{-1}}{2} \pm P_1 \pm P_2 \pm P_3) \ .
\end{align}
This formula is sometimes called in the literature the imaginary DOZZ formula. The shift
equations also characterise the three-point functions of Liouville theory \cite{tes95}, in terms
of a function $\Gamma_b$ which satistifies shift equations similar to \eqref{gshift} but with
$\beta \to ib$ \cite[(3.37)]{rib24}.

\subsubsection{Interchiral blocks}

Nonetheless, shift equations remain useful, because they reduce the number of unknowns in the
bootstrap equations, since they relate together structure constants, and as a consequence,
blocks, that are related by $s \to s+2$. Since moreover the representations $G_{(r, s)}$ are
defined by the bimodule decomposition \eqref{eq:107}, in which the Temperley--Lieb modules are
invariant under $s \mapsto s+2$, we have $G_{(r, s+2)} = G_{(r, s)}$, and $g_{(r, s+2)} = g_{(r, s)}$.

We can thus group together all blocks in the bootstrap equations \eqref{eq:341} and
\eqref{eq:374} that are related by the shift $s \mapsto s+2$ into one single known block, dubbed an
interchiral block
\begin{align}
\label{eq:348}
\tilde{\mathcal{G}}_{(r, s)} = \sum_{n \in \mathbb{Z}} \mathcal{G}_{(r, s+2n)} \ .
\end{align}
Thanks to shift equations, there is only one unknown structure constant in the interchiral block
\eqref{eq:348}, which we conventionnally choose to be the structure constant for the block
$\mathcal{G}_{(r, s)}$ with $s \in (-1, 1]$.

\subsection{Bootstrap equations and combinatorial maps}

The bootstrap equations equations \eqref{eq:341} and \eqref{eq:374} can be considered as a
linear system with unknowns $g^{(x)}_{\mathcal{C}}$, and coefficients the conformal blocks
$\mathcal{G}_{\mathcal{C}}^{(x)}(z)$. Each value of $z$ gives rise to a linear equation, so the system is
overdetermined, and the existence of a solution is non-trivial. The numerical study of this
system, with the spectra $\mathcal{S}$ of \eqref{eq:283} reveals that the system has in general a space of
solution of dimension $>1$.

This fact is naturally explained by the interpretation of the correlation functions in loop
models as correlation functions of tensors discussed in section \ref{sec: correltens}, which is
summarised in the formula \eqref{eq:261}: given a certain number of legs $2r_i$ at each
insertion, there are many ways to connect the legs together, which are not related by conformal
symmetry or by the global symmetry. We have moreover shown in paragraph \ref{subsec: cmaps} that
on an arbitrary surface $\Sigma_{g, N}$, the different ways of connecting the legs together are
indexed by combinatorial maps $\mathcal{M}_{g, N}(2r_1, \dots, 2r_N)$. If the CFT correctly describes the
critical limit of the lattice model, it should thus allow us to compute as many correlation
functions for a given set of insertions
$\left\langle \prod_{i=1}^N V_{(r_i, s_i)} \right\rangle^{\Sigma_g}$ as there are combinatorial maps in
$\mathcal{M}_{g, N}(2r_1, \dots, 2r_N)$. This fact was confirmed numerically in \cite{rrj25,nrj23}, where
it was found that the dimension of the space of solutions of bootstrap equations is indeed given
by the number of combinatorial maps. We conjecture
that this is generally true.

\subsubsection{Signature}

Our goal is to associate a solution of the bootstrap equations to each combinatorial map. For a combinatorial map $M \in \mathcal{M}_{0, 4}$, we call signature
$\sigma^{(x)}$ of the map in the channel $x \in \{s, t, u\}$ half the minimum number of edges that a
cut separating the surface into pairs of pants can intersect. For instance, the map
\begin{align}
  \label{eq:361}
  \tikzsetnextfilename{cmap2211-plane}
  \begin{tikzpicture}[baseline=(base), scale = .4]
    \coordinate (base) at (0, 1);
    \draw (0, 0) node[bigbullet, inner sep = 0pt]{};
    \draw (3, 0) node[bigbullet, inner sep = 0pt]{};
    \draw (0, 3) node[bigbullet, inner sep = 0pt]{};
    \draw (3, 3) node[bigbullet, inner sep = 0pt]{};
    \node[left] at (0, 0) {$_1$};
    \node[left] at (0, 3) {$_2$};
    \node[right] at (3, 3) {$_3$};
    \node[right] at (3, 0) {$_4$};
    \draw (0, 0) -- (3, 0);
    \draw (0, 0) -- (0, 3);
    \draw (0, 3) -- (3, 3);
  \end{tikzpicture} \quad ,
\end{align}
which can be represented on the punctured sphere as 
\begin{align}
  \tikzsetnextfilename{cmap2211-pants}
  \begin{tikzpicture}
    \draw (-2,1.2) circle (.2 and .5);
    \draw (-2,-1.2) circle (.2 and .5);
    \begin{scope}[shift={(2,1.2)}, xscale=.4]
      \draw (0,-.5) arc (-90:90:.5);
      \draw[dashed] (0,.5) arc (90:270:.5);
    \end{scope}
    \begin{scope}[shift={(2,-1.2)}, xscale=.4]
      \draw (0,-.5) arc (-90:90:.5);
      \draw[dashed] (0,.5) arc (90:270:.5);
    \end{scope}
    \begin{scope}[xscale=.4]
      \draw (0,-.9) arc (-90:90:.9);
      \draw[dashed] (0,.9) arc (90:270:.9);
    \end{scope}
    \draw[out=0, in=180] (-2,1.7) to (0,.9) to (2,1.7);
    \draw[out=0, in=180] (-2,-1.7) to (0,-.9) to (2,-1.7);
    \draw[out=0, in=0, looseness=2.5] (-2,-.7) to (-2,.7);
    \draw[out=180, in=180, looseness=2.5] (2,-.7) to (2,.7);
    \node[left] at (-2.4,1.2) {$2$};
    \node[right] at (2.4,1.2) {$3$};            
    \node[right] at (2.4,-1.2) {$4$};
    \node[left] at (-2.4,-1.2) {$1$};
    \foreach \i in {-0.6, 0.6}{
      \pgfmathsetmacro{\x}{-2 + 0.2*cos(90*\i)}
      \pgfmathsetmacro{\y}{1.2 + 0.5*sin(90*\i)}
      \node[bullet] at (\x, \y) {};
    }
    \foreach \i in {0}{
      \pgfmathsetmacro{\x}{2 + 0.2*cos(90*\i)}
      \pgfmathsetmacro{\y}{1.2 + 0.5*sin(90*\i)}
      \node[bullet] at (\x, \y) {};
    }
    \foreach \i in {0}{
      \pgfmathsetmacro{\x}{2 + 0.2*cos(90*\i)}
      \pgfmathsetmacro{\y}{-1.2 + 0.5*sin(90*\i)}
      \node[bullet] at (\x, \y) {};
    }
    \foreach \i in {-0.5, 0.5}{
      \pgfmathsetmacro{\x}{-2 + 0.2*cos(90*\i)}
      \pgfmathsetmacro{\y}{-1.2 + 0.5*sin(90*\i)}
      \node[bullet] at (\x, \y) {};
    }
    \pgfmathsetmacro{\x}{-2 + 0.2*cos(90*0.6)}
    \pgfmathsetmacro{\y}{1.2 + 0.5*sin(90*0.6)}
    \pgfmathsetmacro{\z}{2 + 0.2*cos(-90*0)}
    \pgfmathsetmacro{\t}{1.2 + 0.5*sin(-90*0)}
    \draw[thick, red, out=0, in=180] (\x, \y) to[out=-15] (0.3, 0.6) to (\z, \t);
    \pgfmathsetmacro{\x}{-2 + 0.2*cos(90*0.6)}
    \pgfmathsetmacro{\y}{1.2 + 0.5*sin(-90*0.6)}
    \pgfmathsetmacro{\z}{-2 + 0.2*cos(90*0.5)}
    \pgfmathsetmacro{\t}{-1.2 + 0.5*sin(90*0.5)}
    \draw[thick, red, out=0, in=0, looseness=2.5] (\x, \y) to (\z, \t);
    \pgfmathsetmacro{\x}{-2 + 0.2*cos(90*0.5)}
    \pgfmathsetmacro{\y}{-1.2 + 0.5*sin(-90*0.5)}
    \pgfmathsetmacro{\z}{2 + 0.2*cos(90*0)}
    \pgfmathsetmacro{\t}{-1.2 + 0.5*sin(90*0)}
    \draw[thick, red, out=0, in=180] (\x, \y) to (0.3, -0.6) to (\z, \t);
  \end{tikzpicture} \quad ,
\end{align}
has signature $\sigma = (\sigma^{(s)}, \sigma^{(t)}, \sigma^{(u)}) = (1, \frac12, \frac{3}{2})$. In the plane
geometry, the cut can be represented as a circle separating the points into two
groups:
\begin{align}
  \tikzsetnextfilename{cmap2211-plane-cut-2}
  \begin{tikzpicture}[baseline=(base), scale = .4]
    \coordinate (base) at (0, 1);
    \draw (0, 0) node[bigbullet, inner sep = 0pt]{};
    \draw (3, 0) node[bigbullet, inner sep = 0pt]{};
    \draw (0, 3) node[bigbullet, inner sep = 0pt]{};
    \draw (3, 3) node[bigbullet, inner sep = 0pt]{};
    \node[left] at (0, 0) {$_1$};
    \node[left] at (0, 3) {$_2$};
    \node[right] at (3, 3) {$_3$};
    \node[right] at (3, 0) {$_4$};
    \draw (0, 0) -- (3, 0);
    \draw (0, 0) -- (0, 3);
    \draw (0, 3) -- (3, 3);
    \draw[dashed] (0, 1.5) circle (1.5 and 3);
  \end{tikzpicture} \quad ,
\end{align}
Note that the signature is a property of the combinatorial map itself, and not its embedding:
had we chosen a different embedding, we could have always chosen to cut the sphere along a
more complicated circle to achieve the same number of intersections with the edges of the
map. For instance in the $t$-channel of the map \eqref{eq:361}:
\begin{align}
  \tikzsetnextfilename{embedm1-compl}
  \begin{tikzpicture}[baseline=(base), scale = .4]
    \coordinate (base) at (0, 1);
    \draw (0, 0) node[bullet, inner sep = 1.5pt]{};
    \draw (3, 0) node[bullet, inner sep = 1.5pt]{};
    \draw (0, 3) node[bullet, inner sep = 1.5pt]{};
    \draw (3, 3) node[bullet, inner sep = 1.5pt]{};
    \draw (0, 0) -- (0, 3);
    \draw (0, 0) to [out = 60, in = 0] (0, 4) to [out = 180, in = 180] (0, -1)
    to [out = 0, in = -90] (3, 3);
    \draw (0, 0) to [out = 30, in = 0] (0, 4.5) to [out = 180, in = 180] (0, -2)
    to [out = 0, in = -135] (3, 0);
    \draw[dashed] (0.5, 3) to[out=90, in=90, looseness=2] (-0.5, 3)
    to[out=-90, in=135] (-0.5, -0.5) to[out=-45, in=-90, looseness=0.5] (3.5, 3)
    to[out=90, in=90, looseness=2] (2.5, 3) to[out=-90, in=45] (0.5, 0)
    to[out=-135, in=-90, looseness=1.7] (-0.3, 0) to[out=90, in=-90] (0.5, 3);
  \end{tikzpicture} \qquad .
\end{align}
On the torus, the signature of a map is always the same in all channels:
\begin{align}
\label{eq:379}
\sigma^{(s)} = \sigma^{(t)} = \sigma^{(u)} = \sigma  \ .
\end{align}
this is because if a
given embedding $E_1$ of the map minimises the number of intersections with a given cycle $c_1$,
given another cycle $c_2$ obtained from $c_1$ by a modular transformation, the embedding $E_2$
obtained from $E_1$ by acting with the modular transformation cuts $c_2$ exactly as many times
as $E_1$ does $c_1$. We give an example, drawing the torus as a square with periodic boundary
conditions:
\begin{align}
\label{eq:378}
  \tikzsetnextfilename{torus-sig-eq-1}
  \begin{tikzpicture}[scale=0.7]
    \draw (0, 0) rectangle (3, 3);
    \draw[thick, blue, dashed] (2.5, 0) -- (2.5, 3);
    \node[draw, cross out, inner sep=2pt] at (1.5, 1.5) {};
    \draw[thick, red] (1.5, 1.5) -- (1, 3);
    \draw[thick, red] (1.5, 1.5) -- (2, 3);
    \draw[thick, red] (1.5, 1.5) -- (1, 0);
    \draw[thick, red] (1.5, 1.5) -- (2, 0);
    \node at (1.5, -1) {$\sigma^{(s)} = 0$};
  \end{tikzpicture}
  \qquad \qquad \qquad
  \tikzsetnextfilename{torus-sig-eq-2}
  \begin{tikzpicture}[scale=0.7]
    \draw (0, 0) rectangle (3, 3);
    \draw[thick, blue, dashed] (0, 2.5) -- (3, 2.5);
    \node[draw, cross out, inner sep=2pt] at (1.5, 1.5) {};
    \draw[thick, red] (1.5, 1.5) -- (0, 1);
    \draw[thick, red] (1.5, 1.5) -- (0, 2);
    \draw[thick, red] (1.5, 1.5) -- (3, 1);
    \draw[thick, red] (1.5, 1.5) -- (3, 2);
    \node at (1.5, -1) {$\sigma^{(t)} = 0$};
  \end{tikzpicture} \qquad .
\end{align}

\subsubsection{Solutions of bootstrap equations}

The signature of a map is useful because it tells us that when we cut any of the configurations
that contribute to the statistical sum corresponding to the combinatorial map, the circle along
which we cut will be crossed by at least $\sigma^{(x)}$ of the defect lines coming from the
insertions. There may be more crossings than that, since the defect lines will in some of the
configurations have very complicated topologies. This means that a priori all modules with
$r \geq \sigma^{(x)}$ will appear in the channel. Said otherwise, we predict that
\begin{align}
  g^{(x)}_{(r, s)} = 0, \quad r < \sigma^{(x)} \ ,
\end{align}
such that in any channel, the correlation function can be decomposed as:
\begin{align}
  \label{eq:384}
  \left\langle \prod_{i} V_{(r_i, s_i)} \right\rangle^M = \sum_{\substack{(r, s)\\r \geq \sigma^{(x)}(M)}} g^{(x)}_{(r, s)}
  \tilde{\mathcal{G}}^{(x)}_{(r, s)} \ ,
\end{align}
where $\tilde{\mathcal{G}}^{(x)}_{(r, s)}$ are the known interchiral blocks of \eqref{eq:348}.

There are cases in which the signature $\sigma = (\sigma^{(s)}, \sigma^{(t)}, \sigma^{(u)})$ is enough to
characterise a single map in $\mathcal{M}_{g, N}(2r_i)$, in the sense that there exists a
single map such that $\sigma^{(x)}(M) \geq \sigma^{(x)}$, $\forall x \in \{s, t, u\}$. In all such cases, we expect a
unique solution, up to normalisation, to the bootstrap equations
\begin{align}
\label{eq:362}
  \forall x_1, x_2 \in \{s, t, u\} \ ,
\sum_{\substack{(r, s)\\r \geq \sigma^{(x_1)}(M)}} g^{(x_1)}_{(r, s)} \tilde{\mathcal{G}}^{(x_1)}_{(r, s)} 
 = \sum_{\substack{(r, s)\\r \geq \sigma^{(x_2)}(M)}} g^{(x_2)}_{(r, s)} \tilde{\mathcal{G}}^{(x_2)}_{(r, s)} \ .
\end{align}
seen as linear equations with unknown coefficients $g^{(x)}_{(r, s)}$. There are many cases on
the sphere $\Sigma_{0, 4}$ in which the signature characterizes the combinatorial map. This was used
as a means to numerically compute solutions of the bootstrap equations \eqref{eq:362} in
\cite{nrj23}. On the torus $\Sigma_{1, 1}$, because of the equality
$\sigma^{(s)} = \sigma^{(t)} = \sigma^{(u)}$, this situation is less common. This explained why when we looked
for solutions of the bootstrap equations on the torus \cite{rrj25}, we had to use the relation
\eqref{eq:372} to first map the problem to the sphere, determine unique solutions there, and
then map back to the torus.

We stress that while the signature is convenient in simple cases to isolate solutions of the
bootstrap equations, generically maps are not characterised by their signatures, and signatures
thus do not allow us in general to associate a solution of the bootstrap equations to a
combinatorial map. The algebraic method which we present in \ref{sec: alg} will solve this issue.

\subsection{Analyticity in the momentum}
\label{subsec: log}

We have seen in section \ref{sec: coulomb gas} that we can construct a modular invariant torus
partition function $Z(n, w)$ \eqref{eq:366} by setting the weight of any non-contractible loop
on the torus to an arbitrary value $w = 2\cos(\pi s_0) = 2\cos(2 \pi \beta P_0)$. The effect of this is
to change the degenerate part of the spectrum to the interchiral family of diagonal fields
\begin{align}
\label{eq:368}
\bigoplus_{s \in s_0 + 2 \mathbb{Z}} \mathcal{C}_{(0, s)} \ .
\end{align}

\subsubsection{Diagonal channel fields}

Recall that diagonal fields carry no legs, but change the weight of loops which turn around
them. If we insert a diagonal field in the channel of a correlation function, in each pair of
pants obtained after cutting along the channel the loops which wind around the cut boundary must
thus be given a weight $w$.
There are also non-contractible loops that can go through the cut, for instance on the torus
\begin{align}
  \label{eq:375}
  \tikzsetnextfilename{cuttorus-w}
  \begin{tikzpicture}[scale=0.7]
    \draw (0, 0) circle (0.2 and 0.5);
    \draw (0, 0.5) to[out=0, in=180] (3, 1.5) to[out=0, in=0, looseness=2.5] (3, -1.5)
    to[out=180, in=0] (0, -0.5);
    \draw[bend right=40] (2.1,0.1) to (3.9,.1);
    \draw[bend left=40] (2.25,0) to (3.75,0);
    \draw[very thick, blue] (3.75, 0) arc (180:0:0.71 and 0.3);
    \draw[very thick, blue, dashed] (3.75, 0) arc (180:0:0.71 and -0.3);
    \node[draw, cross out, inner sep=2pt] at (0,0) {};
    \node[left] at (-0.2, 0) {$1$};
    \draw[thick, red] (3, 0.1) circle (1.5 and 0.8);
  \end{tikzpicture} \ .
\end{align}
From the computation of the torus partition function $Z(n, w)$ \eqref{eq:366}, we observe
that the presence of the diagonal field in the channel changes the weight of all
non-contractible loops on the torus to $w$. It is not known at the time of writing how to
interpret this in terms of the topological defect line introduced in \eqref{eq:93}, but in the
loop language the interpretation is clear.

On the sphere, the situation is slightly more complicated. When we cut the sphere into pairs of
pants, by definition of the diagonal operators the loops that wind around the same cycle as the
cut must get weight $w$:
\begin{align}
\label{eq:369}
  \tikzsetnextfilename{pants-diag-field-sphere}
  \begin{tikzpicture}
    \draw (-2,1.2) circle (.1 and .5);
    \draw (-2,-1.2) circle (.1 and .5);
    \begin{scope}[shift={(2,1.2)}, xscale=.4]
      \draw (0,-.5) arc (-90:90:0.3 and 0.5);
      \draw[dashed] (0,.5) arc (90:270:0.3 and 0.5);
    \end{scope}
    \begin{scope}[shift={(2,-1.2)}, xscale=.4]
      \draw (0,-.5) arc (-90:90:0.3 and 0.5);
      \draw[dashed] (0,.5) arc (90:270:0.3 and .5);
    \end{scope}
    \begin{scope}[xscale=.4]
      \draw[thick, blue] (0,-.9) arc (-90:90:.6 and 0.9);
      \draw[thick, blue, dashed] (0,.9) arc (90:270:.6 and 0.9);
    \end{scope}
    \draw[out=0, in=180] (-2,1.7) to (0,.9) to (2,1.7);
    \draw[out=0, in=180] (-2,-1.7) to (0,-.9) to (2,-1.7);
    \draw[out=0, in=0, looseness=2.5] (-2,-.7) to (-2,.7);
    \draw[out=180, in=180, looseness=2.5] (2,-.7) to (2,.7);
    \node[left] at (-2.4,1.2) {$2$};
    \node[right] at (2.4,1.2) {$3$};            
    \node[right] at (2.4,-1.2) {$4$};
    \node[left] at (-2.4,-1.2) {$1$};
    \node[above] at (0, 0.9) {$V_{(0, s)}$};
    \begin{scope}[xscale=.4]
      \draw[thick, red] (-2,-1.18) arc (-90:90:0.3 and 1.18);
      \draw[thick, red, dashed] (-2,1.18) arc (90:270:0.3 and 1.18);
    \end{scope}
    \node[above] at (-0.8, 1.18) {$w$};
  \end{tikzpicture} \quad .
\end{align}
This is more conveniently drawn in the plane geometry:
\begin{align}
\label{eq:376}
  \tikzsetnextfilename{cmap2211-plane-diagloop}
  \begin{tikzpicture}[baseline=(base), scale = .4]
    \coordinate (base) at (0, 1);
    \draw (0, 0) node[bigbullet, inner sep = 0pt]{};
    \draw (3, 0) node[bigbullet, inner sep = 0pt]{};
    \draw (0, 3) node[bigbullet, inner sep = 0pt]{};
    \draw (3, 3) node[bigbullet, inner sep = 0pt]{};
    \node[left] at (0, 0) {$_1$};
    \node[left] at (0, 3) {$_2$};
    \node[right] at (3, 3) {$_3$};
    \node[right] at (3, 0) {$_4$};
    \draw[thick, red] (0, 1.5) circle (1.5 and 3);
    \node[left] at (-1.5, 1.5) {$w$};
  \end{tikzpicture} \quad .
\end{align}
Because the correlation functions we compute are single-valued, the following loop must also
have weight $w$, because it can be obtained from the one drawn in \eqref{eq:376} by a monodromy
of $3$ around $2$:
\begin{align}
\label{eq:377}
  \tikzsetnextfilename{schan-compl-loop}
  \begin{tikzpicture}[baseline=(base), scale = .4]
    \coordinate (base) at (0, 1);
    \draw (0, 0) node[bigbullet, inner sep = 0pt]{};
    \draw (3, 0) node[bigbullet, inner sep = 0pt]{};
    \draw (0, 3) node[bigbullet, inner sep = 0pt]{};
    \draw (3, 3) node[bigbullet, inner sep = 0pt]{};
    \draw[thick, red] (0, 3.5) to[out=180, in=180, looseness=2] (0, 2.5)
    to[out=0, in=180] (3, 3.5) to[out=0, in=45, looseness=1.5] (3, 2.2)
    to[out=-135, in=45] (0, 0.8) to[out=-135, in=135] (-0.5, -0.5)
    to[out=-45, in=-90, looseness=0.5] (4, 3) to[out=90, in=0] (3, 4)
    to[out=180, in=0] (0, 3.5);
  \end{tikzpicture} \quad .
\end{align}
In general, if there is a diagonal field $V_{(0, s)}$ in the channel, any loop which separates
the four external points into the same two pairs as the cutting circle must thus get a weight
$w = 2\cos(\pi s)$. We call such loops $s$-, $t-$ and $u$- channel loops, and we denote their weights
$w_s, w_t, w_u$.

In a given configuration of loops, because loops cannot intersect, $s$-, $t$- and $u$-channel
loops cannot coexist. This means that the correlation function in which we give weights $w_s,
w_t, w_u$ can be decomposed as
\begin{align}
\label{eq:380}
Z(w_s, w_t, w_u) = Z(w_s) + Z(w_t) + Z(w_u) \ ,
\end{align}
where each term $Z(w_x)$ is a sum over configurations without loops of type $x' \neq x$.

In terms of bootstrap equations, this means that in four-point functions we can always restrict
to allowing diagonal fields in one channel only. By permuting the external fields we can always
choose this channel to be the $s$ channel. Because in the bimodule decomposition, diagonal
fields are associated with a trivial representation $G_{\mathcal{C}}$, we assume that
\begin{align}
  g^{(x)}_{(0, s_0)} = 1 \ .
\end{align}
If there is a diagonal field in only one of the channels, this just amounts to a choice of
normalisation for the solution of the linear bootstrap equations. In general, the existence of a
solution with $g^{(x)} = 1$ in several channels is a non-trivial test of the correctness of our
assumption. It is verified in all our numerical tests.

\subsubsection{Logarithmic blocks}

In correlations corresponding to a combinatorial map with $\sigma^{(s)} = 0$, if there is a diagonal
field $V_{(0, s_0)}$ in the $s$-channel, the expansion of the correlation function can be
written as \eqref{eq:384}:
\begin{align}
\label{eq:381}
Z(s_0) = \left\langle \prod_i V_{(r_i, s_i)} \right\rangle^M = \tilde{\mathcal{G}}^{(s)}_{(0, s_0)} +
  \sum_{\substack{(r, s)\\r \geq \frac12}} g_{(r, s)}(s_0) \tilde{\mathcal{G}}^{(s)}_{(r, s)} \ .
\end{align}
The structure constants $g_{(r, s)}$ depend on $s_0$ because they are solutions of the
linear system, which itself depends on $s_0$.

The conformal blocks $\tilde{\mathcal{G}}_{(0, s_0)}$ are meromorphic functions of $s_0$. The poles come
\begin{itemize}
\item from zeros of the two-point structure constants $B_{(0, s_0)} = C_{\operatorname{id}(0,
    s_0)(0, s_0)}$ which appear in the denominator of \eqref{eq:306}, \eqref{eq:349}. The
  two-point structure constants $B_{(0, s_0)}$ have double zeroes at all $s_0 = 2\beta P_{(r, -s)}$,
  $r, s \in \mathbb{N}^{*}$, and simple zeroes at $s_0 = 2\beta P_{(0, s)}$, $s_0 \in 2\beta P_{(r, 0)}$.
\item from simples poles of the chiral blocks $\mathcal{F}_{(0, s_0)}$ at
  $s_0 = 2\beta P_{(r, s)}$, $r, s \in \mathbb{N}^{*}$, discussed in \eqref{eq:315}, \eqref{eq:382}.
\end{itemize}
The non-chiral blocks $\mathcal{G}_{(0, s_0)}$ \eqref{eq:25} thus in total have, for $r, s \in \mathbb{N}^{*}$:
\begin{itemize}
\item double poles at $s_0 = 2\beta P_{(r, \pm s)}$,
\item simple poles at $s_0 = 2\beta P_{(0, s)}, 2\beta P_{(r, 0)}$.
\end{itemize}

However, we expect that the correlation $Z(s_0)$ should be an analytic function of
$s_0$: from the point of view of the lattice models nothing happens in particular at degenerate
values, and in fact the $O(n)$, $PSU(n)$ and Potts models' spectra all have degenerate diagonal
fields \eqref{eq:201}. We thus assume that $Z(s_0)$ is holomorphic in $s_0$, which means that
all the poles in the expansion \eqref{eq:381} must cancel out.

We start with the double poles. Instead of the variable $s_0$, we use the variable
$P = s_0/2\beta$ for convenience. Close to $P = P_{(r, s)}$, the conformal blocks can be expanded
as:
\begin{align}
\label{eq:386}
\mathcal{F}_P = \frac{R_{r,s}}{2P_{(r, s)} (P - P_{(r, s)})} \mathcal{F}_{P_{(r, -s)}} + \mathcal{F}^{\text{reg}}_{P_{(r, s)}}
  + \dots \ .
\end{align}
The factor $2P_{(r, s)}$ in the denominator comes from the Jacobian of the change of variable $\Delta
\to P$. The product $|\mathcal{F}_P|^2$ thus behaves as
\begin{multline}
\label{eq:387}
|\mathcal{F}_P|^2 \underset{P \to P_{(r, s)}}\sim \frac{R_{r,s}\bar R_{r,s}}{4P^2_{(r, s)}(P^2-P^2_{(r, s)})}
|\mathcal{F}_{P_{(r, -s)}}|^2 \\
+ \frac{1}{2P_{(r, s)}(P-P_{(r, s)})}  \Big( R_{r, s} \mathcal{F}_{P_{(r, -s)}}
  \bar{\mathcal{F}}^{\text{reg}}_{P_{(r, s)}} + \bar R_{r, s} \mathcal{F}^{\text{reg}}_{P_{(r, s)}} \bar{\mathcal{F}}_{P_{(r,
      -s)}} \Big) \ .
\end{multline}
The interchiral block $\tilde{\mathcal{G}}_{(0, s_0)}$ \eqref{eq:348} is a sum of non-chiral blocks with
values of $s$ shifted in increments of $2$. Thus, for any $s \in \mathbb{N}^{*}$, if $P = P_{(r, s)} + \epsilon$ appears
in the sum, so does $P = P_{(r, -s)} + \epsilon = P_{(r, s)} + \epsilon + 2\beta^{-1}$. From the expression of the
three-point structure constant \eqref{cref}, one can prove the following identity, for $r, s \in \mathbb{N}^{*}$:
\begin{align}
\label{eq:388}
  \frac{D_{P_{(r, -s)} + \epsilon}}{D_{P_{(r, s)} + \epsilon}} \underset{\epsilon \to 0}{\sim} - \frac{R_{r,s}\bar
  R_{r,s}}{4P^2_{(r, s)}} 
\end{align}
The poles of order two due to the vanishing of the structure constants and to the chiral
conformal blocks thus exactly cancel in $\tilde{\mathcal{G}}_{(0, s_0)}$.

There remain the poles of order 1. The poles of order 1 in the first line of \eqref{eq:387} are at
$P = P_{(r>0, s>0)}$ and involve blocks with momenta $(P_{(r, s)}, P_{(r, -s)})$ or $(P_{(r,
  -s)}, P_{(r, s)})$. There are also poles of order 1 coming from the double pole of $D_P$ at
$P_{(r, -s)}$, $s>0$:
\begin{align}
\label{eq:389}
D_{P_{(r, -s)} + \epsilon} |\mathcal{F}_{P_{(r, -s)} + \epsilon}|^2 = \frac{D_{P_{(r, -s)} + \epsilon}}{\epsilon^2} \left( |\mathcal{F}_{P_{(r,
  -s)}}|^2 + \epsilon \mathcal{F}_{P_{(r, -s)}} \bar{\mathcal{F}}'_{P_{(r, -s)}} + \epsilon \mathcal{F}'_{P_{(r, -s)}} \mathcal{F}_{P_{(r, -s)}}
  \right) \ ,
\end{align}
where the primes denote derivatives with respect to the momentum. The only way in which these
poles can be cancelled is by the following pole in the structure constants $g_{(r, s)}$:
\begin{align}
\label{eq:390}
  \mathop{\mathrm{Res}}_{P_{(r, s)}} g_{(r, s)}(P) \underset{r, s \in \mathbb{N}^{*}}=
  - \frac{D_{P_{(r, s)}}}{D_{(r, s)}} \frac{\bar R_{r, s}}{2P_{(r, s)}} \ ,
\end{align}
and if the blocks $\mathcal{G}_{(r, s)}$ are given by:
\begin{subequations}
\label{grs}
\begin{align}
 \mathcal{G}_{(r,s)} &\underset{r,s\in\mathbb{N}^*}{=} \frac{D_{(r, s)}}{D_{P_{(r,s)}}} \frac{2P_{(r,s)}}{\overline{R}_{r,s}} \left[ \operatorname{Res}_{P=P_{(r,s)}} + \operatorname{Res}_{P=P_{(r,-s)}}\right] D_P\left|\mathcal{F}_{P}\right|^2 \, ,  & \text{(logarithmic)}
 \\
 \mathcal{G}_{(r,s)} &\underset{r,-s\in\mathbb{N}^*}{=} 0 \ . & \text{(convention)}
\end{align}
\end{subequations}
The blocks $\mathcal{G}_{(r, s)}$ are called logarithmic because they involve logarithms of the moduli
$z$ or $\tau$: $(z^{P^2})' = 2P\log(z) z^{P^2}$. The expansions \eqref{eq:389} and
\eqref{eq:387} lead to the following explicit expression for the blocks $\mathcal{G}$:
\begin{multline}
  \mathcal{G}_{(r,s)} = D_{(r, s)} \Big[\left(\mathcal{F}^\text{reg}_{P_{(r,s)}} -\tfrac{R_{r,s}}{2P_{(r,s)}} \mathcal{F}'_{P_{(r,-s)}}\right) \overline{\mathcal{F}}_{P_{(r,-s)}}
  + \frac{R_{r,s}}{\overline{R}_{r,s}} \mathcal{F}_{P_{(r,-s)}} \left(\overline{\mathcal{F}}^\text{reg}_{P_{(r,s)}} -\tfrac{\overline{R}_{r,s}}{2P_{(r,s)}} \overline{\mathcal{F}}'_{P_{(r,-s)}}\right)
  \\
  - \tfrac{R_{r,s}}{2P_{(r,s)}} \ell_{(r,s)} \left|\mathcal{F}_{P_{(r,-s)}}\right|^2 \Big] \ ,
  \label{ggrs}
\end{multline}
where we introduced the coefficient
\begin{align}
 \ell_{(r,s)}= -\frac{D'_{P_{(r,s)}}}{D_{P_{(r,s)}}} + \lim_{P\to
  P_{(r,-s)}}\left[\frac{2}{P-P_{(r,-s)}} +\frac{D'_P}{D_P}\right]\ . 
\end{align}
Since the structure constants $D$ are completely known from \eqref{eq:373}, \eqref{cref}, the
coefficients $\ell_{(r, s)}$ can be computed explicitly both in the case of the sphere and the
torus, with the result \cite[(3.45)]{nr20}, \cite[(3.57)]{rrj25}:
\begin{align}
\label{eq:392}
 \beta\ell_{(r,s)}^{\text{sphere}} &= -4\sum_{j=1-s}^s \Big\{ \psi(-2\beta^{-1}P_{(r,j)}) +\psi(2\beta^{-1}P_{( r,-j)}) \Big\}
 -4\pi \cot(\pi s \beta^{-2}) \nonumber
 \\
 & \quad+\sum_{j\overset{2}{=}1-s}^{s-1}\sum_{\pm,\pm}\Big\{ 
 \psi\left(\tfrac12-\beta^{-1}(P_{( r,j)}\pm P_1\pm P_2)\right)
 + \psi\left(\tfrac12+\beta^{-1}(P_{( r,j)}\pm \bar P_1\pm \bar P_2)\right)
 \Big\} \nonumber
 \\
 &\quad +\sum_{j\overset{2}{=}1-s}^{s-1}\sum_{\pm,\pm}\Big\{ 
 \psi\left(\tfrac12-\beta^{-1}(P_{( r,j)}\pm P_3\pm P_4)\right)
 + \psi\left(\tfrac12+\beta^{-1}(P_{( r,j)}\pm \bar P_3\pm \bar P_4)\right)
 \Big\}  \ ,\\
  \beta \ell_{(r, s)}^{\text{torus}} &= 2\sum_{\pm,\pm} \sum_{j=\frac12-s}^{s-\frac12} \hspace{-0.2cm} \psi\left(\tfrac{r_1+1}{2}\pm r\pm
  \tfrac{s_1}{2}\beta^{-2}  +j\beta^{-2}\right)-4\sum_\pm\hspace{-0.1cm}\sum_{j=1-s}^{s}\hspace{-0.2cm} \psi\left(\pm r+j\beta^{-2}\right)-4\pi\cot(\pi s\beta^{-2}) \ ,
\end{align}
where $\psi =(\log \Gamma)'$ is the digamma function, and for $r\in\mathbb{N}$ we define its value at its pole as
$\psi(-r)=\psi(r+1)$. The fact that we need logarithmic blocks $\mathcal{G}_{(r, s)}$ shows that the non-chiral modules
$\mathcal{C}_{(r, s)}$, $r, s \in \mathbb{N}^{*}$ of the conformal algebra are indecomposable. Their structure was
studied in \cite{nr20,glhj+20}.

\subsubsection{Residues of structure constants}

The residues \eqref{eq:390} can be computed explicitly from the expressions of $R_{r, s}$
and $D_V$. In both cases, after the change of variable $P \to w(P)$, they can be written as
rational fractions in $w$ \cite[(3.25)]{rrj25}:
\begin{align}
\label{eq:385}
\mathop{\mathrm{Res}}_{w_{(r, s)}} g_{(r, s)}^{\text{torus}} &\underset{r, s \in \mathbb{N}^{*}}= \frac{\Theta_1^{r, s}}{\kappa_{(r, s)}} \ , \\
\mathop{\mathrm{Res}}_{w_{(r, s)}} g_{(r, s)}^{\text{sphere}} &\underset{r, s \in \mathbb{N}^{*}}= \omega_{r, s}^{(s)}\frac{\rho_{1, 2}^{r, s}
  \rho_{3, 4}^{r, s}}{\kappa_{(r, s)}} \ ,
\end{align}
where $\omega^{(s)}_{r,s}\in\{-1,1\}$ is a sign factor, and
\begin{itemize}
\item For the torus case,
  \begin{align}
    \Theta^{r,s}_1 = (-)^{r_1s+s+1} \prod_{j\overset{1}{=}\frac{r_1+1}{2}-r}^{r-\frac{r_1+1}{2}}
    2\cos\pi\left(j\beta^2 -\tfrac{s_1}{2}\right)\ .
    \label{dors}
  \end{align}
  This is a product of $2r-r_1$ factors, where the index $j$ runs by increments of $1$. For
  $2r\leq r_1$ we have $\Theta^{r,s}_1=(-)^{r_1s+s+1}$.
\item For the sphere case
  \begin{align}
    \rho^{r,s}_{1,2}= (-)^{s\min(r,|r_1-r_2|)\delta_{r_1<r_2}} \prod_\pm \prod_{j\overset{1}{=}-\frac{r-1-|r_1\pm r_2|}{2}}^{\frac{r-1-|r_1\pm r_2|}{2}} 2\cos\pi\left(j\beta^2+\tfrac{s-s_1\mp s_2}{2}\right)\ .
    \label{rhors}
  \end{align}
\item In both cases, the denominator is
  \begin{align}
    \kappa_{r,s} \ \underset{r \geq 1}{=}\ \frac{2^{2\lfloor r + \frac12 \rfloor -1}}{\sin\pi\left(r-\lfloor r\rfloor+s\right)}
    \prod_{j\overset{1}{=} 1-r}^{r-1} \sin \pi(\beta^2 j +s) \ .
    \label{kappa}
  \end{align}
  While the structure constants $g_{(r, s)}$ only have poles when $r, s \in \mathbb{N}^{*}$, numerically we
  find that the denominator of $g_{(r, s)}$ itself is $\kappa_{(r, s)}$, for any $r, s \in \frac12 \mathbb{N} \times
  \frac{1}{r} \mathbb{Z}$, if we define $\kappa_{(r, s)}$ as in \eqref{kappa}.
  The factors $\kappa_{(r, s)}$ are polynomials in the loop weight $n$:
  \begin{align}
    \kappa_{r,s} \ &\underset{r\in \mathbb{N}^*}{=}\  2\prod_{j=1}^{r-1}\prod_{k=0}^{j-1} \left(n^2 -4\cos^2\pi \tfrac{k+s}{j}\right) \ ,
    \\
    \kappa_{r,s} \ &\underset{r\in \mathbb{N}+\frac32}{=}\ \frac{2(-)^{r-\frac12}}{\cos\pi s} \prod_{j\overset{2}=1}^{2r-2} \prod_{k=0}^{j-1}\left(n+2\cos 2\pi \tfrac{k+s}{j}\right)\ ,
  \end{align}
  of degree
  \begin{align}
    \renewcommand{\arraystretch}{1.2}
    \deg_n\kappa_{r,s} = \left\{\begin{array}{ll} r(r-1) & \text{ if } r\in \mathbb{N}^*\ ,
      \\ (r-\frac12)^2 & \text{ if } r\in \mathbb{N}+\frac32\ .
    \end{array}\right.
    \label{degk}
  \end{align}
  Let us write the first few examples, while completing the definition \eqref{kappa}, which did not cover the cases $r=0,\frac12$. We use the golden ratio $\varphi = \frac{1+\sqrt{5}}{2}= 2\cos(\frac{\pi}{5})$:
  \begin{subequations}
    \label{kappaex}
    \begin{align}
      \kappa_{(0,s)} &=\frac{1}{2\sin^2(\pi s)} \quad , \quad \kappa_{(\frac12, s)} = 2 \quad ,\quad \kappa_{(1,s)} = 2\ ,
      \\
      \kappa_{(\frac32,0)} &= -2(n+2) \quad , \quad \kappa_{(\frac32,\frac23)} = 4(n-1)\ ,
      \\
      \kappa_{(2,0)} &= 2(n^2-4) \quad , \quad \kappa_{(2,\frac12)} = 2n^2\ ,
      \\
      \kappa_{(\frac52, 0)} &= 2(n-1)^2(n+2)^2\ ,
      \\
      \kappa_{(\frac52,\frac25)} &= 4(n-\varphi)(n+\varphi^{-1})(\varphi n^2-n-1-2\varphi)\ ,
      \\
      \kappa_{(\frac52,\frac45)} &= -4(n-\varphi)(n+\varphi^{-1})(\varphi^{-1}n^2+n+1-2\varphi^{-1})\ ,
      \\
      \kappa_{(3,0)} &= 2n^2(n^2-4)^2 \quad , \quad \kappa_{(3,\frac13)} = 2(n^2-1)^2(n^2-3)\ .
    \end{align}
  \end{subequations}
\end{itemize}

\section{Three-point functions}
\label{sec: 3pt}

Despite the shift equation \eqref{eq:shift2} not having a unique solution, in \cite{nrj23} an
exact formula for the three-point structure constants was guessed, and successfully used to
obtain closed-form expressions for a number of sphere four-point structure constants.

\subsection{Exact formula for three-point structure constants}

\subsubsection{Ansatz}

The ansatz was obtained by looking for a simple generalisation of the imaginary DOZZ formula
\eqref{eq:347} which: 
\begin{itemize}
\item is a solution of the shift equation \eqref{eq:shift2}
\item is invariant under space parity $P \leftrightarrow \bar P$ or $(r, s) \leftrightarrow (r, -s)$
\item is invariant under permutations of the three fields
\item is analytic in the indices $s_i$
\item agreement with imaginary DOZZ in the case of diagonal fields $V_{(0, s)}$.
\end{itemize}
The following formula satisfies these requirements, up to the sign factor in the shift equation \eqref{eq:shift2}:
\begin{align}
  C_{123} =\prod_{\epsilon_1,\epsilon_2,\epsilon_3=\pm} \Gamma_\beta^{-1} \left(\tfrac{\beta+\beta^{-1}}{2} + \tfrac{\beta}{2}\left|\textstyle{\sum_i} \epsilon_ir_i\right| + \tfrac{\beta^{-1}}{2}\textstyle{\sum_i} \epsilon_is_i\right)\ .
  \label{cref}
\end{align}
We conjectured in \cite{jnrr25} that this formula is the correct three-point function of loop
models, up to a sign. The conjecture is supported by
\begin{itemize}
\item the comparison with the computation of the specific case $r_1=r_2=r_3=1, s_1=s_2=s_3=0$ using rigorous
  probabilistic constructions in the Conformal Loop Ensemble \cite{acsw21}
\item extensive numerical calculations on the lattice, using transfer matrix techniques.
\end{itemize}
This formula is general: it gives the three-point function of any three fields in the spectrum
of the loop models: non-diagonal fields $V_{(r, s)}$, diagonal fields $V_{(0, s)}$ and
degenerate fields $V^d_{\left\langle 1, s \right\rangle}$, which since they are diagonal must be interpreted
as having the indices $(r, s) = (0, \beta^2 - s)$.

It is worth stressing that this formula is not the unique solution of the shift equations
\eqref{eq:shift2}. The uniqueness of the solution \eqref{eq:347} relied on the fact that it solves
shift equations for both shifts $P \to P + \beta^{-1}$ and $P \to P + \beta$, obtained from the degenerate
fields $V^d_{\left\langle 1, 2 \right\rangle}$ and $V^d_{\left\langle 2, 1 \right\rangle}$. In loop models, the field
$V^d_{\left\langle 2, 1 \right\rangle}$ cannot be inserted in a correlation function while preserving
single-valuedness of correlation functions, since
\begin{align}
\label{eq:346}
\mathcal{C}^d_{\left\langle 2, 1 \right\rangle} \times \mathcal{C}_{(r, s)} = \bigoplus_{\pm} \mathcal{C}_{(r \pm 1, s)} \ .
\end{align}
If the primary $V_{(r, s)}$ of the module $\mathcal{C}_{(r, s)}$ has integer spin $rs$ but
$s \notin \mathbb{Z}$, then the primaries of the modules $\mathcal{C}_{(r \pm 1, s)}$ have spin
$rs \pm s \notin \mathbb{Z}$. Since we restricted ourselves to single-valued correlations functions here, as
discussed at the end of \ref{subsec: cmaps}, we cannot insert
$V^d_{\left\langle 2, 1 \right\rangle}$ inside correlation functions, and so the argument we have used to
prove the uniqueness of the solution \eqref{eq:347} breaks down. Dropping the assumption of
single-valuedness could in principle allow us to obtain shift equations also for the field
$V^d_{\left\langle 2, 1 \right\rangle}$, which could make the solution \eqref{cref} unique. This idea is
consistent with the fact that the structure constants of diagonal operators in loop models obey
both shift equations: since they have no legs, diagonal operators are not affected by the
symmetry defect lines needed to define non-single-valued correlation functions.

\subsubsection{Comparison with Conformal Loop Ensembles}

The three-point structure constant \eqref{cref} depends on the normalisation of the fields
$V_1, V_2, V_3$. In order to compare our result with the result of a different approach, we need
to compare a normalisation independent quantity. We denote with an index $0$ the identity field
$V^d_{(1, 1)}$, which has the same conformal dimensions as $V_{(0, \beta^2-1)}$. Then, the following
quantity is invariant under renormalisation of any of the fields $V_1, V_2, V_3, 0$:
\begin{align}
  \label{eq:23}
  \omega_{123} = C_{123}
  \sqrt{\frac{C_{000}}{C_{011}C_{022}C_{033}}}
  \ .
\end{align}

In \cite[Theorem 1.6]{acsw21}, the authors derived an exact formula for the probability
$P(z_1, z_2, z_3)$ that three points lie on the same loop on the sphere.
In order to compare with $\eqref{eq:23}$, we normalise this probability by the probabilities
$P(z_i, z_j)$ that the points $i$ and $j$ lie on the same loop:
\begin{align}
\label{eq:354}
p = \frac{P(z_1, z_2, z_3)}{\sqrt{P(z_1, z_2) P(z_2, z_3) P(z_1, z_3)}} \ .
\end{align}
By conformal invariance, this ratio is independent of the positions.

In our formalism, the three-point function $P(z_1, z_2, z_3)$ can be computed using three tensor
operators $\mathcal{O}^{a, b}, \mathcal{O}^{a, c}, \mathcal{O}^{b, c}$ with $a \neq b \neq c$, and summing over the 8 possible
pairings $p \in \pi_{0, 3}(2, 2, 2)$:
\begin{align}
\label{eq:351}
  P(z_1, z_2, z_3) = n \Big\langle& \mathcal{O}^{a, b} \mathcal{O}^{a, c} \mathcal{O}^{b, c} + \mathcal{O}^{a, b}\mathcal{O}^{a, c}\mathcal{O}^{c, b}
  + \mathcal{O}^{a, b} \mathcal{O}^{c, a} \mathcal{O}^{b, c} + \mathcal{O}^{a, b}\mathcal{O}^{c, a}\mathcal{O}^{c, b}
   \nonumber \\
  & \quad  + \mathcal{O}^{b, a} \mathcal{O}^{a, c} \mathcal{O}^{b, c} + \mathcal{O}^{b, a}\mathcal{O}^{a, c}\mathcal{O}^{c, b} + \mathcal{O}^{b, a} \mathcal{O}^{c, a} \mathcal{O}^{b, c}
  + \mathcal{O}^{b, a}\mathcal{O}^{c, a}\mathcal{O}^{c, b}\Big\rangle
\end{align}
The factor of $n$ accounts for the weight $n$ given in $\mathbb{P}$ to the loop passing through the three points.
According to \eqref{eq:261}, the correlation of \eqref{eq:351} is the three-point function of
three $V_{(1, 0)}$ operators. By the same reasoning, the probabilities $P(z_1, z_2)$ are equal
to the two-point functions: $P(z_i, z_j) = n \left\langle V_{(1, 0)}(z_i)V_{(1, 0)}(z_j) \right\rangle$.
We arrive at
\begin{align}
\label{eq:352}
p = n^{- \frac12} \omega_{(1, 0)(1, 0)(1, 0)} \ .
\end{align}
This prediction matches with the probabilistic formula for the probability $p$ \cite[Theorem 1.6]{acsw21}.

This probabilistic interpretation is a particular case of the general formula \eqref{eq:261};
more generally, \eqref{eq:261} predicts that the three-point functions
\begin{align}
\label{eq:353}
\left\langle V_{(r_1, 0)} V_{(r_2, 0)} V_{(r_3, 0)} \right\rangle
\end{align}
are related to all the probabilities which we can form from tensors with $2r_1, 2r_2, 2r_3$ legs;
for instance, in the case of three four-leg operators, there are four possible ways to connect
the legs so as to form closed loops:
\newcommand{\tever}{
  \coordinate (base) at (0, .8);
  \node[draw, circle, red!70!black] at (-2, 0) (a) {};
  \node[draw, circle, red!70!black] at (2, 0) (c) {};
  \node[draw, circle, red!70!black] at (0, 3) (b) {};
}
\begin{align}
  \tikzsetnextfilename{loops4leg}
  \begin{tikzpicture}[baseline=(base), scale = .45]
    \tever
    \draw[thick] plot [smooth cycle, tension = .5] coordinates {(-1.9, .1) (-.6, 1)(1.9, -.1) (0, -.9) (-2.1, -.1) (-2.5, 1.5) (0, 3.2) (1, 3) (2.2, .2) (1, 1.2)(0, 2.9) };
  \end{tikzpicture}
  \qquad
  \tikzsetnextfilename{loops4leg1}
  \begin{tikzpicture}[baseline=(base), scale = .45]
    \tever
    \draw[thick] plot [smooth cycle] coordinates {(-1.9, .1) (1.9, .1) (0, 2.8)};
    \draw[thick] plot [smooth cycle, tension = 2.5] coordinates {(-2.1, -.1) (2.1, -.1) (0, 3.2)};
  \end{tikzpicture}
  \qquad
  \tikzsetnextfilename{loops4leg2}
  \begin{tikzpicture}[baseline=(base), scale = .45]
    \tever
    \draw[thick] plot [smooth cycle, tension = 1] coordinates {(-1.9, -.2) (0, .4) (1.9, -.2) (0, -.8)};
    \draw[thick] plot [smooth cycle, tension = 1] coordinates {(-2, .1) (-1.8, 2.6) (0, 3.1) (1.8, 2.6)
      (2, .1)(0, 2.9) };
  \end{tikzpicture}
  \qquad
  \tikzsetnextfilename{loops4leg3}
  \begin{tikzpicture}[baseline=(base), scale = .45]
    \tever
    \draw[thick] plot [smooth cycle, tension = 1] coordinates {(-1.9, -.2) (0, .2) (1.9, -.2) (0, -.9)};
    \draw[thick] plot [smooth cycle, tension = 1] coordinates {(-2.1, .1) (-1.7, 1.9) (-.2, 3) (-.8, 1.5)};
    \draw[thick] plot [smooth cycle, tension = 1] coordinates {(2.1, .1) (1.7, 1.9) (.2, 3) (.8, 1.5)};
  \end{tikzpicture}\quad.
  \label{eq:355}
\end{align}
We predict that all these probabilities are of the form $n^{\ell - \frac12(r_1 + r_2 + r_3)}
\omega_{(r_1, 0)(r_2, 0)(r_3, 0)}$, where $\ell$ is the number of closed loops. In particular, this
gives non-trivial relations between the different probabilities of \eqref{eq:355}.

The formula 

\subsection{Transfer matrix calculation}

Given that the formula \eqref{cref} is not uniquely characterized by the shift equations, the
best we can do at this stage is to provide numerical evidence of its validity. We do this by
computing the three-point functions $\left\langle V_{(r_1, s_1)} V_{(r_2, s_2)} V_{(r_3, s_3)}
\right\rangle$ explicitly on the lattice, using their relation to the tensor operators $\mathcal{O}$ \eqref{eq:261}.

For this, we choose labels $a^i_{1, \dots, 2r_i}$ for $i=1, 2, 3$ for each of the tensors, such
that the only non-zero terms in \eqref{eq:261} are those corresponding to the unique
combinatorial map in $\mathcal{M}_{0, 3}(2r_1, 2r_2, 2r_3)$, cf. \eqref{fig:cmaps}. We can then invert
\eqref{eq:261} as
\begin{align}
\label{eq:356}
\left\langle V_1 V_2 V_3 \right\rangle &= \sum_{\sigma \in \mathbb{Z}_{2r_1} \times \mathbb{Z}_{2r_2} \times \mathbb{Z}_{2r_3}} e^{i \pi \sum_{i=1}^3 \sigma_i s_i}
                             \left\langle \mathcal{O}^{\sigma_1(a^1)} \mathcal{O}^{\sigma_2(a^2)} \mathcal{O}^{\sigma_3(a^3)} \right\rangle \ .
\end{align}
We introduced the shorthand notation
$\mathcal{O}^{\sigma(a)} = \mathcal{O}^{\sigma(a_1), \dots, \sigma(a_{2r})}$. We already used the particular case
$r_i=1, s_i=0$ of this formula in \eqref{eq:351}. The correlations appearing on the right-hand
side of \eqref{eq:261} are statistical sums of loop configurations, with $2r_i$ legs at each
insertion $i=1, 2, 3$, carrying labels $a^i_j$, $j=1, \dots, 2r_i$.

It is technically difficult to compute these probabilities in a transfer matrix approach on the
sphere, or a pair of pants surface. Instead, in \cite{jnrr25} we chose the following geometry:
\begin{align}
  \hspace{-.5cm}
  \label{fig:cyl-lat-3pt}
  \tikzsetnextfilename{cyllat3pt}
  \begin{tikzpicture}[scale=0.5, baseline=(current bounding box.center),
    oriented/.style={postaction={decorate},decoration={markings,
        mark=at position #1 with {\arrow{>}}}}
    ]
    \foreach \i in {1, 2, 3, 4, 5, 6, 7, 8, 9, 10}{
      \draw (2, \i-0.5) arc[start angle=0, end angle=180, x radius=2cm, y radius=-0.2cm]; 
    }
    \pgfmathsetmacro{\L}{6}
    \foreach \i in {0, 1, 2, 3, 4, 5, 6} {
      \pgfmathsetmacro{\t}{(6-\i) * 180 / \L}
      \pgfmathsetmacro{\x}{2 * cos(\t)}
      \pgfmathsetmacro{\y}{-0.2 * sin(\t)}
      \draw (\x, \y) -- ++ (0, 10);
    }
    \draw[red, postaction={decorate}, decoration={markings, mark=at position 0.75 with {\arrow[scale=1.3]{Stealth[reversed]}}}]
    (0, 10) ellipse[x radius=2cm, y radius=0.2cm];
    \node[right, red] at (2, 10) {$V_3$};
    \draw[red, red, postaction={decorate}, decoration={markings, mark=at position 0.5 with
      {\arrow[scale=1.3]{Stealth[reversed]}}}]
    (2, 0) arc[start angle=0, end angle=180, x radius=2cm, y radius=-0.2cm];
    \node[right, red] at (2, 0) {$V_1$}; 
    \node[left] at (-2, 0) {$_{t=-M}$}; 
    \draw[gray, dashed] (2, 5) arc[start angle=0, end angle=180, x radius=2cm, y radius=-0.2cm]; 
    \node[left] at (-2, 5) {$_{t=0}$}; 
    \node[left] at (-2, 10) {$_{t=M}$}; 
    \draw[red, dashed] (2, 0) arc[start angle=0, end angle=180, x radius=2cm, y radius=0.2cm]; 
    \draw[red, red, postaction={decorate}, decoration={markings, mark=at position 0.75 with
      {\arrow[scale=1.3]{Stealth[reversed]}}}]
    (0, 4.8) ellipse[x radius=1.2cm, y radius=5pt];
    \node[red, right] at (2, 4.8) {$V_2$};
    \node[below=3pt] (0, -0.2) {$L$};
    \draw[red,->,thick,>=Stealth] (1,2) arc[start angle=0, end angle=300, radius=0.8cm];
  \end{tikzpicture}
\end{align}
The operators $\mathcal{O}_1$ and $\mathcal{O}_3$ are inserted at the two ends of a long cylinder, and the operator
$\mathcal{O}_2$ is inserted in the middle of the cylinder. We work in the $O(n)$ loop model on the square
lattice, with the local weights $\rho_1, \dots, \rho_9$ of \eqref{eq:79} taken to be:
\begin{subequations}
  \begin{align}
    \rho_1 &= 1 + \sin\left(\tfrac{\pi\beta^2}{4}\right) + \sin\left(\tfrac{3\pi\beta^2}{4}\right) - \sin\left( \tfrac{5\pi\beta^2}{4}\right) \,, \\
    \rho_2 &= \rho_3 = \rho_4 = \rho_5 = 2 \sin\left(\tfrac{\pi\beta^2}{2}\right) \sin \left( \tfrac{\pi}{4}\left( \tfrac{3}{2}\beta^2+1 \right) \right) \,, \\
    \rho_6 &= \rho_7 = 1 + \sin\left(\tfrac{3\pi\beta^2}{4}\right) \,, \\
    \rho_8 &= \rho_9 = \sin\left(\tfrac{\pi\beta^2}{4}\right) + \cos\left(\tfrac{\pi\beta^2}{2}\right) \,.
  \end{align}
\end{subequations}
This is another integrable point of the $O(n)$ model of \cite{wns92}, with the value of the
spectral parameter chosen such that the model has discrete rotation invariance under rotations
by $\frac{\pi}{2}$. We also performed computations for the $PSU(n)$ model which corresponds to
$\rho_1 = \dots = \rho_7 = 0$, $\rho_8=\rho_9=1$. We refer the reader to \cite{jnrr25} for these results,
and focus on the $O(n)$ model in the following.

\subsubsection{Transfer matrix}

The only combinatorial map in $\mathcal{M}_{0, 3}(2r_1, 2r_2, 2r_3)$ has
$r_i + r_j - r_k$ edges going from the vertex $i$ to the vertex $j$. To compute the
correlation functions in the right-hand side of \eqref{eq:356} in the transfer matrix picture,
we start from a state $\mathcal{O}^{a^1_1, \dots, a^1_{2r_1}} | 0 \rangle$, where $0$ is any state in the vacuum
module $\mathcal{W}_0$. We find it convenient for the numerical computation to choose
$| 0 \rangle$ to be the link pattern with all sites empty, but we will show that this choice does not
affect the result. In the loop language, the state $\mathcal{O}^{a^1_1, \dots, a^1_{2r_1}} | 0 \rangle$ is then
represented by the link pattern
\begin{align}
  | \mathcal{O}^{a^1} \rangle = \mathcal{O}^{a^1} | 0 \rangle
  &=
    \tikzsetnextfilename{lp1-On-2r1}
    \begin{tikzpicture}[scale=0.7, baseline=(current bounding box.center)]
      \foreach \i in {0, 1, 3, 4, 5}{
        \node[bullet] at (\i, 0) {};
      }
      \node at (2, 0) {$\dots$};
      \draw[thick, red] (0, 0) -- ++(0, -1) node[below, black]{$a^1_1$};
      \draw[thick, red] (1, 0) -- ++(0, -1) node[below, black]{$a^1_2$};
      \draw[thick, red] (3, 0) -- ++(0, -1) node[below, black]{$a^1_{2r_1}$};
      \node at (6, 0) {$\dots$};
    \end{tikzpicture} \quad .
\end{align}
We abbreviated $\mathcal{O}^{a^1_1, \dots a^1_{2r_1}}$ to $\mathcal{O}^{a^1}$. The transfer matrix is defined from
the local weights $\rho_1, \dots, \rho_9$ as in \eqref{eq:52}. It acts on link patterns by
multiplication in the dilute Temperley--Lieb algebra according to the rules described around
\eqref{eq:77}, and the labels $a^1_1 \neq \dots \neq a^1_{2r_1}$ prevent the defect lines from being
contracted together, since joining lines carrying labels $a, b$ gives a Kronecker
$\delta_{a, b}$ according to \eqref{eq:92}.

We act with the transfer matrix $M$ times, until we arrive at the middle insertion. The effect
of the tensor $\mathcal{O}$ at the middle insertion can be described in the loop language:
\begin{align}
  \label{eq:17}
  \mathcal{O}^{a^2} 
  &=
    \tikzsetnextfilename{tensorO2looprep}
    \begin{tikzpicture}[scale=1.2, baseline=(current bounding box.center)]
      \draw[blue, dashed] (-0.3, 0) -- (6.3, 0);
      \draw[blue, dashed] (-0.3, 2) -- (6.3, 2);
      \foreach \i in {0, 1, 3} {
        \draw[fill] (\i, 0.9) circle (2pt);
        \draw[thick, red] (\i, 0.9) -- ++(0, -0.9);
        \draw[fill] (\i, 1.1) circle (2pt);
        \draw[thick, red] (\i, 1.1) -- ++(0, 0.9);
      }
      \node[below] at (0, 0) {$a^2_1$};
      \node[below] at (1, 0) {$a^2_2$};
      \node[below] at (3, 0) {$a^2_{r_2}$};
      \node[above] at (3, 2) {$a^2_{r_2+1}$};
      \node[above] at (1, 2) {$a^2_{r_2+2}$};
      \node[above] at (0, 2) {$a^2_{2r_2}$};
      \draw[blue, rounded corners=4pt] (-0.2, 0.8) -- (3.2, 0.8) -- (3.2, 1.2) -- (-0.2, 1.2) -- cycle;
      \node at (2, 1) {$\dots$};
      \foreach \i in {4, 6}
      \draw[thick, red, dashed] (\i, 0) -- (\i, 2);
      \node at (5, 1) {$\dots$};
    \end{tikzpicture} \quad ,
\end{align}
where the edges $x=1,2,\ldots, \lfloor r_2 \rfloor$ are broken into two half-edges, one pointing towards the
bottom and the other pointing towards the top. The number of legs $2r_2$ may be odd. If it is,
we also break the edge $x=r_2+1/2$, and we take one of the resulting half-edges to be occupied
and the other to be empty. In order to have a time-reversal symmetric situation, we symmetrise
over the cases where this last occupied half-edge points towards the bottom and the top,
respectively. This is not needed in principle, but is convenient to test the correctness of the
numerical implementation.

The action of the diagram \eqref{eq:17} on link patterns is obtained by diagrammatical rules,
which follow from the definition of the tensor $\mathcal{O}_2$. For instance, in the case $\ell_2=4$,
\begin{subequations}
  \begin{align}
    &\mathcal{O}^{a^2} \cdot
      \tikzsetnextfilename{O2action1}
      \begin{tikzpicture}[baseline=(current bounding box.center)]
        \foreach \i in {0, 1, 2, 3}
        \draw[fill] (\i, 0) circle (2pt);
        \draw[thick, red] (0, 0) to[out=-90, in=-90] (1, 0);
        \draw[thick, red] (2, 0) to[out=-90, in=-90] (3, 0);
      \end{tikzpicture}
      =
      \tikzsetnextfilename{O2action2}
      \begin{tikzpicture}[baseline=(current bounding box.center)]
        \foreach \i in {0, 1, 2, 3}
        \draw[fill] (\i, 0) circle (2pt);
        \draw[thick, red] (0, 0) to[out=-90, in=-90] (1, 0);
        \draw[thick, red] (2, 0) to[out=-90, in=-90] (3, 0);
        \foreach \i in {0, 1} {
          \draw[fill] (\i, 0.9) circle (2pt);
          \draw[thick, red] (\i, 0.9) -- ++(0, -0.9);
          \draw[fill] (\i, 1.1) circle (2pt);
          \draw[thick, red] (\i, 1.1) -- ++(0, 0.9);
        }
        \draw[red, dashed, thick] (2, 0) -- ++(0, 2);
        \draw[red, dashed, thick] (3, 0) -- ++(0, 2);
      \end{tikzpicture}
      = 0 \quad \quad (\text{defects contracted} ) \\
    &\mathcal{O}^{a^2} \cdot
      \tikzsetnextfilename{O2action3}
      \begin{tikzpicture}[baseline=(current bounding box.center)]
        \foreach \i in {0, 1, 2, 3}
        \draw[fill] (\i, 0) circle (2pt);
        \draw[thick, red] (1, 0) to[out=-90, in=-90] (2, 0);
        \draw[thick, red] (0, 0) -- ++(0, -1) node[below, black] {$a^1_1$};
        \draw[thick, red] (3, 0) -- ++(0, -1) node[below, black] {$a^1_2$};
      \end{tikzpicture}
      =
      \delta_{a^1_1, a^2_1}
      \tikzsetnextfilename{O2action4}
      \begin{tikzpicture}[baseline=(current bounding box.center)]
        \foreach \i in {0, 1, 2, 3}
        \draw[fill] (\i, 0) circle (2pt);
        \draw[thick, red] (1, 0) to[out=-90, in=-90] (2, 0);
        \draw[thick, red] (0, 0) -- ++(0, -1);
        \draw[thick, red] (3, 0) -- ++(0, -1);
        \foreach \i in {0, 1} {
          \draw[fill] (\i, 0.9) circle (2pt);
          \draw[thick, red] (\i, 0.9) -- ++(0, -0.9);
          \draw[fill] (\i, 1.1) circle (2pt);
          \draw[thick, red] (\i, 1.1) -- ++(0, 0.9);
        }
        \node[above] at (0, 2) {$a^2_4$};
        \node[above] at (1, 2) {$a^2_3$};
        \draw[red, dashed, thick] (2, 0) -- ++(0, 2);
        \draw[red, dashed, thick] (3, 0) -- ++(0, 2);
      \end{tikzpicture}
      =
      \delta_{a^1_1, a^2_1}
      \tikzsetnextfilename{O2action5}
      \begin{tikzpicture}[baseline=(current bounding box.center)]
        \foreach \i in {0, 1, 2, 3}
        \draw[fill] (\i, 0) circle (2pt);
        \draw[thick, red] (0, 0) -- ++(0, -1) node[below, black] {$a^2_4$};
        \draw[thick, red] (1, 0) -- ++(0, -1) node[below, black] {$a^2_3$};
        \draw[thick, red] (2, 0) -- ++(0, -1) node[below, black] {$a^2_2$};
        \draw[thick, red] (3, 0) -- ++(0, -1) node[below, black] {$a^1_2$};
      \end{tikzpicture}
  \end{align}
\end{subequations}
After that, we act again with the transfer matrix $M$ times, until we reach the top of the
cylinder, where we take the inner product with the state $\langle \mathcal{O}^{a^3} |$,
represented as:
\begin{align}
\label{eq:357}
  \langle \mathcal{O}^{a^3}| =  
    \tikzsetnextfilename{lp3-On-2r3}
    \begin{tikzpicture}[scale=0.7, baseline=(current bounding box.center), yscale=-1]
      \foreach \i in {0, 1, 3, 4, 5}{
        \node[bullet] at (\i, 0) {};
      }
      \node at (2, 0) {$\dots$};
      \draw[thick, red] (0, 0) -- ++(0, -1) node[above, black]{$a^3_1$};
      \draw[thick, red] (1, 0) -- ++(0, -1) node[above, black]{$a^3_2$};
      \draw[thick, red] (3, 0) -- ++(0, -1) node[above, black]{$a^3_{2r_3}$};
      \node at (6, 0) {$\dots$};
    \end{tikzpicture} \ .
\end{align}
The inner product is the dilute version of the inner product defined in \eqref{eq:140}, with a
factor $\delta_{a, b}$ for the contraction of lines carrying labels $a, b$.

This construction allows us to compute the statistical sums entering the right-hand side of \eqref{eq:356}
\begin{align}
  \left\langle \prod_{i=1}^3 \mathcal{O}^{a^i} \right\rangle = \left\langle \mathcal{O}^{a^3} | T^M \mathcal{O}^{a^2}T^M | \mathcal{O}^{a^3} \right\rangle
\end{align}
The construction can be extended to the case where one or several of the fields are diagonal. Recall
from \eqref{eq:93} that the effect of diagonal fields is to change the weight of loops winding
around them. This can be accounted for in the transfer matrix construction by inserting
topological defect lines running between insertions, and modifying the weight of loops depending
on the parity of the number of times they cross the defect lines. We refer the reader to
\cite[(2.20)]{jnrr25} for the details.

\subsubsection{Case of spinless fields}

In the case of spinless fields $s_i=0$, in the sum \eqref{eq:356} the labels at each insertion are
completely symmetrised. The whole sum can thus be computed in one go if we replace the labels
$a^i_1, \dots, a^i_{2r_1}$ by a single label $i$ indicating which insertion the legs come
from. If we keep the same diagrammatic rules as in described in the previous
paragraph, we then obtain the sum of \eqref{eq:356}.

In the numerical implementation, there is one detail we need to be careful about. The
partially-built cylinder $T^k \mathcal{O}^{a^2} T^M | \mathcal{O}^{a^1} \rangle$ is a large linear combination of link
patterns. Among these link patterns, some have less than $2r_3$ remaining defect lines, since
after the symmetrisation of the labels, nothing prevents more than $r_1 + r_2 - r_3$ lines to
contract between the insertions $1$ and $2$. In the inner product $\left\langle \mathcal{O}^{a^3} | T^M \mathcal{O}^{a^2} T^M |
  \mathcal{O}^{a^1} \right\rangle$, these patterns are automatically eliminated, since their inner product with
$\langle \mathcal{O}^{a^3} |$ is $0$. However, these link patterns have an associated critical exponent $2\Delta_{(r, 0)} >
2\Delta_{(2r_3, 0)}$, since they have $2r < 2r_3$ defect lines. Numerically, the coefficient of these
link patterns is thus exponentially dominant compared to that of the link patterns with $\geq 2r_3$
defect lines. This problem can be dealt with by manually setting to zero the coefficient of any
link pattern with $<2r_3$ defect lines in the action of $T$ on states after the insertion of $\mathcal{O}^{a^2}$.

\subsubsection{Normalisation}

The expression \eqref{eq:356} can be rewritten, in the transfer matrix formalism developed in
the previous paragraph, as
\begin{align}
\label{eq:358}
  \left\langle V_1 V_2 V_3 \right\rangle
  = \left(\sum_{\sigma_3 \in \mathbb{Z}_{2r_3}} e^{i \pi \sigma_3 s_3} \Big\langle \mathcal{O}^{\sigma_3(a^3)} \Big| \right)
    &T^M \left(\sum_{\sigma_2 \in \mathbb{Z}_{2r_2}} e^{i \pi \sigma_2 s_2} \mathcal{O}^{\sigma_2(a^2)} \right)
    \nonumber \\
    & T^M \left(\sum_{\sigma_1 \in \mathbb{Z}_{2r_1}} e^{i \pi \sigma_1 s_1} \Big| \mathcal{O}^{\sigma_1(a^1)} \Big\rangle \right)
\end{align}
The states on the bottom and top halves of the cylinder $\sum_{\sigma} e^{i \pi \sigma s} | \mathcal{O}^{\sigma(a)} \rangle$ are in the
modules $\mathcal{W}_{(r, s)}$ of the $uJTL_L(n)$ algebra, where $L$ denotes the circumference of the
cylinder, because of the symmetrisation of the labels carried by their defect lines. In the
limit of large $M$, the expression \eqref{eq:358} thus behaves as
\begin{align}
\label{eq:350}
  \left\langle V_1 V_2 V_3 \right\rangle \underset{M \to \infty}\sim
  \Lambda_3^M \Lambda_1^M \sum_{\sigma_2 \in \mathbb{Z}_{2r_2}} e^{i \pi \sigma_2 s_2} \left\langle \mathcal{O}^{a^3} | V_{(r_3, s_3)}^{a^3} \right\rangle
  \left\langle V_{(r_3, s_3)}^{a^3} \middle| \mathcal{O}^{\sigma_2(a^2)} \middle| V_{(r_1, s_1)}^{a^1} \right\rangle
  \left\langle V_{(r_1, s_1)} | \mathcal{O}^{a^1} \right\rangle\ ,
\end{align}
where $\Lambda_i^M$ denote the leading eigenvalue of the transfer matrix $T$ in the modules $\mathcal{W}_{(r_i,
  s_i)}$, and the states $| V_i^{a^i} \rangle$ are the leading eigenstates in the
modules generated by the action of the transfer matrix on $| \mathcal{O}^{a_i} \rangle$.

We now have all the elements to compare the lattice calculation with the normalised CFT
prediction $\omega_{123}$. When we normalise the lattice three-point function, we must take into
account the fact that the permutation symmetry between the three insertions is broken by our
choice of the cylinder geometry. We denote $Z_{123}$ the three-point function with the fields 1
and 3 inserted at the bottom and top of the cylinder, and the field 2 at the middle.
We normalise the three point functions as
\begin{align}
\label{eq:359}
  C_{123}(L, M) = Z_{123} \sqrt{
  \frac{Z_{000} Z_{022} Z_{220}}{Z_{101}Z_{303}Z_{202}}
  } \ ,
\end{align}
where $0$ denotes an insertion of the identity, i.e. the trivial tensor $1$. Using the
expression \eqref{eq:350}, all eigenvalues simplify in the ratio, and we find that $\omega_{123}$ has
a finite limit as $M \to \infty$. Up to a sign ambiguity from the square root:
\begin{align}
\label{eq:360}
  \omega_{1 2 3}(L) = \frac{\sum_{\sigma_2 \in \mathbb{Z}_{2r_2}} e^{i \pi \sigma_2 s_2} \langle V_{(r_3, s_3)}^{a_3} | \mathcal{O}^{\sigma_2(a^2)} | V_{(r_1, s_1)}^{a_1} \rangle}
  {\sum_{\sigma_2 \in \mathbb{Z}_{2r_2}}e^{i \pi \sigma_2 s_2}\langle V_0 | \mathcal{O}^{\sigma_2(a^2)} | V_{(r_2, s_2)}^{a_2} \rangle} \ .
\end{align}
This proves in particular that $C_{123}(L)$ is independent of the choice of bottom and top
states $\mathcal{O}^{a^1}, \mathcal{O}^{a^3}$.
Taking the limit $L\to\infty$ is much more difficult, and cannot be tackled by standard algebraic
methods.

\subsection{Numerical results for spinless fields}

We now present our numerical results for the three-point structure constants $C_{123}(L)$, discuss how they can be extrapolated to the limit $L\to\infty$, and compare with the analytic conjecture $\omega_{123}$.

We have tested all cases with no enclosures or diagonal fields with $r_i \leq 2$ and $\sum r_i \leq 5$.
Enclosures are monogons of combinatorial maps, as pictured for instance in \eqref{fig:cmaps},
and few cases with enclosures and diagonal fields. All of the numerical results can be found in the repository \cite{roux25}.

\subsubsection{Case of \texorpdfstring{$\langle V_{(1,0)} V_{(1,0)} V_{(1,0)} \rangle$}{(1,0)(1,0)(1,0)}}\label{subsec:101010}

We first give a detailed presentation of the methodology for the case
$\langle V_{(1,0)} V_{(1,0)} V_{(1,0)} \rangle$ of three spinless two-leg fields.
\begin{figure}[htbp]
  \centering
  \includegraphics[width=0.8\textwidth]{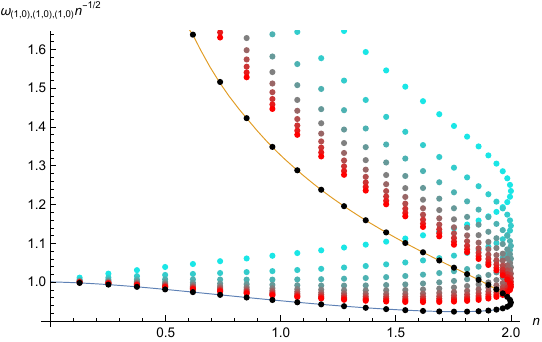}
  \caption{Finite-size results for $\frac{C_{(1,0)(1,0)(1,0)}(L)}{\sqrt n}$ in the $O(n)$ model,
    as functions of $n$. The continuous line plots $\frac{\omega_{(1,0)(1,0)(1,0)}}{\sqrt n}$, with
    a lower branch (blue) for the dense phase, and an upper branch (orange) for the dilute
    phase. The coloured points show numerical results for lattices of finite sizes $L=4$ (cyan)
    to $L=13$ (red). The black points are $L \to \infty$ extrapolations from $8 \le L \le 13$.}
  \label{fig:3ptOn222}
\end{figure}
Figure~\ref{fig:3ptOn222} shows the results for $C_{(1,0)(1,0)(1,0)}(L)$ obtained for sizes in
the interval $4 \le L \le 13$. The values of $n$ shown correspond to varying the parameter
$\beta^2$ from $0.52$ to $1.48$ in steps of $0.02$. This gives access to both the dense phase
(lower part of the figure) and the dilute phase (upper part).

One first feature is that finite-size effects are strong, except when $n \to 0$ in the dense
phase, and that they become more and more pronounced as we move into the dilute phase. These
effects will be even stronger when we consider higher values of the number of legs $\ell_i$. We
can nevertheless obtain precise final results by fitting, for each $\beta^2$, all data points with
$L$ in some interval, $L_{\mathrm{min}} \le L \le L_{\mathrm{max}}$, to a polynomial in the variable
$1/L$ of degree $L_{\mathrm{max}} - L_{\mathrm{min}}$. The black points in
Figure~\ref{fig:3ptOn222} show the constant term in this polynomial fit for the choice
$8 \le L \le 13$. Using all data points ($4 \le L \le 13$) would give an even better result, which is
however graphically indistinguishable from the one shown. Continous curves show the analytic
predictions. The agreement is excellent throughout the dense phase
($\tfrac12 \le \beta^2\le 1$) and still satisfactory in the dilute phase
$1 \le \beta^2 \le \tfrac32$. For instance, when $n=1$, the ratio is $0.99998$ in the dense phase
(percolation) and $0.998$ in the dilute phase (Ising model).

\subsubsection{Case of \texorpdfstring{$\langle V_{(\frac12,0)} V_{(1,0)} V_{(\frac32,0)} \rangle$}{(1/2,
    0)(1, 0)(3/2, 0)}}\label{subsec:V12010320}

In this case, the numbers of legs $1,2,3$ of the three fields are all different, allowing us to
test permutation symmetry. While the 3-point function must be invariant under permutations of
the three fields, the finite-size quantities $C_{123}(L)$, $C_{132}(L)$ and $C_{213}(L)$ are
different, because the field at the middle of the cylinder is treated differently from the
boundary states at the top and bottom.
\begin{figure}[htbp]
  \centering
  \includegraphics[width=0.48\textwidth]{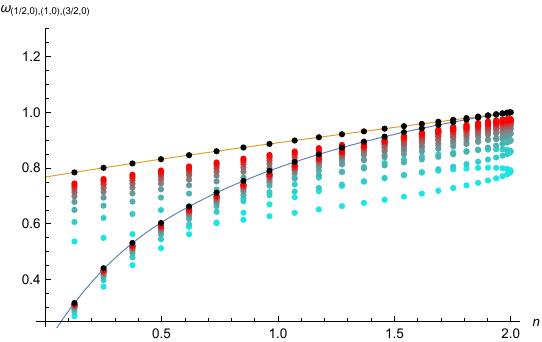} \quad
  \includegraphics[width=0.48\textwidth]{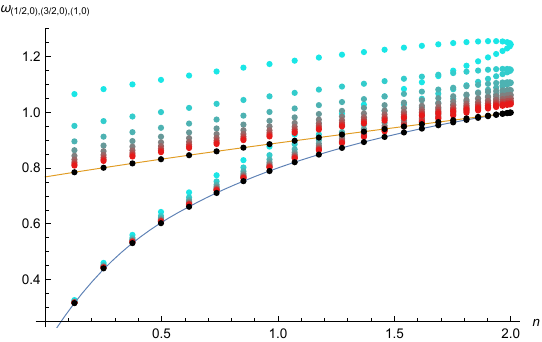}

  \medskip

  \includegraphics[width=0.48\textwidth]{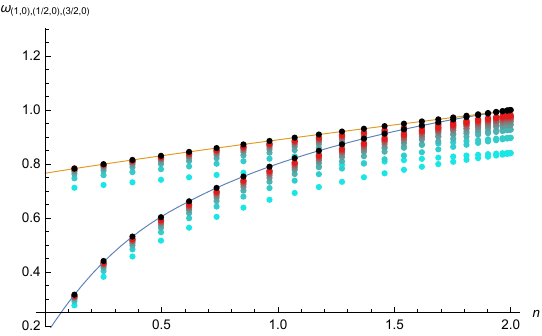}
  \caption{Comparison between $C_{123}(L)$ (upper left panel), $C_{132}(L)$ (upper right panel), and $C_{213}(L)$ (lower left panel). The black points show the $L\to \infty$ extrapolations.}
  \label{fig:3ptOn123}
\end{figure}
Figure~\ref{fig:3ptOn123} shows those three quantities, with the same conventions as those used
in Figure~\ref{fig:3ptOn222}. The finite-size effects have quite different trends. Indeed,
$C_{123}(L)$ and $C_{213}(L)$ are both monotonically increasing functions of $L$, for any value
of $n$ on both the dense and dilute branches, but the variations are stronger for
$C_{123}(L)$. On the other hand, $C_{132}(L)$ is monotonically decreasing and its variations are
even stronger. Remarkably, the $L \to \infty$ extrapolations of all three quantities, shown as black
points in Figure~\ref{fig:3ptOn123}, are fully consistent with the same continuum limit and in
agreement with the analytic formula.

\subsubsection{Case of \texorpdfstring{$\langle V_{(r_1,0)} V_{(r_2,0)} V_{(r_3,0)} \rangle$}{(r1, 0)(r2,
    0)(r3, 0)}}
\label{subsec:caser0r0r0}

\begin{figure}[htbp]
  \centering
  \includegraphics[width=0.31\textwidth]{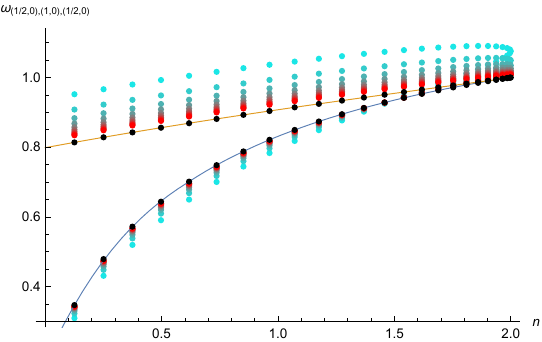} \quad
  \includegraphics[width=0.31\textwidth]{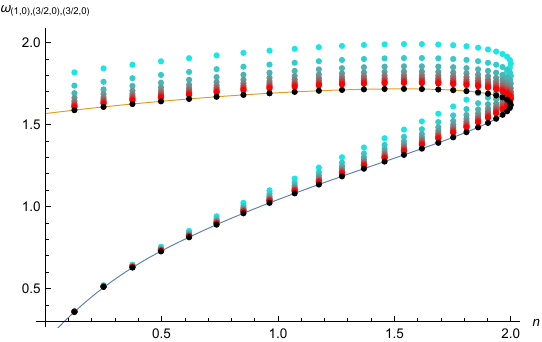} \quad
  \includegraphics[width=0.31\textwidth]{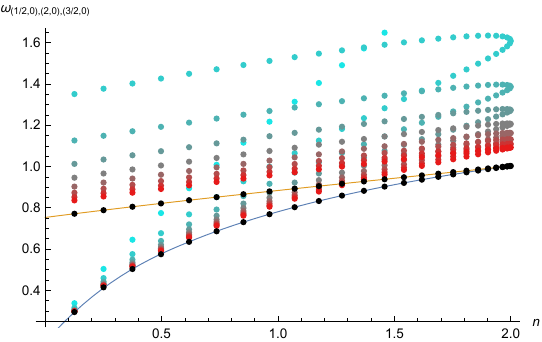} \quad
  
  \medskip
  
  \includegraphics[width=0.31\textwidth]{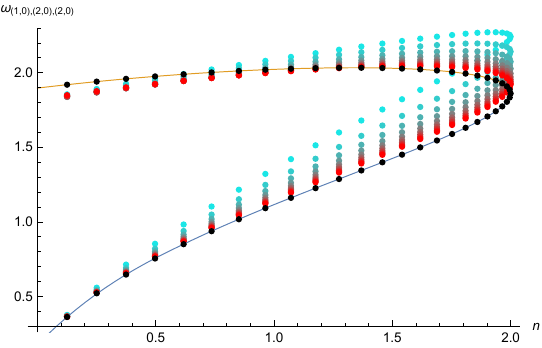}
  \includegraphics[width=0.31\textwidth]{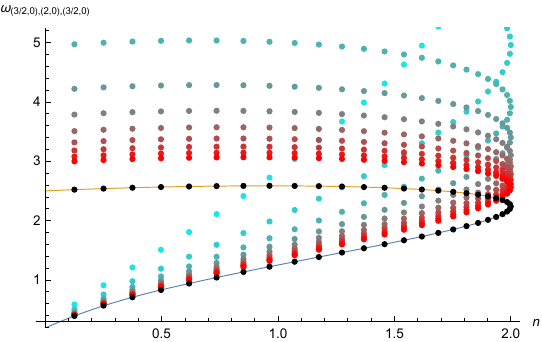} \quad
  \includegraphics[width=0.31\textwidth]{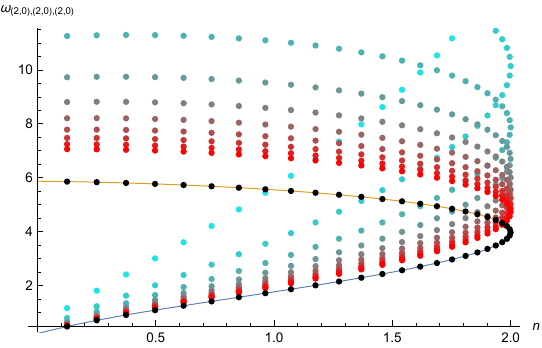} \quad
  
  \caption{Plots of $C_{123}(L)$ for the $O(n)$ loop-model results, their $L\to \infty$ extrapolations and the analytic formula $\omega_{(r_1,0),(r_2,0),(r_3,0)}$, for the cases
    $(r_1, r_2, r_3) = (\frac12,1,\frac12), (1,\frac32,\frac32), (\frac12,2,\frac32)$ (top row, from left to right), and $(1, 2, 2), (\frac32,2,\frac32), (2,2,2)$ (bottom row).}
  \label{fig:3ptOn6}
\end{figure}

In cases without enclosures, we have computed 6 different three-point functions, on top of the two examples of~\ref{subsec:101010} and \ref{subsec:V12010320}.
In Figure~\ref{fig:3ptOn6} we show these quantities and compare their $L \to \infty$ extrapolations with the analytic result $\omega_{(r_1,0),(r_2,0),(r_3,0)}$. The conventions for those plots are the
same as in Figure~\ref{fig:3ptOn222}. The agreement with the analytic result is excellent for small values of the numbers of legs $\ell_i=2r_i$, with the ratio being equal to unity to within $10^{-3}$, uniformly in $n$ for both the dense and dilute phases. For higher numbers of legs, the agreement is of order $10^{-2}$ uniformly, which is still satisfactory.

\begin{figure}[htbp]
  \centering
  \includegraphics[width=0.47\textwidth]{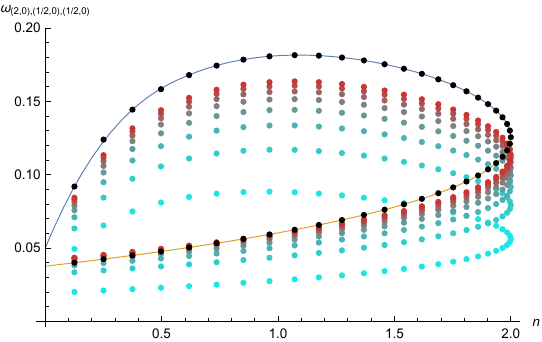} \quad
  \includegraphics[width=0.47\textwidth]{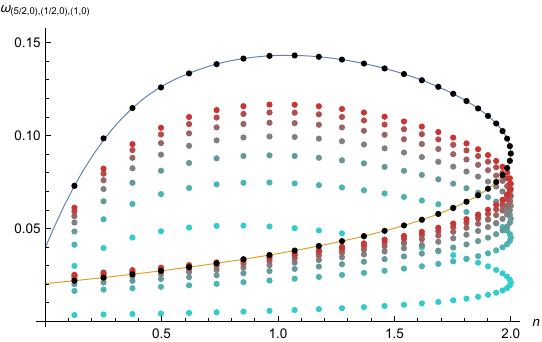}
  \caption{Plots of $C_{123}(L)$ for the $O(n)$ loop-model results, their $L\to \infty$ extrapolations and the analytic formula $\omega_{(r_1,0),(r_2,0),(r_3,0)}$, for two cases with enclosures:
    $(r_1, r_2, r_3) = (2,\frac12,\frac12)$ and $(\frac52,\frac12,1)$.}
  \label{fig:3ptOn411}
\end{figure}

For the cases with enclosures we made computations for the cases $(2r_1,2r_2,2r_3) = (4,1,1)$ and $(5,1,2)$, obtaining again
fine agreement with the analytic results, with a relative precision of the order $10^{-2}$ or better for all values of $n$.
This is shown in the usual way in Figure~\ref{fig:3ptOn411}.

\subsubsection{Case of \texorpdfstring{$\langle V_{(1,0)} V_{(0, s)} V_{(1,0)} \rangle$}{(1, 0)(0, s)(1, 0)}}
\label{subsec:case100s10}

\begin{figure}[htbp]
  \centering
  \includegraphics[width=0.47\textwidth]{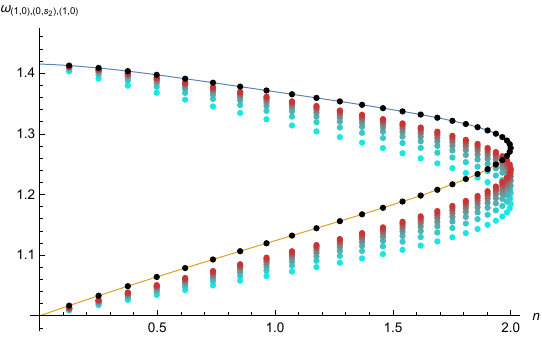} \quad
  \includegraphics[width=0.47\textwidth]{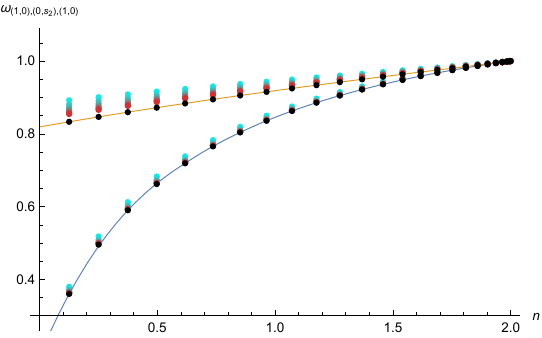}
  \caption{Extrapolated transfer-matrix results for the $O(n)$ loop-model structure constants for the correlation function $\langle V_{(1,0)} V_{(0, s)} V_{(1,0)} \rangle$ with $s=\frac12$ (left panel) and $s=0$ (right panel).}
  \label{fig:3ptOnRatio22}
\end{figure}

In the case of one diagonal and two non-diagonal fields, Figure~\ref{fig:3ptOnRatio22} displays the numerical data with their extrapolations as well as the analytic results for the case $\langle V_{(1,0)} V_{(0, s)} V_{(1,0)} \rangle$. The modified weight $w=2\cos(\pi s)$ of loops encircling the $V_{(0, s)}$ field are chosen as $w=0$ and $w=2$, respectively. In both cases the agreement is to within a relative error of the order $10^{-3}$. Other three-point functions with one diagonal field were examined as well, and again we found a convincing agreement with the analytic results.

\subsection{Numerical results for fields with spin}

In the case of fields with spin, we have tested 43 cases without enclosures nor diagonal fields, and with
\begin{align}
  (r_1, r_2, r_3) \in \{(1, 1, 1), (\tfrac12, 1, \tfrac32), (\tfrac32, 1, \tfrac32), (2, \tfrac12, \tfrac32), (2, 1, 1),  (2, 1, 2)\},
\end{align}
and all possible values of $s_i \in (-1, 1]$ with $(s_1, s_2, s_3) \neq (0, 0, 0)$, taking into account the parity symmetry $(s_1, s_2, s_3) \to (-s_1, -s_2, -s_3)$.

\subsubsection{Cases of \texorpdfstring{$\left< V_{(r_1, s_1)} V_{(r_2, s_2)} V_{(r_3, s_3)}
    \right>$}{(r1, s1)(r2, s2)(r3, s3)} with \texorpdfstring{$s_i \neq 1$}{si not 1}}

\begin{figure}[htbp]
  \centering
  \includegraphics[width=0.45\textwidth]{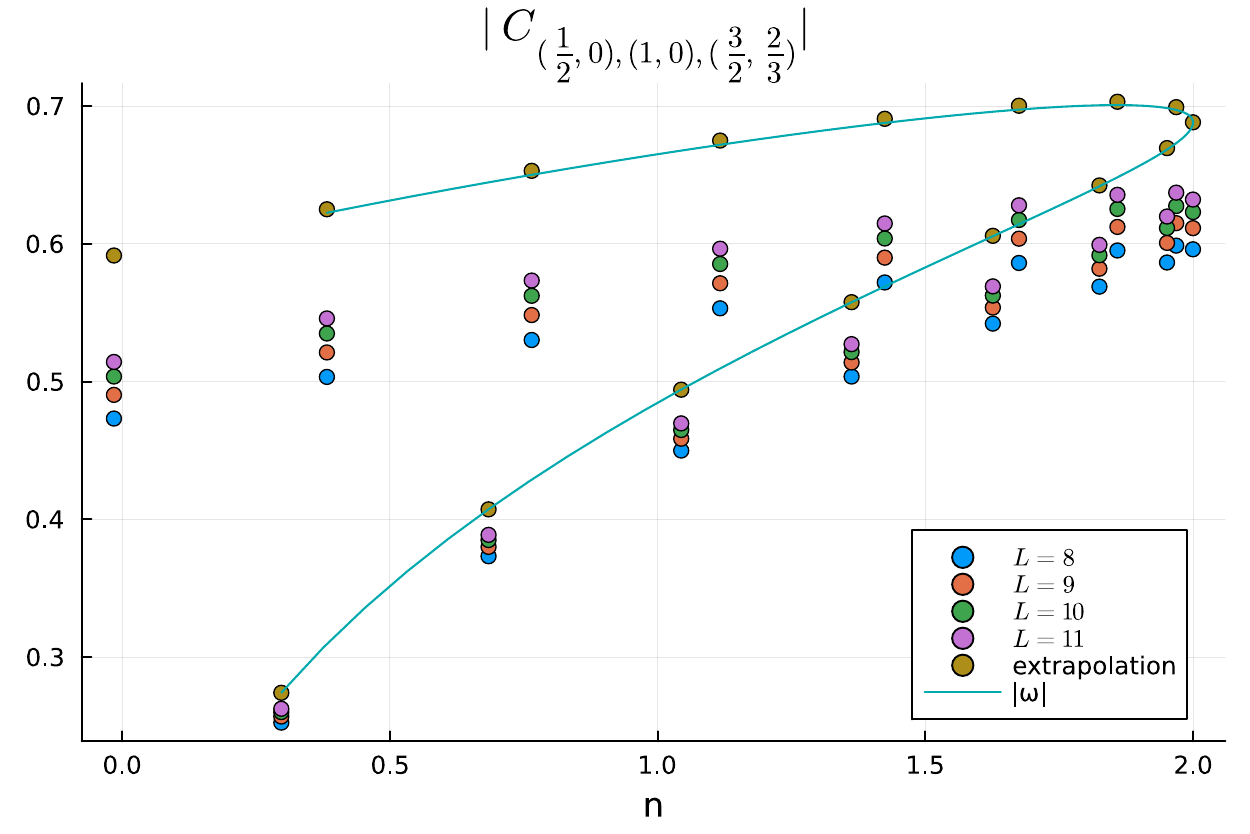} \quad
  \includegraphics[width=0.45\textwidth]{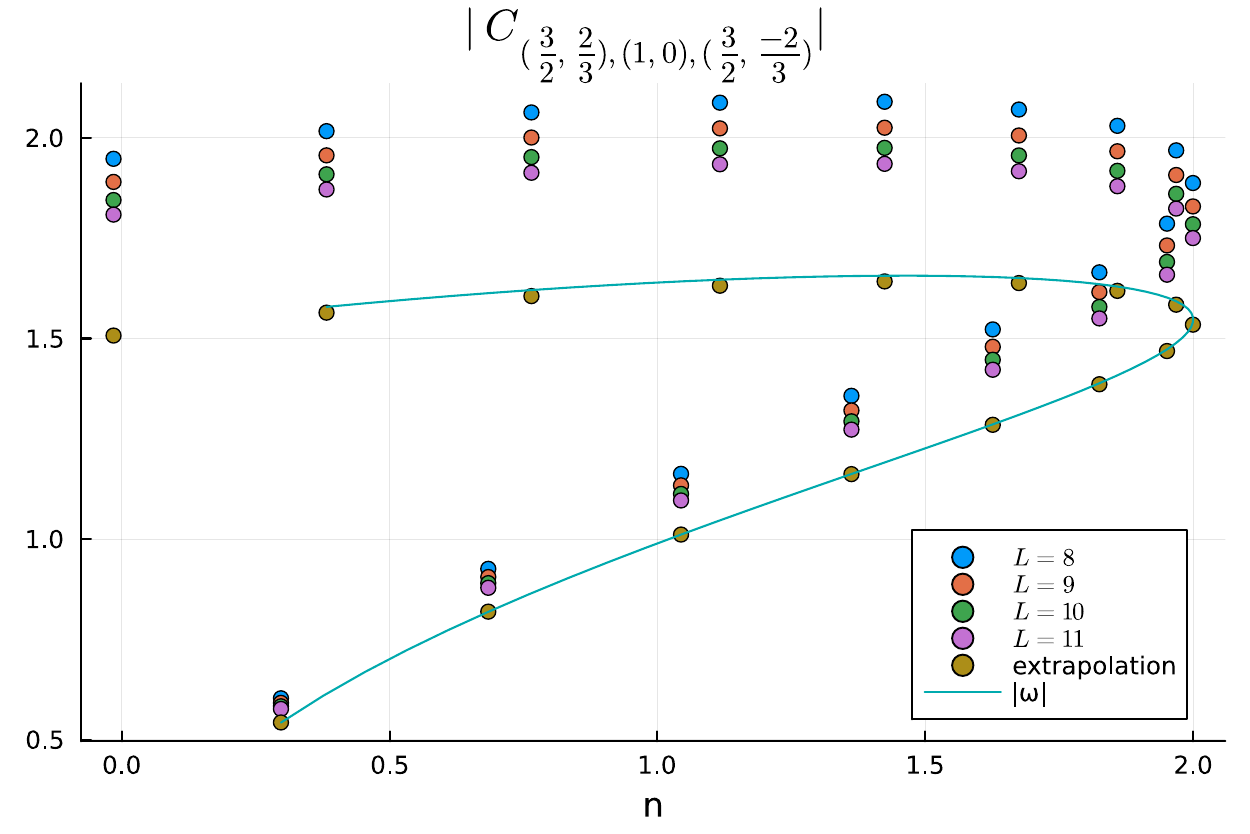}
  \medskip                  
  \includegraphics[width=0.45\textwidth]{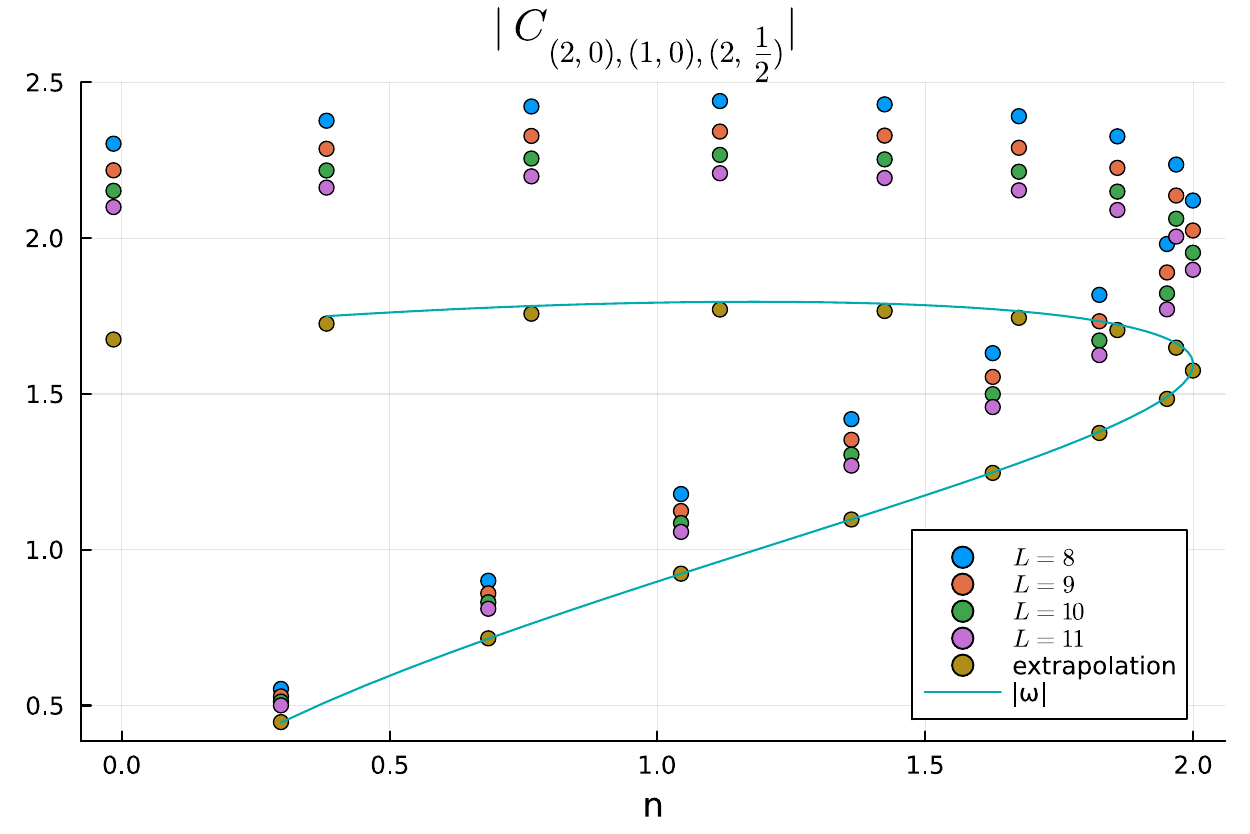} \quad
  \includegraphics[width=0.45\textwidth]{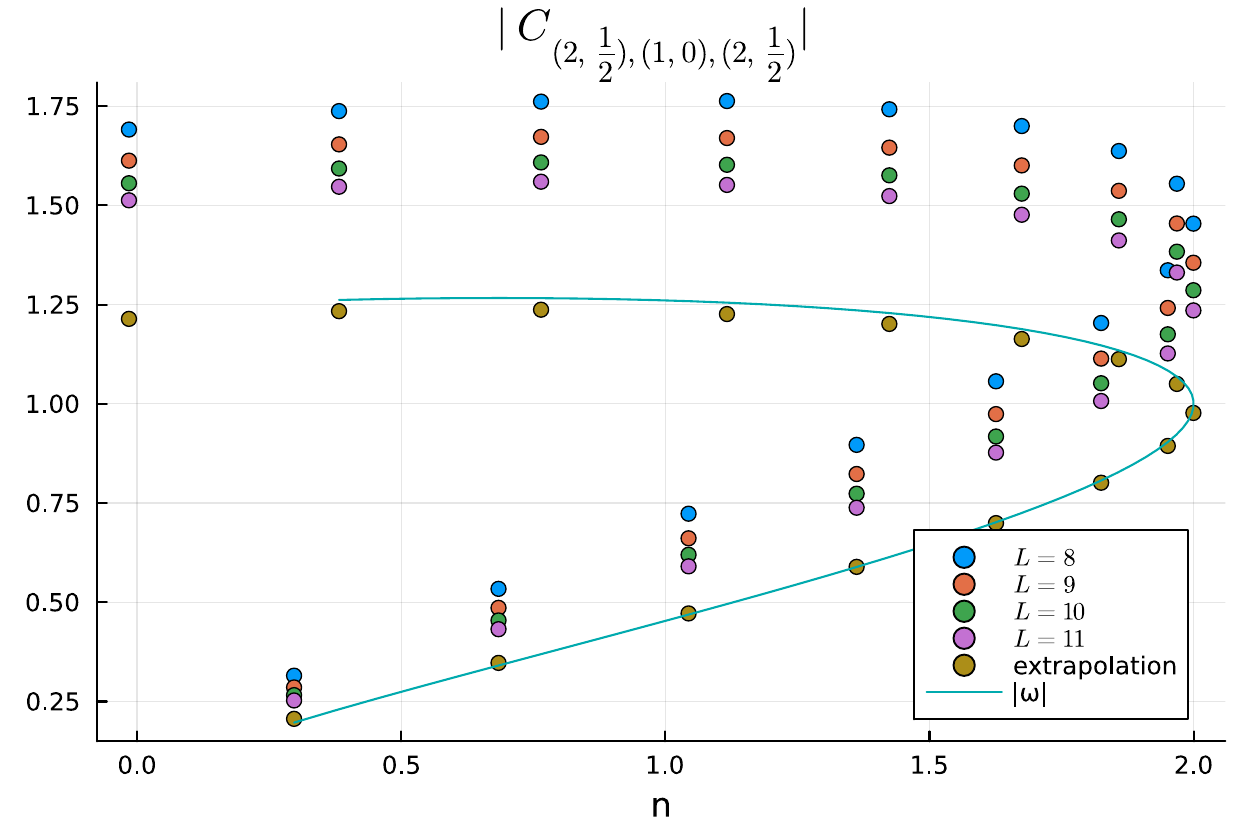} \quad
  \caption{Plots of $|C_{123}(L)|$ for the $O(n)$ loop-model results, their $L\to \infty$ extrapolations, and $|\omega_{(\frac12, 0),(1, 0),(\frac32, \frac23)}|$, $|\omega_{(\frac32,\frac23), (1, 0), (\frac32, -\frac{2}3)}|$ (top row, from left to right), $|\omega_{(2, 0), (1, 0), (2, \frac12)}|$, $|\omega_{(2, \frac12),(1, 0),(2, \frac12)}|$ (bottom row).}
  \label{fig:3pt_spin_plots}
\end{figure}

Of the 43 cases tested, 12 have all $s_i \neq 1$:
\begin{align}
  \label{eq:24}
\renewcommand{\arraystretch}{1.2}
\begin{array}{| c | c |}
  \hline
(r_1, r_2, r_3) & (s_1, s_2, s_3) \\
  \hline
(\frac12, 1, \frac32) & (0, 0, \frac23) \\
  \hline
(\frac32, 1, \frac32) & (0, 0, \frac23), (\frac23, 0, \pm\frac23) \\
  \hline
(2, \frac12, \frac32) & (\frac12, 0, 0), (0, 0, \frac23), (\frac12, 0, \pm\frac12) \\
  \hline
(2, 1, 1)             & (\frac12, 0, 0) \\
  \hline
(2, 1, 2)             &(0, 0, \frac12), (\frac12, 0, \pm\frac12) \\
  \hline
\end{array}
\end{align}
In all cases, the transfer matrix computation successfully gives results that converge to the
expected $\omega_{123}$. Figure \eqref{fig:3pt_spin_plots} shows a few examples, for which we plot
the results in absolute value simply to avoid having to resolve the phase ambiguity in the
definition of the correlation function. The rest of our numerical results can be found in the
repository \cite{roux25}.

\subsubsection{Cases involving \texorpdfstring{$V_{(r, 1)}$}{V(r, 1)}}
\label{subsec:case_s=1}

\paragraph{Degeneracy of the ground state}

In the CFT at generic central charge, the primary fields $V_{(r,s)}$ and $V_{(r,-s)}$ each
generate an irreducible representation of the conformal algebra if $s\in [0, 1)$, but they belong
to the same indecomposable representation if $s=1$ \cite{nr20}. This peculiar feature of the
case $s=1$ also occurs in the lattice model. To see this, let us introduce the space parity $P$
which reflects link patterns with respect to the vertical axis. The action of the transfer
matrix on the modules $\mathcal{W}_{(r, 1)}$ is parity and translation invariant:
\begin{align}
    [T, u] = 0\quad , \quad
    [T, P] = 0\quad , \quad
    Pu = u^{-1}P\ .
\end{align}
The operators $T$ and $u$ can be simultaneously diagonalised. Because $T$ is parity invariant, $P$ preserves eigenspaces of $T$, while it reverses the lattice momentum. Since we know there exists a vector $| V_{(r, 1)} \rangle$ in the leading eigenspace of $T$ with $u^2$-eigenvalue $e^{4 i \pi / L}$, $P | V_{(r, 1)} \rangle$ is a distinct eigenvector with the same eigenvalue for $T$.
Note that we use the operator $u^2$ here because subtleties arise when comparing eigenvalues of $u$ with the conformal spin \cite{cs23}.
In contrast, the action of $T$ on $\mathcal{W}_{(r, s\neq 1)}$ is not parity invariant: it maps $\mathcal{W}_{(r, s)} \to \mathcal{W}_{(r, -s)}$, since parity reverses the orientations of the cyclic permutations.
Since our transfer matrix construction does not select either of the leading eigenvectors, the argument of \eqref{eq:350} does not apply and there is no guarantee that the limit exists.

We could in principle avoid this issue by computing the leading eigenvectors of $T$. Our
approach is instead to rely on $T^M$ to be dominated by the ground state at large $M$, which is
cheaper numerically, but can lead to uncontrolled effects when $T$ has 2 ground states. The
numerical discrepancies are thus simply a limitation of our numerical method, and do not
contradict our claim that the three-point functions of tensor operators on the lattice are given
by the CFT three-point functions \eqref{cref}.

\paragraph{Numerical results} Despite the problem of the ground state degeneracy, we experimentally find that in many cases, introducing simple factors of $\frac{L}{\pi}$ and $\sqrt2$ in \eqref{eq:21} is enough to obtain excellent convergence to $\omega_{123}$, or to combinations of $\omega_{123}$ with its images under parity transformations. The table below summarises the numerical results that we obtained. The limit is obtained from equation \eqref{eq:21}. Every time we indicate $0$ as the limit, in finite size $C_{123}(L) \ll 1$, which means that our argument of \eqref{eq:350} does not apply. An empty limit indicates that our numerical data are insufficient to reliably extrapolate the limit.
\begin{align}
\renewcommand{\arraystretch}{1.2}
\begin{array}{| c | c | c | c | c |}
  \hline
  (r_1, r_2, r_3) & (s_1, s_2, s_3) & \alpha_{123} & f_{123}(L) & \text{limit} \\
  \hline
  \multirow{5}{*}{$(1, 1, 1)$}            & (0, 0, 1) & -1  & \frac{1}{\sqrt{2}} & \omega_{(1,0)(1,0)(1,1)} \\
   & (0, 1, 0) & 1 & \frac{1}{\sqrt{2}}  & \omega_{(1,0)(1,1)(1,0)}   \\
              & (0, 1, 1) & 0  & 1                    & \omega_{(1, 0)(1, 1)(1, 1)} + \omega_{(1, 0)(1, 1)(1, -1)} \\
              & (1, 0, 1) & 0  & 1                    & \omega_{(1, 0)(1, 1)(1, 1)} - \omega_{(1, 0)(1, 1)(1, -1)} \\
              & (1, 1, 1) & 1 & \sqrt{2}  & \omega_{(1, 1)(1, 1)(1, 1)} - \omega_{(1, 1)(1, 1)(1, -1)} \\
  \hline
  \multirow{2}{*}{$(\frac12, 1, \frac32)$} & (0, 1, 0)           & &  & 0 \\
                                & (0, 1, \frac{2}{3}) & 1 & \sqrt{2} & \omega_{(\frac12, 0)(1, 1)(\frac32, \frac23)} - \omega_{(\frac12, 0)(1, -1)(\frac32, \frac23)} \\
  \hline
  \multirow{4}{*}{$(\frac{3}{2}, 1, \frac{3}{2})$} & (0, 1, 0)                   & & & 0 \\
                                  & (0, 1, \frac23)                  &1 & \sqrt2 & \omega_{(\frac32, 0)(1,1)(\frac32,\frac23)} + \omega_{(\frac32, 0)(1,-1)(\frac32,\frac23)} \\
                                  & (\frac23, 1, \frac23)                & 1   & \sqrt2 & \omega_{(\frac32, \frac23)(1,1)(\frac32,\frac23)} + \omega_{(\frac32, \frac23)(1,-1)(\frac32,\frac23)} \\
                                & (\frac23, 1, -\frac23)               & 1    & \sqrt2 & \omega_{(\frac32, \frac23)(1,1)(\frac32,-\frac23)} + \omega_{(\frac32, \frac23)(1,-1)(\frac32,-\frac23)} \\
  \hline
\multirow{6}{*}{$(2, 1, 2)$} & (0, 1, 0) &  1 & \frac{1}{\sqrt2} & \omega_{(2,0)(1,1)(2,0)} \\
              & (0, 1, \frac12)       & 1 & \sqrt2 & \omega_{(2,0)(1,1)(2,\frac12)} \\
              & (0, 1, 1)             &  & &  \\
              & (\frac12, 1, \frac12) & 1 & \frac{1}{\sqrt2} & \omega_{(2,\frac12)(1,1)(2,\frac12)} \\
              & (\frac12, 1, 1)       &  & &   \\
              & (\frac12, 1, -\frac12)&  &  &  \\
  \hline
  \multirow{6}{*}{$(2, 1, 1)$} & (0, 1, 0)           &                  & &  0 \\
              & (0, 1, 1)           & 0 & 1              & \omega_{(2, 0)(1, 1)(1, 1)} - \omega_{(2, 0)(1, 1)(1, -1)} \\
              & (\frac12, 1, 0)     & 1 & \sqrt2 & \omega_{(2, \frac12)(1, 1)(1, 0)} - \omega_{(2, \frac12)(1, -1)(1, 0)} \\
              & (\frac12, 1, 1)     &  &                &  \\
              & (1, 1, 0)           &   &            &  \\
              & (1, 1, 1)           &  &              &  \\
  \hline
  \multirow{2}{*}{$(2, \frac12, \frac23)$} & (1,0,0) &              &                  &  \\
              & (1,0,\frac23)        &  &                &  \\
  \hline
\end{array}
\label{tab}
\end{align}

\section{Exact determination of the structure constants}
\label{sec: alg}

\subsection{Algebraic derivation}

In section \ref{sec: bootstrap}, we have defined the conformal blocks $\mathcal{G}_{\mathcal{C}}$ \eqref{eq:25} by
inserting a resolution of the identity operator of the conformal module \eqref{eq:326}.

According to the bimodule decomposition \eqref{eq:107} of the space of states, on the complete
space of states \eqref{eq:283}, the identity operator must be resolved as
\begin{align}
\label{eq:414}
\operatorname{Id}_{\mathcal{S}} = \sum_{(r, s)} P_{\mathcal{C}_{(r, s)}} \otimes P_{(r, s)} \ ,
\end{align}
where $P_{\mathcal{C}_{(r, s)}}$ is the projector onto the conformal module
$\mathcal{C}_{(r, s)}$, which we have written in \eqref{eq:326} as the identity operator on the module
$\mathcal{V}$, and the operator $P_{(r, s)}$ is the projector onto the module $G_{(r, s)}$. As we have seen in
section \ref{subsec: deligne}, the projectors $P_{(r, s)}$ are not linear operators, but rather
the simple idempotents of the category of representations of the centralising algebras $\mathcal{G}_L(n)$.

\subsubsection{Jones--Wenzl projectors}

In the case of the Brauer and Walled-Brauer algebras, irreducible representations of the
centralisers $O(n)$ and $PSU(n)$ at generic $n$ can be seen as the images of the simple
idempotents $P_{\lambda}$. And we have seen that irreducible representations of $O(n)$ and $PSU(n)$
were obtained by
\begin{itemize}
\item projecting onto an irreducible representation of the symmetric group of permutations of
  the legs: the projectors $P_{\lambda}$ thus transform under the representation $\lambda$ of the symmetric
  group
\item substracting all trace terms, i.e. projecting onto the kernel of all possible contractions
  of the tensors: $e_i P_{\lambda} = P_{\lambda} e_i = 0$, where $e_i$ are the Temperley--Lieb generators
  defined in \eqref{eq:115}.
\end{itemize}
In the case of the centralising algebras $\mathcal{G}_L(n)$, by definition the category of representations
is the periodic Temperley--Lieb category. The construction of the simple idempotents for the
periodic Temperley--Lieb category is similar to the construction of the simple idempotents in the
Brauer category. The difference is that the diagrams are planar. We can thus define the simple
idempotents $P_{(r, s)}$ of the unoriented Jones--Temperley--Lieb category as the unique operators
that
\begin{subequations}
  \label{jweq}
  \begin{itemize}
  \item act on $2r$ sites: $P_{(r, s)} \in uJTL_{2r}(n)$
  \item are idempotent: $P^2_{(r, s)} = P_{(r, s)}$
  \item project onto an irreducible representation of the group of cyclic permutations of the
    legs:
    \begin{align}
      \label{eq:417}
      u P_{(r, s)} = e^{i \pi s} P_{(r, s)} = P_{(r, s)} u
    \end{align}
  \item project onto the subspace of traceless tensors, i.e. onto the kernel of all possible
    contractions:
    \begin{align}
      \label{eq:418}
      e_i P_{(r, s)} = P_{(r, s)} e_i = 0, \forall i \in 1, \dots, L \ .
    \end{align}
  \end{itemize}
\end{subequations}
The operators $P_{(r, s)}$ are called periodic Jones--Wenzl projectors.
We do not know a general
way to compute these operators efficiently, but they are uniquely defined by the relations
\eqref{jweq}. In the following we work in the quotient described in equation \eqref{eq:20}, in
which non-contractible loops have a weight $w$. The first few projectors can be computed
explicitly by hand:
\begin{subequations}
  \label{eq:421}
  \begin{align}
    P_{(\frac12, 0)} &= 1 \\
    P_{(1, s)} &= \frac12(1 + e^{-i \pi s}u)\left(1 - \frac{1}{n + e^{i \pi s}w} \sum_{i=1}^2 e_i \right) \\
    P_{(\frac32, s)} &= \frac13\left(1 + e^{-i \pi s}u + e^{- 2 i \pi s}u^2\right) \left( 1 - \frac{\sum_{j=1}^3
                       e_j}{n + e^{i \pi s} + e^{2 i \pi s}} \right) \\
    P_{(2, s)} &= \frac14\left(\sum_{j=0}^3 e^{-i \pi j s} u^j\right) \Big\{1 + \sum_{j=1}^4 \Big(\frac{4n}{2(1+z^2)-n^2} e_j + \frac{4(1+z^2)}{n^2-4} e_je_{j+1} + \nonumber \\
                     & \quad \quad \frac{4(1+z^2)}{(n^2-4) (n^2 -2 - w z)} \Big(\frac{n^2}{2}  e_je_{j+2} - n (
                       e_je_{j+2}e_{j+1}  +  e_{j+1}e_{j+2}e_j ) +  e_{j+1}e_je_{j+2}e_j  \Big) \Big) \Big\}.
  \end{align}
\end{subequations}
In general, the Jones--Wenzl projectors are linear combinations of Temperley--Lieb diagrams with
coefficients that are rational functions in the loop weights $n$ and $w$.

\subsubsection{Action on tensors}

By definition, the Jones--Wenzl projector $P_{(r, s)}$ projects a generic tensor
$\mathcal{O}^{a_1, \dots, a_{2r}}$ onto its component in the summand
$\mathcal{W}_{(r, s)} \otimes G_{(r, s)}$ in the bimodule decomposition \eqref{eq:207}. It allows us to
considerably simplify the relation between correlation functions of tensor operators and
correlation functions of conformal states, expressed in $\eqref{eq:261}$: after acting with the
Jones--Wenzl projector on the tensors $\mathcal{O}^{a^i}$, all terms with $r'_i < r_i$ vanish because they
correspond to self-contractions of the tensor, which are annihilated by the projector, and all
the terms with $s \neq s_i \mod 2$ are killed by the projector since it projects onto the
irreducible representation of the cyclic group of permutations of the legs of momentum $s$. We
arrive at: \tikzexternaldisable
\begin{tcolorbox}
  \begin{align}
    \label{eq:419}
    \left\langle \prod_{i=1}^N \left(P_{(r_i, s_i)}\mathcal{O}^{a^i_1, \dots, a^i_{2r_i}}\right) \right\rangle =
    \sum_{M \in \mathcal{M}_{g, N}(2r)} \delta^{a_{p_0(M)}} \left\langle \prod_{i=1}^N W_{(r_i, s_i)} \right\rangle^M \ .
  \end{align}
\end{tcolorbox}
\tikzexternalenable
In this formula $W_{(r_i, s_i)}$ is a vector in the Temperley--Lieb module
$\mathcal{W}_{(r_i, s_i)}$, $\delta^{a_p} = \prod_{(kl) \in p} \delta^{a_k^{i_k} a^{i_l}_l}$ as defined in \eqref{eq:260},
and $p_0(M)$ is a pairing of the labels. This pairing is not uniquely defined; as discussed
below \eqref{eq:260}, other pairings are related by a cyclic permutation of the legs, and thus
an overall phase, which we neglected in \eqref{eq:419}.

\subsubsection{Algebraic derivation of the structure constants}

Using the resolution of the identity \eqref{eq:414}, we can now decompose any correlation
function into conformal blocks. Because different choices of channels are nothing but different
choices of cycles along which we insert the identity operator of the space of states, out result
will by construction satisfy the bootstrap equations.

The construction is the same as the construction of \eqref{eq:305}: cut the surface along
$3g-3+N$ cuts, so that each component is topologically a pair of pants. Each cut represents a
resolution of the identity \eqref{eq:414}, and thus it does not matter where we insert the cut.
After this decomposition, we obtain a set of pairs of pants, with at their boundary circles
states of the form $| V \rangle \otimes P_{(r, s)}$. where $V$ is a state in a module of the Temperley--Lieb
algebra, and $P_{(r, s)}$ is a Jones--Wenzl projectors. Each pair of pants can be represented as
\begin{align}
\label{eq:422}
  \tikzsetnextfilename{decorated-pants}
  \begin{tikzpicture}[scale=1.2]
    \draw (-2,0.9) circle (0.2 and 0.5);
    \draw (-2,-0.9) circle (0.2 and 0.5);
    \draw (0.2,-0.5) arc (-90:90:0.2 and 0.5);
    \draw[dashed] (0.2,0.5) arc (90:270:0.2 and 0.5);
    \draw[out=0, in=180] (-2,1.4)  to (0,0.5)  to (0.2, 0.5);
    \draw[out=0, in=180] (-2,-1.4) to (0,-0.5) to (0.2,-0.5);
    \draw[out=0, in=0, looseness=3] (-2,-.4) to (-2,.4);
    \node[left] at (-2.2,0.9) {$P_{(r_2, s_2)}$};
    \node[right] at (0.4,0) {$P_{(r_3, s_3)}$};            
    \node[left] at (-2.2,-0.9) {$P_{(r_1, s_1)}$}; 
    \foreach \i in {-0.3, 0.3}{
      \pgfmathsetmacro{\x}{-2 + 0.2*cos(90*\i)}
      \pgfmathsetmacro{\y}{-0.9 + 0.5*sin(90*\i)}
      \node[bullet] at (\x, \y) {};
    }
    \foreach \i in {-0.4, 0, 0.4}{
      \pgfmathsetmacro{\x}{0.2 + 0.2*cos(90*\i)}
      \pgfmathsetmacro{\y}{0.5*sin(90*\i)}
      \node[bullet] at (\x, \y) {};
    }
    \foreach \i in {-0.4, 0, 0.4}{
      \pgfmathsetmacro{\x}{-2 + 0.2*cos(90*\i)}
      \pgfmathsetmacro{\y}{0.9 + 0.5*sin(90*\i)}
      \node[bullet] at (\x, \y) {};
    }
    \pgfmathsetmacro{\x}{-2 +  0.2*cos(-90*0.3)}
    \pgfmathsetmacro{\y}{-0.9+ 0.5*sin(-90*0.3)}
    \pgfmathsetmacro{\z}{0.2 + 0.2*cos(-90*0.4)}
    \pgfmathsetmacro{\t}{      0.5*sin(-90*0.4)}
    \draw[red, thick] (\x, \y) to[out=0, in=-160] (-0.5, -0.4) to[out=20, in=180] (\z, \t);
    \pgfmathsetmacro{\x}{-2 +  0.2*cos( 90*0.4)}
    \pgfmathsetmacro{\y}{0.9+  0.5*sin( 90*0.4)}
    \pgfmathsetmacro{\z}{0.2 + 0.2*cos( 90*0.4)}
    \pgfmathsetmacro{\t}{      0.5*sin( 90*0.4)}
    \draw[red, thick] (\x, \y) to[out=0, in=160] (-0.5, 0.4) to[out=-20, in=180] (\z, \t);
    \pgfmathsetmacro{\x}{-2 +  0.2*cos(-90*0  )}
    \pgfmathsetmacro{\y}{0.9+  0.5*sin(-90*0  )}
    \pgfmathsetmacro{\z}{0.2 + 0.2*cos( 90*0)}
    \pgfmathsetmacro{\t}{      0.5*sin( 90*0)}
    \draw[red, thick] (\x, \y) to[out=0, in=160] (-0.5, 0.25) to[out=-20, in=180] (\z, \t);
    \pgfmathsetmacro{\x}{-2 +  0.2*cos( 90*0.3)}
    \pgfmathsetmacro{\y}{-0.9+ 0.5*sin( 90*0.3)}
    \pgfmathsetmacro{\z}{-2 +  0.2*cos(-90*0.4)}
    \pgfmathsetmacro{\t}{0.9+  0.5*sin(-90*0.4)}
    \draw[red, thick, looseness=2] (\x, \y) to[out=0, in=0] (\z, \t);
  \end{tikzpicture} \quad .
\end{align}
A general correlation is obtained by gluing together these pairs of pants. We have already
learned how to deal with the gluing in the conformal modules $\mathcal{C}_{(r, s)}$: this gave the
conformal blocks $\mathcal{G}_{(r, s)}$ in section \ref{subsec: blocks}. The evaluation of the
Temperley--Lieb diagrams obtained when gluing the projectors together gives the coefficients
$g_{(r, s)}$. We now illustrate how this procedure works in a few examples of sphere four-point
and torus one-point functions, since these are the two cases where numerical bootstrap results
are available. We stress that our construction is general: it works, by construction, on any
surface $\Sigma_{g, N}$.

\subsubsection{Torus one-point functions}

\paragraph{Case of $\left\langle V_{(1, 0)} \right\rangle$}

We start with the example of a two-leg operator $V_{(1, 0)}$ on the torus. In this case, there
is only a single combinatorial map, drawn in \eqref{eq:249}. There may also be non-contractible
loops; we give them all the weight $w = 2 \cos(\pi s_0)$, which amounts to putting a diagonal
module $\mathcal{C}_{(0, s_0)}$ in the channel, according to our discussion of section \ref{subsec: log}:
\begin{align}
  \tikzsetnextfilename{cuttorus-w-loops}
  \begin{tikzpicture}[scale=0.7]
    \draw (0, 0) circle (0.2 and 0.5);
    \draw[looseness=0.5] (0, 0.5) to[out=0, in=180] (3, 1.5)
    to[out=0, in=0, looseness=2.5] (3, -1.5) to[out=180, in=0] (0, -0.5);
    \draw[bend right=40] (2.1,0.1) to (3.9,.1);
    \draw[bend left=40] (2.25,0) to (3.75,0);
    \draw[very thick, blue] (3.75, 0) arc (180:0:0.71 and 0.3);
    \draw[very thick, blue, dashed] (3.75, 0) arc (180:0:0.71 and -0.3);
    \node[draw, cross out, inner sep=2pt] at (0,0) {};
    \node[left] at (-0.2, 0) {$1$};
    \pgfmathsetmacro{\x}{0.2*cos(90*0.2)}
    \pgfmathsetmacro{\y}{0.5*sin(90*0.2)}
    \node[bullet] at (\x, \y) {};
    \node[bullet] at (\x, -\y) {};
    \draw[thick, red] (\x, \y) to[out=30, in=90,looseness=0.7] (4.7, 0)
    to[out=-90, in=-30,looseness=0.7] (\x, -\y);
    \draw[red, thick] (3, 0) circle (1.5 and 0.5);
  \end{tikzpicture} \ .
\end{align}
According to \eqref{eq:419}, the one-point function is
\begin{align}
\label{eq:263}
\left\langle V_{(1, 0)} \right\rangle = \left\langle P_{(1, 0)}\mathcal{O}^{a, a} \right\rangle \ .
\end{align}
In the continuum limit, the trace over the Temperley--Lieb modules $\mathcal{W}_{(r, s)}$ becomes the trace over the
conformal modules $\mathcal{C}_{(r, s + 2n)}$, $n \in \mathbb{Z}$, that is the interchiral block $\tilde{\mathcal{G}}_{(r, s)}$
defined in \eqref{eq:348}. We thus obtain
\begin{align}
\label{eq:423}
\left\langle V_{(1, 0)} \right\rangle = \sum_{(r, s)} g_{(r, s)} \tilde{\mathcal{G}}_{(r, s)} \ ,
\end{align}
where
\begin{align}
\label{eq:264}
g_{(r, s)} = \operatorname{Tr} \left[ (P_{(1, 0)}\mathcal{O}^{a, a}) P_{(r, s)}\right] \ .
\end{align}
This is a rational function of $n, w$ which can be evaluated explicitly. The state
$P_{(1, 0)} \mathcal{O}^{a, a}$ emits two strands, which have a fixed color $a$ and cannot be contracted
together in a contractible loop. The expressions of the projectors are given in
\eqref{eq:421}. Because of the non-contractible loop, We can thus compute:
\begin{itemize}
\item Case $r=0$: In this case, the projector is the projector onto the trivial
  representation. The corresponding diagram on the torus is
  \begin{align}
    g_{(0, s_0)} =
    \tikzsetnextfilename{torusgdiag}
    \begin{tikzpicture}[scale=0.7]
    \draw (0, 0) circle (0.2 and 0.5);
    \draw[looseness=0.5] (0, 0.5) to[out=0, in=180] (3, 1.5)
    to[out=0, in=0, looseness=2.5] (3, -1.5) to[out=180, in=0] (0, -0.5);
    \draw[bend right=40] (2.1,0.1) to (3.9,.1);
    \draw[bend left=40] (2.25,0) to (3.75,0);
    \draw[very thick, blue] (3.75, 0) arc (180:0:0.71 and 0.3);
    \draw[very thick, blue, dashed] (3.75, 0) arc (180:0:0.71 and -0.3);
    \node[draw, cross out, inner sep=2pt] at (0,0) {};
    \pgfmathsetmacro{\x}{0.2*cos(90*0.2)}
    \pgfmathsetmacro{\y}{0.5*sin(90*0.2)}
    \node[bullet] at (\x, \y) {};
    \node[bullet] at (\x, -\y) {};
    \draw[thick, red] (\x, \y) to[out=30, in=90,looseness=0.7] (2.25, 0);
    \draw[thick, red, dashed, looseness=0.6] (2.25, 0) to[out=-90,in=-20] (0.5, -0.6);
    \draw[thick, red] (0.5, -0.6) to[out=160, in=0] (\x, -\y);
  \end{tikzpicture}  = 1 \ .
  \end{align}
\item Case $(r, s) = (\frac12, 0)$. In this case the projector $P_{(r, s)}$ is
  \begin{align}
  \label{eq:415}
    \tikzsetnextfilename{P120diag}
  \begin{tikzpicture}
   \node[bullet] at (0, 0) {};
   \node[bullet] at (0, 1) {};
   \draw (0, 0) -- (0, 1);
  \end{tikzpicture}
  \end{align}
  And the corresponding diagram on the torus is
  \begin{align}
  \label{eq:416}
  \tikzsetnextfilename{torusg120}
    g_{(\frac12, 0)} =
    \begin{tikzpicture}[scale=0.7]
    \draw (0, 0) circle (0.2 and 0.5);
    \draw[looseness=0.5] (0, 0.5) to[out=0, in=180] (3, 1.5)
    to[out=0, in=0, looseness=2.5] (3, -1.5) to[out=180, in=0] (0, -0.5);
    \draw[bend right=40] (2.1,0.1) to (3.9,.1);
    \draw[bend left=40] (2.25,0) to (3.75,0);
    \draw[very thick, blue] (3.75, 0) arc (180:0:0.71 and 0.3);
    \draw[very thick, blue, dashed] (3.75, 0) arc (180:0:0.71 and -0.3);
    \node[draw, cross out, inner sep=2pt] at (0,0) {};
    \pgfmathsetmacro{\x}{0.2*cos(90*0.2)}
    \pgfmathsetmacro{\y}{0.5*sin(90*0.2)}
    \node[bullet] at (\x, \y) {};
    \node[bullet] at (\x, -\y) {};
    \draw[thick, red] (\x, \y) to[out=30, in=90,looseness=0.7] (4.5, 0.5)
    to[out=-90,in=90] (4.5, -0.5) to[out=-90, in=-30,looseness=0.7] (\x, -\y);
    \node[bullet] at (4.5, 0.5)  {};
    \node[bullet] at (4.5, -0.5) {};
  \end{tikzpicture}  = 1 \ .
  \end{align}
  Instead of drawing diagrams on the torus, we can draw this more simply as:
  \begin{align}
    \tikzsetnextfilename{g120simpler}
    g_{(\frac12, 0)} = \begin{tikzpicture}[scale=0.7]
      \node[bullet] at (0, 0) {};
      \node[bullet] at (0, 1) {};
      \draw (0, 0) -- (0, 1);
      \draw[looseness=2] (0, 0) to[out=-90,in=-90] (-0.5, 0) -- (-0.5, 1) to[out=90,in=90] (0, 1);
      \node[draw, cross out, inner sep = 2pt] at (-0.5, 0.5) {};
    \end{tikzpicture} = 1
  \end{align}
\item For $r=1$,
  \begin{align}
  \label{eq:420}
    \tikzsetnextfilename{g1sdiag}
    g_{(1, s)} = \begin{tikzpicture}[scale=0.7]
      \foreach \i in {0, 1}{
        \foreach \j in {0, 1}{
          \node[bullet] at (\i, \j) {};
          \node[bullet] at (\i, \j) {};
        }
      }
      \draw (-0.3, 0) rectangle (1.3, 1);
      \node at (0.5, 0.5) {$P_{(1, s)}$};
      \draw[looseness=2] (0, 0) to[out=-90,in=-90] (-0.8, 0) -- (-0.8, 1) to[out=90,in=90] (0, 1);
      \draw[looseness=2] (1, 0) to[out=-90,in=-90] (-1.3, 0) -- (-1.3, 1) to[out=90,in=90] (1, 1);
      \node[draw, cross out, inner sep = 2pt] at (-1.3, 0.5) {};
    \end{tikzpicture} \ .
  \end{align}
  According to \eqref{eq:421},
  \newcommand{\vertsPtwo}{
    \foreach \i in {0, 1}{
      \foreach \j in {0, 1}{
        \node[bullet] at (\i, \j) {};
      }
    }
  }
  \begin{align}
  \label{eq:424}
    P_{(1, s)} = \frac12 \left( \ 
    \tikzsetnextfilename{id2}
    \begin{tikzpicture}[xscale=0.8, scale=0.7]
      \vertsPtwo
      \draw (0, 0) -- (0, 1);
      \draw (1, 0) -- (1, 1);
    \end{tikzpicture} + e^{i \pi s}
    \tikzsetnextfilename{u2}
    \begin{tikzpicture}[xscale=0.6, scale=0.7]
      \vertsPtwo
      \draw (0, 0) -- (1, 1);
      \draw (1, 0) to[out=90, in=-135] (1.5, 0.5);
      \draw (-0.5, 0.5) to[out=45, in=-90] (0, 1);
    \end{tikzpicture}
    \right)
    - \frac{1}{2(n+e^{i \pi s}w)}
    \left(
    \tikzsetnextfilename{e1g10}
    \begin{tikzpicture}[xscale=0.6, scale=0.7]
      \vertsPtwo
      \draw (0, 0) to[out=90, in=90  ] (1, 0);
      \draw (0, 1) to[out=-90, in=-90] (1, 1);
    \end{tikzpicture}
    +
    \tikzsetnextfilename{e2g10}
    \begin{tikzpicture}[xscale=0.6, scale=0.7]
      \vertsPtwo
      \draw (1, 0) to[out=90, in=180] (1.5, 0.3);
      \draw (-0.5, 0.3) to[out=0, in=90] (0, 0);
      \draw (1, 1) to[out=-90, in=180] (1.5, 0.7);
      \draw (-0.5, 0.7) to[out=0, in=-90] (0, 1);
    \end{tikzpicture}
    + e^{i \pi s}
    \tikzsetnextfilename{ue1g10}
    \begin{tikzpicture}[xscale=0.6, scale=0.7]
      \vertsPtwo
      \draw (0, 0) to[out=90, in=90  ] (1, 0);
      \draw (1, 1) to[out=-90, in=180] (1.5, 0.7);
      \draw (-0.5, 0.7) to[out=0, in=-90] (0, 1);
    \end{tikzpicture}
    + e^{i \pi s} 
    \tikzsetnextfilename{ue2g10}
    \begin{tikzpicture}[xscale=0.6, scale=0.7]
      \vertsPtwo
      \draw (1, 0) to[out=90, in=180] (1.5, 0.3);
      \draw (-0.5, 0.3) to[out=0, in=90] (0, 0);
      \draw (0, 1) to[out=-90, in=-90] (1, 1);
    \end{tikzpicture}
    \right)
  \end{align}
  Inserting in \eqref{eq:420}, the diagrams corresponding to the generators $e_1$ and $e_2$ in
  \eqref{eq:424} vanish, 
  \begin{align}
  \label{eq:425}
  g_{(1, s)} = \frac12 \left(w + e^{i \pi s} - \frac{1}{w + e^{i \pi s} n} \right) \ .
  \end{align}
  In particular, we see that these structure constants have poles at $w = w_{(1, s)}$, since
  $w_{(1, 0)} = 2\cos(\pi \beta^2) = -n$, $w_{(1, 1)}= n$. This is in agreement with the prediction we
  obtained in \eqref{eq:385}. The residue at these poles is
  $\mathop{\mathrm{Res}}_{w_{(1, s)}} g_{(1, s)} = -1$. There is a difference of sign
  conventions between this residue and the residue $\Theta_1^{r, s}$ of \eqref{eq:385}, which comes
  from the sign ambiguity in the three-point structure constants $C_{123}$ \eqref{cref}.
\item By similar calculations, we obtain
  \begin{align}
  \label{eq:426}
  g_{(\frac32, s)} = \frac13 \left( w^2 + 2\cos(\pi s) - \frac{n + 6\cos(\pi s)}{n + 2\cos (\pi s)} \right) \ .
  \end{align}
  These structure constants have no pole in $w$, as expected from \eqref{eq:385}. We can rewrite
  these in a form comparable to the form of the numerical results \eqref{eq:407}:
  \begin{align}
  \label{eq:391}
  g_{(\frac32, 0)} = \frac{2}{3\kappa_{(\frac32, 0)}} \left( (n+2)w^2 + n -2 \right)  \ , \\
  g_{(\frac32, \frac23)} = \frac{2}{3\kappa_{(\frac32, \frac23)}} \left(2(n-1) w^2 - 4(n-2) \right) \ ,
  \end{align}
  where we used the polynomials $\kappa_{(r, s)}$ of equation \eqref{kappaex}.
\end{itemize}
These results are all in agreement with the numerical bootstrap results \eqref{eq:V10results},
up to signs which we attribute to the sign ambiguity in the definition of the three-point
structure constants.

\paragraph{Case of $\left\langle V_{(2, 0)} \right\rangle$}

In the case of the four-leg operator $V_{(2, 0)}$, there
are two combinatorial maps on the torus:
\begin{align}
  \label{eq:395}
  M_1 \quad = \quad
  \tikzsetnextfilename{mapaabb}
  \begin{tikzpicture}
    \draw[dashed] (0, 0) rectangle (2, 2);
    \draw[red, thick] (1, 1) -- (0.7, 2);
    \draw[red, thick] (1, 1) -- (1.3, 2);
    \draw[red, thick] (1, 1) -- (0.7, 0);
    \draw[red, thick] (1, 1) -- (1.3, 0);
    \node[bullet, inner sep=2pt] at (1, 1) {};
  \end{tikzpicture} \ ,
  \qquad \qquad
  M_2 \quad = \quad
  \tikzsetnextfilename{mapabab}
  \begin{tikzpicture}
    \draw[dashed] (0, 0) rectangle (2, 2);
    \draw[red, thick] (0, 1) -- (2, 1);
    \draw[red, thick] (1, 0) -- (1, 2);
    \node[bullet, inner sep=2pt] at (1, 1) {};
  \end{tikzpicture} \ .
\end{align}
According to \eqref{eq:419}, 
\begin{align}
\label{eq:427}
\left\langle V_{(2, 0)} \right\rangle^{M_1} = \left\langle P_{(2, 0)}\mathcal{O}^{a, a, b, b} \right\rangle \ , \quad \left\langle V_{(2,
  0)} \right\rangle^{M_2} =  \left\langle P_{(2, 0)} \mathcal{O}^{a, b, a, b} \right\rangle \ , a \neq b \ .
\end{align}
The corresponding diagrams can be evaluated explicitly, and the resulting structure constants
$g_{(r, s)}$ were all checked to match the numerical results presented in \eqref{V20-200} and
\eqref{eq:V20results} below, up to the sign issue discussed above.

\subsection{Numerical bootstrap results}
\label{sec: numboot}

The linear system of bootstrap equations \eqref{eq:362}, was studied numerically in \cite{rrj25}
for the case of the torus one-point functions, and in \cite{nrj23} for the case of the sphere
four-point functions. In every case studied, the dimension of the space of solutions was found
to be equal to the number of combinatorial maps $|\mathcal{M}_{g, N}(2r_i)|$, up to accidental vanishings
due to symmetries of the combinatorial maps, see \cite[sec. 2.1]{rrj25} for a discussion.

In the cases where we managed to isolate a unique solution of the bootstrap equations, we
determined the exact form of the first few structure constants $g_{(r, s)}$ from the numerical
results. We present below a few examples of the numerical results we obtained from the numerical
bootstrap of the torus one-point functions. In all cases, the coefficients $g_{(r, s)}$ were found to be rational fractions in the loop weights, of the form:
\begin{align}
\label{eq:407}
g_{(r, s)} = \frac{1}{\kappa_{(r, s)}} \left( \frac{d_{(r, s)}}{r} + \frac{\Theta_1^{r, s}}{w - w_{(r, s)}} \right) \ ,
\end{align}
where
\begin{itemize}
\item $w_{(r, s)} = w(P_{(r, s)}) = 2\cos\pi(\beta^2 r - s)$.
\item The residue $\Theta_1^{r, s}$ is given by the expression \eqref{dors}, and appears only if
  there is a diagonal field $V_{(0, s)}$ in the channel, i.e. if the map has signature
  $\sigma = 0$. The weight $w = 2\cos( \pi s )$ is then the weight of non-contractible loops on the
  torus.
\item $d_{(r, s)}$ is a polynomial in all loop weights: $n$, $w$ if $\sigma=0$, and $w_1 = 2 \cos\pi s_1$ for the
  case of a diagonal field $\left\langle V_1 \right\rangle = \left\langle V_{(0, s_1)} \right\rangle$.
\end{itemize}

We display below a few of these results.
We use the golden ratio $\varphi = \frac{1+\sqrt{5}}{2}= 2\cos(\frac{\pi}{5})$.

The scripts used to produce the numerical results are available on a public repository
\cite{roux26codetorus}. They are based on the Julia package \texttt{BootstrapVirasoro.jl}
\cite{roux252}.

\subsubsection{\texorpdfstring{$\left\langle V_{P_1} \right\rangle$ with map $(0, 0, 0)$}{VP1, map (0, 0, 0)}}
\label{V10-100}

For this 1-point function, $d_{(r, s+1)}(w) = d_{(r, s)}(-w)$ and $d_{(r,s)}=d_{(r,-s)}$.

\begin{subequations}
  \label{eq:VPresults}
  \begin{align}
    d_\text{diag} &= 1 \\
    d_{(\frac{1}{2}, 0)} &= w \\
    d_{(1, 0)} &= (w-1)(w+2) \\
    d_{(\frac{3}{2}, 0)} &= w (w_1 - (n+2) w^2+2) \\
    d_{(\frac{3}{2}, \frac{2}{3})} &= 2 w (-w_1 + (n-1) w^2-3 n+4) \\
    d_{(2, 0)} &= w_1 (-n w^2+2 n+2 w) + (n^2-4) w^4-2 (n^2-6) w^2+2 (n^2-n-4) w-2 n^2 \\
    d_{(2, \frac{1}{2})} &= n \Big\{(2-w^2) w_1 + n (w^4-4 w^2+2)\Big\} \\
    d_{(\frac{5}{2}, 0)} &= w \Big\{w_1^2 + w_1 \Big[(-n^3-2 n^2+n+2) w^2+2 (n^3+4 n^2-6)\Big] +(n^2+n-2)^2 w^4 \nonumber \\
                  & \hspace{-5mm} -2 (2 n^4+4 n^3-7 n^2-9 n+10) w^2+ 7 n^4+10 n^3-28 n^2-24 n+36\Big\} \\
    d_{(\frac{5}{2}, \frac{2}{5})} &= 2 w \Big\{\varphi  w_1^2 + w_1 \Big[-w^2 (n^2-1) (n \varphi-\varphi -1) + 2 n^3 \varphi -n^2 (3 \varphi +2) -2 n \varphi \nonumber \\
                  & \hspace{-5mm} +n+2 \varphi +3\Big] +w^4 (n^2-n-1) (n^2 \varphi -n-2 \varphi -1) \nonumber \\
                  & \hspace{-5mm} +w^2 \Big[-4 n^4 \varphi +4 n^3 (\varphi +1) +14 n^2 \varphi -9 n (\varphi +1)-5 (2 \varphi +1)\Big] \nonumber \\
                  & \hspace{-5mm} + 2 n^4 \varphi -n^3 (\varphi +2)-n^2 (11 \varphi +1)+n (6 \varphi +5)+8 \varphi +4\Big\} \\
    d_{(\frac{5}{2}, \frac{4}{5})} &= -2 w \Big\{(\varphi -1) w_1^2 +w_1 \Big[-w^2(n^2-1)  (n \varphi -n-\varphi +2) + 2 n^3 (\varphi -1) \nonumber \\
                  & \hspace{-5mm} +n^2 (5-3 \varphi ) -2 n \varphi +n+2 \varphi -5\Big] +w^4(n^2-n-1)  (n^2 \varphi -n^2+n-2 \varphi +3) \nonumber \\
                  & \hspace{-5mm} +w^2 \Big[-4 n^4 (\varphi -1)+4 n^3 (\varphi -2)+14 n^2 (\varphi -1)-9 n (\varphi -2)-10 \varphi +15\Big] \nonumber \\
                  & \hspace{-5mm} + 2 n^4 (\varphi -1)-n^3 (\varphi -3)+n^2 (12-11 \varphi )+n (6 \varphi -11)+8 \varphi -12\Big\} \\
    d_{(3, 0)} &= w_1^2 \Big[(n^2-1) w^2-2 n^2+3 w+2\Big] +w_1 \Big[-n (n^4-6 n^2+8) w^4 \nonumber \\
                  & \hspace{-5mm} +3 n (n^4-8 n^2+14) w^2-n (n^4-2 n^3-4 n^2+8 n+6) w + 12 n (n^2-3)\Big] \nonumber \\
                  & \hspace{-5mm} +(n^2-4)^2 n^2 w^6+(-5 n^6+42 n^4-88 n^2) w^4+(n^2-4)^2 n^2 w^3 \nonumber \\
                  & \hspace{-5mm} +(8 n^4-65 n^2+135) n^2 w^2+(-2 n^3+4 n^2+8 n-13) n^2 w -6 n^6+38 n^4-62 n^2 \\
    d_{(3, \frac{1}{3})} &= (n^2-1) \Big\{(w^2-2) w_1^2+w_1 \Big[-n (n^2-2) w^4+3 n (n^2-2) w^2+\nonumber \\
                  & \hspace{-5mm} (n^3+n^2-3 n-3) w\Big] + 2 n^2+(n^4-4 n^2+3) w^6+(-5 n^4+22 n^2-18) w^4\nonumber \\
                  & \hspace{-5mm} +(-n^4+4 n^2-3) w^3 +(5 n^4-27 n^2+24) w^2+ (3 n^4-n^3-13 n^2+3 n+12) w\Big\}
  \end{align} \ .
\end{subequations}

\subsubsection{\texorpdfstring{$\left\langle V_{(1, 0)} \right\rangle$ with map $(1,0,0)$}{V10, map (1, 0, 0)}}

For this 1-point function, $d_{(r, s+1)}(w) = -d_{(r, s)}(-w)$ and $d_{(r,s)}=d_{(r,-s)}$.

\begin{subequations}
  \label{eq:V10results}
  \begin{align}
d_\text{diag} &= 1 \\
d_{(\frac{1}{2}, 0)} &= 1 \\
d_{(1, 0)} &= w+1 \\
d_{(\frac{3}{2}, 0)} &= (-n-2) w^2-n+2 \\
d_{(\frac{3}{2}, \frac{2}{3})} &= 2(n-1) w^2-4 (n-2) \\
d_{(2, 0)} &= (n^2-4) w^3+(12-n^2) w+2 (n^2-2 n-4) \\
d_{(2, \frac{1}{2})} &= n^2 w (w^2-3) \\
d_{(\frac{5}{2}, 0)} &= (n^2+n-2)^2 w^4+(-3 n^4-6 n^3+13 n^2+16 n-20) w^2 \nonumber \\
  &\hspace{-5mm} + 5 n^4+2 n^3-27 n^2-12 n+36 \\
d_{(\frac{5}{2}, \frac{2}{5})} &= 2 \Big\{(n^2-n-1)(n^2 \varphi -n-2 \varphi -1) w^4 +\Big[-3 n^4 \varphi +3 n^3 (\varphi +1)+13 n^2 \varphi\nonumber \\
                    &\hspace{-5mm}  -8 n (\varphi +1)-5 (2 \varphi +1)\Big]w^2 + 2 (n-2) \Big[n^2 \varphi -n (2 \varphi +1)-2 \varphi -1\Big] \Big\} \\
d_{(\frac{5}{2}, \frac{4}{5})} &= -2 \Big\{(n^2-n-1)\Big[n^2 (\varphi -1)+n-2 \varphi +3\Big] w^4 \nonumber \\
  &\hspace{-5mm} +\Big[-3 n^4 (\varphi -1)+3 n^3 (\varphi -2) +13 n^2 (\varphi -1)-8 n (\varphi -2)-10 \varphi +15\Big]w^2 \nonumber \\
  &\hspace{-5mm} + 2 (n-2) \Big[n^2 (\varphi -1)+n (3-2 \varphi )-2 \varphi +3\Big]\Big\} \\
d_{(3, 0)} &= n^2 \Big\{(n^2-4)^2 w^5-4 (n^4-9 n^2+20) w^3+(n^2-4)^2 w^2\nonumber \\
  &\hspace{-5mm} +(5 n^4-40 n^2+92) w+n^4-4 n^3+16 n-4\Big\} \\
d_{(3, \frac{1}{3})} &= (n^2-1) \Big\{(n^4-4 n^2+3) w^5+(-4 n^4+20 n^2-18) w^3+(-n^4+4 n^2-3) w^2\nonumber \\
  &\hspace{-5mm} +2 (n^4-10 n^2+12) w+2 (n^4-n^3-5 n^2+3 n+6)\Big\}
  \end{align}
\end{subequations}

\subsubsection{\texorpdfstring{$\left\langle V_{(2, 0)} \right\rangle$ with maps $(2,0,0)$ and
    $(1,1,0)$}{V20, maps (2, 0, 0) and (1, 1, 0)}}

\paragraph{Map $(2, 0, 0)$}

For this 1-point function, $d_{(r, s+1)}(w) = d_{(r, s)}(-w)$ and $d_{(r,s)}=d_{(r,-s)}$.

\begin{subequations}
\label{V20-200}
  \begin{align}
d_\text{diag} &= 1 \\
d_{(\frac{1}{2}, 0)} &= 0 \\
d_{(1, 0)} &= 1 \\
d_{(\frac{3}{2}, 0)} &= -(n+2) w \\
d_{(\frac{3}{2}, \frac{2}{3})} &= 2 (n-1) w \\
d_{(2, 0)} &= (n-2) \Big\{(n+2) w^2-2)\Big\} \\
d_{(2, \frac{1}{2})} &= n (n w^2-2 n+2) \\
d_{(\frac{5}{2}, 0)} &= (n-1) (n+2) w \Big\{(n^2+n-2) w^2-2 (n^2+n-4)\Big\} \\
 d_{(\frac{5}{2}, \frac{2}{5})} &= 2(2 \varphi +1) w \Big\{- w^2 (n^2-n-1) \Big[n^2 (\varphi -2)+n (2 \varphi -3)+1\Big] \nonumber \\
& \hspace{-5mm} +2 n^4 (\varphi -2)+2 n^3 (\varphi -1)+n^2 (17-9 \varphi )+n (2-3 \varphi )+2 \varphi -5\Big\}\\
 d_{(\frac{5}{2}, \frac{4}{5})} &= 2(2 \varphi -3) w (- w^2 (n^2-n-1) \Big[n^2 (\varphi +1)+2 n \varphi +n-1\Big]\nonumber \\
& \hspace{-5mm} + 2 n^4 (\varphi +1)+2 n^3 \varphi -n^2 (9 \varphi +8)-3 n \varphi +n+2 \varphi +3) \\
d_{(3, 0)} &= (n-2)^2 \Big\{3 n^4+8 n^3+(n+2)^2 n^2 w^4+(n+2)^2 n^2 w-2 n^2\nonumber \\
& \hspace{-5mm} -(3 n^3+12 n^2+10 n-4) n w^2-14 n-1\Big\} \\
 d_{(3, \frac{1}{3})} &= (n-1)(n+1)^2 \Big\{(n^3-n^2-3 n+3) w^4+(-3 n^3+3 n^2+11 n-12) w^2\nonumber \\
& \hspace{-5mm} +(-n^3+n^2+3 n-3) w + 2 (n^2-3 n+2)\Big\}
  \end{align}
\end{subequations}

\paragraph{Map $(1, 1, 0)$}

For this 1-point function, $d_{(r, s+1)} = -d_{(r, s)}$ and $d_{(r,s)}=d_{(r,-s)}$.

\begin{subequations}
  \label{eq:V20results}
  \begin{align}
d_{(\frac{1}{2}, 0)} &= 1  \\
d_{(1, 0)} &= 1  \\
d_{(\frac{3}{2}, 0)} &= -2 (n+1)  \\
d_{(\frac{3}{2}, \frac{2}{3})} &= -2 (n-2)  \\
d_{(2, 0)} &= 2 (n^2-n-2)  \\
d_{(2, \frac{1}{2})} &= 0  \\
d_{(\frac{5}{2}, 0)} &= 2 (2 n^4+2 n^3-7 n^2-4 n+8)  \\
d_{(\frac{5}{2}, \frac{2}{5})} &= -2 (n^2-n-2) \Big\{n^2 \varphi -n (\varphi +1)-1\Big\}  \\
d_{(\frac{5}{2}, \frac{4}{5})} &= 2 (n^2-n-2) \Big\{n^2 (\varphi -1)-n (\varphi -2)+1\Big\}  \\
d_{(3, 0)} &= (n-2)^2 (2 n^4+6 n^3+7 n^2+6 n+3)  \\
d_{(3, \frac{1}{3})} &= (n+1)^2 (n^4-3 n^3-n^2+9 n-6) 
  \end{align} \ .
\end{subequations}

\chapter*{Conclusion}
\addcontentsline{toc}{chapter}{Conclusion}

\subsubsection*{Main results}

In this thesis, we have studied three lattice spin models: the $O(n)$, $PSU(n)$ and Potts
models. We have expressed their correlation functions as correlation functions in a family of
models called loop models. A major advantage of the latter is that they are well-defined when
$n \notin \mathbb{N}$, and much simpler at generic values of $n$. We have developed an algebraic framework to
study loop models, by reformulating them as 1+1-dimensional quantum spin chains.
In the continuum limit, these models are described by non-rational Conformal Field Theories. An
unusual feature of these CFTs is that when $n \notin \mathbb{N}$, their conformal spectrum involves fields
with non-integer multiplicities, as seen in their torus partition functions \eqref{eq:366} for
instance.

We have determined the three-point functions of loop models in section \ref{sec: 3pt}. Our formula is
expressed in terms of the Barnes double-gamma function, a special function which also enters the
expression of three-point functions of Liouville theory. We have provided extensive numerical
checks of our formula, both from lattice and numerical conformal bootstrap computations.

The main conceptual progress of our work is the understanding of the structure of the symmetry
of loop models, both on the lattice and in the continuum limit. In chapter \ref{chap: spectrum},
we have obtained the decomposition of the spectrum of the spin chains and the conformal field
theories as a bimodule under the periodic Temperley--Lieb algebra and its commutant, see
eq. \eqref{eq:107}. This decomposition shows that conformal states carry representations of the
algebra which is Schur--Weyl dual to the Temperley--Lieb algebra. We have called this symmetry a
global symmetry of the models. At generic $n$, the algebra of global symmetries is not
well-defined. However, we have shown that the Deligne construction can be extended to define a
notion of its category of representations. The key idea of this construction is to characterise
irreducible representations as the images of the simple idempotent morphisms of the periodic
Temperley--Lieb category, which are called periodic Jones--Wenzl projectors.

In chapter \ref{chap: correls}, we studied how this categorical global symmetry constrains
correlation functions. In section \ref{sec: alg}, we showed that when conformal states fuse,
the representations of the global symmetry that they carry fuse as well. This is why, unlike
in an ordinary CFT, the structure constants of loop models are not simply products of
three-point structure constants: gluing conformal pairs of pants also glues the corresponding
representations of the global symmetry, which contributes an extra factor. We illustrated this
on a torus one-point function, for which this factor is computed with Temperley--Lieb diagrams.
The resulting prediction agrees with the numerical conformal bootstrap.

Based on this example, we conjecture that the structure constants of loop models are given
by fusion diagrams associated with a pants decomposition of the surface on which the
correlation function is defined. For instance, on a genus-2 surface with moduli denoted
collectively by $x$, we conjecture that the partition function is
\begin{align}
\label{eq:399}
    Z(\text{genus}=2, x) = \sum_{V_1, V_2, V_3}
      \begin{tikzpicture}[scale=0.4]
      \draw (0, 0) circle (1cm);
      \draw (-1, 0) -- (1, 0);
      \node[above=-3pt] at (0, 1)  {$_{V_1}$};
      \node[above=-4pt] at (0, 0)  {$_{V_2}$};
      \node[above=-3pt] at (0, -1) {$_{V_3}$};
    \end{tikzpicture} \mathcal{G}_{V_1, V_2, V_3}(x) \ ,
\end{align}
where $\mathcal{G}_{V_1, V_2, V_3}(x)$ are conformal blocks, and each line of the diagram
carries a periodic Jones--Wenzl projector.

The fusion diagrams are evaluated with the diagrammatic rules of the Temperley--Lieb algebra, and
are rational functions of the loop weights. In ongoing work with Jesper Jacobsen and Hubert
Saleur, we find agreement between the diagrammatic computations and the numerical bootstrap
results of \cite{nrj23}. We have also tested the formalism on boundary loop models, again
finding agreement with numerical bootstrap results. These results will appear in a forthcoming
paper with Max Downing, Rongvoram Nivesvivat and Jesper Jacobsen.

We conjecture that the set of conformal data together with the categorical fusion data
discovered in this thesis determine all correlation functions of loop CFTs.

\subsubsection*{Future directions}

The algebraic approach to the computation of structure constants in loop models that we have
proposed is very new, and much remains to be understood. We start by stating some of the technical
difficulties that still need to be overcome, and conclude with more open ideas.

\begin{itemize}
\item \textbf{Computing periodic Jones--Wenzl projectors.} The algorithm proposed in section
  \ref{sec: alg} is exponentially expensive in the number of legs $2r$, and only reaches
  $2r \lesssim 7$. In \cite{Langlois_R_millard_2026}, a recursion formula was proposed for a
  related family of projectors, which may be adaptable to the projectors appearing in our
  construction.

\item \textbf{Rational values of $\beta^2$.} Our results hold for generic $\beta$. At rational
  $\beta^2$, which includes the integer values of $n$ where the original spin models and
  physical examples such as percolation live, both the conformal blocks and the periodic
  Jones--Wenzl projectors have a complicated pole structure. We expect the poles to cancel in
  correlation functions, which should be analytic in $n$, but we have not shown this.
  A concrete target is an explicit formula for four-point connectivities in percolation.

\item \textbf{Higher-rank models.} Our construction should apply to models based on
  higher-rank diagram algebras, such as the spider web models of \cite{lgj21}. Given their
  conformal spectrum, correlation functions could in principle be obtained by evaluating
  fusion diagrams in the corresponding algebras.

\item \textbf{The category of global symmetry representations.} We expect this category to be an
  infinite generalisation of a fusion category: it has infinitely many simple objects, labelled
  by pairs $(r, s)$. The Temperley--Lieb diagrammatic rules make it possible to assign a value to
  any fusion diagram. In particular, diagrams of the following form are candidates for its
  $F$-symbols:
  \begin{align}
  \label{eq:401}
  {(F^{V_1V_2V_3}_{V_4})^{V'}}_V
      &= \begin{tikzpicture}[scale=0.6]
        \draw (0, 0) circle (1cm);
        \draw (0, 0) -- (0, 1);
        \pgfmathsetmacro{\y}{sqrt(3)}
        \node[left = -2pt] at (-\y / 2, 0.5) {$_{V_4}$};
        \node[right = -2pt] at (\y / 2, 0.5) {$_{V'}$};
        \node[below = -2pt] at (0, -1) {$_{V_3}$};
        \draw (0, 0) -- (-\y / 2, -0.5);
        \draw (0, 0) -- (\y / 2, -0.5);
        \node[left=-3pt] at (0, 0.5) {$_{V_1}$};
        \node[below=-5pt] at (-0.25, -\y / 4) {$_V$};
        \node[above=-1pt] at ( 0.5, -\y / 4) {$_{V_2}$};
      \end{tikzpicture}
  \end{align}
  Proving that the category is well defined requires showing that these diagrams satisfy the
  pentagon identities. These involve infinite sums over simple objects. Thus, proving crossing
  or pentagon identities requires computing an infinite number of $F$-symbols. A possible route
  is to realise the category as the representation category of a type of affine Hecke algebra,
  which could provide the consistency conditions without direct computation.

\item \textbf{CFTs from fusion categories.} A fundamental question raised by our approach is:
  for which fusion categories, finite or infinite, does a consistent CFT exist, with structure
  constants given by fusion diagrams of the category? A general answer could possibly allow one
  to find new exactly solvable two-dimensional CFTs. A possible first step toward this ambitious
  project is to find an algebraic derivation of the conformal dimensions in critical loop
  models, possibly via integrability. Such a derivation could then plausibly be generalised to
  other fusion categories.
\end{itemize}

\begingroup
\newgeometry{top=1.4cm,bottom=2.5cm}
\renewcommand{\contentsname}{Detailed Contents}
\etocsettocstyle{\chapter*{Detailed Contents}\vspace{-1cm}}{}
\etocsettocdepth{subsubsection}
\tableofcontents
\addcontentsline{toc}{chapter}{\contentsname}
\restoregeometry
\endgroup
\pagebreak

\printbibliography[heading=bibintoc]
 
\end{document}